\documentclass[pdflatex,sn-mathphys-num]{sn-jnl}

\usepackage{graphicx}%
\usepackage{multirow}%
\usepackage{amsmath,amssymb,amsfonts}%
\usepackage{amsthm}%
\usepackage{mathrsfs}%
\usepackage[title]{appendix}%
\usepackage{xcolor}%
\usepackage{textcomp}%
\usepackage{manyfoot}%
\usepackage{booktabs}%
\usepackage{algorithm}%
\usepackage{algorithmicx}%
\usepackage{algpseudocode}%
\usepackage{listings}%

\usepackage{bbm}
\usepackage{tabularx}  

\usepackage[table]{xcolor}

\usepackage{xr-hyper}
\usepackage{dcolumn}
\usepackage{bm}

\theoremstyle{thmstyleone}%
\newtheorem{theorem}{Theorem}
\newtheorem{proposition}[theorem]{Proposition}%

\theoremstyle{thmstyletwo}%

\theoremstyle{thmstylethree}%

\makeatletter
\AtBeginDocument{%
  \@twosidefalse\@mparswitchfalse
  \setlength{\oddsidemargin}{\dimexpr(\paperwidth-\textwidth)/2-1in-\hoffset\relax}%
  \setlength{\evensidemargin}{\oddsidemargin}%
}
\makeatother

\begin{document}

\title[Interaction-order decomposition]{Interaction-order decomposition as a unifying framework for multivariate information measures}

\author*[1,2]{\fnm{Gustavo} \sur{Menesse}}\email{gmenesse@facen.una.py}

\author[1]{\fnm{Adrián} \sur{Roig}}

\author[4]{\fnm{Matteo} \sur{Neri}}

\author[5]{\fnm{Alberto} \sur{Liardi}}

\author[5]{\fnm{Pedro A.M.} \sur{Mediano}}

\author[1]{\fnm{Joaquín J.} \sur{Torres}}

\author[3]{\fnm{Henrik J.} \sur{Jensen}}

\affil[1]{\orgdiv{Department of Electromagnetism and Matter Physics and Institute ``Carlos I'' of Theoretical and Computational Physics}, \orgname{University of Granada}, \orgaddress{\street{Campus de Fuentenueva}, \city{Granada}, \postcode{18071}, \state{Andalucia}, \country{Spain}}}

\affil[2]{\orgdiv{Departamento de F\'{\i}sica}, \orgname{Facultad de Ciencias Exactas y Naturales, Universidad Nacional de Asunci\'{o}n}, \orgaddress{\city{San Lorenzo}, \state{Central}, \country{ Paraguay}}}

\affil[3]{\orgdiv{Centre for Complexity Science and Department of Mathematics}, \orgname{Imperial College London}, \orgaddress{\city{South Kensington Campus, London SW7 2AZ}, \country{UK}}}

\affil[4]{\orgdiv{Institut de Neuroscience de la Timone}, \orgname{Aix-Marseille University,  UMR 7289 CNRS, 13005}, \orgaddress{\city{Marseille}, \country{France}}}

\affil[5]{\orgdiv{Department of Computing}, \orgname{Imperial College London}, \orgaddress{\city{South Kensington Campus, London SW7 2AZ}, \country{UK}}}

\abstract{Measures of multivariate interdependence built from Shannon entropies, such as the total correlation and the O-information, are widely used to characterize collective structure in complex systems, yet it is often unclear what they quantify, how they compare, and why their estimates are biased. We show that every such measure that treats all variables alike admits an interaction-order decomposition, a representation as a weighted sum of the interdependence present in subsets of variables, with one weight per interdependence order. These order weights govern how each measure responds to statistical structure and predict the exact bias of its plug-in estimate on independent data. For synergy--redundancy balance measures, they show that a bias towards synergy is unavoidable and identify the O-information as the measure with the lowest computational cost, with a bias at most twice the smallest possible. Finally, they explain why a mixture of distributions with no interdependence can be synergistic. The interaction-order decomposition thus provides a unifying framework for choosing and interpreting these measures.}

\keywords{multivariate information, high-order interdependence, synergy and redundancy, O-information, interaction information, sampling bias, Fourier analysis}

\maketitle

\section{Introduction}
\label{sec:intro}
 
Interdependencies among variables are a defining feature of complex systems, 
and characterizing their organization is a central problem in fields ranging from statistical physics to neuroscience~\cite{battiston2026collective, Rosas2022, neri2025taxonomy, santoro2026charting, combrisson2025, neri2026role, Menesse2024b}. 
Information theory provides a general framework for quantifying collective statistical structure, 
including redundancy, synergy, and other forms of distributed dependence \cite{shannon_mathematical_1948, Rosas2019, Williams2010, liardi2026, Menesse2024}. 
Many measures developed for this purpose are linear combinations of Shannon entropies evaluated on subsets of variables~\cite{Rosas2019,Rosas2025,Lizier2012,Luppi2022,luppi2024,rajpal2023synergistic}. 
Their interpretation is often clear for canonical distributions: these measures vanish for independent variables, while distributions defined by collective rules, such as the $N$-bit COPY and XOR, provide reference cases associated with redundancy and synergy, respectively \cite{Rosas2019}.

Away from such reference distributions, however, the behavior of these measures can be difficult to interpret.
Measures built from entropies cannot distinguish some qualitatively different dependence structures, such as the dyadic and triadic systems studied in Ref.~\cite{James2017}.
Their responses to simple changes in a distribution can be counterintuitive.
The sign of classic measures, such as the co-information, depends on the parity of the number of variables~\cite{Bell2003Coinfo,VARLEY2025,Rosas2025},
and their estimates exhibit systematic finite-sample biases~\cite{Gehlen2024}.
These examples raise a central question: which features of a reported information measure reflect the statistical structure of the system, and which follow from the definition of the measure itself?

Existing frameworks provide useful coordinates for comparing multivariate information measures. 
Early work expressed this class in terms of a basis of non-negative measures $u_k$~\cite{Han1978}, and Rosas \emph{et al.} used this basis to organize measures through entropic conjugation, which exchanges low- and high-order interdependence~\cite{Rosas2025}. 
These representations organize the class and relate measures to one another~\cite{Han1978,Rosas2025}, 
but they leave open how a measure quantifies interdependence of different orders, 
how it responds to different interdependence structures, and why its estimates are systematically biased in particular ways.
In this work, we introduce the interaction-order decomposition, a representation that answers these questions together.

We first show that every labeling-symmetric Shannon measure can be expressed as a weighted sum of the interaction information of subsets of variables, with one weight $\lambda_m$ for all the subsets of $m$ variables, that is, for all the interdependences of order $m$.
The set $\{\lambda_m\}$ of order weights characterizes each measure of the class uniquely and, more importantly, provides a common framework for understanding how different measures extract distinct aspects of the interdependence structure.

\begin{figure}[hbt]
    \centering
    \includegraphics[width=\linewidth]{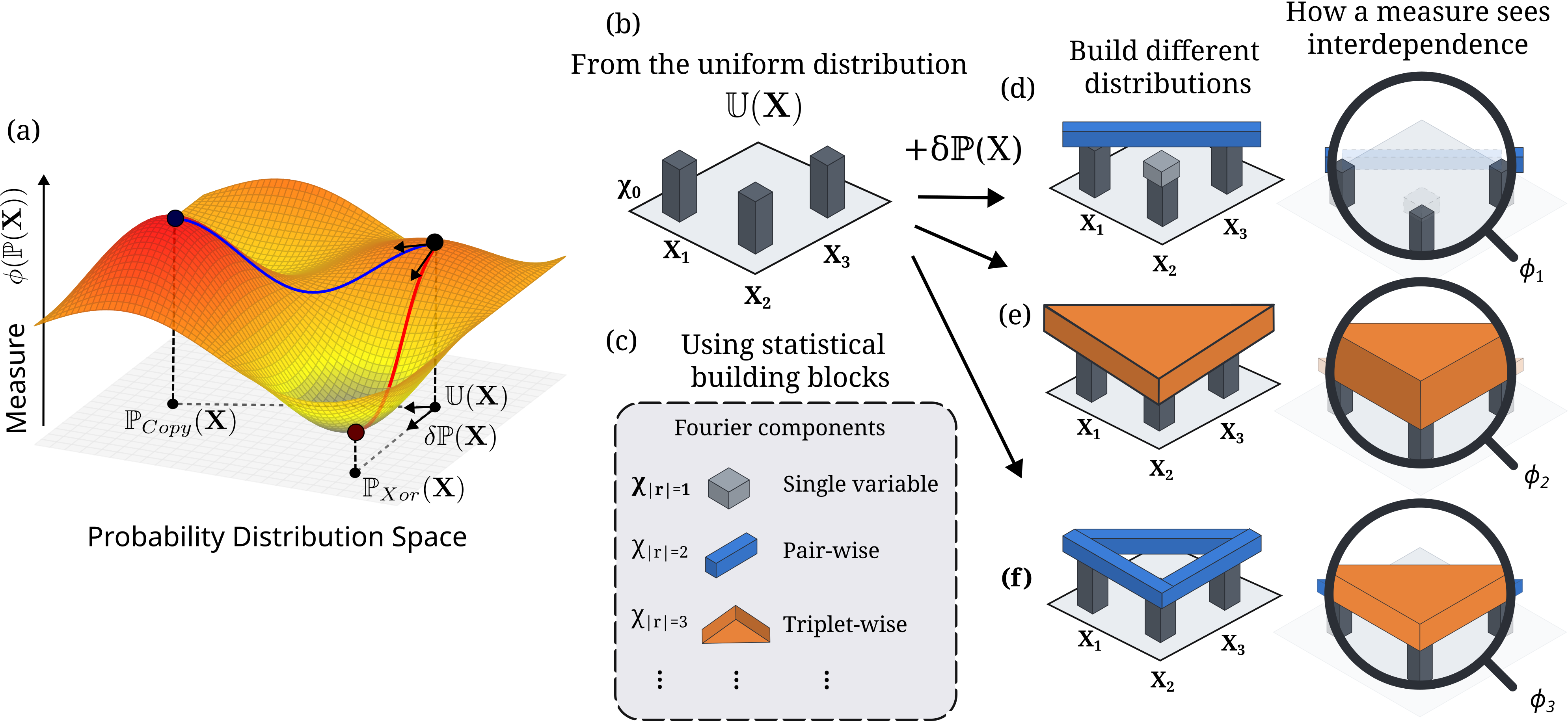}
    \caption{\textbf{How multivariate information measures quantify statistical structure.}
\textbf{(a)}~Discrete probability distributions are points of the probability
simplex, and a measure $\phi$ defines a scalar field over it (schematic). Its
stationary points and its local geometry around them determine how it responds
to statistical structure as the distribution moves across the simplex (Sec.~\ref{sec:local}).
\textbf{(b,c)}~Starting from the uniform distribution $\mathbb U$ (flat ground,
with the variables as pillars), any other distribution can be built by adding
Fourier components (blocks, see Methods~\ref{sec:Four_rep}), each involving a definite set of variables:
single variables, pairs, triplets, and so on.
\textbf{(d--f)}~Three distributions built from different blocks. A measure
(magnifying glass) can read the same building in different ways: depending on
the measure, (d)~it does not count some blocks (component is invisible), (e)~it gives them a greater weight (magnify them), and
(f)~blocks on few variables (low-order blocks) can be seen together as a
block involving more of them (a high-order block).}
\label{fig:geometric-view}
\end{figure}

We then ask how these measures respond as statistical structure is built into a distribution.
Viewing each measure as a landscape over the probability simplex (Fig.~\ref{fig:geometric-view}a), we take the uniform distribution $\mathbb U$ as a reference.
At $\mathbb U$ no interdependence structure is present, and any departure from it adds statistical structure, so the shape of the landscape around $\mathbb U$ tells how a measure responds to that structure.

Figure~\ref{fig:geometric-view} summarizes our approach.
We Taylor-expand each measure around $\mathbb U$.
The discrete Fourier basis is central to this expansion, because each Fourier component defines a perturbation supported on a definite subset of variables (Fig.~\ref{fig:geometric-view}b,c), and in this basis every term of the Taylor series takes a closed form.
The order weights reappear as the eigenvalues of the Hessian at $\mathbb U$, defining the local curvature of the measure, and they also govern every higher-order term.
Thus, a single, alphabet-independent set of numbers determines both what a measure quantifies and how it responds to statistical structure, including which components it ignores and which it amplifies (Fig.~\ref{fig:geometric-view}d,e).
The expansion also reveals how components involving few variables combine to generate interdependence involving many (Fig.~\ref{fig:geometric-view}f).
Beyond characterizing the local response of each measure, it explains how their values evolve as statistical dependencies develop, with consequences for both the interpretation of interdependence and its estimation from finite data.

This novel approach explains behaviors of these measures that were previously not understood, and reveals new ones.
The interaction-order decomposition gives the exact mean of the plug-in estimate of any measure on independent data, at any sample size.
It shows why some measures are biased upwards and others downwards, and why the bias differs between discrete and Gaussian variables.
For measures of synergy--redundancy balance, it reveals a trade-off between interpretability, bias and computational cost.
No measure that weights a single order of interdependence can separate redundancy from synergy by its sign for every system size, as the parity-dependent signs of the interaction information and the co-information illustrate.
Measures whose sign has a consistent interpretation as redundancy versus synergy carry an unavoidable bias towards synergy, as the O-information does.
Among them, the O-information has the lowest computational cost, with a bias at most twice the smallest possible.
Finally, the interaction-order decomposition explains why a mixture of distributions with no interdependence can be synergistic.
Together, these results give a principled basis for choosing a measure of multivariate interdependence, anticipating the bias of its estimates, and interpreting its values.

\section{Results}
\label{sec:results}

\subsection{A unifying decomposition for Shannon measures}
\label{sec:measures-kappa}

Consider $N$ discrete random variables $X_1,\dots,X_N$, each taking $q$ values, collected in the random vector $\mathbf X=(X_1,\dots,X_N)$ with joint probability distribution $\mathbb P(\mathbf X)$.
As usual, capital letters denote random variables and lower-case letters their values, so that $\mathbf x=(x_1,\dots,x_N)$ is a joint state and $\mathbb P(\mathbf x)$ is its probability.

To refer to groups of variables, we label them by their indices.
For a subset of indices $\mathbf a\subseteq I_N=\{1,\dots,N\}$, we write $\mathbf X^{\mathbf a}=(X_i)_{i\in\mathbf a}$ for the random vector of the variables whose indices are in $\mathbf a$, listed in increasing order of index, and $\mathbf x^{\mathbf a}=(x_i)_{i\in\mathbf a}$ for their values.
For example, with $N=4$ and $\mathbf a=\{1,3\}$, we have $\mathbf X^{\mathbf a}=(X_1,X_3)$ and $\mathbf x^{\mathbf a}=(x_1,x_3)$, while $\mathbf a=I_N$ recovers the full vector $\mathbf X$.
Accordingly, $\mathbb P(\mathbf X^{\mathbf a})$ is the marginal distribution of the subset, obtained from $\mathbb P(\mathbf X)$ by summing over the values of all variables whose indices are not in $\mathbf a$, and $\mathbb P(\mathbf x^{\mathbf a})$ is the probability that $\mathbf X^{\mathbf a}=\mathbf x^{\mathbf a}$.

The Shannon entropy~\cite{shannon_mathematical_1948} of the subset is
\begin{equation}
  H(\mathbf X^{\mathbf a})=-\sum_{\mathbf x^{\mathbf a}}\mathbb P(\mathbf x^{\mathbf a})\ln\mathbb P(\mathbf x^{\mathbf a})\,,
  \label{eq:entropy}
\end{equation}
where the sum runs over the joint values of the variables in $\mathbf a$ with $\mathbb P(\mathbf x^{\mathbf a})>0$, which form the support of the marginal distribution of $\mathbf X^{\mathbf a}$.
When the subset is given explicitly, we list its variables directly, writing for instance $H(X_1)$ for $H(\mathbf X^{\{1\}})$ and $H(X_1,X_3)$ for $H(\mathbf X^{\{1,3\}})$.

Combinations of these entropies quantify how the variables depend on each other.
For two variables $\mathbf{X}^{\{1,2\}}=(X_1,X_2)$, the mutual information
\begin{equation}
  I(X_1;X_2)=H(X_1)+H(X_2)-H(X_1,X_2)
  \label{eq:mi}
\end{equation}
vanishes if and only if they are independent.
Unlike the linear correlation, which can vanish for dependent variables, it therefore detects any form of statistical dependence, and it is the natural measure of the dependence between two variables.

For $N$ variables, there is no single extension, and many multivariate measures have been proposed, such as the total correlation (TC)~\cite{Watanabe1960}, the dual total correlation (DTC)~\cite{Han1975}, the S-information ($\Sigma$) and the O-information ($\Omega$)~\cite{James2011,Rosas2019}, and others (Table~\ref{tab:measures} in Methods).
They are built from the same entropies of subsets of variables, but their different definitions make it hard to see which aspects of the statistical structure each one emphasizes.
Following Refs.~\cite{Han1978,Rosas2025}, we consider measures of the form
\begin{equation}
  \phi(\mathbb P)=\sum_{k=1}^{N}c_k\sum_{|\mathbf a|=k}H(\mathbf X^{\mathbf a})\,,
  \label{eq:phi-symmetric}
\end{equation}
where the inner sum runs over all subsets $\mathbf{a}$ of $k$ variables.
The class is defined by two properties:
\begin{enumerate}
    \item[(i)] \emph{Labeling symmetry}: the measure does not change when the variables are relabeled, so all subsets of the same size share a coefficient $c_k$, as in Eq.~\eqref{eq:phi-symmetric}.
    \item[(ii)] \emph{Dependency}: $\phi$ vanishes for independent variables, which constrains the coefficients $c_k$ (Methods~\ref{sec:phi-kappa}).
\end{enumerate}
We show that all such measures act on a common set of distribution-dependent quantities, the subset interdependences, and differ only in how they weight them.

\subsubsection{Subset interdependences and the order weights}
\label{sec:order-weights}

To construct these quantities, we use inclusion--exclusion on the
lattice of subsets
\cite{Ting1962,Yeung1991,Bell2003Coinfo}. For every
subset $S$ containing at least two variables, define
\begin{equation}
  \kappa_S=(-1)^{|S|}\,\mathrm{coI}(\mathbf X^{S})
  =-\sum_{\mathbf{b}\subseteq S}(-1)^{|S|-|\mathbf{b}|}\,H(\mathbf X^{\mathbf{b}})\,,
  \label{eq:kappa}
\end{equation}
where $\mathrm{coI}$ is the co-information~\cite{Bell2003Coinfo} (Table~\ref{tab:measures}) of the
variables in $S$, and $\kappa_S$ is the interaction information~\cite{McGill1954}. For two variables,
$\kappa_{ij}=I(X_i;X_j)$; for three,
$\kappa_{ijk}=I(X_i;X_j\,|\,X_k)-I(X_i;X_j)$, being positive when the triplet
is synergy-dominated. 
We call $\kappa_S$ the \emph{interdependence} of $S$, following the
common reading of the interaction information as the dependence among
the variables of $S$ not accounted for by its smaller
subsets~\cite{Williams2010,VARLEY2025}.

These quantities provide the building blocks for the following result.
\begin{proposition}\label{prop:phi-kappa}
Every measure $\phi$ satisfying (i) and (ii) can be written, for any
distribution $\mathbb P$, as
\begin{equation}
  \phi(\mathbb P)=\sum_{m=2}^{N}\lambda_m
  \sum_{|S|=m}\kappa_S(\mathbb P)\,.
  \label{eq:phi-kappa}
\end{equation}
\end{proposition}
 
The proof (see Methods~\ref{sec:phi-kappa}) follows from Möbius
inversion of the entropies on the lattice of subsets
\cite{Yeung1991,Bell2003Coinfo,Jansma2025}. We call $\{\lambda_m\}$ the \emph{order weights} of $\phi$, and Eq.~\eqref{eq:phi-kappa}, 
which groups the interaction informations $\kappa_S$ by their order $|S|$, its \emph{interaction-order decomposition}.
In terms of the entropy coefficients $c_k$,
the order weights are
\begin{equation}
  \lambda_m = -\sum_{k=m}^{N} c_k
  \binom{N-m}{k-m}\,,\qquad m=1,\dots,N\,.
  \label{eq:lam_general}
\end{equation}
The condition that the measure vanishes for mutually independent
variables is equivalent to $\lambda_1=0$ (Methods~\ref{sec:phi-kappa}), which explains
why only subset sizes $m\geq2$ appear in
Eq.~\eqref{eq:phi-kappa}. The transformation can be inverted (see Methods~\ref{sec:phi-kappa}). 
Thus, the order weights $(0,\lambda_2,\dots,\lambda_N)$ provide coordinates for the class of measures considered here.

The representation in Eq.~\eqref{eq:phi-kappa} separates
the distribution-dependent quantities $\kappa_S$ from the
measure-dependent weights $\lambda_m$. 
All measures in the
class therefore act on the same subset interdependences,
differing only in how they weight them.
 
\subsubsection{Order weights of common measures}
\label{sec:measures_spectra}
 
For several widely used measures, the order weights take simple
closed forms (derivations in Supplementary Information
Sec.~\ref{si:spectra}). For $2\leq m\leq N$,
\begin{equation}
\begin{gathered}
  \lambda_m^{\rm TC}=1,\qquad
  \lambda_m^{\rm DTC}=m-1,\qquad
  \lambda_m^{\Sigma}=m,\qquad
  \lambda_m^{\Omega}=2-m,\\[4pt]
  \lambda_m^{\rm coI}=(-1)^N\delta_{m,N},\qquad
  \lambda_m^{\rm TSE}=
  \frac{(N+1)(m-1)}{2(m+1)}\,,
\end{gathered}
\label{eq:spectra}
\end{equation}
with $\lambda_1=0$ for all these measures. None of these
weights depends on the alphabet size $q$.

\begin{figure}[t]
    \centering
    \includegraphics[width=\linewidth]{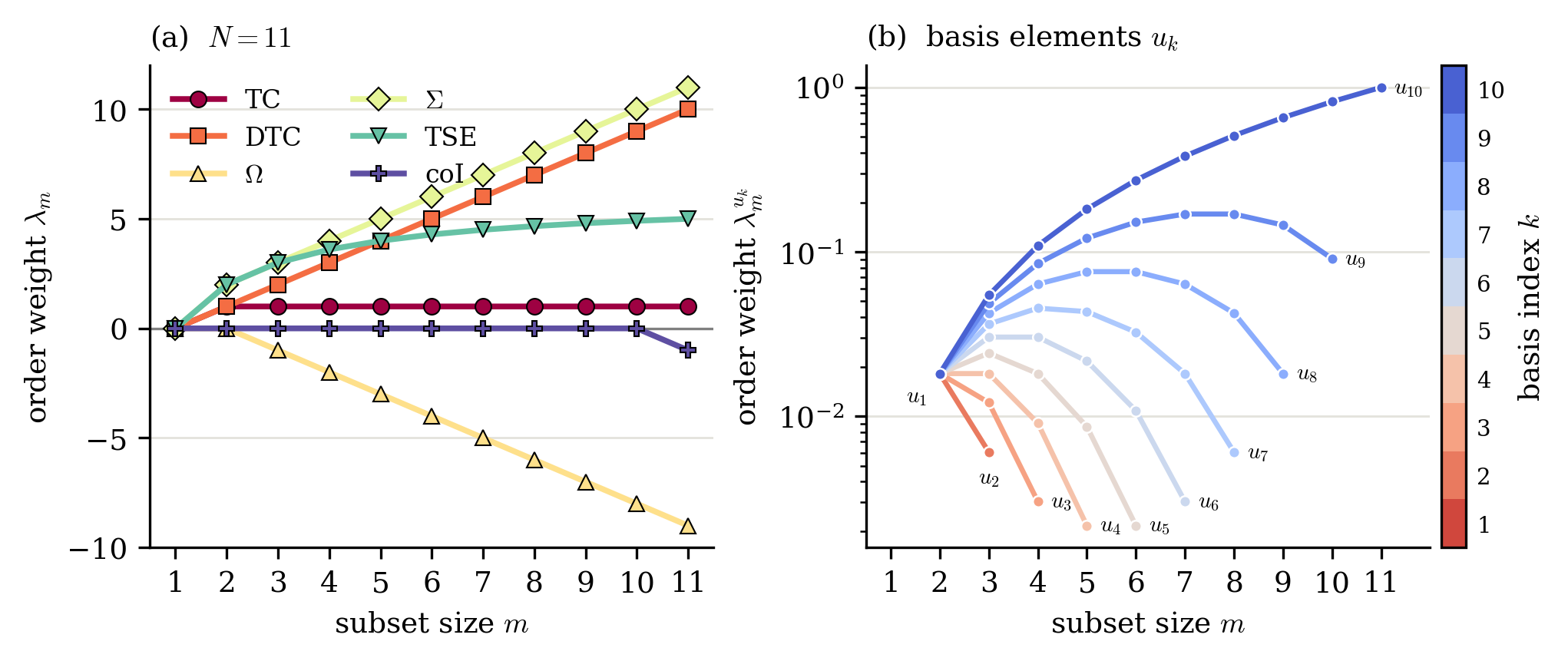}
    \caption{\textbf{Order weights of common multivariate information
measures.} Each panel shows, as a function of $m$, the weight $\lambda_m$ that a measure assigns to the interdependence of subsets of $m$ variables (Eq.~\eqref{eq:phi-kappa}), for $N=11$.
\textbf{(a)}~Six common measures (Eq.~\eqref{eq:spectra}). The
profiles distinguish measures that weight all subset sizes equally,
emphasize larger subsets, assign negative weights to higher orders,
or retain only the interdependence of the full set.
\textbf{(b)}~The basis elements $u_k$, $k=1,\dots,N-1$, in which
all measures of the class decompose~\cite{Han1978,Rosas2025}
(Supplementary Information, Sec.~\ref{si:spectra}). Each $u_k$
assigns positive weights to subsets of $2$ to $k+1$ variables and
zero weight to larger subsets.}
    \label{fig:spectra}
\end{figure}

The profiles in Fig.~\ref{fig:spectra} reveal how these
measures differ in their sensitivity to interdependence at
different subset sizes. TC assigns equal
weight to every subset size. DTC
and $\Sigma$ increasingly emphasize larger
subsets, whereas the weights of total shared entropy (TSE)
increase more slowly and approach a finite limit.
$\Omega$ assigns zero weight to pairs and
negative weights to all larger subsets, with increasingly
negative weights as the subset size grows. Co-information, in contrast, retains only the
interdependence of the full set. Its factor $(-1)^N$ follows
from the sign convention in Eq.~\eqref{eq:kappa}.

These differences also clarify an important limitation of
interpreting a measure in isolation. When weights have
different signs, contributions from distinct subset sizes
can cancel, so a measure may vanish even when the
distribution has nonzero subset interdependences. 

The order-weight profiles describe how each measure combines
interdependences across subset sizes. We next examine their
consequences for two canonical dependency structures, COPY and
generalized XOR (GXOR), which provide a direct comparison between
redundancy-dominated and synergy-dominated dependencies.

The $q$-ary COPY
distribution sets all variables to a common value drawn uniformly from
$\mathbb Z_q$. The generalized XOR (GXOR) distribution draws
$X_1,\dots,X_{N-1}$ independently and uniformly, and sets the last
variable so that $\sum_iX_i\equiv0\pmod q$. For $q=2$ they reduce to
the $N$-bit COPY and XOR, hallmarks of redundancy and
synergy~\cite{Rosas2019}. Every proper marginal of GXOR is uniform, so
$\kappa_S=0$ for $|S|<N$ and $\kappa_{I_N}=\ln q$. Every subset of $m$
COPY variables is itself a COPY, with co-information $\ln q$, so
$\kappa_S=(-1)^{m}\ln q$. Hence, any multivariate measure $\phi$ evaluated on GXOR and COPY can be written as
\begin{equation}
\phi(\mathbb P_{\mathrm{GXOR}})=\lambda_N\ln q\,,\qquad
  \phi(\mathbb P_{\mathrm{COPY}})=\ln q\sum_{m=2}^{N}(-1)^m\binom Nm\lambda_m\,.
\label{eq:extremals-spectral}
\end{equation}

For co-information,
$\mathrm{coI}(\mathbb P_{\mathrm{COPY}})=\ln q$ and
$\mathrm{coI}(\mathbb P_{\mathrm{GXOR}})=(-1)^N\ln q$.
Although GXOR is synergistic for every $N$, the sign of coI
on it depends on the parity of $N$
\cite{Bell2003Coinfo,VARLEY2025,Rosas2025}.
Equation~\eqref{eq:extremals-spectral} shows that this limitation affects every measure that weights a single order of interdependence.
If that order is $m<N$, the measure vanishes on GXOR, since every proper subset of GXOR has $\kappa_S=0$.
If it is $m=N$, the measure is the co-information up to a factor, and its sign on GXOR or on COPY depends on the parity of $N$.
A sign that separates the two for every $N$ therefore requires combining several orders, as the O-information does, with $\lambda_m=2-m$ yielding $-(N-2)\ln q$ on GXOR and $(N-2)\ln q$ on COPY.

\subsection{Local geometry near independence}
\label{sec:local}

Section~\ref{sec:measures-kappa} showed how each measure weights the interdependence in subsets of each size. 
We now ask how each measure responds as statistical structure is introduced. 
For discrete variables, throughout the rest of the paper, we take as reference the uniform distribution $\mathbb U(\mathbf x)=q^{-N}$, at which all variables
are independent and every measure vanishes. 
Any departure from $\mathbb U$ adds statistical structure, which makes it the natural point from which to study how $\phi$ responds. 
Viewing each measure as a scalar field over the probability simplex (Fig.~\ref{fig:geometric-view}a), we find that $\mathbb U$ is also a stationary point of every measure, $\delta\phi|_{\mathbb U}=0$ (Proposition~\ref{Proposition_7}, Methods~\ref{app:extremals}).
Measures therefore differ only in their local geometry around $\mathbb U$, which we describe through the Taylor expansion of $\phi$, starting at the second variation, the local curvature.
To describe the statistical structure created in the perturbation of $\mathbb U$, we need coordinates indicating which variables each piece of added structure involves. 
Fourier components provide them (Fig.~\ref{fig:geometric-view}b,c). 
Using these coordinates, we derive every term of the Taylor expansion in closed form and show that the order weights govern all of them. 

\subsubsection{Fourier components and the Taylor expansion}
\label{sec:variations}

To build intuition for Fourier components as coordinates for
statistical structure, we start with Boolean variables $x_i\in\{0,1\}$, viewed as spins $s_i=(-1)^{x_i}$, as in the familiar Ising system. 
Every distribution can then be
written as~\cite{ODonnell2014}
\begin{equation}
  \mathbb P(\mathbf x)=\mathbb U(\mathbf x)\Big[1+\sum_{S\neq\emptyset}
  \hat\rho_S\prod_{i\in S}s_i\Big]\,,\qquad
  \hat\rho_S=\mathbb E_{\mathbb P}\Big[\prod_{i\in S}s_i\Big]\,,
  \label{eq:odonell}
\end{equation}
where the sum runs over the non-empty subsets $S\subseteq\{1,\dots,N\}$ of spins.
Each term of the sum, $\hat\rho_S\prod_{i\in S}s_i$, is the Fourier component of $\mathbb P$ on $S$, and its coefficient $\hat\rho_S$ is a spin moment: $\hat\rho_i$ is the magnetization of $s_i$, $\hat\rho_{ij}$ the correlation of a pair of spins, $\hat\rho_{ijk}$ that of a triplet, and so on.
All of them vanish at $\mathbb U$, as in any Ising model at infinite temperature.
The component on $S$ changes the joint distribution of the spins in $S$, but none of its marginals on fewer spins. 
The three-bit XOR, for instance, has $\hat\rho_{123}=1$ and every other coefficient zero, so its statistical structure involves the three spins jointly and is invisible in any pair. 
The three-bit COPY has instead $\hat\rho_{ij}=1$ for the three pairs and no component on the triplet. 
Each component is thus a block of statistical structure placed on a definite subset of variables (Fig.~\ref{fig:geometric-view}b,c), 
and, as we show below, $\kappa_S$ (Eq.~\eqref{eq:kappa}) depends (at quadratic order) only on the component on $S$.

The same expansion can be written in Fourier notation, which extends
directly to variables with more than two states and which we use in the
rest of the paper. Each subset $S$ is labeled by a vector $\mathbf r$ of
zeros and ones, with $r_i=1$ for the variables in $S$. For three
variables, for instance, $S=\{1,3\}$ corresponds to $\mathbf r=(1,0,1)$.
The product of the spins in $S$ is then
$(-1)^{\mathbf r\cdot\mathbf x}$, which we write $\chi_{\mathbf r}(\mathbf x)$.
In this notation, Eq.~\eqref{eq:odonell} reads
\begin{equation}
  \rho(\mathbf x)=\sum_{\mathbf r\neq\mathbf 0}\hat\rho(\mathbf r)\,\chi_{\mathbf r}(\mathbf x)\,,
  \label{eq:rho-fourier}
\end{equation}
where $\rho=\mathbb P/\mathbb U-1$ is the relative deviation of
$\mathbb P$ from uniformity, i.e. the perturbation that takes $\mathbb U$ to $\mathbb P$, 
and $\hat\rho(\mathbf r)=\mathbb E_{\mathbb P}[\chi_{\mathbf r}]$ is the moment of the spins in $S$. 
We call $\mathbf r$ a Fourier direction, since $\chi_{\mathbf r}$ gives the direction in which the distribution departs from $\mathbb U$ when structure is added on $S$. 
The support of a direction $\mathbf r$ is the set of variables it involves, $a(\mathbf r)=\{i:r_i\neq0\}$.
Its weight is the number of these variables, $\mathrm{wt}(\mathbf r)=|a(\mathbf r)|$.

For variables with $q$ states, the same construction holds with complex
characters, $\chi_{\mathbf r}(\mathbf x)=\omega^{\mathbf r\cdot\mathbf x}$,
where $\omega=e^{2\pi i/q}$ and each entry $r_i$ ranges over
$\{0,\dots,q-1\}$~\cite{ODonnell2014}. For $q=3$, for instance,
$\mathbf r=(1,0,2)$ involves $X_1$ and $X_3$ and has weight two.
Unlike for spins, several directions now share the same support: each subset of $m$ variables carries $(q-1)^m$ of them. 
The coefficients become $\hat\rho(\mathbf r)=\mathbb E_{\mathbb P}[\overline{\chi_{\mathbf r}}]$,
and, as for spins, the component along $\mathbf r$ leaves every marginal on fewer variables unchanged (Methods~\ref{sec:Four_rep}).

In these coordinates, we obtain every term of the Taylor expansion of $\phi$ around $\mathbb U$ in closed form, together with the domain in which the expansion converges.
\begin{proposition}\label{prop:expansion}
Let $\phi$ satisfy (i) and (ii), and let $\rho=\mathbb P/\mathbb U-1$
satisfy $\displaystyle\|\rho\|_\infty=\max_{\mathbf x}|\rho(\mathbf x)|\leq1$. Then
$\displaystyle \phi(\mathbb P)=\sum_{n\geq2}\delta^n\phi|_{\mathbb U}$, where the series
converges absolutely and
\begin{equation}
  \delta^n\phi\big|_{\mathbb U}
  = \frac{(-1)^{n}}{n(n-1)}
  \sum_{\substack{\mathbf r_1,\dots,\mathbf r_n\neq\mathbf 0\\ \mathbf r_1+\dots+\mathbf r_n=\mathbf 0\ (\mathrm{mod}\ q)}}
  \lambda_{|a(\mathbf r_1)\cup\dots\cup a(\mathbf r_n)|}\;
  \hat\rho(\mathbf r_1)\cdots\hat\rho(\mathbf r_n)\,.
  \label{eq:nth-uniform}
\end{equation}
\end{proposition}
The derivation is given in Methods~\ref{sec:nth_var}, with details in Supplementary Information, Sec.~\ref{si:nth-variation}.
In other words, Proposition~\ref{prop:expansion} writes any measure, at any distribution in this domain, as a sum over products of Fourier coefficients, in which each product is weighted by the order weight of the number of variables it involves jointly.
The term of order $n$ collects products of $n$ components, and, because all states are equally likely at $\mathbb U$, a product contributes only
if its directions cancel, $\mathbf r_1+\dots+\mathbf r_n=\mathbf 0$ modulo $q$. 
The spin example makes this transparent: a product of
components is again a product of spins, in which every spin that appears twice drops out, since $s_i^2=1$, while a spin left over takes the values $\pm1$ equally often and averages to zero. 
Only products in which every spin appears an even number of times, that is, whose directions cancel, survive. 
The same holds for $q$ states, since $\chi_{\mathbf r_1}\cdots\chi_{\mathbf r_n}=\chi_{\mathbf r_1+\dots+\mathbf r_n}$.

More importantly, Proposition~\ref{prop:expansion} shows that the order weights govern the response to statistical structure, at all Taylor expansion orders. 
Since each entropy $H(\mathbf X^{\mathbf a})$ sees only the components with $a(\mathbf r)\subseteq\mathbf a$, each surviving product is weighted by the order weight of the number of variables it involves jointly. 
The order weights thus set how strongly a measure responds to each piece of statistical structure and to every combination of pieces.
The same holds around any product distribution with full support (Supplementary Information, Sec.~\ref{si:efron-stein}).

The condition $\|\rho\|_\infty\leq1$ means that no state has more than twice its probability under the uniform distribution.
Although it restricts the range of the expansion, the domain it defines contains distributions far from independence, such as the XOR, AND, OR and majority rule distributions (Fig.~\ref{fig:fourier-rules}). 
So does non-COPY on the slice of Fig.~\ref{fig:slice}.
The domain also contains weakly interdependent systems, which makes the expansion relevant, for instance, to small populations of weakly correlated neurons~\cite{Schneidman2006}.

\subsubsection{Local curvature and the Hessian spectrum}
\label{sec:curvature}

We now show how the first orders of the expansion of Eq.~\eqref{eq:nth-uniform} can provide important insights into the structure and behavior of these measures. 

For $n=2$, the closure condition in Eq.~\eqref{eq:nth-uniform}
requires $\mathbf r_2=-\mathbf r_1$, yielding
\begin{equation}
  \delta^2\phi\big|_{\mathbb U}
  =\frac{1}{2}\sum_{\mathbf r\neq\mathbf 0}
  \lambda_{\mathrm{wt}(\mathbf r)}
  |\hat\rho(\mathbf r)|^2\,.
  \label{eq:uni_var_Phi}
\end{equation}
The Fourier characters are therefore eigenvectors of the Hessian
of $\phi$ at $\mathbb U$, restricted to perturbations that keep the
distribution normalized, $\sum_{\mathbf x}\delta\mathbb P(\mathbf x)=0$
(equivalently, $\hat\rho(\mathbf 0)=0$), with eigenvalues given by the
corresponding order weights.

Grouping the Fourier directions by their weight $m=\mathrm{wt}(\mathbf{r})$, that is, by the order of the structure they carry, gives
\begin{equation}
  \delta^2\phi\big|_{\mathbb U}
  =\frac12\sum_{m=2}^{N}\lambda_m\chi_m^2,\qquad
  \chi_m^2=\sum_{\mathrm{wt}(\mathbf r)=m}
  |\hat\rho(\mathbf r)|^2\,,
  \label{eq:phi-chi2}
\end{equation}
where the order profile $\{\chi_m^2\}$ decomposes the $\chi^2$
divergence from uniformity by interaction order:
$\chi^2(\mathbb P\|\mathbb U)=\sum_{m=1}^{N}\chi_m^2$
(Methods~\ref{sec:nth_var}). The order profile describes which orders are present in the
distribution, whereas the order weights determine how strongly the
measure responds to them. A measure detects order $m$ at quadratic
order if and only if $\lambda_m\neq0$; along directions with
$\lambda_m=0$, its leading response comes from higher variations
(Sec.~\ref{sec:cubic}). Single-variable non-uniformity, represented
by $\chi_1^2$, is invisible to every measure in this class at quadratic order. This is expected, as changing the marginal of one variable, without changing how the variables depend on each other, creates no interdependence. Notice that property~(ii) requires every measure to vanish for independent variables whatever their marginals, and this is what forces $\lambda_1=0$.

\begin{figure}
    \centering
    \includegraphics[width=\linewidth]{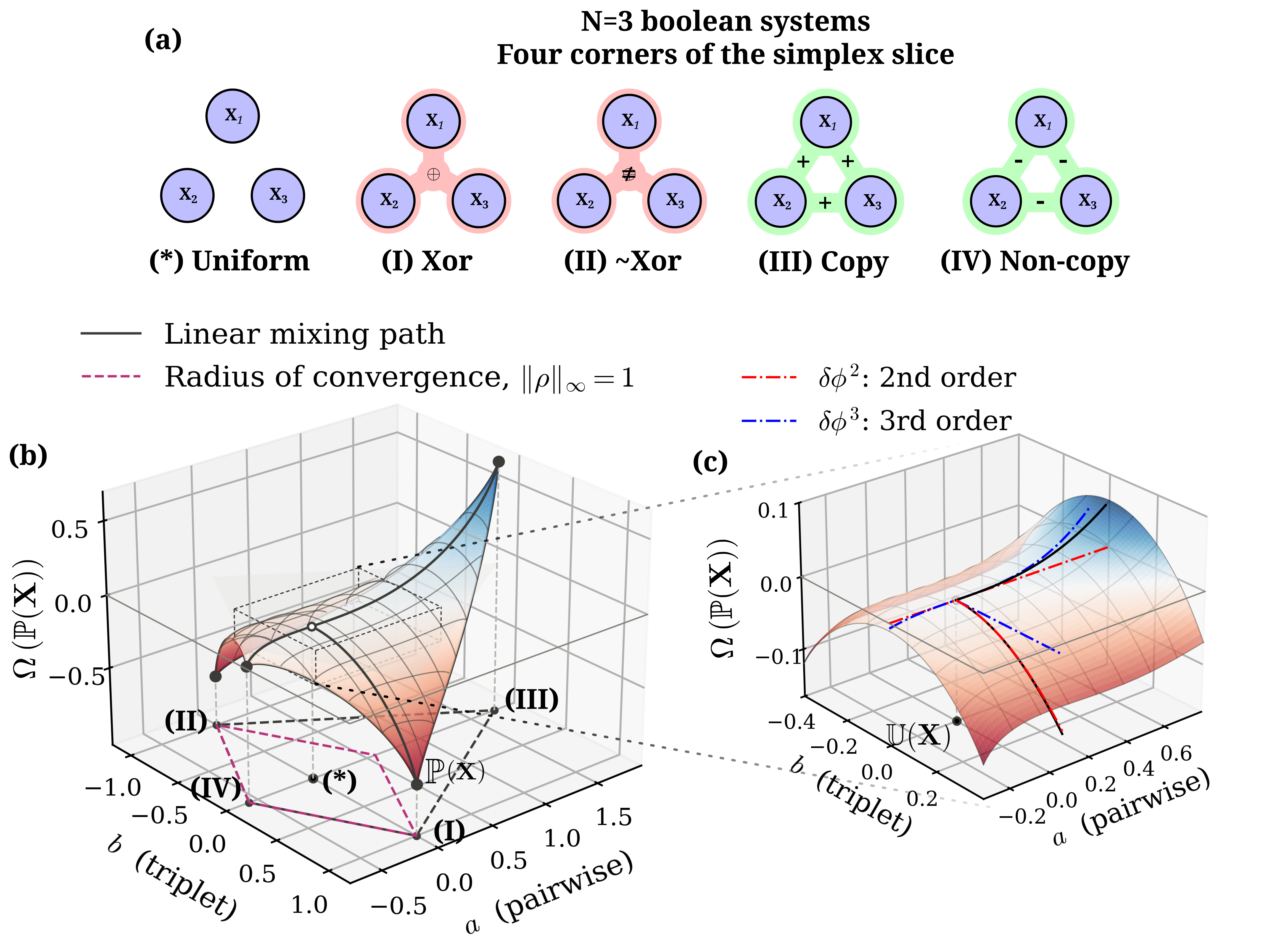}
    \caption{\textbf{Geometry of $\Omega$ on a two-dimensional slice
    of the Boolean ($q=2$) probability simplex for $N=3$ variables.}
    (a) The slice contains the distributions $\mathbb P=\mathbb U(1+a\psi_2+b\psi_3)$, where $\psi_2$ is the normalized sum of the three pairwise components and $\psi_3$ the triplet component (Supplementary Information, Sec. \ref{si:slice}).
    The slice is a kite with $\mathbb U$ at the origin and corners
    corresponding to XOR (even parity), $\sim$ XOR (odd parity), COPY, and non-COPY.
    (b) O-information $\Omega$: red, $\Omega<0$; blue,
    $\Omega>0$. Solid black lines indicate linear mixtures from
    $\mathbb U$ towards COPY and XOR; the magenta dashed line marks
    the convergence boundary $\|\rho\|_\infty=1$.
    (c) Zoom around $\mathbb U$: the quadratic term gives negative
    curvature towards XOR, while the pairwise direction is flat
    to second order. The cubic term then distinguishes COPY
    ($\Omega>0$) from non-COPY ($\Omega<0$), as shown in
    Eq.~\eqref{eq:slice-cubic}.}
    \label{fig:slice}
\end{figure}

Figure~\ref{fig:slice} illustrates this geometry for the
O-information of three Boolean variables. 
The plane is spanned by the symmetric combination of the three pairwise directions and the triplet direction; 
every point on it has uniform marginals (Supplementary Information, Sec.~\ref{si:slice}).
The two coordinates correspond to the weight-2 and weight-3 Fourier directions, so their squared amplitudes give the order profile on this slice. 
Since $\lambda_2=0$ and $\lambda_3=-1$, the O-information is flat to second order along the pairwise
direction, towards COPY, but bends downwards along the triplet direction, towards XOR (Fig.~\ref{fig:slice}b,c). 
This distinction does not depend on the chosen plane: the Hessian eigenvalue depends only on the weight of a direction, 
so every pairwise direction is flat to second order, whereas every triplet direction has negative curvature.

\subsubsection{Third variation: emergent interdependence}
\label{sec:cubic}

Along directions where the curvature vanishes, the third
variation can determine the leading behavior. From
Eq.~\eqref{eq:nth-uniform},
\begin{equation}
  \delta^3\phi\big|_{\mathbb U}
  =-\frac16
  \sum_{\substack{\mathbf r,\mathbf r',\mathbf r''\neq\mathbf 0\\
  \mathbf r+\mathbf r'+\mathbf r''=\mathbf 0}}
  \lambda_{|a(\mathbf r)\cup a(\mathbf r')\cup a(\mathbf r'')|}
  \hat\rho(\mathbf r)\hat\rho(\mathbf r')\hat\rho(\mathbf r'')\,.
  \label{eq:cubic}
\end{equation}
Unlike the Hessian, this variation is not diagonal: directions
involving fewer variables can combine to contribute with the
weight associated with their larger joint support.

For Boolean variables, consider a perturbation containing only
pairwise Fourier directions. Writing
$\hat\rho_{ij}=\mathbb E_{\mathbb P}[s_is_j]$ for the pair
correlation, with $s_i=(-1)^{x_i}$, closure modulo 2 requires
each variable to occur an even number of times. Three pairwise
directions therefore close only when they form a triangle.
Summing its six orderings gives
\begin{equation}
  \delta^3\phi\big|_{\mathbb U}
  =-\lambda_3\sum_{i<j<k}
  \hat\rho_{ij}\hat\rho_{ik}\hat\rho_{jk}\,.
  \label{eq:triangle}
\end{equation}
Thus, pairwise correlations can generate a triplet interdependence even without a Fourier component supported on all three variables. 
The triangle contributes $-\hat\rho_{ij}\hat\rho_{ik}\hat\rho_{jk}$ to the
interdependence $\kappa_{ijk}$, whatever the measure, consistent with structural balance theory~\cite{Harary1953}; 
each measure then weights this contribution by $\lambda_3$. For the O-information, $\lambda_3=-1$,
so anti-balanced (frustrated) triangles contribute synergistically, consistent with results
for frustrated Ising triplets
\cite{Matsuda2000,Rosas2022,Caprioglio2026,liardi2026}.

More generally, every variable in a closed tuple must appear at
least twice. Consequently, contributions built exclusively from
pairwise directions first arise at order $m$ through cycles of
$m$ pairs, weighted by $\lambda_m$. The same mechanism holds for
$q>2$, with a sum over the $q-1$ Fourier directions associated
with each pair (Supplementary Information,
Section~\ref{si:cubic}). This mechanism parallels loop
contributions in small-correlation expansions in statistical
physics~\cite{Georges1991,Sessak2009} and illustrates how
low-order statistical structure can generate high-order
interdependence~\cite{Rosas2022,Robiglio2025}.

Returning to the O-information on the slice of Fig.~\ref{fig:slice},
the three pair correlations are equal to $a/\sqrt3$, giving
\begin{equation}
  \delta^3\Omega=-\lambda_3\frac{a^3}{3\sqrt3}
  =\frac{a^3}{3\sqrt3}\,.
  \label{eq:slice-cubic}
\end{equation}
The cubic term is positive towards COPY ($a>0$) and negative
towards non-COPY ($a<0$). Thus, although the Hessian is negative
semi-definite, making $\mathbb U$ a local maximum to quadratic
order, the cubic term changes sign along the Hessian's null
direction. Consequently, $\mathbb U$ is in fact a degenerate
saddle point of the O-information, rather than a local maximum.

\subsubsection{Interdependence measures in Gaussian systems}
\label{sec:gaussian-walks}

So far we have considered discrete variables. Many applications, however, estimate these measures for continuous variables under a Gaussian or Gaussian-copula model, from brain imaging~\cite{Ince2017,liardi2026} to physiological and financial time series~\cite{Cliff2023}. 
Gaussian systems are also a standard model of collective activity, from linear rate models of neural populations near criticality~\cite{Dahmen2019} to benchmarks of information measures~\cite{Barrett2015}.

For continuous variables in general, the entropies in Eq.~\eqref{eq:phi-symmetric} become differential entropies, which depend on the units of each variable. 
This dependence cancels in $\phi$. 
Rescaling a variable, or more generally changing it by any smooth invertible function, shifts every entropy that contains it by the same amount, which depends on that variable alone and vanishes from $\phi$ by property~(ii).
Proposition~\ref{prop:phi-kappa} uses only the entropies of subsets, not the discreteness of the variables, so the decomposition into subset interdependences holds unchanged, with the same order weights, whenever these entropies are finite (for Gaussian variables, whenever the covariance matrix is non-singular).

For Gaussian variables, each marginal entropy is
$H(\mathbf X^{\mathbf a})=\sum_{i\in\mathbf a}H(X_i)+\tfrac12\ln\det C_{\mathbf a}$,
where $C_{\mathbf a}$ is the correlation matrix of $\mathbf X^{\mathbf a}$.
The single-variable entropies cancel in $\phi$, so every measure depends only on the correlations, and independence corresponds to $C=\mathbb I$, i.e.\ the continuous counterpart of $\mathbb U$. 
Writing $C=\mathbb I+W$, measures admit an expansion in closed walks on the correlation graph~\cite{Barnett2009,Caprioglio2026}, which converges when the spectral radius of $W$ is below one (Methods~\ref{sec:gaussian}),
\begin{equation}
  \phi(\mathbf X)=\sum_{\ell\geq2}\frac{(-1)^\ell}{2\ell}
  \sum_{w\in\mathcal W^\ell}\lambda_{|S(w)|}\sigma(w)\,,
  \label{eq:gauss-walks}
\end{equation}
where $S(w)$ is the set of variables visited by walk $w$ and
$\sigma(w)$ is the product of its edge correlations. 
The correlations $W_{ij}$ play the role of the Fourier components, restricted to pairs,
and closed walks play the role of tuples of directions that cancel. As in Proposition~\ref{prop:expansion}, 
each walk is weighted by the order weight of the variables it visits, e.g. triangles contribute $-\lambda_3\sum_{i<j<k}W_{ij}W_{ik}W_{jk}$, the counterpart of Eq.~\eqref{eq:triangle}: each adds $-W_{ij}W_{ik}W_{jk}$ to the interdependence of its triplet, which every measure weights by $\lambda_3$. 
For the O-information, this expansion shows how anti-balanced correlations yield synergy-dominated Gaussian systems~\cite{Caprioglio2026}. 
Unlike discrete variables, Gaussian systems have no counterpart to higher-weight Fourier components, 
such as the triplet direction of XOR: their higher-order interdependence arises only through combinations of pairwise correlations.

\subsection{Applications}
\label{sec:applications}

Since the interaction-order decomposition fixes how a measure responds to every piece of statistical structure (Proposition~\ref{prop:expansion} and Eq.~\eqref{eq:kappa-series}), it can be used to predict and explain the behavior of a measure, and to design new ones.
We use it on three problems.
The first is clarifying the sampling bias of plug-in estimates (Sec.~\ref{sec:bias}). 
The second is the design of synergy--redundancy indices such as the O-information, 
in which requirements on an index become conditions on its order weights (Sec.~\ref{sec:design}). 
The third is to explain a counterintuitive behavior: data combined across regimes can show interdependence that none of the regimes has, including synergy (Sec.~\ref{sec:mixtures}).

\subsubsection{Sampling bias}
\label{sec:bias}

In practice, a measure $\phi$ is evaluated on the empirical
distribution $\mathbb P_T$ of $T$ observations, giving the plug-in estimate $\hat\phi=\phi(\mathbb P_T)$. 
Even when the variables are independent, finite-sample fluctuations make $\hat\phi$ non-zero. 
For independent draws from $\mathbb U$, where $\phi(\mathbb U)=0$, the mean estimate is the bias, and the order weights determine it exactly.

\begin{proposition}\label{prop:bias}
Let $\phi$ satisfy (i) and (ii), and let $\hat\phi$ be its plug-in estimate from $T$ independent samples of $\mathbb U$. 
Then
\begin{equation}
  \mathbb E\big[\hat\phi\big]
  =\sum_{m=2}^{N}\lambda_m\binom Nm\,\beta_m(T)\,,
  \qquad
  \beta_m(T)=\sum_{k=0}^{m}(-1)^{m-k}\binom mk\,q^{k}\,h_T\big(q^{-k}\big)\,,
  \label{eq:bias-exact}
\end{equation}
where $h_T(p)$ is the mean of $(n/T)\ln(n/T)$ for a count $n$ that follows a binomial distribution with parameters $T$ and $p$.
\end{proposition}

The coefficient $\beta_m(T)=\mathbb E[\hat\kappa_S]$ is the mean plug-in estimate of $\kappa_S$ for any subset $S$ of $m$ variables, 
and it depends neither on the measure nor on $N$.
Equation~\eqref{eq:bias-exact} follows by applying
Eq.~\eqref{eq:phi-kappa} to the empirical distribution, 
since each of the $\binom Nm$ subsets of $m$ variables contributes $\beta_m(T)$,
weighted by $\lambda_m$ (Methods~\ref{sec:bias-methods}; Supplementary Information Sec.~\ref{si:bias}).

For large samples, $\beta_m(T)\simeq(q-1)^m/2T$, and
\begin{equation}
  \mathbb E\big[\hat\phi\big]
  \simeq\frac{1}{2T}\sum_{m=2}^{N}\lambda_m\binom Nm(q-1)^m\,,
  \label{eq:bias}
\end{equation}
which is the sum of the Miller--Madow corrections~\cite{Miller1955} of the entropies entering the measure. 
Equivalently, each of the $(q-1)^m$ Fourier directions of a subset of $m$ variables contributes $1/2T$ through Eq.~\eqref{eq:phi-chi2}. 
Measures whose order weights are all non-positive, such as the O-information, are therefore biased towards synergy for large samples, consistent with empirical observations~\cite{Gehlen2024}, whereas measures with positive weights, such as $\Sigma$, are biased upwards.
The approximation fails when the sample cannot resolve the subsets of highest order, since $\beta_m(T)$
can change sign when $T$ is of the order of $q^m$ (Supplementary Information Sec.~\ref{si:bias}).
 
\begin{figure}[t]
    \centering
    \includegraphics[width=\linewidth]{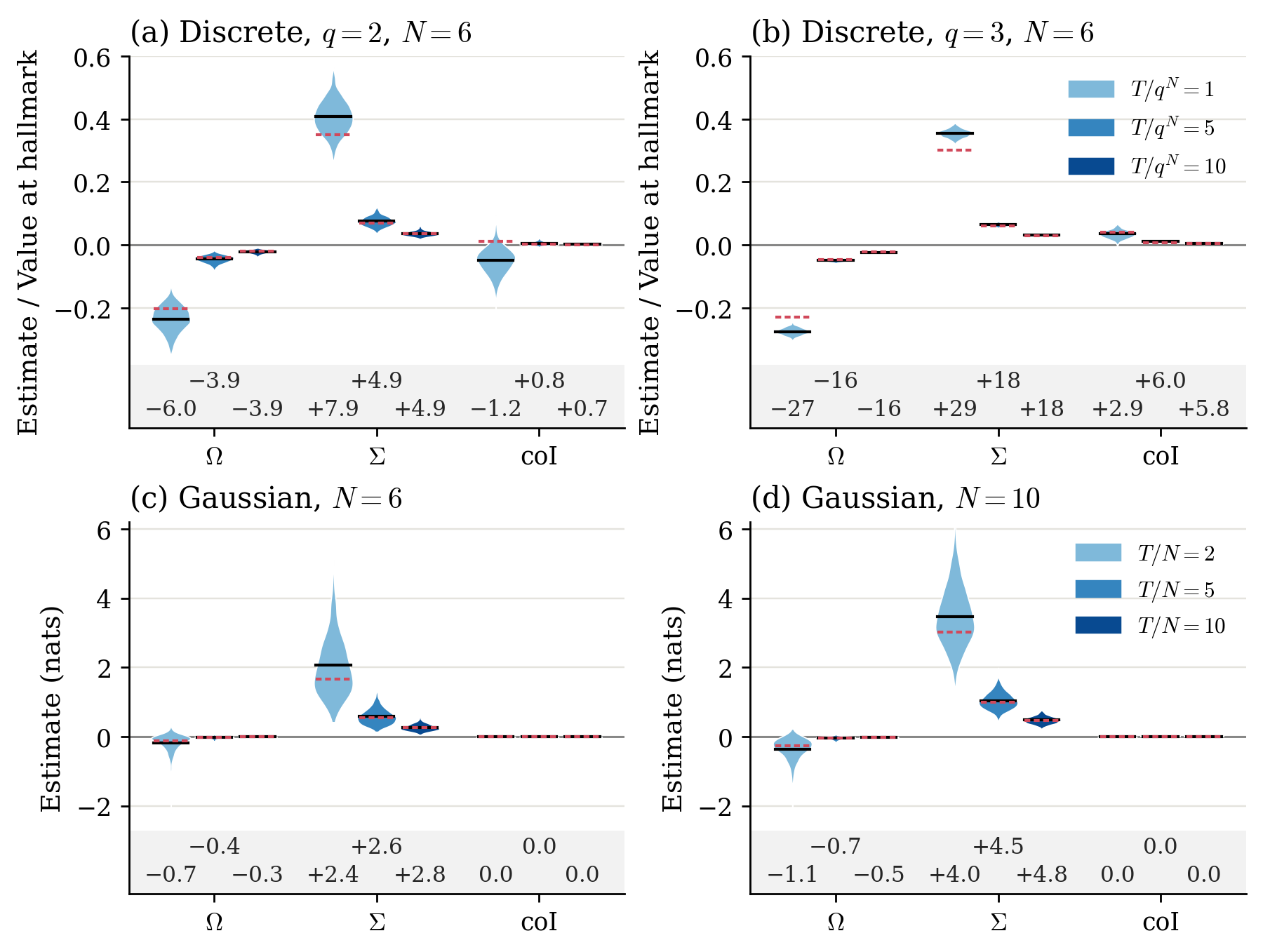}
    \caption{\textbf{Plug-in estimates on independent data.}
    Distribution of the estimates of the O-information, the
    S-information and the co-information over $1000$ data sets
    of independent samples. \textbf{(a,b)}~$N=6$ uniform discrete
    variables with $q=2$ and $q=3$ states, for $T=q^N$, $5q^N$ and
    $10q^N$ samples. \textbf{(c,d)}~$N=6$ and $N=10$ Gaussian variables,
    for $T=2N$, $5N$ and $10N$ samples. The true value of every measure
    is zero. Discrete estimates are divided by the largest absolute value
    of the measure at the hallmark distributions COPY and GXOR; Gaussian
    estimates are given in nats. Black lines mark the exact mean
    (Eqs.~\eqref{eq:bias-exact} and~\eqref{eq:gauss-bias}), and red
    dashed lines its leading term for large samples
    (Eq.~\eqref{eq:bias} and $\beta^{\rm G}_m\simeq(m-2)!/2n^{m-1}$).
    Numbers in the grey strips give the mean of each distribution in units of its standard deviation, for the three sample sizes from left to right (the middle one on the upper row).}
    \label{fig:bias}
\end{figure}

The sign of an individual $\beta_m(T)$ does not, in general,
determine the sign of the total bias, which depends on the
weighted sum over all orders. Figure~\ref{fig:bias}a,b illustrates this distinction for three different measures and $N=6$. 
At one sample per joint state, the mean O-information estimate has a magnitude of about one quarter of the O-information at GXOR, 
while the mean estimate of $\Sigma$ exceeds one third of its value at COPY. 
Increasing $T$ reduces the bias, but not necessarily its significance: in the large-sample regime, 
both the mean and standard deviation scale as $1/T$ (Supplementary Information Sec.~\ref{si:bias-expansion}).
Consequently, the mean estimate of $\Omega$ remains about four standard deviations below zero for $q=2$ and sixteen for $q=3$ (grey strips in Fig.~\ref{fig:bias}a,b). 
Across the cases considered, the biases of $\Omega$ and $\Sigma$ retain the signs predicted by their order weights down to one sample per joint state, 
whereas the co-information, which depends only on $\beta_N(T)$, loses its sign first. 
For $q=2$ and one sample per state, its mean estimate is negative, 
whereas the large-sample approximation predicts
a positive bias (Fig.~\ref{fig:bias}a; Supplementary Information
Fig.~\ref{si:fig-bias} and Table~\ref{tab:S-bias}).

For samples small compared with the number of joint states, the bias can reverse its direction, although the order weights are unchanged. 
The bias of the O-information, for instance, reverses below about $q^{N/2}$ samples. 
There, Eq.~\eqref{eq:bias-exact} gives a positive mean estimate, so that independent data appear redundancy-dominated (Supplementary Information Sec.~\ref{si:bias-numerics} and Fig.~\ref{si:fig-saturation}). 
The reversal arises because $\beta_m(T)$ changes sign for orders with $q^m\gg T$. 
This behavior matters for interpretation. Because the bias of the O-information points towards synergy for large samples, a positive estimate is usually read as evidence of redundancy. 
Below about $q^{N/2}$ samples this reading fails. Large-sample corrections such as Miller--Madow's are known to fail when samples are scarce~\cite{Paninski2003}.
For the O-information, the correction increases the bias instead of correcting it, moving the estimate further towards redundancy.

Although the exact mean bias can be subtracted from a plug-in
estimate, this correction alone does not establish statistical
significance. The estimate must also be interpreted relative to
its sampling distribution. Moreover, the uniform discrete null
does not capture all features of empirical data: skewed marginals,
such as those associated with sparse neural activity \cite{Buzsaki2014}, can reduce
the bias by up to two orders of magnitude, whereas temporal
correlations can increase it by up to a factor of six
(Supplementary Information Sec.~\ref{si:bias-beyond},
Tables~\ref{tab:S-marginals} and~\ref{tab:S-autocorr}).
Practical significance testing therefore requires a null model
that preserves the marginal distributions and temporal correlations of the data, for example through surrogate data~\cite{Theiler1992}.
Surrogate data become costly when many subsets of variables are
tested. With $M$ surrogates, the smallest attainable $p$-value is
$1/(M+1)$, whereas a Bonferroni correction over $K$ tested subsets
lowers the significance threshold to $\alpha/K$. Testing all triplets
of 50 variables at $\alpha=0.05$, for example, requires about
$4\times10^{5}$ surrogates per triplet, and the measure must be
estimated on each of them. An analytical null model built on the order
weights could give these $p$-values without estimating the measure on
surrogates, and is a direction for future work
(Sec.~\ref{sec:discussion}).

The interaction-order decomposition also holds for Gaussian variables
estimated from the sample covariance. For every Gaussian
distribution,
$\mathbb E[\hat\phi]-\phi
=\sum_m\lambda_m\binom Nm\beta^{\rm G}_m(n)$,
where $n=T-1$ (Methods~\ref{sec:gaussian}). 
The scaling of the coefficients, however, differs from that of discrete variables.
Gaussian sampling fluctuations are captured by pairwise
covariance fluctuations, and contributions of order $m$ arise
through combinations of $m-1$ such fluctuations:
$\beta^{\rm G}_m\simeq(m-2)!/(2n^{m-1})$. 
Measures with $\lambda_2\neq0$ therefore have a leading bias of order $1/T$, whereas measures with $\lambda_2=0$, including the O-information, have bias of order $1/T^2$. 
For the O-information, the bias falls below one standard deviation once $T$ exceeds approximately $\binom N3/4$. 
For $N=10$ independent Gaussian variables and $T=100$, for example, the estimate of $\Sigma$ lies almost five standard deviations above zero, and that of $\Omega$ half a standard deviation below (Fig.~\ref{fig:bias}c,d). 
The co-information, which weights only the full set, has a bias of order $1/T^{N-1}$, negligible in practice.

\subsubsection{Designing a measure for synergy--redundancy balance}
\label{sec:design}
 
A measure of synergy--redundancy balance, such as the
O-information~\cite{Rosas2019}, 
is a measure whose sign tells whether a distribution is dominated by redundancy or synergy. 
We follow the convention of the O-information, positive when redundancy dominates and negative when synergy dominates. 
Here we use the order weights to characterize all such measures and to find which of them are best suited for practice.
We ask first which order weights give a sign with the same meaning as for three variables, and then, among these, which require the fewest subset entropies and give the smallest sampling bias (Eq.~\eqref{eq:bias}).

For three variables, the O-information equals the co-information $I(X;Y)-I(X;Y\,|\,Z)$, 
which is redundancy minus synergy in the partial information decomposition, 
whichever variable is taken as the target~\cite{Williams2010}. 
Its sign is therefore positive when redundancy dominates and negative when synergy dominates~\cite{Brenner_2000,Rosas2019}. 
We call a measure \emph{valid at the triplet level}, or \emph{valid} for short, 
if it is a non-zero, non-negative combination of co-informations, 
each between three disjoint groups of variables (Methods~\ref{sec:triplets}), 
so that its sign keeps the reading it has for three variables. 
Different co-informations in the combination may share variables, 
but the groups within each must be disjoint. 
This requirement fixes the sign of every order weight.
 
\begin{proposition}\label{prop:valid}
If a measure $\phi$ satisfying (i) and (ii) is valid, its order weights
satisfy
\begin{equation}
  \lambda_2=0\,,\qquad
  \lambda_3<0\,,\qquad
  \lambda_m\leq0\quad(m\geq4)\,.
  \label{eq:valid-weights}
\end{equation}
\end{proposition}
 
The proof expresses the co-information of three disjoint groups through the subset interdependences (Methods~\ref{sec:triplets}).
A valid measure thus ignores the interdependence of pairs, and it cannot ignore that of triplets.
The O-information is valid (Methods~\ref{sec:triplets}). 
The co-information of all $N$ variables, whose only non-zero weight is $\lambda_N$, 
is not valid for $N\geq4$, since it has $\lambda_3=0$.

By Proposition~\ref{prop:valid}, every weight of a valid measure is zero or negative, 
so its leading bias (Eq.~\eqref{eq:bias}) is towards synergy, and its size grows with each $|\lambda_m|$. 
A valid measure can, however, ignore every order above three. 
The sum of the co-informations of all triplets, for instance, has $\lambda_3=-1$ as its only non-zero weight.
It is cheap and weakly biased, but for $N\geq4$ it vanishes at GXOR, since every triplet of GXOR is
independent. 
While high-order redundancy appears in the marginals of three variables, high-order synergy does not. 
We therefore require a measure to respond to GXOR, the hallmark of synergy, 
and fix its scale by dividing it by $|\lambda_N|$, so that $\lambda_N=-1$
(Eq.~\eqref{eq:extremals-spectral}). This requirement constrains every order.
 
\begin{proposition}\label{prop:bound}
Let $\phi$ satisfy (i) and (ii), with $\lambda_2=0$ and
$\lambda_m$ normalized so that $\lambda_N=-1$.
\begin{enumerate}
\item[(a)] If $\phi$ is valid, then
\begin{equation}
  |\lambda_m|\ \geq\ \frac{m(m-1)}{N(N-1)}\qquad (m\geq3)\,,
  \label{eq:valid-bound}
\end{equation}
with equality at every order if and only if $\phi=\Omega^{*}$, where
\begin{equation}
  \Omega^{*}
  =\binom N2^{-1}\sum_{i<j}\Big[I(X_i;X_j)-I\big(X_i;X_j\,\big|\,\mathbf X^{\setminus\{i,j\}}\big)\Big]
  =u_1-u_{N-1}\,.
  \label{eq:phi-SR}
\end{equation}
\item[(b)] $\phi$ requires at least $2N+1$ subset entropies, and the
only such measure with exactly $2N+1$ is the O-information divided by
$N-2$.
\end{enumerate}
\end{proposition}
 
The proofs are given in Methods~\ref{sec:triplets}. By (a), a valid
measure that responds to GXOR responds to every order, with
$\lambda_m<0$ for all $m\geq3$, and $\Omega^{*}$ is the one that weights
each order as little as validity allows. It compares the dependence of
each pair of variables with their dependence given all the others.

Inserting Eq.~\eqref{eq:valid-bound} into Eq.~\eqref{eq:bias}, the
leading bias of every valid measure on independent data satisfies
\begin{equation}
  \frac{1}{2T}\,\Big|\sum_{m=2}^{N}\lambda_m\binom Nm(q-1)^m\Big|\ \geq\
  \frac{(q-1)^2\,(q^{N-2}-1)}{2T}\,,
  \label{eq:bias-bound}
\end{equation}
with equality for $\Omega^{*}$. A sign with a consistent interpretation
thus comes with a leading bias towards synergy that grows exponentially
with $N$, whatever the valid measure.

The measure $\Omega^{*}$ is therefore the least biased valid measure,
but it requires of the order of $N^2$ entropies.
The O-information is the cheapest (Proposition~\ref{prop:bound}b), and
its bias is close to the bound. 
For $N=10$ binary variables, for instance, the O-information requires $21$ entropies and $\Omega^{*}$
requires $111$, while the leading bias of the O-information is $1.5$ times larger. 
In general, it exceeds the bound of Eq.~\eqref{eq:bias-bound} by a factor smaller than $q/(q-1)\leq2$, 
which equals one for $N=3$ and $N=4$, where the two measures coincide, and tends to $q/(q-1)$ for large $N$ (Methods~\ref{sec:triplets}). 
Among valid measures, the O-information thus pays at most a factor $q/(q-1)$ in bias for the lowest cost. 
A smaller bias than Eq.~\eqref{eq:bias-bound} is possible only for measures that are not valid, 
whose sign loses the reading it has for three variables.

\subsubsection{Synergy created by mixing regimes}
\label{sec:mixtures}

Many data sets combine samples recorded under different conditions or
regimes into a single estimate of the joint distribution, which can
create correlations absent from each of them~\cite{Brody1999}. The
estimated distribution is then a mixture of the distributions of the
regimes. As a minimal model, we consider a system that alternates
between an incoherent regime, in which its variables are independent
and uniform, and episodes with some statistical structure, described by a distribution $\mathbb P_{\rm target}$. If a fraction $\varepsilon$ of the samples
comes from these episodes, the data follow
\begin{equation}
  \mathbb P_\varepsilon=(1-\varepsilon)\,\mathbb U+\varepsilon\,\mathbb P_{\rm target}\,.
  \label{eq:mixture}
\end{equation}

\begin{figure}[h]
    \centering
    \includegraphics[width=\linewidth]{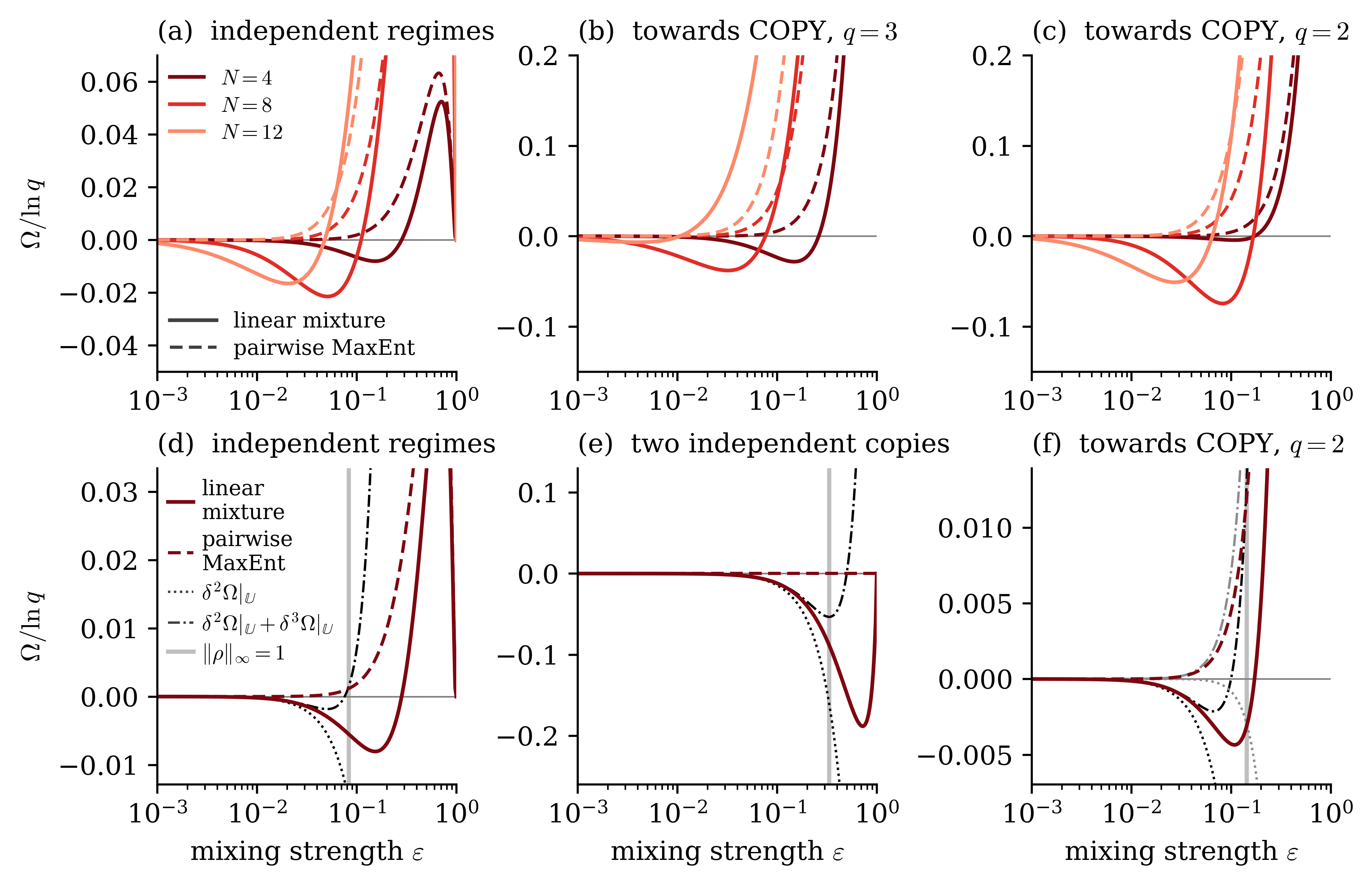}
    \caption{\textbf{O-information along the mixture and the maximum-entropy path.} O-information, in units of $\ln q$, along the mixture of Eq.~\eqref{eq:mixture} (solid) and along the maximum-entropy distribution with the same pairwise marginals (dashed), as a function of the mixing strength $\varepsilon$.
    Top row: colors indicate $N=4$, $8$ and $12$. 
    Bottom row: $N=4$, with both paths in the color of $N=4$ in the top row. 
    Dotted lines show the second variation, Eq.~\eqref{eq:mixing-omega} for the mixture, and dash-dotted lines its sum with the third variation, in black for the mixture and in grey for the maximum-entropy path (shown in (f) only).
    The light vertical line marks the radius of convergence of the expansion along the mixture, $\|\rho\|_\infty=1$.
    (a,d) Independent regimes: the target is a product distribution in which each binary variable equals one with probability $p=0.05$.
    The maximum-entropy path is an Ising model with a uniform field and a uniform ferromagnetic coupling, which reproduce the pairwise statistics of the mixture.
    (b,c) Target COPY, for $q=3$ and $q=2$; both paths end at $\Omega=(N-2)\ln q$.
    (e) Two independent copies, $q=2$.
    The maximum-entropy path is the product of two independent pairs, with $\Omega=0$.
    (f) Target COPY, $q=2$.
    For the maximum-entropy path, the dash-dotted line reduces near $\mathbb U$ to Eq.~\eqref{eq:maxent-omega}.}
    \label{fig:mixing}
\end{figure}

Take first episodes in which the variables are still independent, but a
common field biases all of them, so that each binary variable is active
with probability $p=0.05$, as for neurons whose excitability changes
together from trial to trial~\cite{Brody1999}. Neither regime has any
interdependence. The mixture, however, has interdependence at every
order, since whether a sample comes from the biased regime is shared by
all the variables. Its O-information is negative near $\mathbb U$ and positive in the middle of the path (Fig.~\ref{fig:mixing}a,d;
Supplementary Information Sec.~\ref{si:maxent-field}).

As a second example, take episodes with pairwise interdependence only: four binary variables whose episodes consist of two independent copies, $x_1=x_2$ and $x_3=x_4$. In both regimes, the only
interdependence lies within the two pairs, so every measure with
$\lambda_2=0$, including the O-information, vanishes for each of them.
In the combined data, however, the two pairs are no longer independent.
An agreement within one pair makes an episode more likely, and with it
an agreement within the other. This dependence involves all four
variables at once, since any three of them show only the dependence
within one pair. The O-information of the mixture is negative for every
$0<\varepsilon<1$ (Fig.~\ref{fig:mixing}e), so the combined data are
synergistic although neither regime is. The same happens when the
episodes are redundant. With COPY as target, the O-information of the
mixture is negative near $\mathbb U$ for every $N$ and $q$ except three
binary variables, although it is positive at COPY
(Fig.~\ref{fig:mixing}b,c and f; Supplementary Information Sec.~\ref{si:maxent-exact}). Proposition~\ref{prop:mixture} explains
the three cases.

\begin{proposition}\label{prop:mixture}
Let $\phi$ satisfy (i) and (ii), and let $\mathbb P_\varepsilon$ be the
mixture of Eq.~\eqref{eq:mixture}, with any target. Then
\begin{equation}
  \phi(\mathbb P_\varepsilon)=\frac{\varepsilon^2}{2}\sum_{m=2}^{N}
  \lambda_m\,\chi_m^2(\rho_{\rm target})+O(\varepsilon^3)\,.
  \label{eq:mixing-omega}
\end{equation}
If, in addition, $\lambda_2=0$ and $\lambda_m\leq0$ for all $m\geq3$,
the quadratic term is negative when the target has a non-zero Fourier
component of some weight $m$ with $\lambda_m<0$, and vanishes
otherwise.
\end{proposition}

\begin{proof}
The first statement follows from Eq.~\eqref{eq:phi-chi2}, since $\rho_\varepsilon=\varepsilon\rho_{\rm target}$, 
and the second from the sign of each term. 
\end{proof}
The O-information and every valid synergy--redundancy balance measure of Sec.~\ref{sec:design} satisfy the condition on the order weights. 
For two independent copies, the dependence between the pairs is the weight-four component $s_1s_2s_3s_4$,
the product of the two pairwise ones, and Eq.~\eqref{eq:mixing-omega} gives
$\phi(\mathbb P_\varepsilon)=\lambda_4\varepsilon^2/2+O(\varepsilon^3)$.
For the O-information, $\lambda_4=-2$ and $\Omega(\mathbb P_\varepsilon)=-\varepsilon^2+2\varepsilon^3+O(\varepsilon^4)$ (Methods~\ref{sec:Combinations_of_chi}). 
The components of COPY are the directions whose entries sum to zero modulo $q$, 
all with unit amplitude (Supplementary Information Sec.~\ref{si:maxent-fourier}). 
For $q\geq3$ they include directions of weight three, so every valid synergy--redundancy balance measure,
since $\lambda_3<0$, is negative near $\mathbb U$ along the mixture.
For $q=2$, COPY has components of even weight only, 
and for $N=3$ all of them are pairwise, hence the exception (Fig.~\ref{fig:slice}c).

This synergy does not emerge from the pairwise statistics of the mixture,
as the comparison with the maximum-entropy distribution with the same pairwise marginals shows. As $\varepsilon$ varies,
this distribution traces a second path from $\mathbb U$, the maximum-entropy path~\cite{Jaynes1957}. 
Its relative deviation has only pairwise
components at first order, and components of weight three or more appear only at higher orders. 
For two independent copies, it is the product of two independent pairs, and every measure with $\lambda_2=0$
vanishes along it. 
In the other two cases, the leading term of every measure with $\lambda_2=0$ is cubic, given by triangles of pairwise components (Eq.~\eqref{eq:triangle}). 
For the independent regimes, the maximum-entropy distribution is an Ising model with a uniform field and a uniform coupling, 
whose pair correlations are those of the mixture, $\varepsilon\mu^2$, where $\mu$ is the mean of each spin in the biased regime, so that
$\phi=-\lambda_3\binom N3\mu^6\varepsilon^3+O(\varepsilon^4)$ (Supplementary Information Sec.~\ref{si:maxent-field}). 
For COPY, it is the ferromagnetic Potts model $\mathbb P_J\propto\exp[J\sum_{i<j}\delta(x_i,x_j)]$, with $J$ fixed by $\varepsilon$, and
\begin{equation}
  \phi(\mathbb P_J)=-\lambda_3\binom N3\frac{q-1}{q^3}\,J^3+O(J^4)
  \label{eq:maxent-omega}
\end{equation}
(Fig.~\ref{fig:mixing}f; Supplementary Information
Secs.~\ref{si:maxent-potts} and~\ref{si:maxent-leading}). 
Every valid measure is therefore positive near $\mathbb U$ along this path. The
O-information stays non-negative along the whole maximum-entropy path in all the cases of Fig.~\ref{fig:mixing}.

\section{Discussion}
\label{sec:discussion}

\subsection{Relation to previous work}
Co-informations on the lattice of subsets are a common tool for decomposing entropies and multivariate
measures~\cite{McGill1954,Ting1962,Yeung1991,Bell2003Coinfo},
and here they led to the interaction-order decomposition, which gives every labeling-symmetric measure one weight per order of interdependence.
Other coordinates for the class have been proposed, most notably Han's basis of non-negative measures $u_k$,
which he read as averages of the conditional mutual information between two variables given increasing numbers of the others~\cite{Han1978},
and which Rosas \emph{et al.} used to organize the class through entropic conjugation, an operation that exchanges low- and high-order interdependence~\cite{Rosas2025}.
Han's basis, however, mixes the orders, since each $u_k$ counts the interdependence of every subset of $2$ to $k+1$ variables,
and the coefficients of a measure in this basis therefore do not tell which orders it responds to.
The order weights tell this directly, and because the same numbers also fix how a measure responds to statistical structure and how its estimates are biased,
they explain why each measure behaves as it does.
They are also consistent with readings proposed for specific families of measures.
The family $\Delta^k$ of Ref.~\cite{Varley2026}, for instance, has $\lambda_m=m-k$, so that its sign tells whether orders above or below $k$ dominate, as proposed there.

Near independence, our Taylor expansion in Fourier coordinates can be compared with the decomposition
of the total correlation into connected information,
which measures the entropy lost at each order by maximum-entropy models matching marginals of increasing size~\cite{Amari2001,Nakahara2002,Schneidman2003}.
Since the marginals of $m$ variables fix the Fourier components of weight up to $m$, 
the connected information of order $m$ and the summed
interdependence of the subsets of $m$ variables both equal $\chi^2_m/2$ at quadratic order (Eq.~\eqref{eq:phi-chi2}). 
However, beyond quadratic order they differ. A distribution with only pairwise couplings has no
connected information beyond order two, 
yet its pairwise components can close into triangles and create interdependence among three variables (Eq.~\eqref{eq:triangle}). 
This is the distinction between high-order mechanisms and high-order behaviors~\cite{Rosas2022,Robiglio2025}, 
which the higher terms of our expansion quantify near independence. 
These terms play the role of the loop corrections of small-correlation expansions in statistical physics~\cite{Georges1991,Sessak2009}, 
and they explain why frustrated triplets are synergistic~\cite{Matsuda2000,Caprioglio2026}.

\subsection{Implications for multivariate data analysis}

Measures of this class are widely used to study complex systems~\cite{VARLEY2025}, and the brain in particular, 
from the total correlation of populations of neurons~\cite{Schneidman2006} to the O-information of functional imaging data~\cite{Gatica2021,Varley2023}.
Their plug-in estimates are biased, as has long been known for entropies~\cite{Miller1955,Panzeri1996,Paninski2003,Panzeri2007}. 
The O-information, for instance, has been reported to be biased towards synergy~\cite{Gehlen2024}, but it has not been clear why, nor how the bias differs from one multivariate measure to another.
Our results answer both questions, with the order weights at their center. 
On independent data, the mean estimate is a sum over orders of one coefficient per order, the same for every measure, weighted by the order weights of the measure.
The direction and the size of the bias therefore follow from the order weights alone.
For large samples, the O-information is biased towards synergy because all its weights beyond pairs are negative.
For Gaussian estimators, the leading sampling fluctuations are pairwise, so that measures that ignore pairs, such as the O-information, are much less biased (Sec.~\ref{sec:bias}).

Our framework also turns the choice of a measure of synergy--redundancy balance into a question with precise answers.
If the sign is to keep the meaning it has for three variables~\cite{Brenner_2000,Williams2010}, some bias towards synergy cannot be avoided, and $\Omega^{*}$ is the measure that makes it smallest.
The O-information~\cite{Rosas2019}, now a common choice in these applications, is the measure with the lowest computational cost that keeps this meaning, 
in line with its minimal cost among measures that are antisymmetric under entropic conjugation~\cite{Rosas2025}.
Its bias is at most twice that of $\Omega^{*}$.
The O-information is therefore a sound default, and $\Omega^{*}$ is the better choice when the bias matters more than the computational cost.

A further point concerns data that combine several regimes.
Many systems switch between regimes, such as cortical activity alternating between up and down states~\cite{Steriade1993}, bursts of coordinated activity separated by quiescent periods~\cite{Beggs2003}, 
or financial markets moving between calm and turbulent periods~\cite{Longin2001}.
In non-stationary systems, pooling samples over time likewise mixes the distributions that govern the system at different times.
Such mixtures create correlations between neurons that do not interact~\cite{Brody1999,BenShaul2001,Grun2003,KassVentura2006,Ecker2014}, and inflate the measured correlations in financial markets~\cite{Forbes2002}.
Our framework explains these effects for every measure of the class, beyond pairwise correlations.
Near independence, the response of a measure to a mixture is fixed by its order weights and by the Fourier components of the regimes (Proposition~\ref{prop:mixture}),
so that pooling can create interdependence of any order, and synergy, that none of the regimes has (Sec.~\ref{sec:mixtures}).

In practice, these information-theoretic measures are often compared across conditions rather than interpreted in isolation, for example between wakefulness and anesthesia~\cite{EspinosaCurilem2026}, between age groups~\cite{Gatica2021}, or between the epochs of a task~\cite{Stramaglia2020}.
When the recorded systems visit the same regimes in the same proportions in all conditions or groups, such comparisons cancel the effects of pooling described here.
When the proportions differ, a difference in a measure still distinguishes the conditions, but it may reflect how often each regime is visited rather than a change in the interdependence within the regimes.
The proportions can also depend on the protocol rather than on the property under study.
Resting-state fMRI recordings, for instance, can drift between wakefulness and sleep, motivating calls to monitor wakefulness and to assess possible false positives and negatives~\cite{Tagliazucchi2014}.
Arousal and spontaneous movements likewise shape cortical activity and its correlations~\cite{Vinck2015,Musall2019}, so that groups or sessions that differ in these states pool different mixtures of them.
Estimating the measures within each regime avoids this ambiguity.
Such regimes can be identified using external markers or inferred as latent population states~\cite{Ecker2014}; for continuous drift, approximately stationary windows serve the same purpose, but yield fewer samples and thus greater bias (Sec.~\ref{sec:bias}).
How large these effects are in recorded data, and how they depend on the number of regimes and on how distinct they are,
would be worth studying.

\subsection{Limitations and future work}

Our results rest on three restrictions, each of which points to further work.
The first is the range of the Taylor expansion.
The decomposition into subset interdependences holds for any distribution, but the expansion around independence converges only when no state is more than twice as likely as under the uniform distribution (Sec.~\ref{sec:variations}).
This domain contains strongly dependent distributions, such as XOR, but not those concentrated on a few states, such as COPY.
Outside it, the order weights still say what a measure quantifies, but no longer how it responds to specific statistical structures.
Every term of the expansion also takes a closed form only around the uniform distribution.
With the Efron--Stein decomposition~\cite{Hoeffding1948,Efron1981} in place of the Fourier basis, the second-order term is the same, with the same order weights, around any product distribution with full support, but the higher-order terms depend on the moments of the marginals (Supplementary Information Sec.~\ref{si:efron-stein}).
The variations of Eq.~\eqref{eq:nth-general} hold around any distribution with full support, and expanding around a model fitted to the data, such as a pairwise maximum-entropy model, could extend the local analysis to strongly dependent systems.

The second limitation concerns the sampling bias.
Our exact results concern independent samples of independent variables, the null model of a test for interdependence.
They hold for any marginals, and for Gaussian variables with any covariance (Supplementary Information Secs.~\ref{si:bias-exact} and~\ref{si:gaussian-bias}), but samples from a time series are usually correlated in time.
In the examples we studied, temporal correlations increased the bias by up to a factor of six (Supplementary Information Sec.~\ref{si:bias-beyond}).
Extending the exact mean to temporally correlated samples, and to bias-corrected and Bayesian entropy estimators~\cite{Panzeri2007,Nemenman2004}, is a natural next step.
Together with the fluctuations of the estimate, it would give an analytical null model that tests many subsets of variables without the large numbers of surrogates this requires (Sec.~\ref{sec:bias}).

The third limitation belongs to the class of measures itself.
Its measures treat all variables alike, and depend on the distribution only through the entropies of subsets.
Each of them is therefore a weighted sum of interaction informations, which already combines redundancy and synergy, so no choice of weights can separate the two.
For the same reason, distributions with the same subset entropies, such as the dyadic and triadic distributions of Ref.~\cite{James2017}, take the same value for every measure of the class, although their Fourier components differ (Supplementary Information Sec.~\ref{si:dyadic-triadic}).
Future work could extend the framework in both directions: the decomposition and the expansion carry over to measures that are not labeling-symmetric, with one weight per subset of variables (Methods~\ref{sec:phi-kappa}), and combining the order weights with a partial information decomposition~\cite{Williams2010,liardi2026mathematical}, to split each subset interdependence into redundant and synergistic parts, could take it beyond the limits of entropies.

\subsection{Conclusion}

The central contribution of this work is the interaction-order decomposition, which writes every labeling-symmetric Shannon measure as a weighted sum of the interdependences of subsets of variables, with one weight per order of interdependence.
These order weights determine what a measure quantifies, how it responds to statistical structure, and how its estimates are biased, questions for which only partial answers existed, mostly for individual measures.
They also turn the choice of a measure into a design problem, in which one decides which orders of interdependence a study should weight, and how much bias and computational cost it can afford, and derives the measure from these requirements.
For measures of synergy--redundancy balance, this route leads back to the O-information as a nearly optimal choice.
The same weights also explain why pooling samples from several regimes can create interdependence, and synergy, that none of the regimes has, with practical consequences for the design of experiments, the analysis of data and the interpretation of results.
The interaction-order decomposition thus offers a common language in which measures of multivariate interdependence can be compared, chosen and designed.

\section{Methods}\label{Methods}

\subsection{Common measures of the class}
\label{sec:common-measures}

Table~\ref{tab:measures} lists the best-known measures of the class, with their usual interpretation and their entropy coefficients $c_k$, together with the basis elements $u_k$ in which all of them decompose~\cite{Han1978,Rosas2025}.
Their order weights are given in Eq.~\eqref{eq:spectra} and derived in Supplementary Information Sec.~\ref{si:spectra}.

\begin{table}[t]
\centering
\small
\renewcommand{\arraystretch}{1.3}
\caption{Multivariate information measures analyzed in this work, as
linear combinations $\phi=\sum_{k=1}^{N} c_k \sum_{|\mathbf a|=k} H(\mathbf X^{\mathbf a})$
of Shannon entropies ($c_k=0$ unless stated).}
\begin{tabularx}{\linewidth}{@{} l X X l @{}}
\toprule
Symbol & Name (usual interpretation) & Coefficients $\{c_k\}$ & Ref. \\
\midrule
TC & \textbf{Total correlation}:\newline overall statistical dependence among all $N$ variables & $c_1=1,\ c_N=-1$ & \cite{Watanabe1960} \\
DTC & \textbf{Dual total correlation}:\newline ``binding information'' shared at the full-system level & $c_{N-1}=1,\ c_N=-(N-1)$ & \cite{Han1975} \\
$\Sigma$ & \textbf{S-information}:\newline sum of TC and DTC; non-negative by construction & $c_1=c_{N-1}=1,\ c_N=-N$ & \cite{Rosas2019} \\
$\Omega$ & \textbf{O-information}:\newline net redundancy ($\Omega>0$) vs.\ synergy ($\Omega<0$) & $c_1=1,\ c_{N-1}=-1,\ c_N=N-2$ & \cite{James2011,Rosas2019} \\
TSE & \textbf{TSE complexity}:\newline balance of integration and segregation across scales & $c_k=\binom Nk^{-1}$ ($k<N$),\ $c_N=-\frac{N-1}{2}$ & \cite{Tononi1994} \\
coI & \textbf{Co-information}:\newline generalizes mutual information to three or more variables, measuring the information shared across all of them. Historically read as a synergy--redundancy index & $c_k=(-1)^{k+1}$ for all $k$ & \cite{Bell2003Coinfo} \\
\midrule
$u_k$ & \textbf{Basis element}:\newline a family in which all measures above decompose; $k=1,\dots,N-1$ & $c_{k-1}=-\binom{N}{k-1}^{-1}$, $c_k=2\binom{N}{k}^{-1}$, $c_{k+1}=-\binom{N}{k+1}^{-1}$ & \cite{Han1978,Rosas2025} \\
\bottomrule
\end{tabularx}
\label{tab:measures}
\end{table}

\subsection{Decomposition into subset interdependences}
\label{sec:phi-kappa}

We write a general combination of subset entropies as $\phi=\sum_{\mathbf a\subseteq I_N}c_{\mathbf a}H(\mathbf X^{\mathbf a})$, with one coefficient per subset, and labeling symmetry~(i) sets $c_{\mathbf a}=c_{|\mathbf a|}$.

\begin{proof}[Proof of Proposition~\ref{prop:phi-kappa}]
Define $g(S)=\sum_{\mathbf b\subseteq S}(-1)^{|S|-|\mathbf b|}H(\mathbf X^{\mathbf b})$ for
every $S\subseteq I_N$, so that $g(\emptyset)=0$, $g(\{i\})=H(X_i)$ and
$g(S)=-\kappa_S$ for $|S|\geq2$. By Möbius inversion on the lattice of
subsets~\cite{Bell2003Coinfo,Jansma2025},
\begin{equation*}
  H(\mathbf X^{\mathbf a})=\sum_{S\subseteq\mathbf a}g(S)\qquad\text{for every }\mathbf a\,.
\end{equation*}
Inserting this into $\phi$ and exchanging the sums,
\begin{equation*}
\begin{aligned}
  \phi&=\sum_{\mathbf a}c_{\mathbf a}\sum_{S\subseteq\mathbf a}g(S)
  =\sum_{S}g(S)\sum_{\mathbf a\supseteq S}c_{\mathbf a}\\
  &=\sum_{S}g(S)\sum_{k=|S|}^{N}c_k\binom{N-|S|}{k-|S|}
  =-\sum_{S}\lambda_{|S|}\,g(S)\,,
\end{aligned}
\end{equation*}
using labeling symmetry (i) and Eq.~\eqref{eq:lam_general}. For independent variables, every subset entropy is the sum of the single-variable entropies, so that $g(S)=0$ for $|S|\geq 2$ and $\phi=-\lambda_1\sum_i H(X_i)$.
Dependency~(ii), which requires $\phi$ to vanish for every choice of marginals, is therefore equivalent to $\lambda_1=0$, and $g(S)=-\kappa_S$ for the remaining subsets gives Eq.~\eqref{eq:phi-kappa}.
\end{proof}

Since $H(\mathbf X^{\mathbf a})=\sum_{S\subseteq\mathbf a}g(S)$ for every $\mathbf a$, and there are as many subsets $S$ as entropies, the single-variable entropies and the interdependences $\kappa_S$ form a basis of the combinations of entropies. The coefficients of a measure in this basis are therefore unique.

\subsubsection{Inversion}
The map of Eq.~\eqref{eq:lam_general} is triangular, since $\lambda_m$
involves only the $c_k$ with $k\geq m$, and has unit diagonal, since
$\binom{N-m}{0}=1$. It is therefore invertible, and binomial inversion
gives 
\begin{equation}
  c_k = -\sum_{m=k}^{N}(-1)^{m-k}
  \binom{N-k}{m-k}\lambda_m\,.
  \label{eq:c-from-lambda}
\end{equation}

\subsection{Discrete Fourier analysis of probability distributions of $q$-ary systems}\label{sec:Four_rep}
 
For $q$-ary systems, probability distributions can be naturally analyzed using the discrete Fourier basis of $\mathbb{Z}_q^N$.
 
Consider the vector space of functions
$f:\mathcal X\rightarrow\mathbb{C}$, with $\mathcal X=\{0,\dots,q-1\}^{N}$, equipped with the (Hermitian) inner product
\begin{equation*}
\langle f,g\rangle = \frac{1}{q^N}\sum_{\mathbf{x}\in\mathcal X} f(\mathbf{x})\overline{g(\mathbf{x})}.
\end{equation*}
 
An orthonormal basis for this space is given by the characters
$$\chi_{\mathbf{r}}(\mathbf{x}) = \omega^{\mathbf{r}\cdot\mathbf{x}}\:, \qquad \omega=e^{2\pi i/q}\:,$$
where $\mathbf{r}\in\{0,\dots,q-1\}^N$ labels the Fourier directions, and $\mathbf{r}\cdot\mathbf{x}=\sum_i r_i x_i \pmod q$. At $q=2$, $\omega=-1$ and $\chi_{\mathbf{r}}$ reduces to the real-valued parity functions of Boolean Fourier analysis~\cite{Wolf2008}. Any function $f(\mathbf{x})$ can therefore be expanded as
\begin{equation*}
f(\mathbf{x}) = \sum_{\mathbf{r}} \hat{f}(\mathbf{r}) \chi_{\mathbf{r}}(\mathbf{x}),
\end{equation*}
with Fourier coefficients
$$ \hat{f}(\mathbf{r}) = \langle f, \chi_{\mathbf{r}} \rangle = \frac{1}{q^N}\sum_{\mathbf x\in\mathcal X} f(\mathbf x)\overline{\chi_{\mathbf r}(\mathbf x)} \: .$$

A probability distribution $\mathbb P$ is such a function. The uniform
distribution $\mathbb U(\mathbf x)=q^{-N}$ has a single nonzero
coefficient, at $\mathbf r=\mathbf 0$, which fixes the normalization and
is shared by every distribution. Every other coefficient measures a
deviation from uniformity. We describe it through the relative
deviation of $\mathbb P$ from $\mathbb U$~\cite{ODonnell2014},
\begin{equation}
  \rho(\mathbf x)=\frac{\mathbb P(\mathbf x)}{\mathbb U(\mathbf x)}-1\,,
  \qquad
  \hat\rho(\mathbf r)=\frac{1}{q^N}\sum_{\mathbf x\in\mathcal X}\rho(\mathbf x)\,\overline{\chi_{\mathbf r}(\mathbf x)}
  =\mathbb E_{\mathbb P}\big[\overline{\chi_{\mathbf r}}\big]
  \quad\text{for }\mathbf r\neq\mathbf 0\,,
  \label{eq:rho}
\end{equation}
with $\hat\rho(\mathbf 0)=0$ by normalization and
$\hat\rho(-\mathbf r)=\overline{\hat\rho(\mathbf r)}$ because $\rho$ is
real. These are the Fourier coefficients of $\mathbb P$ itself in units
of the uniform probability, $\hat\rho(\mathbf r)=q^N\hat{\mathbb P}(\mathbf r)$
for $\mathbf r\neq\mathbf 0$, and
\begin{equation}
  \mathbb P(\mathbf x)=\mathbb U(\mathbf x)\Big[1+\sum_{\mathbf r\neq\mathbf 0}\hat\rho(\mathbf r)\,\chi_{\mathbf r}(\mathbf x)\Big]\,.
  \label{eq:P-rho}
\end{equation}
 
\subsubsection{Fourier representation of marginals}
\begin{figure}[h]
    \centering
    \includegraphics[width=\linewidth]{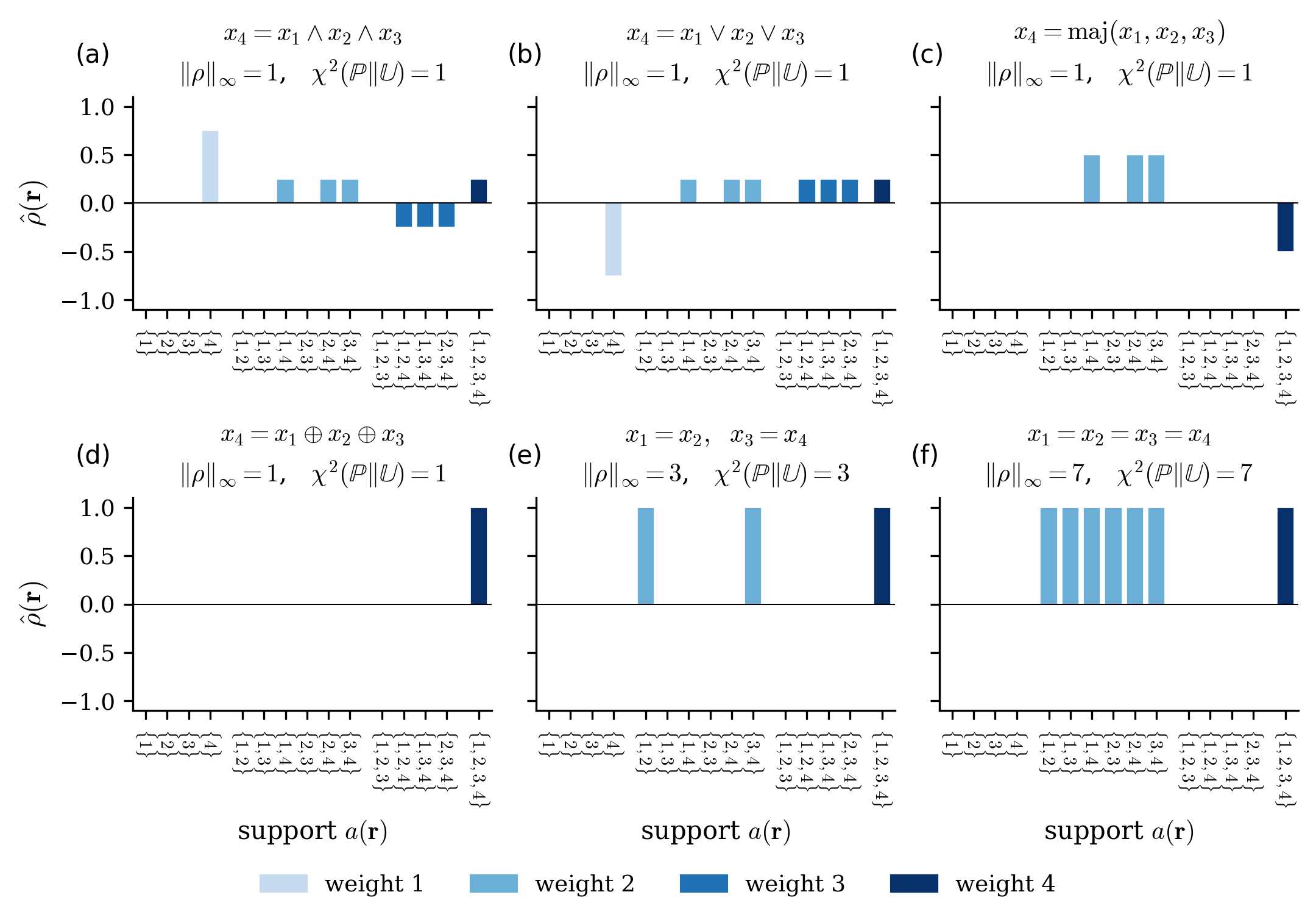}
    \caption{\textbf{Fourier components of some distributions defined by
    Boolean rules.} Coefficients $\hat\rho(\mathbf r)$ of the relative deviation from uniformity for $N=4$ binary variables, ordered by 
    the support $a(\mathbf r)$ of each direction (the set of indices of the variables it involves) and colored by its 
    weight. In (a)--(d) the variables $X_1,X_2,X_3$ are uniform and independent and $X_4$ is a function of them: (a) AND, (b) OR, (c) majority, (d) XOR. 
    In (e) and (f) the distribution is uniform over the states that satisfy the rule: (e) two independent copies, (f) COPY. Each title gives $\|\rho\|_\infty$ and the divergence $\chi^2(\mathbb P\|\mathbb U)=\sum_{\mathbf r\neq\mathbf 0}|\hat\rho(\mathbf r)|^2$. 
    The rules (a)--(d) have $\|\rho\|_\infty=1$ and lie on the boundary of the domain of convergence of the expansion, where the expansion still converges (see Methods~\ref{sec:nth_var}); (e) and (f) lie outside it. The weight-one components in (a) and (b) reflect the non-uniform marginal of $X_4$. 
    In (e), the component of weight four is the product of the two components of weight two.}
    \label{fig:fourier-rules}
\end{figure}

Each direction $\mathbf r$ has a support $a(\mathbf r)=\{i:r_i\neq0\}$,
the set of variables it involves, and a weight
$\mathrm{wt}(\mathbf r)=|a(\mathbf r)|$, the number of those variables.
Marginalizing onto a subset of variables $\mathbf a\subseteq I_N$
amounts to summing over the variables $\mathbf x^{\mathbf a^c}$
outside $\mathbf a$. Since
$\sum_{x_i=0}^{q-1}\omega^{r_ix_i}=q\,\delta_{r_i,0}$, a character
survives this sum only if it does not depend on the summed variables:
\begin{equation}
  \sum_{\mathbf x^{\mathbf a^c}}\chi_{\mathbf r}(\mathbf x)=
  \begin{cases}
    q^{N-|\mathbf a|}\,\chi_{\mathbf r}(\mathbf x^{\mathbf a}) & \text{if } a(\mathbf r)\subseteq\mathbf a\,,\\
    0 & \text{otherwise}.
  \end{cases}
  \label{eq:char-marg}
\end{equation}
The marginal distribution of $\mathbf X^{\mathbf a}$ is therefore
\begin{equation}
  \mathbb P^{(\mathbf a)}(\mathbf x^{\mathbf a})
  =\frac{1}{q^{|\mathbf a|}}\Big[1+\sum_{\substack{\mathbf r\neq\mathbf 0\\ a(\mathbf r)\subseteq\mathbf a}}
  \hat\rho(\mathbf r)\,\chi_{\mathbf r}(\mathbf x^{\mathbf a})\Big]\,,
  \label{eq:marginal-fourier}
\end{equation}
that is, the coefficients $\hat\rho$ of a marginal, computed on
$\mathbb Z_q^{|\mathbf a|}$, are the coefficients of the joint
distribution whose support lies within $\mathbf a$, unchanged.
In the Fourier basis, marginalization thus keeps the directions
supported inside $\mathbf a$ and discards all others. In particular, a direction of weight $m$ is
invisible to every marginal that does not contain all the variables of
its support, and hence to every marginal of fewer than $m$ variables.
Adding such a direction to a distribution changes the joint
distribution of the variables it involves without changing any of their
smaller marginals. The XOR distribution is the extreme case: its only
nonzero directions besides $\mathbf 0$ involve all $N$ variables, so all
its marginals of fewer than $N$ variables are uniform.
Figure~\ref{fig:fourier-rules} shows the components of this and other
distributions defined by Boolean rules. The weight-one components of
the AND and OR rules, for instance, signal that the marginal of $X_4$
is not uniform, and the two-copies rule has no component of weight one
or three.
 
\subsection{Pure perturbations}\label{Fourier_pertu}
 
A perturbation of $\mathbb U$ confined to a single Fourier direction
must be real to remain a valid modification of a probability
distribution. Since $\chi_{\mathbf r}$ takes values in the $q$-th roots
of unity, a real perturbation is obtained by combining $\mathbf r$ with
its conjugate direction $-\mathbf r$, which has the same support:
\begin{equation}
\rho(\mathbf{x}) = \alpha\,\chi_{\mathbf{r}}(\mathbf{x}) + \overline{\alpha}\,\chi_{-\mathbf{r}}(\mathbf{x}) = 2\,\mathrm{Re}\!\left[\alpha\,\chi_{\mathbf{r}}(\mathbf{x})\right] ,
\label{eq:pure_pert}
\end{equation}
that is, $\hat\rho(\mathbf r)=\alpha$ and $\hat\rho(-\mathbf r)=\overline\alpha$ when $-\mathbf r\neq\mathbf r$, for a complex amplitude $\alpha$. For $q=2$, $-\mathbf r=\mathbf r$ and
$\chi_{\mathbf r}$ is real, so Eq.~\eqref{eq:pure_pert} reduces to
$2\alpha\,\chi_{\mathbf r}$ with real $\alpha$, and $\hat\rho(\mathbf r)=2\alpha$. We call
Eq.~\eqref{eq:pure_pert} a \emph{pure} perturbation of weight
$\mathrm{wt}(\mathbf r)$. By Eq.~\eqref{eq:marginal-fourier}, it
reshapes the joint distribution of the variables in $a(\mathbf r)$ and
leaves every marginal that does not contain all of them uniform:
directions of weight one modify single-variable marginals, directions
of weight two the joint distribution of a pair without altering either
variable, and so on. 

For $q>2$ the modification is a complex phase rather than a
sign, but the subset of variables involved is again fixed by the
support. For a pure perturbation, the weight of the direction is
exactly the order of the interdependence it creates, at any amplitude;
superpositions of several directions are discussed in
Methods~\ref{sec:Combinations_of_chi}.
 
\subsection{Stationary points of $\phi$}\label{app:extremals}
 
Since $\phi$ is defined for any normalized, non-negative assignment of
probabilities, it can be expanded around a reference distribution in a
perturbation $\delta\mathbb P$ that preserves normalization,
$\sum_{\mathbf x}\delta\mathbb P(\mathbf x)=0$. We look for
distributions in the interior of the simplex, $\mathbb P(\mathbf x)>0$
for every $\mathbf x\in\mathcal X$, at which the first variation
vanishes. With a Lagrange multiplier $\alpha_0$ for the normalization
constraint, stationarity requires the functional derivative of $\phi$ to
take the same value at every state,
$\delta\phi/\delta\mathbb P(\mathbf x)=\alpha_0$. The derivative of each
entropy is
\begin{equation}
\frac{\delta H(\mathbf{X}^{\mathbf{a}})}{\delta \mathbb{P}(\mathbf{x})} = -\left[1 + \ln \mathbb{P}(\mathbf{x}^{\mathbf{a}}) \right]\,,
\label{eq:dH-derivative}
\end{equation}
and absorbing the constant $\sum_{\mathbf a}c_{\mathbf a}$ into $\alpha_0$,
the condition becomes
\begin{equation}
\sum_{\mathbf a\subseteq I_N} c_{\mathbf a} \ln \mathbb P(\mathbf x^{\mathbf a}) = \text{constant}
\quad\text{for every } \mathbf x\in\mathcal X\,.
\label{eq:stationarity}
\end{equation}
 
\begin{proposition}\label{Proposition_7}
Any distribution whose marginals $\mathbb P(\mathbf X^{\mathbf a})$ are
uniform for all subsets $\mathbf a$ with $c_{\mathbf a}\neq 0$ is a
stationary point of $\phi$.
\end{proposition}
\begin{proof}
By Eq.~\eqref{eq:dH-derivative}, the first variation of $\phi$ along a
perturbation $\delta\mathbb P$ that preserves normalization is
\begin{equation*}
  \delta\phi=-\sum_{\mathbf x}\delta\mathbb P(\mathbf x)
  \sum_{\mathbf a}c_{\mathbf a}\big[1+\ln\mathbb P(\mathbf x^{\mathbf a})\big]\,.
\end{equation*}
If every marginal with $c_{\mathbf a}\neq0$ is uniform, each term
$c_{\mathbf a}\big[1+\ln\mathbb P(\mathbf x^{\mathbf a})\big]$ takes the same
value for every $\mathbf x$, and its contribution to $\delta\phi$ is that
value times $\sum_{\mathbf x}\delta\mathbb P(\mathbf x)=0$.
\end{proof}

\noindent Equivalently, at a uniform marginal the first-order
sensitivity of $H(\mathbf X^{\mathbf a})$ is the same for every state,
and moving probability from one state to another leaves it unchanged to
first order. Proposition~\ref{Proposition_7} does not rely on
properties (i) and (ii), and the uniform distribution satisfies it for
every measure. The argument assumes an interior point. The COPY and
GXOR distributions of Sec.~\ref{sec:measures_spectra} are also stationary, but
only within their own support (Supplementary Information
Sec.~\ref{si:extremals-qary}). They lie on the boundary of the simplex,
where perturbations that populate empty states produce a non-analytic
$t\ln(1/t)$ response, and their nature over the full simplex is
analyzed in Supplementary Information Sec.~\ref{si:kkt}.

\subsection{The $n$-th variation: derivation and expansion convergence}
\label{sec:nth_var}

We derive Eq.~\eqref{eq:nth-uniform}, the order profile of
Eq.~\eqref{eq:phi-chi2} and the domain in which the expansion
converges; further details are in Supplementary Information
Sec.~\ref{si:nth-variation}.

Since $\phi=\sum_{\mathbf a}c_{\mathbf a}H(\mathbf X^{\mathbf a})$ is
linear in the entropies and each marginal
$\mathbb P^{(\mathbf a)}$ is linear in $\mathbb P$, it suffices to
expand a single entropy in its own marginal. The $n$-th derivative of
$-p\ln p$ is $(-1)^{n-1}(n-2)!/p^{n-1}$ for $n\geq 2$, so the $n$-th
Taylor term, $1/n!$ times the $n$-th derivative, yields, for any
$\mathbb P>0$ and any per-variable alphabets,
\begin{equation}
  \delta^n\phi = \frac{(-1)^{n-1}}{n(n-1)}\sum_{\mathbf a\subseteq I_N} c_{\mathbf a}
  \sum_{\mathbf y\in\mathcal X^{\mathbf a}}
  \frac{\big[\delta\mathbb P^{(\mathbf a)}(\mathbf y)\big]^n}{\mathbb P^{(\mathbf a)}(\mathbf y)^{n-1}}\,,
  \qquad n\geq 2\,,
  \label{eq:nth-general}
\end{equation}
where
$\delta\mathbb P^{(\mathbf a)}(\mathbf y)=\sum_{\mathbf z\in\mathcal X^{\mathbf a^c}}\delta\mathbb P(\mathbf y,\mathbf z)$
is the perturbation induced on the marginal of $\mathbf X^{\mathbf a}$.
 
At the uniform distribution every marginal is uniform,
$\mathbb P^{(\mathbf a)}(\mathbf y)=q^{-|\mathbf a|}$, and the
perturbation is described by the relative deviation
$\rho=\mathbb P/\mathbb U-1$ (Eq.~\eqref{eq:rho}). The relative
deviation of the marginal of $\mathbf X^{\mathbf a}$,
$\rho_{\mathbf a}=q^{|\mathbf a|}\,\mathbb P^{(\mathbf a)}-1$, is the
average of $\rho$ over the states of the variables outside $\mathbf a$,
\begin{equation}
  \rho_{\mathbf a}(\mathbf x^{\mathbf a})
  =\frac{1}{q^{N-|\mathbf a|}}\sum_{\mathbf x^{\mathbf a^c}}
  \rho(\mathbf x^{\mathbf a},\mathbf x^{\mathbf a^c})
  =\sum_{\substack{\mathbf r\neq\mathbf 0\\ a(\mathbf r)\subseteq\mathbf a}}
  \hat\rho(\mathbf r)\,\chi_{\mathbf r}(\mathbf x^{\mathbf a})\,,
  \label{eq:rho-marginal}
\end{equation}
where the second equality is Eq.~\eqref{eq:marginal-fourier}. We write
$\mathbb E_{\mathbb U}[f]=q^{-N}\sum_{\mathbf x}f(\mathbf x)$ for the
average of a function under the uniform distribution. With
$\delta\mathbb P^{(\mathbf a)}(\mathbf y)=q^{-|\mathbf a|}\rho_{\mathbf a}(\mathbf y)$,
the inner sum of Eq.~\eqref{eq:nth-general} is
\begin{equation*}
  \sum_{\mathbf y\in\mathcal X^{\mathbf a}}
  \frac{\big[\delta\mathbb P^{(\mathbf a)}(\mathbf y)\big]^n}{\mathbb P(\mathbf y)^{n-1}}
  =\frac{1}{q^{|\mathbf a|}}\sum_{\mathbf y\in\mathcal X^{\mathbf a}}\rho_{\mathbf a}(\mathbf y)^n
  =\mathbb E_{\mathbb U}\big[\rho_{\mathbf a}^{\,n}\big]\,,
\end{equation*}
and
\begin{equation}
  \delta^n\phi\big|_{\mathbb U}=\frac{(-1)^{n-1}}{n(n-1)}\sum_{\mathbf a\subseteq I_N}c_{\mathbf a}\,
  \mathbb E_{\mathbb U}\big[\rho_{\mathbf a}^{\,n}\big]\,,
  \qquad n\geq 2\,.
  \label{eq:nth-rho}
\end{equation}
 
\subsubsection{Fourier form}
Inserting the Fourier expansion of $\rho_{\mathbf a}$ (Eq.~\eqref{eq:rho-marginal}) into Eq.~\eqref{eq:nth-rho} and 
expanding the $n$-th power gives products of $n$ coefficients, each multiplied by the average of a product of characters.
By the orthogonality of the characters,
$\mathbb E_{\mathbb U}[\chi_{\mathbf r_1}\cdots\chi_{\mathbf r_n}]=\mathbbm 1[\mathbf r_1+\dots+\mathbf r_n=\mathbf 0]$,
so each subset $\mathbf a$ collects the closed tuples whose joint support
$S=a(\mathbf r_1)\cup\dots\cup a(\mathbf r_n)$ lies in $\mathbf a$.
Exchanging the sums, a closed tuple with $|S|=m$ appears in the term of every subset $\mathbf a\supseteq S$, and is therefore weighted by
\begin{equation}
  \sum_{\mathbf a\supseteq S}c_{\mathbf a}
  =\sum_{k=m}^{N}c_k\binom{N-m}{k-m}=-\lambda_m\,,
\end{equation}
since $S$ has $\binom{N-m}{k-m}$ supersets of size $k$.
This gives Eq.~\eqref{eq:nth-uniform}, with the order weights of Eq.~\eqref{eq:lam_general}.
For $n=2$, closure forces $\mathbf r_2=-\mathbf r_1$, and
$\hat\rho(-\mathbf r)=\overline{\hat\rho(\mathbf r)}$
gives Eq.~\eqref{eq:uni_var_Phi}.
 
\subsubsection{Distance to uniformity and the order profile}
By Parseval's identity, the $\chi^2$ divergence from uniformity, which
to leading order is twice the Kullback--Leibler
divergence~\cite{Kullback1959}, splits over the weights of the
directions,
\begin{equation}
  \chi^2(\mathbb P\,\|\,\mathbb U)=\mathbb E_{\mathbb U}[\rho^2]=\sum_{m=1}^{N}\chi^2_m\,,
  \qquad
  \chi^2_m=\sum_{\mathrm{wt}(\mathbf r)=m}|\hat\rho(\mathbf r)|^2\,.
  \label{eq:chi2m}
\end{equation}
The terms $\chi^2_m$ form the order profile of
Eq.~\eqref{eq:phi-chi2}: $\chi^2_1$ measures the non-uniformity of the
single-variable marginals, and $\chi^2_m$ for $m\geq2$ the power of the
perturbation along directions that involve exactly $m$ variables.
 
\subsubsection{Radius of convergence}
Each term of Eq.~\eqref{eq:nth-rho} comes from expanding one entropy.
Written through the relative deviation of its marginal, the entropy of a subset is
\begin{equation*}
  H(\mathbf X^{\mathbf a})=|\mathbf a|\ln q-\mathbb E_{\mathbb U}\big[(1+\rho_{\mathbf a})\ln(1+\rho_{\mathbf a})\big]\,,
\end{equation*}
and the series
\begin{equation*}
  (1+u)\ln(1+u)=u+\sum_{n\geq2}\frac{(-1)^n}{n(n-1)}\,u^n
\end{equation*}
gives Eq.~\eqref{eq:nth-rho} term by term. The linear term drops out because $\rho_{\mathbf a}$ averages to zero.
This series converges absolutely for $|u|\leq1$, because $\sum_{n\geq2}1/[n(n-1)]=1$.
The relative deviation of a marginal is an average of $\rho$, so it never exceeds the largest relative deviation of the joint distribution, $\|\rho\|_\infty=\max_{\mathbf x}|\rho(\mathbf x)|$.
All the entropy series therefore converge together, and so does the expansion of $\phi$, a finite combination of them, for any coefficients $c_{\mathbf a}$, whenever
\begin{equation}
  \|\rho\|_\infty=\max_{\mathbf x}\left|\frac{\mathbb P(\mathbf x)}{\mathbb U(\mathbf x)}-1\right|\leq1\,.
  \label{eq:radius}
\end{equation}
In words, no state may be more than twice as likely as under the uniform distribution.

A simpler sufficient condition uses the Fourier coefficients.
Each $|\rho(\mathbf x)|$ is at most the sum of the $|\hat\rho(\mathbf r)|$, so the expansion converges whenever
\begin{equation}
  \sum_{\mathbf r\neq\mathbf 0}|\hat\rho(\mathbf r)|\leq 1\,.
  \label{eq:radius-fourier}
\end{equation}
The more directions a perturbation occupies, the smaller their amplitudes must be.

For the mixtures of Sec.~\ref{sec:mixtures}, $\rho_\varepsilon=\varepsilon\,\rho_{\rm target}$, and the expansion converges for $\varepsilon\leq1/\|\rho_{\rm target}\|_\infty$.
This gives $\varepsilon\leq1/(q^{N-1}-1)$ towards COPY (Fig.~\ref{fig:mixing}f) and $\varepsilon\leq1/3$ towards two independent copies (Fig.~\ref{fig:mixing}e).

The same quantity controls how fast the terms decrease.
Bounding $|\rho_{\mathbf a}|^n\leq\|\rho\|_\infty^{\,n-2}\rho_{\mathbf a}^2$ in Eq.~\eqref{eq:nth-rho} gives
\begin{equation*}
  |\delta^n\phi|\leq\frac{\|\rho\|_\infty^{\,n-2}}{n(n-1)}\,S\,,\qquad
  S=\sum_{\mathbf a}|c_{\mathbf a}|\,\mathbb E_{\mathbb U}\big[\rho_{\mathbf a}^2\big]\,.
\end{equation*}
The cubic term is thus at most $\|\rho\|_\infty S/6$, and all the terms beyond it add up to at most
\begin{equation}
  \Big|\sum_{n\geq 4}\delta^n\phi\Big|\leq
  \|\rho\|_\infty^2\,S\,\min\Big\{\frac13,\ \frac{1}{12\,(1-\|\rho\|_\infty)}\Big\}\,.
  \label{eq:tail}
\end{equation}
The first bound holds on the whole domain, boundary included, and the second is tighter for $\|\rho\|_\infty<3/4$.

\subsubsection{Taylor expansion of $\kappa_S$ in Fourier coordinates}
With the relative deviation $\rho=\mathbb P/\mathbb U-1$
(Methods~\ref{sec:nth_var}), each marginal entropy is
$H(\mathbf X^{\mathbf a})=|\mathbf a|\ln q-\mathbb E_{\mathbb U}[(1+\rho_{\mathbf a})\ln(1+\rho_{\mathbf a})]$,
and expanding the logarithm gives, for $\|\rho\|_\infty\leq 1$,
\begin{equation*}
  H(\mathbf X^{\mathbf a})=|\mathbf a|\ln q-\sum_{n\geq2}\frac{(-1)^n}{n(n-1)}\,
  \mathbb E_{\mathbb U}\big[\rho_{\mathbf a}^{\,n}\big]\,.
\end{equation*}
Since $\rho_{\mathbf a}=\sum_{a(\mathbf r)\subseteq\mathbf a}\hat\rho(\mathbf r)\chi_{\mathbf r}$
 and the characters are orthonormal,
$\mathbb E_{\mathbb U}[\rho_{\mathbf a}^{\,n}]$ is the sum of
$\hat\rho(\mathbf r_1)\cdots\hat\rho(\mathbf r_n)$ over closed tuples
with every support contained in $\mathbf a$. Sorting these tuples by
their joint support,
$\mathbb E_{\mathbb U}[\rho_{\mathbf a}^{\,n}]=\sum_{S\subseteq\mathbf a}C^{(n)}_S$,
where $C^{(n)}_S$ is the sum over closed $n$-tuples with joint support
exactly $S$. Hence $H(\mathbf X^{\mathbf a})=\sum_{S\subseteq\mathbf a}h(S)$
with $h(S)=\ln q\,\mathbbm 1[|S|=1]-\sum_{n\geq2}\frac{(-1)^n}{n(n-1)}C^{(n)}_S$.
Möbius inversion is unique, so $g(S)=h(S)$, and $\kappa_S=-g(S)$ gives
\begin{equation}
  \kappa_S=\sum_{n\geq2}\frac{(-1)^n}{n(n-1)}
  \sum_{\substack{\mathbf r_1+\dots+\mathbf r_n=\mathbf 0\\ a(\mathbf r_1)\cup\dots\cup a(\mathbf r_n)=S}}
  \hat\rho(\mathbf r_1)\cdots\hat\rho(\mathbf r_n)\,,
  \label{eq:kappa-series}
\end{equation}
the sum of all closed tuples whose joint support is exactly $S$. Inserting it into
Eq.~\eqref{eq:phi-kappa} recovers Eq.~\eqref{eq:nth-uniform} term by
term: the Taylor expansion is the exact decomposition of
Proposition~\ref{prop:phi-kappa}, written in powers of the Fourier
coefficients. The leading term,
$\kappa_S\simeq\tfrac12\sum_{a(\mathbf r)=S}|\hat\rho(\mathbf r)|^2$,
is the squared amplitude of the Fourier component on $S$ itself. The
higher terms combine components on smaller subsets whose supports
jointly cover $S$.

Each entropy series converges absolutely
for $\|\rho\|_\infty\leq 1$, and $\kappa_S$ is a finite combination of them,
so Eq.~\eqref{eq:kappa-series} converges in the same domain. Outside it,
$\kappa_S$ and Eq.~\eqref{eq:phi-kappa} remain exact, but the expansion of $\kappa_S$ in powers of the
Fourier coefficients no longer converges.

\subsection{Combination of Fourier directions} \label{sec:Combinations_of_chi}
 
This subsection shows how the interdependence of a subset of variables,
measured by $\kappa_S$ (Eq.~\eqref{eq:kappa}), relates to the Fourier
components of a perturbation. For a single direction the relation is
one-to-one, at any amplitude. For a superposition of directions it is
not: components on smaller subsets combine into interdependence of
larger subsets. Throughout, we write $\mathbb P=\mathbb U(1+\rho)$ with
$\rho=\sum_{\mathbf r}\hat\rho(\mathbf r)\chi_{\mathbf r}$
(Eq.~\eqref{eq:P-rho}).
 
\subsubsection{A single direction}
Consider a pure perturbation along $\mathbf r$ and its conjugate
$-\mathbf r$ (Eq.~\eqref{eq:pure_pert}), with support
$A=a(\mathbf r)$. By Eq.~\eqref{eq:marginal-fourier}, every marginal on
a proper subset of $A$ is uniform, and the variables outside $A$ are
uniform and independent of those in $A$. Hence, for $|S|\geq2$, the
entropies entering $\kappa_S$ are maximal when $S\subsetneq A$, which
gives $\kappa_S=0$, and $S$ contains a variable independent of the rest
when $S\not\subseteq A$, which also gives $\kappa_S=0$. The only nonzero
subset interdependence is therefore $\kappa_A$, at every amplitude and
not only near $\mathbb U$: for a pure perturbation, the weight of the
direction is exactly the order of the interdependence it creates.
 
\subsubsection{A superposition of directions}
By orthogonality of the characters, superposing directions never
creates or removes Fourier components: the Fourier support of $\rho$ is
exactly the set of directions added. The interdependences $\kappa_S$,
however, are nonlinear in $\mathbb P$. Their expansion,
Eq.~\eqref{eq:kappa-series}, collects all closed tuples of directions
whose joint support is exactly $S$. The quadratic term involves only
the component on $S$ itself. From the cubic term on, components on
smaller subsets contribute whenever their supports jointly cover $S$
and the directions close, $\mathbf r_1+\dots+\mathbf r_n=\mathbf 0$.
Three Boolean examples on $N=3$ variables, with $\rho$ built from
components of weight at most two and no component on $\{1,2,3\}$,
illustrate this:
\begin{enumerate}
  \item \emph{Triangle}, $\rho=a\,(s_1s_2+s_1s_3+s_2s_3)$, with spins
  $s_i=(-1)^{x_i}$. The three pairwise directions close,
  $(1,1,0)+(1,0,1)+(0,1,1)=\mathbf 0$, and
  $\kappa_{123}=-a^3+O(a^4)$ (cf.\ Eq.~\eqref{eq:triangle}).
  \item \emph{Open chain}, $\rho=a\,(s_1s_2+s_2s_3)$. Three directions
  cannot close, but four can, $2(1,1,0)+2(0,1,1)=\mathbf 0$, and
  $\kappa_{123}=a^4/2+O(a^5)$.
  \item \emph{Disjoint supports}, $\rho=a\,(s_1+s_2s_3)$. The two
  components share no variable, yet
  $2(1,0,0)+2(0,1,1)=\mathbf 0$ closes, and $\kappa_{123}=a^4/2+O(a^5)$.
\end{enumerate}
 
The last example is instructive. $X_1$ and the pair
$(X_2,X_3)$ would be independent if the two components were combined
multiplicatively, $\mathbb P=\mathbb U(1+a\,s_1)(1+a\,s_2s_3)$, whose
expansion contains an additional weight-three component $a^2s_1s_2s_3$,
and indeed $\kappa_{123}=0$ exactly in that case. Adding the components,
without that term, couples $X_1$ to the pair. Superposition in the
Fourier basis is therefore not the same as combining independent
subsystems, and a subset can carry interdependence ($\kappa_S\neq0$)
without any Fourier component on it.
 
These contributions are suppressed by powers of the amplitude: the
shortest closed tuple covering $S$ sets the variation at which
components on smaller subsets first reach $\kappa_S$. Triangles
contribute at the cubic term, chains and disjoint supports at the
quartic term. The weight of a Fourier component and the order of the
interdependence it contributes to therefore coincide in the quadratic
term, Eq.~\eqref{eq:phi-chi2}, and separate beyond it. The Fourier
coefficients are expectations, which factorize over independent groups
of variables, whereas the interdependences $\kappa_S$ vanish for
subsets that join independent groups; the order of interdependence of a
distribution is read from $\kappa_S$.

\subsubsection{A component without interdependence}

The second example in Sec.~\ref{sec:mixtures} illustrates that a
Fourier component can be present without contributing to
interdependence, provided its amplitude is consistent with the
independence structure of the distribution. Consider two independent
pairs of Boolean variables, each with correlation $a$:
$\mathbb P=\mathbb U(1+a\,s_1s_2)(1+a\,s_3s_4)$.
The relative deviation from the uniform distribution is
$\rho=a\,s_1s_2+a\,s_3s_4+a^2s_1s_2s_3s_4$.
The weight-four Fourier coefficient satisfies
$\hat\rho_{1234}=\mathbb E_{\mathbb P}[s_1s_2s_3s_4]
=\hat\rho_{12}\hat\rho_{34}=a^2$,
as required by independence between the two pairs. Thus, although
the distribution has a non-zero Fourier component of order four,
this component does not reflect interdependence at that order:
its amplitude is entirely determined by the two pairwise
correlations. Since entropies are additive over independent groups
of variables, $\kappa_S=0$ for every subset $S$ containing variables
from both pairs. Consequently, every measure in our class reduces to
$\phi=\lambda_2(\kappa_{12}+\kappa_{34})$.
The order-four component therefore encodes the product structure
of the distribution rather than additional interdependence between
the pairs.

We now compare two distributions with the same pairwise marginals:
the linear mixture of the uniform distribution with the target
distribution, and the corresponding maximum-entropy distribution.
The target is obtained by taking $a=1$ above, so that
$\mathbb P_{\mathrm{target}} =\mathbb U(1+s_1s_2)(1+s_3s_4)$.
Mixing this distribution with the uniform distribution gives
$\mathbb P_\varepsilon=(1-\varepsilon)\mathbb U+\varepsilon\mathbb P_{\mathrm{target}}$, whose relative deviation is
$\rho_\varepsilon=\varepsilon s_1s_2+\varepsilon s_3s_4+\varepsilon s_1s_2s_3s_4$.
The two pairwise correlations are both $\varepsilon$, but the
weight-four Fourier coefficient is also $\varepsilon$. Independence
would instead require it to equal the product of the pairwise
correlations, $\varepsilon^2$. Thus, the linear mixture introduces
an excess weight-four component of amplitude
$\varepsilon-\varepsilon^2$, coupling the two pairs.

The maximum-entropy distribution with these same pairwise marginals
is obtained by retaining the pairwise correlations while imposing
no additional constraints on higher-order structure. Because the
two pairs have no cross-pair correlations, this distribution
factorizes:
$\mathbb P_{\mathrm{ME}}=\mathbb U(1+\varepsilon s_1s_2)(1+\varepsilon s_3s_4)$.
Its relative deviation is therefore
$\rho_{\mathrm{ME}}=\varepsilon s_1s_2+\varepsilon s_3s_4
+\varepsilon^2s_1s_2s_3s_4$.
The weight-four coefficient is now exactly the product of the
pairwise correlations, as required for independence. Hence,
$\kappa_S=0$ for every subset containing variables from both pairs,
and $\Omega(\mathbb P_{\mathrm{ME}})=0$ for all $\varepsilon$.

The contrast between the two paths is thus entirely captured by
their weight-four Fourier coefficients: the MaxEnt path preserves
the product structure, whereas the linear mixture introduces an
excess higher-order component. For the latter, the resulting
O-information satisfies
$\Omega(\mathbb P_\varepsilon)=-2\kappa_{1234}=-\varepsilon^2+2\varepsilon^3+O(\varepsilon^4)$
near the uniform distribution. Numerical evaluation confirms that
it remains negative for $0<\varepsilon<1$
(Fig.~\ref{fig:mixing}e).
 
\subsection{Exact mean of plug-in estimates}
\label{sec:bias-methods}

\begin{proof}[Proof of Proposition~\ref{prop:bias}]
Proposition~\ref{prop:phi-kappa} holds for any distribution, including the empirical one, so that $\hat\phi=\sum_{m}\lambda_m\sum_{|S|=m}\hat\kappa_S$, with $\hat\kappa_S=\kappa_S(\mathbb P_T)$. 
For $T$ independent draws from $\mathbb U$, the number $n$ of observations in a given state of a subset of $k$ variables
follows a binomial distribution with parameters $T$ and $q^{-k}$, and the state contributes $-(n/T)\ln(n/T)$ to the plug-in entropy of the subset. Let
\begin{equation}
  h_T(p)=\sum_{n=1}^{T}\binom Tn\,p^{n}(1-p)^{T-n}\,
  \frac nT\ln\frac nT
  \label{eq:hT}
\end{equation}
be the mean of $(n/T)\ln(n/T)$ for a state of probability $p$. Each term
of the plug-in entropy involves a single count, so by linearity of the
mean the expected plug-in entropy of any subset of $k$ variables is
$-q^k\,h_T(q^{-k})$, although the counts of different states are not
independent. Taking the mean of Eq.~\eqref{eq:kappa} term by term, and
counting the $\binom mk$ subsets of $k$ variables of a set $S$ of $m$
variables,
\begin{equation*}
  \mathbb E\big[\hat\kappa_S\big]
  =\sum_{k=0}^{m}(-1)^{m-k}\binom mk\,q^{k}\,h_T\big(q^{-k}\big)
  =\beta_m(T)\,,
\end{equation*}
where the term $k=0$ vanishes because $h_T(1)=0$. This mean is the same
for all $\binom Nm$ subsets of $m$ variables, which gives
Eq.~\eqref{eq:bias-exact}.
\end{proof}

The expansion for large samples, the fluctuations of the estimate, and
the regime of fewer samples than states are derived in Supplementary Information Sec.~\ref{si:bias}.

\subsection{Gaussian systems}
\label{sec:gaussian}

\subsubsection{Walk expansion}
For standardized Gaussian variables with correlation matrix
$C=\mathbb I+W$, every marginal entropy is
$H(\mathbf X^{\mathbf a})=\tfrac12\ln\det C_{\mathbf a}+|\mathbf a|\,\mathrm{const}$,
where $C_{\mathbf a}$ is the submatrix of the variables in
$\mathbf a$. The constants cancel in $\phi$ by condition~(ii). Since
$W$ has zero diagonal, the Mercator series gives
\begin{equation*}
  \ln\det C_{\mathbf a}=\mathrm{tr}\ln(\mathbb I+W_{\mathbf a})
  =\sum_{\ell\geq2}\frac{(-1)^{\ell+1}}{\ell}\,\mathrm{tr}\,W_{\mathbf a}^{\ell}\,,
\end{equation*}
and $\mathrm{tr}\,W_{\mathbf a}^{\ell}$ is the sum of $\sigma(w)$ over
the closed walks of length $\ell$ within
$\mathbf a$~\cite{Barnett2009,Caprioglio2026}. The series converges
when the spectral radius of $W$ is below one. A walk that visits the
variables $S(w)$ appears in the entropy of every subset
$\mathbf a\supseteq S(w)$, and the sum of the coefficients
$c_{\mathbf a}$ over these subsets is $-\lambda_{|S(w)|}$
(Eq.~\eqref{eq:lam_general}). This gives Eq.~\eqref{eq:gauss-walks}.
For the O-information, $\lambda_m=2-m$, and the walk weight $|w|-2$ of
Ref.~\cite{Caprioglio2026} is $-\lambda_{|w|}$.
 
\subsubsection{Sampling bias}
The plug-in estimate replaces $C$ by the sample covariance $S$ of the
$T$ observations, and $nS_{\mathbf a}$, with $n=T-1$, follows a Wishart
distribution. For every covariance matrix,
\begin{equation*}
  \mathbb E\big[\ln\det S_{\mathbf a}\big]-\ln\det C_{\mathbf a}
  =\sum_{i=0}^{k-1}\psi\Big(\frac{n-i}2\Big)+k\ln\frac2n\,,
  \qquad k=|\mathbf a|\,,
\end{equation*}
with $\psi$ the digamma function. The bias of each entropy thus depends
only on the number of variables, as in the discrete case, and the same
finite differences that lead to Eq.~\eqref{eq:bias-exact} give
\begin{equation}
  \begin{aligned}
    \mathbb E\big[\hat\phi\big]-\phi
    &=\sum_{m=2}^{N}\lambda_m\binom Nm\,\beta^{\rm G}_m(n)\,,\\
    \beta^{\rm G}_m(n)
    &=\frac12\sum_{j=0}^{m-1}(-1)^{m-j}\binom{m-1}{j}\,
      \psi\Big(\frac{n-j}2\Big)\simeq\frac{(m-2)!}{2\,n^{m-1}}\,.
  \end{aligned}
  \label{eq:gauss-bias}
\end{equation}
The sample variances cancel in $\phi$, since rescaling a variable is a
single-variable term and $\lambda_1=0$. The estimate is therefore the
value of $\phi$ at the sample correlation matrix, and its noise is
entirely pairwise. The expansion for large $n$, the fluctuations of the
estimate, and numerical checks, including correlated covariance
matrices, are given in Supplementary Information
Sec.~\ref{si:gaussian-bias}.

For the O-information, Eq.~\eqref{eq:gauss-bias} is also the mean
over the Wishart ensemble of random Gaussian systems considered in
Ref.~\cite{liardi2026b}.

\subsection{Order weights of measures of synergy--redundancy balance}
\label{sec:triplets}
 
This subsection gives the derivations behind Sec.~\ref{sec:design}, in
the order in which the results appear there.
 
\subsubsection{Co-information of three groups}
Each entropy is a sum of contributions of the subsets of its variables,
$H(\mathbf X^{\mathbf a})=\sum_{S\subseteq\mathbf a}g(S)$, with
$g(\{i\})=H(X_i)$ and $g(S)=-\kappa_S$ for $|S|\geq2$
(Sec.~\ref{sec:phi-kappa}). For two variables, this is
$H(X_i,X_j)=H(X_i)+H(X_j)-I(X_i;X_j)$. Writing $H(\mathbf A)$ for
$H(\mathbf X^{\mathbf A})$ and $H(\mathbf A,\mathbf B)$ for the joint
entropy of the variables in $\mathbf A\cup\mathbf B$, the
co-information of three disjoint groups is
\begin{equation*}
  \mathrm{coI}(\mathbf A;\mathbf B;\mathbf C)
  =H(\mathbf A)+H(\mathbf B)+H(\mathbf C)
  -H(\mathbf A,\mathbf B)-H(\mathbf A,\mathbf C)-H(\mathbf B,\mathbf C)
  +H(\mathbf A,\mathbf B,\mathbf C)\,.
\end{equation*}
A contribution $g(S)$, with $S\subseteq\mathbf A\cup\mathbf B\cup\mathbf C$,
enters every entropy whose variables include $S$, with the sign of that
entropy. We say that $S$ meets a group if it contains at least one of its
variables. If $S$ lies within one group, say $\mathbf A$, it enters the
four entropies that contain $\mathbf A$, and $1-1-1+1=0$. If $S$ meets
exactly two groups, say $\mathbf A$ and $\mathbf B$, it enters
$H(\mathbf A,\mathbf B)$ and $H(\mathbf A,\mathbf B,\mathbf C)$, and
$-1+1=0$. If $S$ meets the three groups, it enters only
$H(\mathbf A,\mathbf B,\mathbf C)$, with coefficient $+1$, and
$g(S)=-\kappa_S$ since $|S|\geq3$. Hence
\begin{equation}
  \mathrm{coI}(\mathbf A;\mathbf B;\mathbf C)
  =-\sum_{\substack{S\subseteq\mathbf A\cup\mathbf B\cup\mathbf C\\ S\cap\mathbf A,\,S\cap\mathbf B,\,S\cap\mathbf C\neq\emptyset}}\kappa_S\,:
  \label{eq:triplet-kappa}
\end{equation}
a co-information of three groups counts, with negative sign, only the
interdependence of the subsets that meet the three groups. For example,
$\mathrm{coI}(X_1;X_2;X_3X_4)=-(\kappa_{123}+\kappa_{124}+\kappa_{1234})$.

\subsubsection{Order weights of valid measures}

A valid measure is
\begin{equation*}
  \phi=\sum_{(\mathbf A,\mathbf B,\mathbf C)}w(\mathbf A,\mathbf B,\mathbf C)\,
  \mathrm{coI}(\mathbf A;\mathbf B;\mathbf C)\,,
  \qquad w(\mathbf A,\mathbf B,\mathbf C)\geq0\,,
\end{equation*}
as a combination of entropies, where the sum runs over the triplets of non-empty, disjoint groups of
variables, and the weights $w(\mathbf A,\mathbf B,\mathbf C)$ are not all zero.

\begin{proof}[Proof of Proposition~\ref{prop:valid}]
Equation~\eqref{eq:triplet-kappa} and Proposition~\ref{prop:phi-kappa} both write $\phi$ as a combination of the single-variable entropies and the interdependences $\kappa_S$, and this combination is unique (Methods~\ref{sec:phi-kappa}). The two therefore give the same coefficient for each $\kappa_S$. By Eq.~\eqref{eq:triplet-kappa}, this coefficient is minus the total weight of the triplets whose three groups $S$ meets, and by Proposition~\ref{prop:phi-kappa} it is $\lambda_{|S|}$. Hence
\begin{equation*}
  \lambda_{|S|}=-\sum_{\substack{(\mathbf A,\mathbf B,\mathbf C)\,:\,S\subseteq\mathbf A\cup\mathbf B\cup\mathbf C\\ S\cap\mathbf A,\,S\cap\mathbf B,\,S\cap\mathbf C\neq\emptyset}}w(\mathbf A,\mathbf B,\mathbf C)\;\leq\;0\,.
\end{equation*}
A pair cannot meet three groups, so $\lambda_2=0$. If
$w(\mathbf A,\mathbf B,\mathbf C)>0$, one variable from each of
$\mathbf A$, $\mathbf B$ and $\mathbf C$ forms a subset of three
variables that meets them, so $\lambda_3<0$.
\end{proof}

The O-information is valid~\cite{Rosas2019}. For $b=1,\dots,N-2$,
average $\mathrm{coI}(X_i;\mathbf X^{\mathbf B};\mathbf X^{\mathbf C})$
over the variables $i$ and the subsets $\mathbf B$ of $b$ of the other
variables, with $\mathbf C$ the remaining ones. A subset of $m$
variables meets the three groups when it contains $i$ and meets both
$\mathbf B$ and $\mathbf C$. The fraction of such subsets is
$[\binom{N-1}{m-1}-\binom b{m-1}-\binom{N-1-b}{m-1}]/\binom Nm$, and
summing over $b$ with
$\sum_{b=1}^{N-2}\binom b{m-1}=\binom{N-1}m$ gives
$(N-2)\,m/N-2\,(N-m)/N=m-2$. Hence
\begin{equation*}
  \Omega=\sum_{b=1}^{N-2}\big\langle\mathrm{coI}(X_i;\mathbf X^{\mathbf B};\mathbf X^{\mathbf C})\big\rangle_{|\mathbf B|=b}\,,
\end{equation*}
since both sides have $\lambda_m=2-m$.
 
\subsubsection{Bounds on the order weights of valid synergy--redundancy balance measures}

\begin{proof}[Proof of Proposition~\ref{prop:bound}(a)]
For a labeling-symmetric $\phi$, $\lambda_m$ is the average coefficient of
$\kappa_S$ over the subsets of $m$ variables, so that, by
Eq.~\eqref{eq:triplet-kappa},
\begin{equation*}
  \lambda_m=-\sum_{(\mathbf A,\mathbf B,\mathbf C)}w(\mathbf A,\mathbf B,\mathbf C)\,
  \pi_m(\mathbf A,\mathbf B,\mathbf C)\,,
\end{equation*}
where $\pi_m(\mathbf A,\mathbf B,\mathbf C)$ is the fraction of the
subsets of $m$ variables that lie in $\mathbf A\cup\mathbf B\cup\mathbf C$
and meet the three groups. The set of all $N$ variables lies in
$\mathbf A\cup\mathbf B\cup\mathbf C$ only if the triplet covers all the
variables, in which case $\pi_N=1$; otherwise $\pi_N=0$. The
normalization $\lambda_N=-1$ thus gives total weight one to the covering
triplets.

Take a covering triplet, and fix $i\in\mathbf A$, $j\in\mathbf B$ and
$c\in\mathbf C$. The fraction of subsets of $m$ variables that contain
both $i$ and $j$ is $\binom{N-2}{m-2}/\binom Nm=m(m-1)/N(N-1)$. We map
each of these subsets to one that meets the three groups. A subset that
meets $\mathbf C$ is kept. A subset that misses $\mathbf C$ has
$m-2\geq1$ further variables, all in $\mathbf A\cup\mathbf B$. If one of
them is in $\mathbf B$, we replace $j$ by $c$; otherwise we replace $i$
by $c$. The three kinds of image contain both $i$ and $j$, only $i$, and
only $j$, respectively, and within each kind the replacement can be
undone, so different subsets have different images. Hence
$\pi_m\geq m(m-1)/N(N-1)$. The covering triplets, with total weight one,
give Eq.~\eqref{eq:valid-bound}, and the other triplets can only
increase $|\lambda_m|$, since all the weights are non-negative.

For the triplets $(\{i\},\{j\},\mathbf X^{\setminus\{i,j\}})$, a subset
meets the three groups exactly when it contains $i$ and $j$, so their
$\pi_m$ equals the bound at every order. Their average over all pairs,
which is $\Omega^{*}$ (Eq.~\eqref{eq:phi-SR}), therefore attains
Eq.~\eqref{eq:valid-bound} at every order. Conversely, equality at every
order fixes all the order weights, and with them, by
Eq.~\eqref{eq:c-from-lambda}, all the coefficients $c_k$, so $\Omega^{*}$
is the only measure that attains it.
\end{proof}

Since all the weights of a valid measure have the same sign, its leading
bias, Eq.~\eqref{eq:bias}, has magnitude
$\sum_m|\lambda_m|\binom Nm(q-1)^m/2T$. Inserting
Eq.~\eqref{eq:valid-bound} and using
$\binom Nm\,m(m-1)/N(N-1)=\binom{N-2}{m-2}$,
\begin{equation*}
  \sum_{m=3}^{N}\binom{N-2}{m-2}(q-1)^m=(q-1)^2\big(q^{N-2}-1\big)\,,
\end{equation*}
which gives Eq.~\eqref{eq:bias-bound}. Each term of the sum reaches its
bound only with equality at that order, so the leading bias reaches
Eq.~\eqref{eq:bias-bound} only for $\Omega^{*}$.

\begin{proof}[Proof of Proposition~\ref{prop:bound}(b)]
Let $K$ be the set of subset sizes $k\geq1$ with $c_k\neq0$. By labeling
symmetry, the measure requires $\sum_{k\in K}\binom Nk$ entropies. By
Eq.~\eqref{eq:lam_general}, $\lambda_N=-c_N$, so that $N\in K$, and
\begin{equation*}
  \lambda_1=-\sum_{k\in K}c_k\binom{N-1}{k-1}=0\,,\qquad
  \lambda_2=-\sum_{k\in K}c_k\binom{N-2}{k-2}=0\,.
\end{equation*}
The set $K$ cannot be $\{N\}$, since then $\lambda_1=-c_N=\lambda_N$.
Suppose that $K=\{k,N\}$ with $1\leq k\leq N-1$. Subtracting the two
conditions, and using
$\binom{N-1}{k-1}-\binom{N-2}{k-2}=\binom{N-2}{k-1}$, gives
$c_k\binom{N-2}{k-1}=0$, so that $c_k=0$, which contradicts $k\in K$.
The set $K$ therefore contains $N$ and at least two other sizes. Since
$\binom Nk\geq N$ for $1\leq k\leq N-1$, the measure requires at least
$N+N+1=2N+1$ entropies. For $N\geq4$, equality holds only for
$K=\{1,N-1,N\}$, since $\binom Nk>N$ for $2\leq k\leq N-2$; for $N=3$,
these are the only sizes. With $K=\{1,N-1,N\}$ and $c_N=1$, the two
conditions,
\begin{equation*}
  c_1+(N-1)\,c_{N-1}+c_N=0\,,\qquad
  (N-2)\,c_{N-1}+c_N=0\,,
\end{equation*}
give $c_{N-1}=-1/(N-2)$ and $c_1=1/(N-2)$, the coefficients of the
O-information divided by $N-2$ (Table~\ref{tab:measures}).
\end{proof}

\subsubsection{Bias of the O-information relative to the least biased measure}
The O-information has $\lambda_m=2-m$, and $\lambda_N=-(N-2)$. Divided
by $N-2$, so that $\lambda_N=-1$, its leading bias is
$\displaystyle-\sum_{m\geq3}(m-2)\binom Nm(q-1)^m/[2T(N-2)]$. Summing with
$\displaystyle\sum_m\binom Nm x^m=(1+x)^N$ and $\displaystyle\sum_m m\binom Nm x^m=Nx(1+x)^{N-1}$
at $x=q-1$, and dividing by Eq.~\eqref{eq:bias-bound}, the ratio of the
two biases is
\begin{equation}
  \frac{N(q-1)\,q^{N-1}-2q^{N}+N(q-1)+2}{(N-2)\,(q-1)^2\,(q^{N-2}-1)}
  \;<\;\frac{q}{q-1}\,.
  \label{eq:omega-ratio}
\end{equation}
The inequality is equivalent to
$\displaystyle 2q^{N-1}-N(q^2-1)+2q(q-1)-2>0$. 
The left-hand side equals $(q-1)^2>0$ for $N=3$, and increases with $N$, by $\displaystyle (q-1)(2q^{N-1}-q-1)>0$ at each step. 
The ratio equals one for $N=3$ and $N=4$, where the O-information and $\Omega^{*}$ coincide, 
and tends to $q/(q-1)$ as $N$ grows.

\subsection*{Use of large language models}
We used Claude (Anthropic) to assist with editing the manuscript, with numerical checks of the derivations, and with preparing the code. 
All content was verified by the authors, who take full responsibility for it.
 
\subsection*{Data availability}
No external data were used. All results can be reproduced with the code
described below.
 
\subsection*{Code availability}

The code that reproduces all figures and tables of the main text and the
Supplementary Information is available at
\url{https://github.com/GuEMM/OrderWeights}.
It includes a Python package for computing order weights and exact
sampling biases, and a Jupyter notebook that generates every
numerical result.

\section*{Acknowledgements}

G.M. acknowledges the financial support provided by the 
``Programa Nacional de Becas de Postgrados en el Exterior 
“Don Carlos Antonio López” (BECAL)'' of the Ministry of Economy and Finance of Paraguay, which funded his doctoral studies in the Physics and Mathematics Program at the University of Granada. 
G.M. gratefully acknowledges the hospitality and support of the Centre for Complexity Science and the Department of Mathematics at Imperial College London during his visiting research stay. 
G.M. also thanks Hardik Rajpal and Fernando E. Rosas from the Centre for Complexity Science at Imperial College London, and Miguel Ángel Muñoz from the University of Granada.
J.J.T. acknowledges support by Grant No. PID2023-149174NB-I00 financed by the Spanish Ministry and Agencia Estatal de Investigación MICIU/AEI/10.13039/501100011033 and ERDF funds (European Union).

\bmhead{Author contributions}
G.M.: Conceptualization, Methodology, Formal analysis, Investigation, Software, Validation, Visualization, Writing -- original draft, Writing -- review \& editing.
A.R., M.N., A.L.: 
Conceptualization (supporting), Investigation (supporting), Validation, Writing -- review \& editing.
P.A.M.M.: Conceptualization (supporting), Methodology (supporting), Validation, Writing -- review \& editing. 
H.J.J., J.J.T.: Supervision, Funding acquisition, Conceptualization
(supporting), Writing -- review \& editing.
All authors discussed the results and approved the final version.
 
\bmhead{Competing interests}
The authors declare no competing interests.
 
\bibliography{sn-bibliography}

\providecommand{\noopsort}[1]{}\providecommand{\singleletter}[1]{#1}%

\begin{thebibliography}{78}
\ifx \bisbn   \undefined \def \bisbn  #1{ISBN #1}\fi
\ifx \binits  \undefined \def \binits#1{#1}\fi
\ifx \bauthor  \undefined \def \bauthor#1{#1}\fi
\ifx \batitle  \undefined \def \batitle#1{#1}\fi
\ifx \bjtitle  \undefined \def \bjtitle#1{#1}\fi
\ifx \bvolume  \undefined \def \bvolume#1{\textbf{#1}}\fi
\ifx \byear  \undefined \def \byear#1{#1}\fi
\ifx \bissue  \undefined \def \bissue#1{#1}\fi
\ifx \bfpage  \undefined \def \bfpage#1{#1}\fi
\ifx \blpage  \undefined \def \blpage #1{#1}\fi
\ifx \burl  \undefined \def \burl#1{\textsf{#1}}\fi
\ifx \doiurl  \undefined \def \doiurl#1{\url{https://doi.org/#1}}\fi
\ifx \betal  \undefined \def \betal{\textit{et al.}}\fi
\ifx \binstitute  \undefined \def \binstitute#1{#1}\fi
\ifx \binstitutionaled  \undefined \def \binstitutionaled#1{#1}\fi
\ifx \bctitle  \undefined \def \bctitle#1{#1}\fi
\ifx \beditor  \undefined \def \beditor#1{#1}\fi
\ifx \bpublisher  \undefined \def \bpublisher#1{#1}\fi
\ifx \bbtitle  \undefined \def \bbtitle#1{#1}\fi
\ifx \bedition  \undefined \def \bedition#1{#1}\fi
\ifx \bseriesno  \undefined \def \bseriesno#1{#1}\fi
\ifx \blocation  \undefined \def \blocation#1{#1}\fi
\ifx \bsertitle  \undefined \def \bsertitle#1{#1}\fi
\ifx \bsnm \undefined \def \bsnm#1{#1}\fi
\ifx \bsuffix \undefined \def \bsuffix#1{#1}\fi
\ifx \bparticle \undefined \def \bparticle#1{#1}\fi
\ifx \barticle \undefined \def \barticle#1{#1}\fi
\bibcommenthead
\ifx \bconfdate \undefined \def \bconfdate #1{#1}\fi
\ifx \botherref \undefined \def \botherref #1{#1}\fi
\ifx \url \undefined \def \url#1{\textsf{#1}}\fi
\ifx \bchapter \undefined \def \bchapter#1{#1}\fi
\ifx \bbook \undefined \def \bbook#1{#1}\fi
\ifx \bcomment \undefined \def \bcomment#1{#1}\fi
\ifx \oauthor \undefined \def \oauthor#1{#1}\fi
\ifx \citeauthoryear \undefined \def \citeauthoryear#1{#1}\fi
\ifx \endbibitem  \undefined \def \endbibitem {}\fi
\ifx \bconflocation  \undefined \def \bconflocation#1{#1}\fi
\ifx \arxivurl  \undefined \def \arxivurl#1{\textsf{#1}}\fi
\csname PreBibitemsHook\endcsname

\bibitem[\protect\citeauthoryear{Battiston et~al.}{2026}]{battiston2026collective}
\begin{barticle}
\bauthor{\bsnm{Battiston}, \binits{F.}},
\bauthor{\bsnm{Bick}, \binits{C.}},
\bauthor{\bsnm{Lucas}, \binits{M.}},
\bauthor{\bsnm{Mill{\'a}n}, \binits{A.P.}},
\bauthor{\bsnm{Skardal}, \binits{P.S.}},
\bauthor{\bsnm{Zhang}, \binits{Y.}}:
\batitle{Collective dynamics on higher-order networks}.
\bjtitle{Nature Reviews Physics}
\bvolume{8}(\bissue{3}),
\bfpage{146}--\blpage{159}
(\byear{2026})
\end{barticle}
\endbibitem

\bibitem[\protect\citeauthoryear{Rosas et~al.}{2022}]{Rosas2022}
\begin{barticle}
\bauthor{\bsnm{Rosas}, \binits{F.E.}},
\bauthor{\bsnm{Mediano}, \binits{P.A.M.}},
\bauthor{\bsnm{Luppi}, \binits{A.I.}},
\bauthor{\bsnm{Varley}, \binits{T.F.}},
\bauthor{\bsnm{Lizier}, \binits{J.T.}},
\bauthor{\bsnm{Stramaglia}, \binits{S.}},
\bauthor{\bsnm{Jensen}, \binits{H.J.}},
\bauthor{\bsnm{Marinazzo}, \binits{D.}}:
\batitle{Disentangling high-order mechanisms and high-order behaviours in complex systems}.
\bjtitle{Nature Physics}
\bvolume{18},
\bfpage{476}--\blpage{477}
(\byear{2022})
\doiurl{10.1038/s41567-022-01548-5}
\end{barticle}
\endbibitem

\bibitem[\protect\citeauthoryear{Neri et~al.}{2025}]{neri2025taxonomy}
\begin{barticle}
\bauthor{\bsnm{Neri}, \binits{M.}},
\bauthor{\bsnm{Brovelli}, \binits{A.}},
\bauthor{\bsnm{Castro}, \binits{S.}},
\bauthor{\bsnm{Fraisopi}, \binits{F.}},
\bauthor{\bsnm{Gatica}, \binits{M.}},
\bauthor{\bsnm{Herzog}, \binits{R.}},
\bauthor{\bsnm{Mediano}, \binits{P.A.}},
\bauthor{\bsnm{Mindlin}, \binits{I.}},
\bauthor{\bsnm{Petri}, \binits{G.}},
\bauthor{\bsnm{Bor}, \binits{D.}}, \betal:
\batitle{A taxonomy of neuroscientific strategies based on interaction orders}.
\bjtitle{European Journal of Neuroscience}
\bvolume{61}(\bissue{3}),
\bfpage{16676}
(\byear{2025})
\end{barticle}
\endbibitem

\bibitem[\protect\citeauthoryear{Santoro et~al.}{2026}]{santoro2026charting}
\begin{botherref}
\oauthor{\bsnm{Santoro}, \binits{A.}},
\oauthor{\bsnm{Neri}, \binits{M.}},
\oauthor{\bsnm{Poetto}, \binits{S.}},
\oauthor{\bsnm{Orsenigo}, \binits{D.}},
\oauthor{\bsnm{Diano}, \binits{M.}},
\oauthor{\bsnm{Gatica}, \binits{M.}},
\oauthor{\bsnm{Petri}, \binits{G.}}:
Charting higher-order models of brain function beyond pairwise interactions.
Nat. Commun.
\textbf{17}(1)
(2026)
\end{botherref}
\endbibitem

\bibitem[\protect\citeauthoryear{Combrisson et~al.}{2025}]{combrisson2025}
\begin{barticle}
\bauthor{\bsnm{Combrisson}, \binits{E.}},
\bauthor{\bsnm{Basanisi}, \binits{R.}},
\bauthor{\bsnm{Neri}, \binits{M.}},
\bauthor{\bsnm{Auzias}, \binits{G.}},
\bauthor{\bsnm{Petri}, \binits{G.}},
\bauthor{\bsnm{Marinazzo}, \binits{D.}},
\bauthor{\bsnm{Panzeri}, \binits{S.}},
\bauthor{\bsnm{Brovelli}, \binits{A.}}:
\batitle{Higher-order and distributed synergistic functional interactions encode information gain in goal-directed learning}.
\bjtitle{Nature Communications}
\bvolume{16}(\bissue{1}),
\bfpage{7179}
(\byear{2025})
\doiurl{10.1038/s41467-025-62507-1}
\end{barticle}
\endbibitem

\bibitem[\protect\citeauthoryear{Neri et~al.}{2026}]{neri2026role}
\begin{barticle}
\bauthor{\bsnm{Neri}, \binits{M.}},
\bauthor{\bsnm{Runfola}, \binits{C.}},
\bauthor{\bsnm{Guilleminot}, \binits{P.}},
\bauthor{\bsnm{Te~Rietmolen}, \binits{N.}},
\bauthor{\bsnm{Sorrentino}, \binits{P.}},
\bauthor{\bsnm{Schon}, \binits{D.}},
\bauthor{\bsnm{Morillon}, \binits{B.}},
\bauthor{\bsnm{Rabuffo}, \binits{G.}}:
\batitle{The role of high-amplitude bursts of high-gamma activity in naturalistic speech and music listening}.
\bjtitle{Imaging Neuroscience}
\bvolume{4},
\bfpage{1348}
(\byear{2026})
\doiurl{10.1162/IMAG.a.1348}
\end{barticle}
\endbibitem

\bibitem[\protect\citeauthoryear{Menesse and Torres}{2024}]{Menesse2024b}
\begin{barticle}
\bauthor{\bsnm{Menesse}, \binits{G.}},
\bauthor{\bsnm{Torres}, \binits{J.J.}}:
\batitle{Information dynamics of in silico {EEG} brain waves: Insights into oscillations and functions}.
\bjtitle{PLoS Comput. Biol.}
\bvolume{20}(\bissue{9}),
\bfpage{1012369}
(\byear{2024})
\end{barticle}
\endbibitem

\bibitem[\protect\citeauthoryear{Shannon}{1948}]{shannon_mathematical_1948}
\begin{barticle}
\bauthor{\bsnm{Shannon}, \binits{C.E.}}:
\batitle{A mathematical theory of communication}.
\bjtitle{Bell System Technical Journal}
\bvolume{27}(\bissue{3}),
\bfpage{379}--\blpage{423}
(\byear{1948})
\doiurl{10.1002/j.1538-7305.1948.tb01338.x} .
Accessed 2025-11-20
\end{barticle}
\endbibitem

\bibitem[\protect\citeauthoryear{Rosas et~al.}{2019}]{Rosas2019}
\begin{barticle}
\bauthor{\bsnm{Rosas}, \binits{F.E.}},
\bauthor{\bsnm{Mediano}, \binits{P.A.M.}},
\bauthor{\bsnm{Gastpar}, \binits{M.}},
\bauthor{\bsnm{Jensen}, \binits{H.J.}}:
\batitle{Quantifying high-order interdependencies via multivariate extensions of the mutual information}.
\bjtitle{Physical Review E}
\bvolume{100},
\bfpage{032305}
(\byear{2019})
\doiurl{10.1103/PhysRevE.100.032305}
\end{barticle}
\endbibitem

\bibitem[\protect\citeauthoryear{Williams and Beer}{2010}]{Williams2010}
\begin{botherref}
\oauthor{\bsnm{Williams}, \binits{P.L.}},
\oauthor{\bsnm{Beer}, \binits{R.D.}}:
Nonnegative decomposition of multivariate information.
arXiv preprint arXiv:1004.2515
(2010)
\end{botherref}
\endbibitem

\bibitem[\protect\citeauthoryear{Liardi et~al.}{2026}]{liardi2026}
\begin{botherref}
\oauthor{\bsnm{Liardi}, \binits{A.}},
\oauthor{\bsnm{Blackburne}, \binits{G.}},
\oauthor{\bsnm{Rajpal}, \binits{H.}},
\oauthor{\bsnm{Rosas}, \binits{F.E.}},
\oauthor{\bsnm{Mediano}, \binits{P.A.M.}}:
A scalable estimator of higher-order information in complex dynamical systems.
Cell Reports Physical Science,
103550
(2026)
\doiurl{10.1016/j.xcrp.2026.103550}
\end{botherref}
\endbibitem

\bibitem[\protect\citeauthoryear{Menesse et~al.}{2024}]{Menesse2024}
\begin{barticle}
\bauthor{\bsnm{Menesse}, \binits{G.}},
\bauthor{\bsnm{Houben}, \binits{A.M.}},
\bauthor{\bsnm{Soriano}, \binits{J.}},
\bauthor{\bsnm{Torres}, \binits{J.J.}}:
\batitle{Integrated information decomposition unveils major structural traits of in silico and in vitro neuronal networks}.
\bjtitle{Chaos}
\bvolume{34}(\bissue{5}),
\bfpage{053139}
(\byear{2024})
\end{barticle}
\endbibitem

\bibitem[\protect\citeauthoryear{Rosas et~al.}{2025}]{Rosas2025}
\begin{barticle}
\bauthor{\bsnm{Rosas}, \binits{F.E.}},
\bauthor{\bsnm{Gutknecht}, \binits{A.J.}},
\bauthor{\bsnm{Mediano}, \binits{P.A.M.}},
\bauthor{\bsnm{Gastpar}, \binits{M.}}:
\batitle{Characterising high-order interdependence via entropic conjugation}.
\bjtitle{Communications Physics}
\bvolume{8},
\bfpage{347}
(\byear{2025})
\doiurl{10.1038/s42005-025-02250-7}
\end{barticle}
\endbibitem

\bibitem[\protect\citeauthoryear{Lizier}{2012}]{Lizier2012}
\begin{bbook}
\bauthor{\bsnm{Lizier}, \binits{J.T.}}:
\bbtitle{The Local Information Dynamics of Distributed Computation in Complex Systems},
\bedition{2013} edn.
\bsertitle{Springer Theses}.
\bpublisher{Springer},
\blocation{Berlin, Germany}
(\byear{2012})
\end{bbook}
\endbibitem

\bibitem[\protect\citeauthoryear{Luppi et~al.}{2022}]{Luppi2022}
\begin{barticle}
\bauthor{\bsnm{Luppi}, \binits{A.I.}},
\bauthor{\bsnm{Mediano}, \binits{P.A.M.}},
\bauthor{\bsnm{Rosas}, \binits{F.E.}},
\bauthor{\bsnm{Holland}, \binits{N.}},
\bauthor{\bsnm{Fryer}, \binits{T.D.}},
\bauthor{\bsnm{O'Brien}, \binits{J.T.}},
\bauthor{\bsnm{Rowe}, \binits{J.B.}},
\bauthor{\bsnm{Menon}, \binits{D.K.}},
\bauthor{\bsnm{Bor}, \binits{D.}},
\bauthor{\bsnm{Stamatakis}, \binits{E.A.}}:
\batitle{A synergistic core for human brain evolution and cognition}.
\bjtitle{Nat. Neurosci.}
\bvolume{25}(\bissue{6}),
\bfpage{771}--\blpage{782}
(\byear{2022})
\end{barticle}
\endbibitem

\bibitem[\protect\citeauthoryear{Luppi et~al.}{2024}]{luppi2024}
\begin{barticle}
\bauthor{\bsnm{Luppi}, \binits{A.I.}},
\bauthor{\bsnm{Rosas}, \binits{F.E.}},
\bauthor{\bsnm{Mediano}, \binits{P.A.M.}},
\bauthor{\bsnm{Menon}, \binits{D.K.}},
\bauthor{\bsnm{Stamatakis}, \binits{E.A.}}:
\batitle{Information decomposition and the informational architecture of the brain}.
\bjtitle{Trends Cogn. Sci.}
\bvolume{28}(\bissue{4}),
\bfpage{352}--\blpage{368}
(\byear{2024})
\end{barticle}
\endbibitem

\bibitem[\protect\citeauthoryear{Rajpal and Guerrero}{2023}]{rajpal2023synergistic}
\begin{botherref}
\oauthor{\bsnm{Rajpal}, \binits{H.}},
\oauthor{\bsnm{Guerrero}, \binits{O.A.}}:
Synergistic small worlds that drive technological sophistication.
arXiv preprint arXiv:2301.04579
(2023)
\end{botherref}
\endbibitem

\bibitem[\protect\citeauthoryear{James and Crutchfield}{2017}]{James2017}
\begin{barticle}
\bauthor{\bsnm{James}, \binits{R.}},
\bauthor{\bsnm{Crutchfield}, \binits{J.}}:
\batitle{Multivariate dependence beyond shannon information}.
\bjtitle{Entropy}
\bvolume{19},
\bfpage{531}
(\byear{2017})
\doiurl{10.3390/e19100531}
\end{barticle}
\endbibitem

\bibitem[\protect\citeauthoryear{Bell}{2003}]{Bell2003Coinfo}
\begin{bchapter}
\bauthor{\bsnm{Bell}, \binits{A.J.}}:
\bctitle{The co-information lattice}.
In: \bbtitle{Proceedings of the Fifth International Workshop on Independent Component Analysis and Blind Signal Separation (ICA 2003)},
pp. \bfpage{921}--\blpage{926}
(\byear{2003})
\end{bchapter}
\endbibitem

\bibitem[\protect\citeauthoryear{Varley}{2025}]{VARLEY2025}
\begin{barticle}
\bauthor{\bsnm{Varley}, \binits{T.F.}}:
\batitle{Information theory for complex systems scientists: What, why, and how}.
\bjtitle{Physics Reports}
\bvolume{1148},
\bfpage{1}--\blpage{55}
(\byear{2025})
\doiurl{10.1016/j.physrep.2025.09.007}
\end{barticle}
\endbibitem

\bibitem[\protect\citeauthoryear{Gehlen et~al.}{2024}]{Gehlen2024}
\begin{botherref}
\oauthor{\bsnm{Gehlen}, \binits{J.}},
\oauthor{\bsnm{Li}, \binits{J.}},
\oauthor{\bsnm{Hourican}, \binits{C.}},
\oauthor{\bsnm{Tassi}, \binits{S.}},
\oauthor{\bsnm{Mishra}, \binits{P.P.}},
\oauthor{\bsnm{Lehtimäki}, \binits{T.}},
\oauthor{\bsnm{Kähönen}, \binits{M.}},
\oauthor{\bsnm{Raitakari}, \binits{O.}},
\oauthor{\bsnm{Bosch}, \binits{J.A.}},
\oauthor{\bsnm{Quax}, \binits{R.}}:
Bias in o-information estimation.
Entropy
\textbf{26}(10)
(2024)
\doiurl{10.3390/e26100837}
\end{botherref}
\endbibitem

\bibitem[\protect\citeauthoryear{Han}{1978}]{Han1978}
\begin{barticle}
\bauthor{\bsnm{Han}, \binits{T.S.}}:
\batitle{Nonnegative entropy measures of multivariate symmetric correlations}.
\bjtitle{Inf. Contr.}
\bvolume{36}(\bissue{2}),
\bfpage{133}--\blpage{156}
(\byear{1978})
\doiurl{10.1016/S0019-9958(78)90275-9}
\end{barticle}
\endbibitem

\bibitem[\protect\citeauthoryear{Watanabe}{1960}]{Watanabe1960}
\begin{barticle}
\bauthor{\bsnm{Watanabe}, \binits{S.}}:
\batitle{Information theoretical analysis of multivariate correlation}.
\bjtitle{IBM Journal of Research and Development}
\bvolume{4},
\bfpage{66}--\blpage{82}
(\byear{1960})
\doiurl{10.1147/rd.41.0066}
\end{barticle}
\endbibitem

\bibitem[\protect\citeauthoryear{Han}{1975}]{Han1975}
\begin{barticle}
\bauthor{\bsnm{Han}, \binits{T.S.}}:
\batitle{Linear dependence structure of the entropy space}.
\bjtitle{Information and Control}
\bvolume{29},
\bfpage{337}--\blpage{368}
(\byear{1975})
\doiurl{10.1016/S0019-9958(75)80004-0}
\end{barticle}
\endbibitem

\bibitem[\protect\citeauthoryear{James et~al.}{2011}]{James2011}
\begin{barticle}
\bauthor{\bsnm{James}, \binits{R.G.}},
\bauthor{\bsnm{Ellison}, \binits{C.J.}},
\bauthor{\bsnm{Crutchfield}, \binits{J.P.}}:
\batitle{Anatomy of a bit: Information in a time series observation}.
\bjtitle{Chaos: An Interdisciplinary Journal of Nonlinear Science}
\bvolume{21}(\bissue{3}),
\bfpage{037109}
(\byear{2011})
\doiurl{10.1063/1.3637494}
\end{barticle}
\endbibitem

\bibitem[\protect\citeauthoryear{Ting}{1962}]{Ting1962}
\begin{barticle}
\bauthor{\bsnm{Ting}, \binits{H.K.}}:
\batitle{On the amount of information}.
\bjtitle{Theory Probab. Appl.}
\bvolume{7}(\bissue{4}),
\bfpage{439}--\blpage{447}
(\byear{1962})
\end{barticle}
\endbibitem

\bibitem[\protect\citeauthoryear{Yeung}{1991}]{Yeung1991}
\begin{barticle}
\bauthor{\bsnm{Yeung}, \binits{R.W.}}:
\batitle{A new outlook on shannon's information measures}.
\bjtitle{IEEE Trans. Inf. Theory}
\bvolume{37}(\bissue{3}),
\bfpage{466}--\blpage{474}
(\byear{1991})
\end{barticle}
\endbibitem

\bibitem[\protect\citeauthoryear{McGill}{1954}]{McGill1954}
\begin{barticle}
\bauthor{\bsnm{McGill}, \binits{W.}}:
\batitle{Multivariate information transmission}.
\bjtitle{Psychometrika}
\bvolume{19}(\bissue{2}),
\bfpage{97}--\blpage{116}
(\byear{1954})
\end{barticle}
\endbibitem

\bibitem[\protect\citeauthoryear{Jansma et~al.}{2025}]{Jansma2025}
\begin{barticle}
\bauthor{\bsnm{Jansma}, \binits{A.}},
\bauthor{\bsnm{Mediano}, \binits{P.A.M.}},
\bauthor{\bsnm{Rosas}, \binits{F.E.}}:
\batitle{Fast m\"obius transform: An algebraic approach to information decomposition}.
\bjtitle{Phys. Rev. Res.}
\bvolume{7},
\bfpage{033049}
(\byear{2025})
\doiurl{10.1103/32sq-z2jf}
\end{barticle}
\endbibitem

\bibitem[\protect\citeauthoryear{O'Donnell}{2014}]{ODonnell2014}
\begin{bbook}
\bauthor{\bsnm{O'Donnell}, \binits{R.}}:
\bbtitle{Analysis of Boolean Functions}.
\bpublisher{Cambridge University Press},
\blocation{Cambridge, England}
(\byear{2014})
\end{bbook}
\endbibitem

\bibitem[\protect\citeauthoryear{Schneidman et~al.}{2006}]{Schneidman2006}
\begin{barticle}
\bauthor{\bsnm{Schneidman}, \binits{E.}},
\bauthor{\bsnm{Berry}, \binits{M.J.} \bsuffix{2nd}},
\bauthor{\bsnm{Segev}, \binits{R.}},
\bauthor{\bsnm{Bialek}, \binits{W.}}:
\batitle{Weak pairwise correlations imply strongly correlated network states in a neural population}.
\bjtitle{Nature}
\bvolume{440}(\bissue{7087}),
\bfpage{1007}--\blpage{1012}
(\byear{2006})
\end{barticle}
\endbibitem

\bibitem[\protect\citeauthoryear{Harary}{1953}]{Harary1953}
\begin{barticle}
\bauthor{\bsnm{Harary}, \binits{F.}}:
\batitle{On the notion of balance of a signed graph}.
\bjtitle{Michigan Math. J.}
\bvolume{2}(\bissue{2}),
\bfpage{143}--\blpage{146}
(\byear{1953})
\doiurl{10.1307/mmj/1028989917}
\end{barticle}
\endbibitem

\bibitem[\protect\citeauthoryear{Matsuda}{2000}]{Matsuda2000}
\begin{barticle}
\bauthor{\bsnm{Matsuda}, \binits{H.}}:
\batitle{Physical nature of higher-order mutual information: intrinsic correlations and frustration}.
\bjtitle{Phys. Rev. E Stat. Phys. Plasmas Fluids Relat. Interdiscip. Topics}
\bvolume{62}(\bissue{3 Pt A}),
\bfpage{3096}--\blpage{3102}
(\byear{2000})
\end{barticle}
\endbibitem

\bibitem[\protect\citeauthoryear{Caprioglio et~al.}{2026}]{Caprioglio2026}
\begin{barticle}
\bauthor{\bsnm{Caprioglio}, \binits{E.}},
\bauthor{\bsnm{Mediano}, \binits{P.A.M.}},
\bauthor{\bsnm{Berthouze}, \binits{L.}}:
\batitle{Synergistic motifs in gaussian systems}.
\bjtitle{Phys. Rev. Lett.}
\bvolume{136}(\bissue{12}),
\bfpage{127401}
(\byear{2026})
\end{barticle}
\endbibitem

\bibitem[\protect\citeauthoryear{Georges and Yedidia}{1991}]{Georges1991}
\begin{barticle}
\bauthor{\bsnm{Georges}, \binits{A.}},
\bauthor{\bsnm{Yedidia}, \binits{J.S.}}:
\batitle{How to expand around mean-field theory using high-temperature expansions}.
\bjtitle{J. Phys. A Math. Gen.}
\bvolume{24}(\bissue{9}),
\bfpage{2173}--\blpage{2192}
(\byear{1991})
\end{barticle}
\endbibitem

\bibitem[\protect\citeauthoryear{Sessak and Monasson}{2009}]{Sessak2009}
\begin{barticle}
\bauthor{\bsnm{Sessak}, \binits{V.}},
\bauthor{\bsnm{Monasson}, \binits{R.}}:
\batitle{Small-correlation expansions for the inverse ising problem}.
\bjtitle{J. Phys. A Math. Theor.}
\bvolume{42}(\bissue{5}),
\bfpage{055001}
(\byear{2009})
\end{barticle}
\endbibitem

\bibitem[\protect\citeauthoryear{Robiglio et~al.}{2025}]{Robiglio2025}
\begin{barticle}
\bauthor{\bsnm{Robiglio}, \binits{T.}},
\bauthor{\bsnm{Neri}, \binits{M.}},
\bauthor{\bsnm{Coppes}, \binits{D.}},
\bauthor{\bsnm{Agostinelli}, \binits{C.}},
\bauthor{\bsnm{Battiston}, \binits{F.}},
\bauthor{\bsnm{Lucas}, \binits{M.}},
\bauthor{\bsnm{Petri}, \binits{G.}}:
\batitle{Synergistic signatures of group mechanisms in higher-order systems}.
\bjtitle{Phys. Rev. Lett.}
\bvolume{134},
\bfpage{137401}
(\byear{2025})
\doiurl{10.1103/PhysRevLett.134.137401}
\end{barticle}
\endbibitem

\bibitem[\protect\citeauthoryear{Ince et~al.}{2017}]{Ince2017}
\begin{barticle}
\bauthor{\bsnm{Ince}, \binits{R.A.A.}},
\bauthor{\bsnm{Giordano}, \binits{B.L.}},
\bauthor{\bsnm{Kayser}, \binits{C.}},
\bauthor{\bsnm{Rousselet}, \binits{G.A.}},
\bauthor{\bsnm{Gross}, \binits{J.}},
\bauthor{\bsnm{Schyns}, \binits{P.G.}}:
\batitle{A statistical framework for neuroimaging data analysis based on mutual information estimated via a gaussian copula}.
\bjtitle{Hum. Brain Mapp.}
\bvolume{38}(\bissue{3}),
\bfpage{1541}--\blpage{1573}
(\byear{2017})
\end{barticle}
\endbibitem

\bibitem[\protect\citeauthoryear{Cliff et~al.}{2023}]{Cliff2023}
\begin{barticle}
\bauthor{\bsnm{Cliff}, \binits{O.M.}},
\bauthor{\bsnm{Bryant}, \binits{A.G.}},
\bauthor{\bsnm{Lizier}, \binits{J.T.}},
\bauthor{\bsnm{Tsuchiya}, \binits{N.}},
\bauthor{\bsnm{Fulcher}, \binits{B.D.}}:
\batitle{Unifying pairwise interactions in complex dynamics}.
\bjtitle{Nat. Comput. Sci.}
\bvolume{3}(\bissue{10}),
\bfpage{883}--\blpage{893}
(\byear{2023})
\end{barticle}
\endbibitem

\bibitem[\protect\citeauthoryear{Dahmen et~al.}{2019}]{Dahmen2019}
\begin{barticle}
\bauthor{\bsnm{Dahmen}, \binits{D.}},
\bauthor{\bsnm{Gr{\"u}n}, \binits{S.}},
\bauthor{\bsnm{Diesmann}, \binits{M.}},
\bauthor{\bsnm{Helias}, \binits{M.}}:
\batitle{Second type of criticality in the brain uncovers rich multiple-neuron dynamics}.
\bjtitle{Proc. Natl. Acad. Sci. U. S. A.}
\bvolume{116}(\bissue{26}),
\bfpage{13051}--\blpage{13060}
(\byear{2019})
\end{barticle}
\endbibitem

\bibitem[\protect\citeauthoryear{Barrett}{2015}]{Barrett2015}
\begin{barticle}
\bauthor{\bsnm{Barrett}, \binits{A.B.}}:
\batitle{Exploration of synergistic and redundant information sharing in static and dynamical gaussian systems}.
\bjtitle{Phys. Rev. E Stat. Nonlin. Soft Matter Phys.}
\bvolume{91}(\bissue{5}),
\bfpage{052802}
(\byear{2015})
\end{barticle}
\endbibitem

\bibitem[\protect\citeauthoryear{Barnett et~al.}{2009}]{Barnett2009}
\begin{barticle}
\bauthor{\bsnm{Barnett}, \binits{L.}},
\bauthor{\bsnm{Buckley}, \binits{C.L.}},
\bauthor{\bsnm{Bullock}, \binits{S.}}:
\batitle{Neural complexity and structural connectivity}.
\bjtitle{Phys. Rev. E Stat. Nonlin. Soft Matter Phys.}
\bvolume{79}(\bissue{5 Pt 1}),
\bfpage{051914}
(\byear{2009})
\end{barticle}
\endbibitem

\bibitem[\protect\citeauthoryear{Miller}{1955}]{Miller1955}
\begin{bchapter}
\bauthor{\bsnm{Miller}, \binits{G.A.}}:
\bctitle{Note on the bias of information estimates}.
In: \beditor{\bsnm{Quastler}, \binits{H.}} (ed.)
\bbtitle{Information Theory in Psychology: Problems and Methods},
pp. \bfpage{95}--\blpage{100}.
\bpublisher{Free Press},
\blocation{Glencoe, IL}
(\byear{1955})
\end{bchapter}
\endbibitem

\bibitem[\protect\citeauthoryear{Paninski}{2003}]{Paninski2003}
\begin{barticle}
\bauthor{\bsnm{Paninski}, \binits{L.}}:
\batitle{Estimation of entropy and mutual information}.
\bjtitle{Neural Comput.}
\bvolume{15}(\bissue{6}),
\bfpage{1191}--\blpage{1253}
(\byear{2003})
\end{barticle}
\endbibitem

\bibitem[\protect\citeauthoryear{Buzs{\'a}ki and Mizuseki}{2014}]{Buzsaki2014}
\begin{barticle}
\bauthor{\bsnm{Buzs{\'a}ki}, \binits{G.}},
\bauthor{\bsnm{Mizuseki}, \binits{K.}}:
\batitle{The log-dynamic brain: how skewed distributions affect network operations}.
\bjtitle{Nat. Rev. Neurosci.}
\bvolume{15}(\bissue{4}),
\bfpage{264}--\blpage{278}
(\byear{2014})
\end{barticle}
\endbibitem

\bibitem[\protect\citeauthoryear{Theiler et~al.}{1992}]{Theiler1992}
\begin{barticle}
\bauthor{\bsnm{Theiler}, \binits{J.}},
\bauthor{\bsnm{Eubank}, \binits{S.}},
\bauthor{\bsnm{Longtin}, \binits{A.}},
\bauthor{\bsnm{Galdrikian}, \binits{B.}},
\bauthor{\bsnm{Doyne~Farmer}, \binits{J.}}:
\batitle{Testing for nonlinearity in time series: the method of surrogate data}.
\bjtitle{Physica D}
\bvolume{58}(\bissue{1-4}),
\bfpage{77}--\blpage{94}
(\byear{1992})
\end{barticle}
\endbibitem

\bibitem[\protect\citeauthoryear{Brenner et~al.}{2000}]{Brenner_2000}
\begin{barticle}
\bauthor{\bsnm{Brenner}, \binits{N.}},
\bauthor{\bsnm{Strong}, \binits{S.P.}},
\bauthor{\bsnm{Koberle}, \binits{R.}},
\bauthor{\bsnm{Bialek}, \binits{W.}},
\bauthor{\bsnm{Steveninck}, \binits{R.R.d.R.v.}}:
\batitle{Synergy in a neural code}.
\bjtitle{Neural Computation}
\bvolume{12}(\bissue{7}),
\bfpage{1531}--\blpage{1552}
(\byear{2000})
\doiurl{10.1162/089976600300015259}
\end{barticle}
\endbibitem

\bibitem[\protect\citeauthoryear{Brody}{1999}]{Brody1999}
\begin{barticle}
\bauthor{\bsnm{Brody}, \binits{C.D.}}:
\batitle{Correlations without synchrony}.
\bjtitle{Neural Computation}
\bvolume{11}(\bissue{7}),
\bfpage{1537}--\blpage{1551}
(\byear{1999})
\doiurl{10.1162/089976699300016133}
\end{barticle}
\endbibitem

\bibitem[\protect\citeauthoryear{Jaynes}{1957}]{Jaynes1957}
\begin{barticle}
\bauthor{\bsnm{Jaynes}, \binits{E.T.}}:
\batitle{Information theory and statistical mechanics}.
\bjtitle{Phys. Rev.}
\bvolume{106}(\bissue{4}),
\bfpage{620}--\blpage{630}
(\byear{1957})
\end{barticle}
\endbibitem

\bibitem[\protect\citeauthoryear{Varley}{2026}]{Varley2026}
\begin{botherref}
\oauthor{\bsnm{Varley}, \binits{T.F.}}:
The many faces of multivariate information
(2026)
\end{botherref}
\endbibitem

\bibitem[\protect\citeauthoryear{Amari}{2001}]{Amari2001}
\begin{barticle}
\bauthor{\bsnm{Amari}, \binits{S.-I.}}:
\batitle{Information geometry on hierarchy of probability distributions}.
\bjtitle{IEEE Trans. Inf. Theory}
\bvolume{47}(\bissue{5}),
\bfpage{1701}--\blpage{1711}
(\byear{2001})
\end{barticle}
\endbibitem

\bibitem[\protect\citeauthoryear{Nakahara and Amari}{2002}]{Nakahara2002}
\begin{barticle}
\bauthor{\bsnm{Nakahara}, \binits{H.}},
\bauthor{\bsnm{Amari}, \binits{S.-I.}}:
\batitle{Information-geometric measure for neural spikes}.
\bjtitle{Neural Comput.}
\bvolume{14}(\bissue{10}),
\bfpage{2269}--\blpage{2316}
(\byear{2002})
\end{barticle}
\endbibitem

\bibitem[\protect\citeauthoryear{Schneidman et~al.}{2003}]{Schneidman2003}
\begin{barticle}
\bauthor{\bsnm{Schneidman}, \binits{E.}},
\bauthor{\bsnm{Still}, \binits{S.}},
\bauthor{\bsnm{Berry}, \binits{M.J.} \bsuffix{2nd}},
\bauthor{\bsnm{Bialek}, \binits{W.}}:
\batitle{Network information and connected correlations}.
\bjtitle{Phys. Rev. Lett.}
\bvolume{91}(\bissue{23}),
\bfpage{238701}
(\byear{2003})
\end{barticle}
\endbibitem

\bibitem[\protect\citeauthoryear{Gatica et~al.}{2021}]{Gatica2021}
\begin{barticle}
\bauthor{\bsnm{Gatica}, \binits{M.}},
\bauthor{\bsnm{Cofré}, \binits{R.}},
\bauthor{\bsnm{Mediano}, \binits{P.A.M.}},
\bauthor{\bsnm{Rosas}, \binits{F.E.}},
\bauthor{\bsnm{Orio}, \binits{P.}},
\bauthor{\bsnm{Diez}, \binits{I.}},
\bauthor{\bsnm{Swinnen}, \binits{S.P.}},
\bauthor{\bsnm{Cortes}, \binits{J.M.}}:
\batitle{High-order interdependencies in the aging brain}.
\bjtitle{Brain Connectivity}
\bvolume{11}(\bissue{9}),
\bfpage{734}--\blpage{744}
(\byear{2021})
\doiurl{10.1089/brain.2020.0982}
\end{barticle}
\endbibitem

\bibitem[\protect\citeauthoryear{Varley et~al.}{2023}]{Varley2023}
\begin{barticle}
\bauthor{\bsnm{Varley}, \binits{T.F.}},
\bauthor{\bsnm{Pope}, \binits{M.}},
\bauthor{\bsnm{Faskowitz}, \binits{J.}},
\bauthor{\bsnm{Sporns}, \binits{O.}}:
\batitle{Multivariate information theory uncovers synergistic subsystems of the human cerebral cortex}.
\bjtitle{Commun. Biol.}
\bvolume{6}(\bissue{1}),
\bfpage{451}
(\byear{2023})
\end{barticle}
\endbibitem

\bibitem[\protect\citeauthoryear{Panzeri and Treves}{1996}]{Panzeri1996}
\begin{barticle}
\bauthor{\bsnm{Panzeri}, \binits{S.}},
\bauthor{\bsnm{Treves}, \binits{A.}}:
\batitle{Analytical estimates of limited sampling biases in different information measures}.
\bjtitle{Network}
\bvolume{7}(\bissue{1}),
\bfpage{87}--\blpage{107}
(\byear{1996})
\end{barticle}
\endbibitem

\bibitem[\protect\citeauthoryear{Panzeri et~al.}{2007}]{Panzeri2007}
\begin{barticle}
\bauthor{\bsnm{Panzeri}, \binits{S.}},
\bauthor{\bsnm{Senatore}, \binits{R.}},
\bauthor{\bsnm{Montemurro}, \binits{M.A.}},
\bauthor{\bsnm{Petersen}, \binits{R.S.}}:
\batitle{Correcting for the sampling bias problem in spike train information measures}.
\bjtitle{J. Neurophysiol.}
\bvolume{98}(\bissue{3}),
\bfpage{1064}--\blpage{1072}
(\byear{2007})
\end{barticle}
\endbibitem

\bibitem[\protect\citeauthoryear{Steriade et~al.}{1993}]{Steriade1993}
\begin{barticle}
\bauthor{\bsnm{Steriade}, \binits{M.}},
\bauthor{\bsnm{Nu{\~n}ez}, \binits{A.}},
\bauthor{\bsnm{Amzica}, \binits{F.}}:
\batitle{A novel slow ($<1$ hz) oscillation of neocortical neurons in vivo: depolarizing and hyperpolarizing components}.
\bjtitle{J. Neurosci.}
\bvolume{13}(\bissue{8}),
\bfpage{3252}--\blpage{3265}
(\byear{1993})
\end{barticle}
\endbibitem

\bibitem[\protect\citeauthoryear{Beggs and Plenz}{2003}]{Beggs2003}
\begin{barticle}
\bauthor{\bsnm{Beggs}, \binits{J.M.}},
\bauthor{\bsnm{Plenz}, \binits{D.}}:
\batitle{Neuronal avalanches in neocortical circuits}.
\bjtitle{J. Neurosci.}
\bvolume{23}(\bissue{35}),
\bfpage{11167}--\blpage{11177}
(\byear{2003})
\end{barticle}
\endbibitem

\bibitem[\protect\citeauthoryear{Longin and Solnik}{2001}]{Longin2001}
\begin{barticle}
\bauthor{\bsnm{Longin}, \binits{F.}},
\bauthor{\bsnm{Solnik}, \binits{B.}}:
\batitle{Extreme correlation of international equity markets}.
\bjtitle{J. Finance}
\bvolume{56}(\bissue{2}),
\bfpage{649}--\blpage{676}
(\byear{2001})
\end{barticle}
\endbibitem

\bibitem[\protect\citeauthoryear{Ben-Shaul et~al.}{2001}]{BenShaul2001}
\begin{barticle}
\bauthor{\bsnm{Ben-Shaul}, \binits{Y.}},
\bauthor{\bsnm{Bergman}, \binits{H.}},
\bauthor{\bsnm{Ritov}, \binits{Y.}},
\bauthor{\bsnm{Abeles}, \binits{M.}}:
\batitle{Trial to trial variability in either stimulus or action causes apparent correlation and synchrony in neuronal activity}.
\bjtitle{J. Neurosci. Methods}
\bvolume{111}(\bissue{2}),
\bfpage{99}--\blpage{110}
(\byear{2001})
\end{barticle}
\endbibitem

\bibitem[\protect\citeauthoryear{Gr{\"u}n et~al.}{2003}]{Grun2003}
\begin{barticle}
\bauthor{\bsnm{Gr{\"u}n}, \binits{S.}},
\bauthor{\bsnm{Riehle}, \binits{A.}},
\bauthor{\bsnm{Diesmann}, \binits{M.}}:
\batitle{Effect of cross-trial nonstationarity on joint-spike events}.
\bjtitle{Biol. Cybern.}
\bvolume{88},
\bfpage{335}--\blpage{351}
(\byear{2003})
\doiurl{10.1007/s00422-002-0386-2}
\end{barticle}
\endbibitem

\bibitem[\protect\citeauthoryear{Kass and Ventura}{2006}]{KassVentura2006}
\begin{barticle}
\bauthor{\bsnm{Kass}, \binits{R.E.}},
\bauthor{\bsnm{Ventura}, \binits{V.}}:
\batitle{Spike count correlation increases with length of time interval in the presence of trial-to-trial variation}.
\bjtitle{Neural Comput.}
\bvolume{18},
\bfpage{2583}--\blpage{2591}
(\byear{2006})
\end{barticle}
\endbibitem

\bibitem[\protect\citeauthoryear{Ecker et~al.}{2014}]{Ecker2014}
\begin{barticle}
\bauthor{\bsnm{Ecker}, \binits{A.S.}},
\bauthor{\bsnm{Berens}, \binits{P.}},
\bauthor{\bsnm{Cotton}, \binits{R.J.}},
\bauthor{\bsnm{Subramaniyan}, \binits{M.}},
\bauthor{\bsnm{Denfield}, \binits{G.H.}},
\bauthor{\bsnm{Cadwell}, \binits{C.R.}},
\bauthor{\bsnm{Smirnakis}, \binits{S.M.}},
\bauthor{\bsnm{Bethge}, \binits{M.}},
\bauthor{\bsnm{Tolias}, \binits{A.S.}}:
\batitle{State dependence of noise correlations in macaque primary visual cortex}.
\bjtitle{Neuron}
\bvolume{82}(\bissue{1}),
\bfpage{235}--\blpage{248}
(\byear{2014})
\doiurl{10.1016/j.neuron.2014.02.006}
\end{barticle}
\endbibitem

\bibitem[\protect\citeauthoryear{Forbes and Rigobon}{2002}]{Forbes2002}
\begin{barticle}
\bauthor{\bsnm{Forbes}, \binits{K.J.}},
\bauthor{\bsnm{Rigobon}, \binits{R.}}:
\batitle{No contagion, only interdependence: measuring stock market comovements}.
\bjtitle{J. Finance}
\bvolume{57}(\bissue{5}),
\bfpage{2223}--\blpage{2261}
(\byear{2002})
\doiurl{10.1111/0022-1082.00494}
\end{barticle}
\endbibitem

\bibitem[\protect\citeauthoryear{Espinosa-Curilem et~al.}{2026}]{EspinosaCurilem2026}
\begin{botherref}
\oauthor{\bsnm{Espinosa-Curilem}, \binits{C.}},
\oauthor{\bsnm{Uhrig}, \binits{L.}},
\oauthor{\bsnm{Tasserie}, \binits{J.}},
\oauthor{\bsnm{Herzog}, \binits{R.}},
\oauthor{\bsnm{Gatica}, \binits{M.}},
\oauthor{\bsnm{Luppi}, \binits{A.}},
\oauthor{\bsnm{Silva}, \binits{J.F.}},
\oauthor{\bsnm{Jarraya}, \binits{B.}},
\oauthor{\bsnm{Cofr{\'e}}, \binits{R.}}:
High-order brain interactions distinguish wakefulness, anaesthesia, and recovery induced by deep brain stimulation.
bioRxiv preprint
(2026).
\doiurl{10.64898/2026.06.01.728390}
\end{botherref}
\endbibitem

\bibitem[\protect\citeauthoryear{Stramaglia et~al.}{2020}]{Stramaglia2020}
\begin{barticle}
\bauthor{\bsnm{Stramaglia}, \binits{S.}},
\bauthor{\bsnm{Scagliarini}, \binits{T.}},
\bauthor{\bsnm{Daniels}, \binits{B.C.}},
\bauthor{\bsnm{Marinazzo}, \binits{D.}}:
\batitle{Quantifying dynamical high-order interdependencies from the {O}-information: An application to neural spiking dynamics}.
\bjtitle{Front. Physiol.}
\bvolume{11},
\bfpage{595736}
(\byear{2020})
\doiurl{10.3389/fphys.2020.595736}
\end{barticle}
\endbibitem

\bibitem[\protect\citeauthoryear{Tagliazucchi and Laufs}{2014}]{Tagliazucchi2014}
\begin{barticle}
\bauthor{\bsnm{Tagliazucchi}, \binits{E.}},
\bauthor{\bsnm{Laufs}, \binits{H.}}:
\batitle{Decoding wakefulness levels from typical {fMRI} resting-state data reveals reliable drifts between wakefulness and sleep}.
\bjtitle{Neuron}
\bvolume{82}(\bissue{3}),
\bfpage{695}--\blpage{708}
(\byear{2014})
\doiurl{10.1016/j.neuron.2014.03.020}
\end{barticle}
\endbibitem

\bibitem[\protect\citeauthoryear{Vinck et~al.}{2015}]{Vinck2015}
\begin{barticle}
\bauthor{\bsnm{Vinck}, \binits{M.}},
\bauthor{\bsnm{Batista-Brito}, \binits{R.}},
\bauthor{\bsnm{Knoblich}, \binits{U.}},
\bauthor{\bsnm{Cardin}, \binits{J.A.}}:
\batitle{Arousal and locomotion make distinct contributions to cortical activity patterns and visual encoding}.
\bjtitle{Neuron}
\bvolume{86}(\bissue{3}),
\bfpage{740}--\blpage{754}
(\byear{2015})
\end{barticle}
\endbibitem

\bibitem[\protect\citeauthoryear{Musall et~al.}{2019}]{Musall2019}
\begin{barticle}
\bauthor{\bsnm{Musall}, \binits{S.}},
\bauthor{\bsnm{Kaufman}, \binits{M.T.}},
\bauthor{\bsnm{Juavinett}, \binits{A.L.}},
\bauthor{\bsnm{Gluf}, \binits{S.}},
\bauthor{\bsnm{Churchland}, \binits{A.K.}}:
\batitle{Single-trial neural dynamics are dominated by richly varied movements}.
\bjtitle{Nat. Neurosci.}
\bvolume{22}(\bissue{10}),
\bfpage{1677}--\blpage{1686}
(\byear{2019})
\end{barticle}
\endbibitem

\bibitem[\protect\citeauthoryear{Hoeffding}{1948}]{Hoeffding1948}
\begin{barticle}
\bauthor{\bsnm{Hoeffding}, \binits{W.}}:
\batitle{A class of statistics with asymptotically normal distribution}.
\bjtitle{Ann. Math. Stat.}
\bvolume{19}(\bissue{3}),
\bfpage{293}--\blpage{325}
(\byear{1948})
\end{barticle}
\endbibitem

\bibitem[\protect\citeauthoryear{Efron and Stein}{1981}]{Efron1981}
\begin{barticle}
\bauthor{\bsnm{Efron}, \binits{B.}},
\bauthor{\bsnm{Stein}, \binits{C.}}:
\batitle{The jackknife estimate of variance}.
\bjtitle{Ann. Stat.}
\bvolume{9}(\bissue{3}),
\bfpage{586}--\blpage{596}
(\byear{1981})
\end{barticle}
\endbibitem

\bibitem[\protect\citeauthoryear{Nemenman et~al.}{2004}]{Nemenman2004}
\begin{barticle}
\bauthor{\bsnm{Nemenman}, \binits{I.}},
\bauthor{\bsnm{Bialek}, \binits{W.}},
\bauthor{\bsnm{Steveninck}, \binits{R.}}:
\batitle{Entropy and information in neural spike trains: progress on the sampling problem}.
\bjtitle{Phys. Rev. E Stat. Nonlin. Soft Matter Phys.}
\bvolume{69}(\bissue{5 Pt 2}),
\bfpage{056111}
(\byear{2004})
\end{barticle}
\endbibitem

\bibitem[\protect\citeauthoryear{Liardi et~al.}{2026}]{liardi2026mathematical}
\begin{botherref}
\oauthor{\bsnm{Liardi}, \binits{A.}},
\oauthor{\bsnm{Down}, \binits{K.J.}},
\oauthor{\bsnm{Blackburne}, \binits{G.}},
\oauthor{\bsnm{Neri}, \binits{M.}},
\oauthor{\bsnm{Mediano}, \binits{P.A.}}:
The mathematical landscape of partial information decomposition: A comprehensive review of properties and measures.
arXiv preprint arXiv:2603.06678
(2026)
\end{botherref}
\endbibitem

\bibitem[\protect\citeauthoryear{Tononi et~al.}{1994}]{Tononi1994}
\begin{barticle}
\bauthor{\bsnm{Tononi}, \binits{G.}},
\bauthor{\bsnm{Sporns}, \binits{O.}},
\bauthor{\bsnm{Edelman}, \binits{G.M.}}:
\batitle{A measure for brain complexity: relating functional segregation and integration in the nervous system.}
\bjtitle{Proceedings of the National Academy of Sciences}
\bvolume{91},
\bfpage{5033}--\blpage{5037}
(\byear{1994})
\doiurl{10.1073/pnas.91.11.5033}
\end{barticle}
\endbibitem

\bibitem[\protect\citeauthoryear{de~Wolf}{2008}]{Wolf2008}
\begin{barticle}
\bauthor{\bsnm{Wolf}, \binits{R.}}:
\batitle{A brief introduction to fourier analysis on the boolean cube}.
\bjtitle{Theory Comput.}
\bvolume{1}(\bissue{1}),
\bfpage{1}--\blpage{20}
(\byear{2008})
\doiurl{10.4086/toc.gs.2008.001}
\end{barticle}
\endbibitem

\bibitem[\protect\citeauthoryear{Kullback}{1959}]{Kullback1959}
\begin{bbook}
\bauthor{\bsnm{Kullback}, \binits{S.}}:
\bbtitle{Information Theory and Statistics}.
\bpublisher{John Wiley \& Sons},
\blocation{New York}
(\byear{1959})
\end{bbook}
\endbibitem

\bibitem[\protect\citeauthoryear{Liardi et~al.}{2026}]{liardi2026b}
\begin{botherref}
\oauthor{\bsnm{Liardi}, \binits{A.}},
\oauthor{\bsnm{Rosas}, \binits{F.E.}},
\oauthor{\bsnm{Marinazzo}, \binits{D.}},
\oauthor{\bsnm{Varley}, \binits{T.F.}},
\oauthor{\bsnm{Gastpar}, \binits{M.}},
\oauthor{\bsnm{Mediano}, \binits{P.A.M.}}:
Statistical Dark Matter: Synergy is everywhere but is hard to capture
(2026)
\end{botherref}
\endbibitem

\end{thebibliography}


\providecommand{\noopsort}[1]{}\providecommand{\singleletter}[1]{#1}%
\begin{thebibliography}{17}%
\makeatletter
\providecommand \@ifxundefined [1]{%
 \@ifx{#1\undefined}
}%
\providecommand \@ifnum [1]{%
 \ifnum #1\expandafter \@firstoftwo
 \else \expandafter \@secondoftwo
 \fi
}%
\providecommand \@ifx [1]{%
 \ifx #1\expandafter \@firstoftwo
 \else \expandafter \@secondoftwo
 \fi
}%
\providecommand \natexlab [1]{#1}%
\providecommand \enquote  [1]{``#1''}%
\providecommand \bibnamefont  [1]{#1}%
\providecommand \bibfnamefont [1]{#1}%
\providecommand \citenamefont [1]{#1}%
\providecommand \href@noop [0]{\@secondoftwo}%
\providecommand \href [0]{\begingroup \@sanitize@url \@href}%
\providecommand \@href[1]{\@@startlink{#1}\@@href}%
\providecommand \@@href[1]{\endgroup#1\@@endlink}%
\providecommand \@sanitize@url [0]{\catcode `\\12\catcode `\$12\catcode `\&12\catcode `\#12\catcode `\^12\catcode `\_12\catcode `\%12\relax}%
\providecommand \@@startlink[1]{}%
\providecommand \@@endlink[0]{}%
\providecommand \url  [0]{\begingroup\@sanitize@url \@url }%
\providecommand \@url [1]{\endgroup\@href {#1}{\urlprefix }}%
\providecommand \urlprefix  [0]{URL }%
\providecommand \Eprint [0]{\href }%
\providecommand \doibase [0]{https://doi.org/}%
\providecommand \selectlanguage [0]{\@gobble}%
\providecommand \bibinfo  [0]{\@secondoftwo}%
\providecommand \bibfield  [0]{\@secondoftwo}%
\providecommand \translation [1]{[#1]}%
\providecommand \BibitemOpen [0]{}%
\providecommand \bibitemStop [0]{}%
\providecommand \bibitemNoStop [0]{.\EOS\space}%
\providecommand \EOS [0]{\spacefactor3000\relax}%
\providecommand \BibitemShut  [1]{\csname bibitem#1\endcsname}%
\let\auto@bib@innerbib\@empty
\bibitem [{\citenamefont {Tononi}\ \emph {et~al.}(1994)\citenamefont {Tononi}, \citenamefont {Sporns},\ and\ \citenamefont {Edelman}}]{Tononi1994}%
  \BibitemOpen
  \bibfield  {author} {\bibinfo {author} {\bibfnamefont {G.}~\bibnamefont {Tononi}}, \bibinfo {author} {\bibfnamefont {O.}~\bibnamefont {Sporns}},\ and\ \bibinfo {author} {\bibfnamefont {G.~M.}\ \bibnamefont {Edelman}},\ }\bibfield  {title} {\bibinfo {title} {A measure for brain complexity: relating functional segregation and integration in the nervous system.},\ }\href {https://doi.org/10.1073/pnas.91.11.5033} {\bibfield  {journal} {\bibinfo  {journal} {Proceedings of the National Academy of Sciences}\ }\textbf {\bibinfo {volume} {91}},\ \bibinfo {pages} {5033} (\bibinfo {year} {1994})}\BibitemShut {NoStop}%
\bibitem [{\citenamefont {Rosas}\ \emph {et~al.}(2025)\citenamefont {Rosas}, \citenamefont {Gutknecht}, \citenamefont {Mediano},\ and\ \citenamefont {Gastpar}}]{Rosas2025}%
  \BibitemOpen
  \bibfield  {author} {\bibinfo {author} {\bibfnamefont {F.~E.}\ \bibnamefont {Rosas}}, \bibinfo {author} {\bibfnamefont {A.~J.}\ \bibnamefont {Gutknecht}}, \bibinfo {author} {\bibfnamefont {P.~A.~M.}\ \bibnamefont {Mediano}},\ and\ \bibinfo {author} {\bibfnamefont {M.}~\bibnamefont {Gastpar}},\ }\bibfield  {title} {\bibinfo {title} {Characterising high-order interdependence via entropic conjugation},\ }\href {https://doi.org/10.1038/s42005-025-02250-7} {\bibfield  {journal} {\bibinfo  {journal} {Communications Physics}\ }\textbf {\bibinfo {volume} {8}},\ \bibinfo {pages} {347} (\bibinfo {year} {2025})}\BibitemShut {NoStop}%
\bibitem [{\citenamefont {Rosas}\ \emph {et~al.}(2019)\citenamefont {Rosas}, \citenamefont {Mediano}, \citenamefont {Gastpar},\ and\ \citenamefont {Jensen}}]{Rosas2019}%
  \BibitemOpen
  \bibfield  {author} {\bibinfo {author} {\bibfnamefont {F.~E.}\ \bibnamefont {Rosas}}, \bibinfo {author} {\bibfnamefont {P.~A.~M.}\ \bibnamefont {Mediano}}, \bibinfo {author} {\bibfnamefont {M.}~\bibnamefont {Gastpar}},\ and\ \bibinfo {author} {\bibfnamefont {H.~J.}\ \bibnamefont {Jensen}},\ }\bibfield  {title} {\bibinfo {title} {Quantifying high-order interdependencies via multivariate extensions of the mutual information},\ }\href {https://doi.org/10.1103/PhysRevE.100.032305} {\bibfield  {journal} {\bibinfo  {journal} {Physical Review E}\ }\textbf {\bibinfo {volume} {100}},\ \bibinfo {pages} {032305} (\bibinfo {year} {2019})}\BibitemShut {NoStop}%
\bibitem [{\citenamefont {Hoeffding}(1948)}]{Hoeffding1948}%
  \BibitemOpen
  \bibfield  {author} {\bibinfo {author} {\bibfnamefont {W.}~\bibnamefont {Hoeffding}},\ }\bibfield  {title} {\bibinfo {title} {A class of statistics with asymptotically normal distribution},\ }\href@noop {} {\bibfield  {journal} {\bibinfo  {journal} {Ann. Math. Stat.}\ }\textbf {\bibinfo {volume} {19}},\ \bibinfo {pages} {293} (\bibinfo {year} {1948})}\BibitemShut {NoStop}%
\bibitem [{\citenamefont {Efron}\ and\ \citenamefont {Stein}(1981)}]{Efron1981}%
  \BibitemOpen
  \bibfield  {author} {\bibinfo {author} {\bibfnamefont {B.}~\bibnamefont {Efron}}\ and\ \bibinfo {author} {\bibfnamefont {C.}~\bibnamefont {Stein}},\ }\bibfield  {title} {\bibinfo {title} {The jackknife estimate of variance},\ }\href@noop {} {\bibfield  {journal} {\bibinfo  {journal} {Ann. Stat.}\ }\textbf {\bibinfo {volume} {9}},\ \bibinfo {pages} {586} (\bibinfo {year} {1981})}\BibitemShut {NoStop}%
\bibitem [{\citenamefont {O'Donnell}(2014)}]{ODonnell2014}%
  \BibitemOpen
  \bibfield  {author} {\bibinfo {author} {\bibfnamefont {R.}~\bibnamefont {O'Donnell}},\ }\href@noop {} {\emph {\bibinfo {title} {Analysis of Boolean functions}}}\ (\bibinfo  {publisher} {Cambridge University Press},\ \bibinfo {address} {Cambridge, England},\ \bibinfo {year} {2014})\BibitemShut {NoStop}%
\bibitem [{\citenamefont {Jaynes}(1957)}]{Jaynes1957}%
  \BibitemOpen
  \bibfield  {author} {\bibinfo {author} {\bibfnamefont {E.~T.}\ \bibnamefont {Jaynes}},\ }\bibfield  {title} {\bibinfo {title} {Information theory and statistical mechanics},\ }\href@noop {} {\bibfield  {journal} {\bibinfo  {journal} {Phys. Rev.}\ }\textbf {\bibinfo {volume} {106}},\ \bibinfo {pages} {620} (\bibinfo {year} {1957})}\BibitemShut {NoStop}%
\bibitem [{\citenamefont {Schneidman}\ \emph {et~al.}(2006)\citenamefont {Schneidman}, \citenamefont {Berry}, \citenamefont {Segev},\ and\ \citenamefont {Bialek}}]{Schneidman2006}%
  \BibitemOpen
  \bibfield  {author} {\bibinfo {author} {\bibfnamefont {E.}~\bibnamefont {Schneidman}}, \bibinfo {author} {\bibfnamefont {M.~J.}\ \bibnamefont {Berry}, \bibfnamefont {2nd}}, \bibinfo {author} {\bibfnamefont {R.}~\bibnamefont {Segev}},\ and\ \bibinfo {author} {\bibfnamefont {W.}~\bibnamefont {Bialek}},\ }\bibfield  {title} {\bibinfo {title} {Weak pairwise correlations imply strongly correlated network states in a neural population},\ }\href@noop {} {\bibfield  {journal} {\bibinfo  {journal} {Nature}\ }\textbf {\bibinfo {volume} {440}},\ \bibinfo {pages} {1007} (\bibinfo {year} {2006})}\BibitemShut {NoStop}%
\bibitem [{\citenamefont {Wu}(1982)}]{Wu1982}%
  \BibitemOpen
  \bibfield  {author} {\bibinfo {author} {\bibfnamefont {F.~Y.}\ \bibnamefont {Wu}},\ }\bibfield  {title} {\bibinfo {title} {The potts model},\ }\href@noop {} {\bibfield  {journal} {\bibinfo  {journal} {Rev. Mod. Phys.}\ }\textbf {\bibinfo {volume} {54}},\ \bibinfo {pages} {235} (\bibinfo {year} {1982})}\BibitemShut {NoStop}%
\bibitem [{\citenamefont {Miller}(1955)}]{Miller1955}%
  \BibitemOpen
  \bibfield  {author} {\bibinfo {author} {\bibfnamefont {G.~A.}\ \bibnamefont {Miller}},\ }\bibfield  {title} {\bibinfo {title} {Note on the bias of information estimates},\ }in\ \href@noop {} {\emph {\bibinfo {booktitle} {Information Theory in Psychology: Problems and Methods}}},\ \bibinfo {editor} {edited by\ \bibinfo {editor} {\bibfnamefont {H.}~\bibnamefont {Quastler}}}\ (\bibinfo  {publisher} {Free Press},\ \bibinfo {address} {Glencoe, IL},\ \bibinfo {year} {1955})\ pp.\ \bibinfo {pages} {95--100}\BibitemShut {NoStop}%
\bibitem [{\citenamefont {Muirhead}(1982)}]{Muirhead1982-ix}%
  \BibitemOpen
  \bibfield  {author} {\bibinfo {author} {\bibfnamefont {R.~J.}\ \bibnamefont {Muirhead}},\ }\href@noop {} {\emph {\bibinfo {title} {Aspects of multivariate statistical theory}}},\ edited by\ \bibinfo {editor} {\bibfnamefont {R.~J.}\ \bibnamefont {Muirhead}},\ Probability \& Mathematical Statistics S.\ (\bibinfo  {publisher} {John Wiley \& Sons},\ \bibinfo {address} {Nashville, TN},\ \bibinfo {year} {1982})\BibitemShut {NoStop}%
\bibitem [{\citenamefont {Ince}\ \emph {et~al.}(2017)\citenamefont {Ince}, \citenamefont {Giordano}, \citenamefont {Kayser}, \citenamefont {Rousselet}, \citenamefont {Gross},\ and\ \citenamefont {Schyns}}]{Ince2017}%
  \BibitemOpen
  \bibfield  {author} {\bibinfo {author} {\bibfnamefont {R.~A.~A.}\ \bibnamefont {Ince}}, \bibinfo {author} {\bibfnamefont {B.~L.}\ \bibnamefont {Giordano}}, \bibinfo {author} {\bibfnamefont {C.}~\bibnamefont {Kayser}}, \bibinfo {author} {\bibfnamefont {G.~A.}\ \bibnamefont {Rousselet}}, \bibinfo {author} {\bibfnamefont {J.}~\bibnamefont {Gross}},\ and\ \bibinfo {author} {\bibfnamefont {P.~G.}\ \bibnamefont {Schyns}},\ }\bibfield  {title} {\bibinfo {title} {A statistical framework for neuroimaging data analysis based on mutual information estimated via a gaussian copula},\ }\href@noop {} {\bibfield  {journal} {\bibinfo  {journal} {Hum. Brain Mapp.}\ }\textbf {\bibinfo {volume} {38}},\ \bibinfo {pages} {1541} (\bibinfo {year} {2017})}\BibitemShut {NoStop}%
\bibitem [{\citenamefont {James}\ and\ \citenamefont {Crutchfield}(2017)}]{James2017}%
  \BibitemOpen
  \bibfield  {author} {\bibinfo {author} {\bibfnamefont {R.}~\bibnamefont {James}}\ and\ \bibinfo {author} {\bibfnamefont {J.}~\bibnamefont {Crutchfield}},\ }\bibfield  {title} {\bibinfo {title} {Multivariate dependence beyond shannon information},\ }\href {https://doi.org/10.3390/e19100531} {\bibfield  {journal} {\bibinfo  {journal} {Entropy}\ }\textbf {\bibinfo {volume} {19}},\ \bibinfo {pages} {531} (\bibinfo {year} {2017})}\BibitemShut {NoStop}%
\bibitem [{\citenamefont {Amari}(2001)}]{Amari2001}%
  \BibitemOpen
  \bibfield  {author} {\bibinfo {author} {\bibfnamefont {S.-I.}\ \bibnamefont {Amari}},\ }\bibfield  {title} {\bibinfo {title} {Information geometry on hierarchy of probability distributions},\ }\href@noop {} {\bibfield  {journal} {\bibinfo  {journal} {IEEE Trans. Inf. Theory}\ }\textbf {\bibinfo {volume} {47}},\ \bibinfo {pages} {1701} (\bibinfo {year} {2001})}\BibitemShut {NoStop}%
\bibitem [{\citenamefont {Schneidman}\ \emph {et~al.}(2003)\citenamefont {Schneidman}, \citenamefont {Still}, \citenamefont {Berry},\ and\ \citenamefont {Bialek}}]{Schneidman2003}%
  \BibitemOpen
  \bibfield  {author} {\bibinfo {author} {\bibfnamefont {E.}~\bibnamefont {Schneidman}}, \bibinfo {author} {\bibfnamefont {S.}~\bibnamefont {Still}}, \bibinfo {author} {\bibfnamefont {M.~J.}\ \bibnamefont {Berry}, \bibfnamefont {2nd}},\ and\ \bibinfo {author} {\bibfnamefont {W.}~\bibnamefont {Bialek}},\ }\bibfield  {title} {\bibinfo {title} {Network information and connected correlations},\ }\href@noop {} {\bibfield  {journal} {\bibinfo  {journal} {Phys. Rev. Lett.}\ }\textbf {\bibinfo {volume} {91}},\ \bibinfo {pages} {238701} (\bibinfo {year} {2003})}\BibitemShut {NoStop}%
\bibitem [{\citenamefont {Zhou}(2008)}]{Zhou2008}%
  \BibitemOpen
  \bibfield  {author} {\bibinfo {author} {\bibfnamefont {D.~L.}\ \bibnamefont {Zhou}},\ }\bibfield  {title} {\bibinfo {title} {Irreducible multiparty correlations in quantum states without maximal rank},\ }\href@noop {} {\bibfield  {journal} {\bibinfo  {journal} {Phys. Rev. Lett.}\ }\textbf {\bibinfo {volume} {101}},\ \bibinfo {pages} {180505} (\bibinfo {year} {2008})}\BibitemShut {NoStop}%
\bibitem [{\citenamefont {Jansma}(2023)}]{Jansma2023}%
  \BibitemOpen
  \bibfield  {author} {\bibinfo {author} {\bibfnamefont {A.}~\bibnamefont {Jansma}},\ }\bibfield  {title} {\bibinfo {title} {Higher-order interactions and their duals reveal synergy and logical dependence beyond shannon-information},\ }\bibfield  {journal} {\bibinfo  {journal} {Entropy}\ }\textbf {\bibinfo {volume} {25}},\ \href {https://doi.org/10.3390/e25040648} {10.3390/e25040648} (\bibinfo {year} {2023})\BibitemShut {NoStop}%
\end{thebibliography}%

\end{document}


\title{Supplementary Information \\
Interaction-order decomposition as a unifying framework for multivariate information measures}
\author{Gustavo Menesse, Adrián Roig, Matteo Neri, Alberto Liardi, Pedro A.M. Mediano, Joaquín J. Torres and Henrik J. Jensen}

\maketitle

\onecolumngrid

\section{Order weights of common measures}\label{si:spectra}

Throughout this section, $\lambda_m$ is computed from the coefficients
$c_k$ with Eq.~\eqref{eq:lam_general} of the main text,
$\lambda_m=-\sum_{k=m}^{N}c_k\binom{N-m}{k-m}$.

\paragraph{Total correlation.}
$\mathrm{TC}=\sum_iH(X_i)-H(\mathbf X)$ has $c_1=1$ and $c_N=-1$. For
$m\geq2$ only $c_N$ contributes, with $\binom{N-m}{N-m}=1$:
\begin{equation}
  \lambda_m^{\mathrm{TC}}=1\,.
\end{equation}
 
\paragraph{Dual total correlation.}
$\mathrm{DTC}=\sum_iH(\mathbf X^{\setminus i})-(N-1)H(\mathbf X)$ has
$c_{N-1}=1$ and $c_N=-(N-1)$. For $2\leq m\leq N-1$,
\begin{equation}
  \lambda_m^{\mathrm{DTC}}=-\Big[\binom{N-m}{N-1-m}-(N-1)\Big]=-(N-m)+(N-1)=m-1\,,
\end{equation}
and for $m=N$ only $c_N$ contributes, giving $N-1$, which is the same
expression.
 
\paragraph{$\Sigma$- and $\Omega$-information.}
Since $\Sigma=\mathrm{TC}+\mathrm{DTC}$ and $\Omega=\mathrm{TC}-\mathrm{DTC}$,
and Eq.~\eqref{eq:lam_general} is linear in the coefficients,
\begin{equation}
  \lambda_m^{\Sigma}=m\,,\qquad \lambda_m^{\Omega}=2-m\,.
\end{equation}
 
\paragraph{Co-information.}
With $c_k=(-1)^{k+1}$ for every $k$, and $j=k-m$,
\begin{equation}
  \lambda_m^{\mathrm{coI}}=-\sum_{k=m}^{N}(-1)^{k+1}\binom{N-m}{k-m}
  =(-1)^{m}\sum_{j=0}^{N-m}(-1)^{j}\binom{N-m}{j}
  =(-1)^{m}\,\delta_{m,N}=(-1)^N\,\delta_{m,N}\,,
\end{equation}
since the alternating binomial sum vanishes unless $N-m=0$.
 
\paragraph{TSE complexity.}
The TSE complexity~\cite{Tononi1994} is
\begin{equation}
  \mathrm{TSE}(\mathbf X)=\sum_{k=1}^{N-1}\Big[\frac kN\,\mathrm{TC}(\mathbf X)
  -\big\langle\mathrm{TC}(\mathbf X^{\mathbf a})\big\rangle_{|\mathbf a|=k}\Big]\,,
  \label{eq:si-tse}
\end{equation}
where $\langle\cdot\rangle_{|\mathbf a|=k}$ averages over the
$\binom Nk$ subsets of size $k$. Writing
$\mathrm{TC}(\mathbf X^{\mathbf a})=\sum_{i\in\mathbf a}H(X_i)-H(\mathbf X^{\mathbf a})$,
the average over subsets splits into two parts.
 
The single-variable entropies average is
\begin{eqnarray*}
\langle\sum_{i\in\mathbf a}H(X_i)\rangle_{|\mathbf a|=k} &=& \binom{N}{k}^{-1}\sum_{|\mathbf a|=k}\sum_{i\in \mathbf a}H(X_i) = \binom{N}{k}^{-1}\sum_{i}^{N}H(X_i)\binom{N-1}{k-1}\:,
\end{eqnarray*}
where we count the number of subsets containing $i$. The ratio $\binom{N-1}{k-1}/\binom{N}{k}= \frac{k}{N}$. Hence, the two averages are
$$\langle\sum_{i\in\mathbf a}H(X_i)\rangle_{|\mathbf a|=k}=\tfrac kN\sum_iH(X_i)\:,\quad \langle H(\mathbf{X}^a)\rangle_{|\mathbf{a}|=k} = \binom{N}{k}^{-1} \sum_{|\mathbf{a}|=k}H(\mathbf{X}^{\mathbf{a}})
\:,$$ and 
$$\big\langle\mathrm{TC}(\mathbf X^{\mathbf a})\big\rangle_{|\mathbf a|=k} = \tfrac kN\sum_iH(X_i) - \binom{N}{k}^{-1} \sum_{|\mathbf{a}|=k}H(\mathbf{X}^{\mathbf{a}})\:.$$
 
Inserting into Eq.~\eqref{eq:si-tse}, the single-variable entropies cancel and
\begin{equation}
  \mathrm{TSE}(\mathbf X)= \sum_{k=1}^{N-1}\Big[ -\frac{k}{N}H(\mathbf{X}) + \binom{N}{k}^{-1}\sum_{|\mathbf{a}|=k}H(\mathbf{X}^{\mathbf{a}})\Big]\,,
  \label{eq:si-tse-ck}
\end{equation}
and summing over $k$, with $\sum_{k=1}^{N-1}k/N=(N-1)/2$, exposes the coefficients $\lbrace c_k\rbrace $ as
\begin{equation}
  c_k=\binom Nk^{-1}\quad(1\leq k\leq N-1)\,,\qquad
  c_N=-\frac{N-1}{2}\,.
\end{equation}
Inserting these into Eq.~\eqref{eq:lam_general},
\begin{equation}
  \lambda_m^{\mathrm{TSE}}=\frac{N-1}{2}-\sum_{k=m}^{N-1}\binom{N-m}{k-m}\binom Nk^{-1}\,.
\end{equation}
The ratio of binomials simplifies,
$\binom{N-m}{k-m}\big/\binom Nk=\binom km\big/\binom Nm$, and the
hockey-stick identity $\sum_{k=m}^{N}\binom km=\binom{N+1}{m+1}$, together
with $\binom{N+1}{m+1}\big/\binom Nm=\frac{N+1}{m+1}$, gives
\begin{equation}
  \sum_{k=m}^{N-1}\binom km\binom Nm^{-1}=\frac{N+1}{m+1}-1\,.
\end{equation}
Hence
\begin{equation}
  \lambda_m^{\mathrm{TSE}}=\frac{N+1}{2}-\frac{N+1}{m+1}
  =\frac{(N+1)(m-1)}{2(m+1)}\,,
\end{equation}
which vanishes at $m=1$, increases with $m$, and saturates at
$(N+1)/2$: unlike DTC and $\Sigma$, TSE does not keep increasing its
weight on higher orders. For $N=3$, $(\lambda_2,\lambda_3)=(2/3,1)$.

\paragraph{The basis elements $u_k$.}
Every measure satisfying (i) and (ii) can be written as a linear
combination $\phi=\sum_{k=1}^{N-1}b_k\,u_k$ of the basis
$\{u_k\}$ of Ref.~\cite{Rosas2025}, and is non-negative whenever all
$b_k\geq0$. Here we treat each $u_k$ as an interdependence measure in
its own right,
\begin{equation}
  u_k=\frac{2}{\binom Nk}\sum_{|\mathbf a|=k}H(\mathbf X^{\mathbf a})
  -\frac{1}{\binom N{k+1}}\sum_{|\mathbf a|=k+1}H(\mathbf X^{\mathbf a})
  -\frac{1}{\binom N{k-1}}\sum_{|\mathbf a|=k-1}H(\mathbf X^{\mathbf a})\,,
\end{equation}
i.e.\ a measure whose only nonzero coefficients are
\begin{equation}
  c_{k-1}=-\binom N{k-1}^{-1},\qquad
  c_k=2\binom Nk^{-1},\qquad
  c_{k+1}=-\binom N{k+1}^{-1}.
\end{equation}
For $k=1$ the first term involves only $H(\mathbf X^{\emptyset})=0$ and
drops out; for $k=N-1$ the last coefficient is $c_N$. Inserting these
coefficients into Eq.~\eqref{eq:lam_general},
\begin{equation}
  \lambda_m^{u_k}=\frac{\binom{N-m}{k-1-m}}{\binom N{k-1}}
  -2\,\frac{\binom{N-m}{k-m}}{\binom Nk}
  +\frac{\binom{N-m}{k+1-m}}{\binom N{k+1}}\,.
\end{equation}
Each ratio has the form
$\binom{N-m}{j-m}\big/\binom Nj=\frac{(N-m)!}{N!}\,j^{\underline m}$,
where $j^{\underline m}=j!/(j-m)!=j(j-1)\cdots(j-m+1)$ is the falling
factorial, which vanishes for $m>j$. Hence
\begin{equation}
  \lambda_m^{u_k}=\frac{(N-m)!}{N!}\Big[(k-1)^{\underline m}
  -2\,k^{\underline m}+(k+1)^{\underline m}\Big]\,.
\end{equation}
The bracket is the second difference of the falling factorial, which
satisfies $\Delta j^{\underline m}=m\,j^{\underline{m-1}}$, so that
\begin{equation}
  (k+1)^{\underline m}-2\,k^{\underline m}+(k-1)^{\underline m}
  =m(m-1)\,(k-1)^{\underline{m-2}}
  =m(m-1)\,\frac{(k-1)!}{(k+1-m)!}\,.
\end{equation}
Therefore
\begin{equation}
  \lambda_m^{u_k}=\frac{m(m-1)\,(N-m)!\,(k-1)!}{N!\,(k+1-m)!}
  =\frac{\binom{k-1}{m-2}}{\binom Nm}\,.
\end{equation}
Each $u_k$ thus weights only subsets of $2\leq m\leq k+1$ variables,
since $\binom{k-1}{m-2}>0$ only for $0\leq m-2\leq k-1$: $u_1$ counts
only pairs, $u_2$ pairs and triplets, and so on. In particular
$\lambda_1^{u_k}=0$, in agreement with the dependency property, and all
nonzero order weights are positive. Since $u_k\geq0$, the uniform
distribution is a global minimum of every $u_k$.
  
\newpage
 
\section{Stationary points of $\phi$ at COPY and GXOR}
\label{si:extremals-qary}
 
In this section we verify that the $q$-ary COPY and $q$-ary generalized XOR
distributions satisfy the stationarity condition on their own support. Both
distributions have reduced support (many states occur with zero probability),
so this verification is not equivalent to the interior-point argument of
Methods~\ref{app:extremals}: it establishes that $\phi$ is stationary with respect to
perturbations that redistribute probability mass within the support, which is
what Sec.~\ref{app:extremal-value} requires to evaluate $\phi(\mathbb{P}_{\mathrm{COPY}})$ and
$\phi(\mathbb{P}_{\mathrm{GXOR}})$ via Eq.~\eqref{eq:phi-extremal}. It does not
by itself establish that these points are extrema over the full simplex; we
return to that question, and the additional conditions it requires, in
Sec.~\ref{si:kkt}.
 
It is useful to rewrite the stationarity condition (Eq.~\eqref{eq:stationarity}) as a self-consistency equation by isolating the $\mathbf a=I_N$ term (i.e., $c_N\ln
\mathbb{P}(\mathbf{x})$, since $\mathbf{X}^{I_N}=\mathbf{X}$). This gives $\mathbb{P}(\mathbf{x})$ as an explicit function
of its own marginals,
\begin{equation}
    \mathbb{P}(\mathbf{x}) = \frac{1}{\mathcal Z}
    \left[\prod_{\mathbf a\subset I_N} \mathbb{P}(\mathbf{x}^{\mathbf a})^{-c_{\mathbf a}}\right]^{1/c_N},
    \label{eq:constrain}
\end{equation}
where $\mathcal Z$ is a normalization constant and the product runs
over proper subsets $\mathbf a\subset I_N$ only. 
As a sanity check, the uniform distribution,
already known from Proposition~\ref{Proposition_7} to satisfy Eq.~\eqref{eq:stationarity},
indeed solves Eq.~\eqref{eq:constrain} as well. Note that $\mathbb{P}(\mathbf{x}^{\mathbf a})=|\mathcal X^{\mathbf a}|^{-1}$ (for any marginal with support $\mathcal X^{\mathbf a}\subseteq \mathcal X$), then $\displaystyle \mathcal Z =
|\mathcal X|\prod_{\mathbf a\subset I_N}|\mathcal X^{\mathbf a}|^{c_{\mathbf a}/c_N}$, which by substitution in Eq.~\eqref{eq:constrain}, leads to the full uniform distribution $\mathbb{P}(\mathbf{x})=|\mathcal X|^{-1}$.
 
Throughout, sums over $\mathbf a\subset I_N$ run over the nonempty proper
subsets of $I_N$, and we assume $c_N\neq 0$ (for $c_N=0$, e.g.\ $\Omega$ at
$N=2$, the self-consistent form below is not defined). Before we start, we
define
\begin{equation}
    g_\phi(\mathbf{x}) = \prod_{\mathbf a\subset I_N}\mathbb{P}(\mathbf{x}^{\mathbf a})^{-c_{\mathbf a}},
    \label{eq:g-phi}
\end{equation}
so that the self-consistent form of the stationarity condition
(Eq.~\eqref{eq:constrain}) reads
$\displaystyle \mathbb{P}(\mathbf{x}) = \frac{1}{\mathcal Z}\,g_\phi(\mathbf{x})^{1/c_N}$.
This form simplifies the self-consistency checks in the following subsections.
 
\subsection{Value of $\phi$ at a stationary point}\label{app:extremal-value}
 
For a stationary distribution with support $\mathcal S$, the value of $\phi$ follows directly from Eq.~\eqref{eq:constrain}. Note that for any measure $\phi$, we can define a linear combination of surprises,
\begin{eqnarray*}
\varphi(\mathbf{x}) &=& \sum_{\mathbf a\subseteq I_N} c_{\mathbf a} h(\mathbf{x}^{\mathbf{a}}) \\
&=& c_N h(\mathbf{x}) - \sum_{\mathbf a\subset I_N} c_{\mathbf a}\ln \mathbb{P}(\mathbf{x}^{\mathbf{a}}) \:.
\end{eqnarray*}
which we can call a ``local'' measure of interdependence. Then, a joint state that satisfies Eq.~\eqref{eq:constrain} (extremization condition), the surprise $h(\mathbf{x})=-\ln\mathbb{P}(\mathbf{x})$ can be expressed as
\begin{eqnarray*}
h(\mathbf{x}) &=& \ln \mathcal{Z} + \frac{1}{c_{N}}\ln \prod_{\mathbf a\subset I_N}\mathbb{P}(\mathbf{x}^{\mathbf a})^{c_{\mathbf a}}\:,
\end{eqnarray*}
where $\mathcal{Z}$ denotes the normalization factor of the extremal distribution. Then the local measure can be written as
\begin{eqnarray*}
\varphi(\mathbf{x}) &=&  c_{N}\ln \mathcal{Z} + \sum_{\mathbf a\subset I_N}c_{\mathbf a}\ln \mathbb{P}(\mathbf{x}^{\mathbf a}) - \sum_{\mathbf a\subset I_N}c_{\mathbf a}\ln \mathbb{P}(\mathbf{x}^{\mathbf a}) \\
&=& c_{N}\ln \mathcal{Z}  \:,
\end{eqnarray*}
which is constant with respect to the joint states $\mathbf{x}$.
 
Hence, as the global $\phi$ is the expected value for local $\varphi$, we see that
\begin{equation}
\phi(\mathbb{P}) = c_{N}\ln \mathcal{Z}\,,
\label{eq:phi-extremal}
\end{equation}
where $\mathcal Z$ is the normalization in Eq.~\eqref{eq:constrain}. Applied to COPY and GXOR on their supports (Secs.~\ref{si:extremals-copy} and~\ref{si:extremals-xor}), it gives $\phi(\mathbb P_{\rm COPY})=\sum_{k=1}^{N}c_k\binom Nk\ln q$ and $\phi(\mathbb P_{\rm GXOR})=-c_N\ln q$, which by Eq.~\eqref{eq:c-from-lambda} coincide with Eq.~\eqref{eq:extremals-spectral} of the main text.
 
\subsection{$q$-ary COPY: hallmark of redundant high-order interdependencies}
\label{si:extremals-copy}
 
A $q$-ary COPY system has all variables in the same state,
$X_1=\cdots=X_N$, set by the roll of a fair $q$-sided die. There are only $q$
states with $\mathbb{P}(\mathbf{x})>0$, namely $\mathbf{x}=(i,\dots,i)$ with
$i\in\{0,1,\dots,q-1\}$, each with probability $1/q$. Hence, on its support,
$\mathbb{P}(\mathbf{x}^{\mathbf a}) = 1/q$ for every nonempty $\mathbf a\subseteq I_N$.
 
Substituting into Eq.~\eqref{eq:g-phi},
\begin{equation*}
    g_\phi(\mathbf{x})^{1/c_N} = \left[\prod_{\mathbf a\subset I_N} q^{c_{\mathbf a}}\right]^{1/c_N}
    = q^{\left(\sum_{\mathbf a\subset I_N} c_{\mathbf a}\right)/c_N},
\end{equation*}
independent of $\mathbf{x}$, and the normalization constant is
$\mathcal Z_{\mathrm{COPY}} = q\cdot q^{(\sum_{\mathbf a\subset I_N} c_{\mathbf a})/c_N}
= q^{1+(\sum_{\mathbf a\subset I_N} c_{\mathbf a})/c_N}$. We then have
\begin{equation*}
    \mathbb{P}_{\mathrm{COPY}}(\mathbf{x}) = \frac{1}{\mathcal Z_{\mathrm{COPY}}}\, g_\phi(\mathbf{x})^{1/c_N} = \frac{1}{q},
\end{equation*}
confirming that $\mathbb{P}_{\mathrm{COPY}}$ satisfies the stationarity condition
on its support for any choice of $\{c_{\mathbf a}\}$, including choices that violate
properties (i) and (ii).
 
Evaluating $\phi$ at this distribution via Eq.~\eqref{eq:phi-extremal},
\begin{equation*}
    \phi(\mathbb{P}_{\mathrm{COPY}}) = c_N \ln \mathcal Z_{\mathrm{COPY}}
    = \left[c_N + \sum_{\mathbf a\subset I_N} c_{\mathbf a}\right]\ln q
    = \sum_{\emptyset\neq \mathbf a\subseteq I_N} c_{\mathbf a} \ln q.
\end{equation*}
Imposing labeling symmetry (i) and dependency (ii), with
$\displaystyle c_N = -\frac{1}{N}\sum_{k=1}^{N-1} c_k k\binom{N}{k}$, this becomes
\begin{equation}
\boxed{\phi(\mathbb{P}_{\mathrm{COPY}}) = \sum_{k=1}^{N-1} c_k \binom{N}{k}\frac{N-k}{N}\,\ln q
      = C(N)\ln q,}
    \qquad C(n):=\sum_{k=1}^{n}\binom{n}{k}c_k .
    \label{eq:qary_COPY}
\end{equation}
 
\subsection{Modulo-$q$ addition (generalized XOR): hallmark of synergistic high-order interdependencies}
\label{si:extremals-xor}
 
In the Boolean space, the $N$-bit XOR distribution has $N-1$ independent
fair-coin variables and one variable set by their parity. Any $N-1$ variables
determine the joint state, while any smaller set carries no information about
the remaining variables; hence XOR represents the maximally synergistic
distribution~\cite{Rosas2019}. Here we generalize it to the addition-modulo-$q$,
or generalized XOR (GXOR), distribution, which includes the former as the
special case $q=2$.
 
Take $N$ variables with $q$ possible states each: $X_1,\dots,X_{N-1}$ are
independent fair $q$-sided dice, and the last one is set by
\begin{equation}
    X_N \equiv -\sum_{i=1}^{N-1} X_i \pmod q,
    \qquad\text{i.e.}\qquad
    \sum_{i=1}^{N} X_i \equiv 0 \pmod q .
    \label{eq:gxor-def}
\end{equation}
Note that, for $q=2$ this is the usual parity constraint. In the general case ($q\geq 2$), there are $q^{N-1}$ states with $\mathbb{P}(\mathbf{x})>0$, each with
probability $q^{-(N-1)}$, and for any proper subset $\mathbf a\subset I_N$ the marginal
is uniform, $\mathbb{P}(\mathbf{x}^{\mathbf a}) = q^{-|\mathbf a|}$.
 
Substituting into Eq.~\eqref{eq:g-phi},
\begin{equation*}
    g_\phi(\mathbf{x})^{1/c_N} = q^{\left(\sum_{\mathbf a\subset I_N} c_{\mathbf a} |\mathbf a|\right)/c_N},
    \qquad
    \mathcal Z_{\mathrm{GXOR}} = q^{(N-1) + \left(\sum_{\mathbf a\subset I_N} c_{\mathbf a}|\mathbf a|\right)/c_N},
\end{equation*}
so that
\begin{equation*}
    \mathbb{P}_{\mathrm{GXOR}}(\mathbf{x}) = \frac{1}{\mathcal Z_{\mathrm{GXOR}}}\, g_\phi(\mathbf{x})^{1/c_N} = \frac{1}{q^{N-1}},
\end{equation*}
confirming stationarity on the support for any $\{c_{\mathbf a}\}$. Evaluating $\phi$
via Eq.~\eqref{eq:phi-extremal},
\begin{equation*}
    \phi(\mathbb{P}_{\mathrm{GXOR}}) = c_N \ln \mathcal Z_{\mathrm{GXOR}}
    = \left[(N-1)c_N + \sum_{\mathbf a\subset I_N} c_{\mathbf a}|\mathbf a|\right]\ln q.
\end{equation*}
Imposing (i) and (ii) as above, and using
$\sum_{k=1}^{N-1}c_k k\binom Nk=-Nc_N$, this reduces to
\begin{equation}
\boxed{\phi(\mathbb{P}_{\mathrm{GXOR}}) = \sum_{k=1}^{N-1} c_k \frac{k}{N}\binom{N}{k}\ln q
      = -c_N\ln q.}
    \label{eq:qary_XOR}
\end{equation}
 
\subsection{Full-simplex extremality of boundary extremals}
\label{si:kkt}
 
Sections~\ref{si:extremals-copy}--\ref{si:extremals-xor} establish that the
$q$-ary COPY and GXOR distributions satisfy the stationarity condition
(Eq.~\eqref{eq:stationarity}) restricted to their own support $\mathcal S$ ($q$
states for COPY, $q^{N-1}$ states for GXOR). This is sufficient to evaluate
$\phi$ at these points via Eq.~\eqref{eq:phi-extremal}, but it does not by
itself establish that $\mathbb{P}^*\in\{\mathbb{P}_{\mathrm{COPY}},
\mathbb{P}_{\mathrm{GXOR}}\}$ is a local extremum of $\phi$ over the full
simplex, for two reasons. First, stationarity on $\mathcal S$ does not say
whether $\mathbb{P}^*$ is a maximum or a minimum within the face
$\Delta_{\mathcal S}=\{\mathbb P:\ \mathrm{supp}\,\mathbb P\subseteq\mathcal S\}$;
this requires a second-order check. Second, since $\mathbb{P}^*(\mathbf{x})=0$
for every $\mathbf{x}\notin\mathcal S$, positivity is an active constraint, and
perturbations that move probability mass onto a zero-probability state require
a separate, one-sided argument. We address both here.
 
\subsubsection{Leading-order behavior of boundary perturbations}
 
Let $\mathbb{P}^*$ be a distribution supported on $\mathcal S\subsetneq\mathcal X$,
satisfying Eq.~\eqref{eq:stationarity} on $\mathcal S$, and let $\mathcal S^{\mathbf a}$ denote
the support of its marginal over subset $\mathbf a$. Consider the perturbation
\begin{equation}
    \mathbb{P}_t = \mathbb{P}^* + t(\delta_\mathbf{x} - \delta_{\mathbf{x}'}), \qquad \mathbf{x}'\in\mathcal S,\ \mathbf{x}\notin\mathcal S,\ t\in(0,1),
\end{equation}
which moves a small amount of probability mass $t$ from a state $\mathbf{x}'$
already in the support onto a state $\mathbf{x}$ currently outside it. We expand
$\phi(\mathbb P_t)=\sum_{\mathbf a}c_{\mathbf a} H(\mathbf X^{\mathbf a})$ term by term. Throughout we use
\begin{equation*}
    h(p):=-p\ln p,\qquad h'(p)=-\ln p-1,\qquad
    p_{\mathbf a}:=\mathbb P^*(\mathbf x^{\mathbf a}),\qquad p'_{\mathbf a}:=\mathbb P^*(\mathbf x'^{\mathbf a}),
\end{equation*}
and we split the subsets according to whether the receiving marginal state $\mathbf{x}^{\mathbf a}$
is already in the support,
\begin{equation}
    A(\mathbf x):=\{\mathbf a\subseteq I_N:\ \mathbf x^{\mathbf a}\in\mathcal S^{\mathbf a}\},
    \qquad
    I_N\in A(\mathbf x)^{\mathrm c}\ \text{ (since } \mathbf x\notin\mathcal S).
    \label{eq:A-def}
\end{equation}
Note that $p'_{\mathbf a}>0$ for every $\mathbf a$, because $\mathbf x'\in\mathcal S$.
 
\paragraph{Change of each marginal entropy.}
Since $\mathbb P_t$ differs from $\mathbb P^*$ only at $\mathbf x$ and $\mathbf x'$,
the marginal over $\mathbf a$ changes at most at the two marginal states $\mathbf x^{\mathbf a}$
(gains $t$) and $\mathbf x'^{\mathbf a}$ (loses $t$). Writing
$\Delta H_{\mathbf a}:=H(\mathbf X^{\mathbf a})|_{\mathbb P_t}-H(\mathbf X^{\mathbf a})|_{\mathbb P^*}$, three
cases arise.
\begin{itemize}
    \item[(a)] $\mathbf{x}^{\mathbf a} = \mathbf{x}'^{\mathbf a}$. The moved atom maps to the same
    marginal state before and after, so the marginal is unchanged and
    $\Delta H_{\mathbf a}=0$.
    \item[(b)] $\mathbf{x}^{\mathbf a}\neq \mathbf{x}'^{\mathbf a}$, both in $\mathcal S^{\mathbf a}$. Both
    probabilities are strictly positive, so $h$ is smooth at both and an ordinary
    Taylor expansion applies:
    \begin{equation}
        \Delta H_{\mathbf a} = h(p_{\mathbf a}+t)-h(p_{\mathbf a})+h(p'_{\mathbf a}-t)-h(p'_{\mathbf a})
        = t\,\big[h'(p_{\mathbf a})-h'(p'_{\mathbf a})\big]+O(t^2)
        = t\,\big[\ln p'_{\mathbf a}-\ln p_{\mathbf a}\big]+O(t^2).
        \label{eq:dH-b}
    \end{equation}
    The constants $-1$ in $h'$ cancel because the mass gained by $\mathbf x^{\mathbf a}$
    equals the mass lost by $\mathbf x'^{\mathbf a}$. Eq.~\eqref{eq:dH-b} also gives
    $\Delta H_{\mathbf a}=0$ in case (a), where $p_{\mathbf a}=p'_{\mathbf a}$; hence it holds for
    every $\mathbf a\in A(\mathbf x)$.
    \item[(c)] $\mathbf{x}^{\mathbf a}\notin \mathcal S^{\mathbf a}$, i.e.\ $\mathbf a\notin A(\mathbf x)$
    (then necessarily $\mathbf x^{\mathbf a}\neq\mathbf x'^{\mathbf a}$). The receiving state starts
    at probability zero, where $h'(0^+)=+\infty$, so it cannot be Taylor-expanded;
    but its contribution is known exactly, $h(t)-h(0)=t\ln(1/t)$. Expanding only
    the donor side,
    \begin{equation}
        \Delta H_{\mathbf a} = h(t) + h(p'_{\mathbf a}-t)-h(p'_{\mathbf a})
        = t\ln\tfrac1t + t\,\big[\ln p'_{\mathbf a}+1\big]+O(t^2).
        \label{eq:dH-c}
    \end{equation}
    Here the constant $+1$ does not cancel: the donor side contributes it
    through $-h'(p'_{\mathbf a})$, while the receiving side, $h(t)$, has no linear term to
    cancel it.
\end{itemize}
Because $\mathcal S$ is finite, all $p_{\mathbf a},p'_{\mathbf a}$ with $\mathbf a\in A(\mathbf x)$ are
bounded away from zero, so the $O(t^2)$ remainders in
Eqs.~\eqref{eq:dH-b}--\eqref{eq:dH-c} are uniform (bounded by
$t^2/\min_{\mathbf a}\{p_{\mathbf a},p'_{\mathbf a}\}$ for $t$ small enough).
 
\paragraph{Weighted sum.}
Multiplying by $c_{\mathbf a}$ and summing, and noting that the term $c_{\mathbf a}\ln p'_{\mathbf a}$ appears
in both Eq.~\eqref{eq:dH-b} and Eq.~\eqref{eq:dH-c}, so it runs over \emph{all}
nonempty $\mathbf a\subseteq I_N$,
\begin{equation}
    \phi(\mathbb P_t)-\phi(\mathbb P^*)
    = t\ln\tfrac1t\sum_{\mathbf a\notin A(\mathbf x)}c_{\mathbf a}
    \;+\; t\Big[\sum_{\mathbf a\subseteq I_N}c_{\mathbf a}\ln p'_{\mathbf a}
    \;+\;\sum_{\mathbf a\notin A(\mathbf x)}c_{\mathbf a}
    \;-\;\sum_{\mathbf a\in A(\mathbf x)}c_{\mathbf a}\ln p_{\mathbf a}\Big] + O(t^2).
    \label{eq:dphi-raw}
\end{equation}
 
\paragraph{Stationarity removes the donor.}
The only dependence on the donor state $\mathbf x'$ is through
$\sum_{\mathbf a\subseteq I_N}c_{\mathbf a}\ln p'_{\mathbf a}$. Taking the logarithm of the self-consistent
stationarity condition at $\mathbf x'\in\mathcal S$,
$c_N\ln\mathbb P^*(\mathbf x')=-\sum_{\mathbf a\subset I_N}c_{\mathbf a}\ln\mathbb P^*(\mathbf x'^{\mathbf a})-c_N\ln\mathcal Z$,
and using Eq.~\eqref{eq:phi-extremal},
\begin{equation}
    \sum_{\mathbf a\subseteq I_N}c_{\mathbf a}\ln\mathbb P^*(\mathbf x'^{\mathbf a}) = -c_N\ln\mathcal Z = -\phi(\mathbb P^*),
    \qquad\text{for every }\mathbf x'\in\mathcal S .
    \label{eq:donor-const}
\end{equation}
This is precisely the content of stationarity on the support: all support states
share the same Lagrange multiplier. Substituting Eq.~\eqref{eq:donor-const} into
Eq.~\eqref{eq:dphi-raw} yields
\begin{equation}
    \phi(\mathbb P_t) - \phi(\mathbb P^*) = K(\mathbf{x})\, t\ln(1/t) + D(\mathbf x)\,t + O(t^2),
    \qquad
    K(\mathbf{x}) := \sum_{\mathbf a\notin A(\mathbf x)} c_{\mathbf a},
    \label{eq:K-def}
\end{equation}
\begin{equation}
    D(\mathbf x) := K(\mathbf x) - \phi(\mathbb P^*) - \sum_{\mathbf a\in A(\mathbf x)} c_{\mathbf a} \ln\mathbb P^*(\mathbf x^{\mathbf a}),
    \label{eq:D-def}
\end{equation}
where $K$ includes the term $\mathbf a=I_N$. Both coefficients depend only on the
receiving state $\mathbf x$, not on which $\mathbf x'\in\mathcal S$ supplied the
mass.
 
\paragraph{Interpretation.}
The partial derivative of $\phi$ with respect to the probability of a state
$\mathbf y$ is $\partial\phi/\partial\mathbb P(\mathbf y)=-\sum_{\mathbf a} c_{\mathbf a}\,[\ln\mathbb P(\mathbf y^{\mathbf a})+1]$.
At the donor $\mathbf x'$ it is finite and, by Eq.~\eqref{eq:donor-const}, equal
to $\phi(\mathbb P^*)-\sum_{\mathbf a} c_{\mathbf a}$ for every support state. At the receiving state
$\mathbf x$ the terms with $\mathbf a\notin A(\mathbf x)$ diverge; they are resolved by the
exact entropy of the new atom and produce the $K(\mathbf x)\,t\ln(1/t)$ term.
Dropping them leaves the finite part
$-\sum_{\mathbf a\in A(\mathbf x)}c_{\mathbf a}[\ln p_{\mathbf a}+1]$, and one checks directly that
\begin{equation*}
    D(\mathbf x)=\Big[\frac{\partial\phi}{\partial\mathbb P(\mathbf x)}\Big]_{\mathrm{finite}}
    -\frac{\partial\phi}{\partial\mathbb P(\mathbf x')} ,
\end{equation*}
i.e.\ $D$ is the ordinary directional derivative along
$\delta_{\mathbf x}-\delta_{\mathbf x'}$ once the divergent pieces have been
separated out. The extra $K(\mathbf x)$ inside $D$ is the uncancelled $+1$ of
case (c).
 
\paragraph{Consequences.}
Since $t\ln(1/t)>0$ for $t\in(0,1)$ and $t\ln(1/t)/t\to\infty$ as $t\to0^+$, the
first term dominates whenever $K(\mathbf x)\neq0$: it outweighs $D(\mathbf x)\,t$,
the $O(t^2)$ remainder, second-order moves inside the face and the mixed terms,
and the same holds for perturbations spreading mass over several states outside
$\mathcal S$. Only when $K(\mathbf x)=0$ does $D(\mathbf x)$ become the leading
coefficient.
 
\paragraph{What the sign of $K$ implies.}
Equation~\eqref{eq:K-def} determines the behavior of $\phi$ along every
direction leaving the face, but says nothing about directions inside it. It
therefore constrains, without fully determining, the nature of $\mathbb P^*$:
\begin{itemize}
    \item If $K(\mathbf{x})<0$ for every $\mathbf{x}\notin\mathcal S$, every
    perturbation that puts mass outside the support decreases $\phi$.
    $\mathbb P^*$ is then either a local maximum of the full simplex (if it is a
    local maximum within the face) or a saddle point (if $\phi$ increases along
    some direction within the face).
    \item If $K(\mathbf{x})>0$ for every $\mathbf{x}\notin\mathcal S$, symmetrically,
    $\mathbb P^*$ is either a local minimum or a saddle point.
    \item If $K(\mathbf{x})$ takes both signs across $\mathbf{x}\notin\mathcal S$,
    $\mathbb{P}^*$ is a saddle point of the full simplex, independently of the
    curvature inside the support.
    \item If $K(\mathbf x)=0$ for some $\mathbf x\notin\mathcal S$, the divergent
    term vanishes along that direction and the sign of $D(\mathbf x)$ decides; if
    $D(\mathbf x)=0$ as well, that direction must be analyzed at second order,
    together with the curvature inside the support.
\end{itemize}
In the first two cases, which of the two alternatives holds is decided by the
local curvature within $\Delta_{\mathcal S}$.
Stationarity on $\mathcal S$ alone does not settle it: for instance, for $N=3$
the labeling-symmetric measure with $c_1=3$, $c_2=c_3=-1$ (satisfying (i) and
(ii)) has $K=c_N<0$ at GXOR, yet $\phi$ increases along directions inside the
face, so GXOR is a saddle point of that measure.
 
We now evaluate $K(\mathbf x)$ for GXOR (Sec.~\ref{si:kkt-gxor}) and COPY
(Sec.~\ref{si:kkt-copy}).
 
\subsubsection{GXOR}
\label{si:kkt-gxor}
 
For the GXOR distribution every proper marginal has full support:
$\mathcal S^{\mathbf a} = \{0,1,\dots,q-1\}^{|\mathbf a|}$ for every $\mathbf a\subsetneq I_N$
(Sec.~\ref{si:extremals-xor}). Consequently, for any state $\mathbf{x}$ with
$\sum_{i=1}^{N} x_i \not\equiv 0 \pmod q$ (i.e., $\mathbf{x}\notin\mathcal S$), we
have $\mathbf{x}^{\mathbf a}\in\mathcal S^{\mathbf a}$ for every proper subset $\mathbf a$, and the only
subset contributing to Eq.~\eqref{eq:K-def} is $\mathbf a=I_N$ itself. Hence
\begin{equation}
    K(\mathbf{x}) = c_N \qquad \text{for every } \mathbf{x}\notin\mathcal S,
    \label{eq:K-xor}
\end{equation}
independent of $\mathbf{x}$ and of $q$. The divergent part therefore has a
single, uniform sign: for $c_N<0$, $\phi$ decreases along every direction
leaving the support, and GXOR can only be a local maximum or a saddle point;
for $c_N>0$, it can only be a local minimum or a saddle point. For the three
measures of interest:
\begin{itemize}
    \item $\Sigma$: $K=c_N=-N<0$ (maximum or saddle);
    \item $\Omega$: $K=c_N=N-2>0$ for $N\ge3$ (minimum or saddle);
    \item coI: $K=c_N=(-1)^{N+1}$ (minimum or saddle for $N$ odd, maximum or
    saddle for $N$ even).
\end{itemize}

 \subsubsection{$q$-ary COPY}
\label{si:kkt-copy}

For COPY the analysis is more involved. Every marginal on two or more
variables is supported on the diagonal, so a state
$\mathbf x\notin\mathcal S$ contributes to $K(\mathbf x)$ through every
subset on which it is not constant. Under labeling symmetry, $K$
depends only on the sizes $n_1,\dots,n_l$ of the groups of variables
that share a value in $\mathbf x$,
\begin{equation}
  K=C(N)-\sum_{j=1}^{l}C(n_j)\,,\qquad 2\leq l\leq\min(q,N)\,,
  \label{eq:K-copy}
\end{equation}
with $C(n)$ as in Eq.~\eqref{eq:qary_COPY}. Unlike for GXOR, $K$
therefore varies with the direction, and the set of possible directions
grows with $q$. For the co-information and the O-information,
$K<0$ along every direction, so COPY can only be a local maximum or a
saddle point. For the S-information, $K$ vanishes along some directions
when $N\geq4$, or when $N=3$ and $q\geq3$. Along these directions the
leading term is of second order and must be combined with the curvature
within the face. We do not pursue this case further here.
 
\newpage

\section{n-th variations of $\phi$}\label{si:nth-variation}
 
A labeling-symmetric measure $\phi=\sum_{\mathbf a}c_{\mathbf a}H(\mathbf X^{\mathbf a})$, with $c_{\mathbf a}=c_{|\mathbf a|}$ depending only on the size of the subset $\mathbf a\subseteq I_N=\{1,\ldots,N\}$, is a functional of the joint distribution $\mathbb P$ of $N$ discrete random variables. We are interested in its Taylor expansion in a normalization-preserving perturbation $\delta\mathbb P$ (i.e.\ $\sum_{\mathbf x}\delta\mathbb P(\mathbf x)=0$) around a reference distribution $\mathbb P$,
\begin{equation*}
\phi(\mathbb P+\delta\mathbb P) = \phi(\mathbb P) + \sum_{n=1}^\infty \delta^n\phi \: .
\end{equation*}
 
We derive the general term $\delta^n\phi$ in three stages, which expand the derivation of Methods~\ref{sec:nth_var}:
\begin{enumerate}
\item[(I)] We compute $\delta^n\phi$, for every order $n\geq2$, at an arbitrary reference distribution $\mathbb P>0$, with no assumption on the alphabets of the individual variables (Secs.~\ref{sec:var_derivative}--\ref{sec:var_general}).
\item[(II)] We set $\mathbb P=\mathbb U$ and write the perturbation through its relative deviation $\rho$. Every power of the alphabet size then cancels, and each entropy contributes the average $\mathbb E_{\mathbb U}[\rho_{\mathbf a}^{\,n}]$ (Sec.~\ref{sec:var_uniform}).
\item[(III)] For variables with a common $q$-ary alphabet, we expand $\rho$ in the discrete Fourier basis of $\mathbb Z_q^N$, in which these averages close, and obtain every term in terms of the order weights (Secs.~\ref{si:nth-fourier}--\ref{si:nth-uniform}). The quadratic ($n=2$) and cubic ($n=3$) terms follow as its two lowest cases (Secs.~\ref{si:hessian}--\ref{si:cubic}).
\end{enumerate}
 
\subsection{Functional derivatives of a single entropy term}\label{sec:var_derivative}
 
The $n$-th order term of the Taylor expansion of a functional $\phi(\mathbb P)$ around the reference distribution $\mathbb P$, in a perturbation $\delta\mathbb P$, is
\begin{equation}
\delta^n\phi = \frac1{n!}\sum_{\mathbf x_1,\ldots,\mathbf x_n\in\mathcal X}\frac{\delta^n\phi(\mathbb P)}{\delta\mathbb P(\mathbf x_1)\cdots\delta\mathbb P(\mathbf x_n)}\,\delta\mathbb P(\mathbf x_1)\cdots\delta\mathbb P(\mathbf x_n) \: ,
\label{eq:taylor_n}
\end{equation}
with the functional derivative evaluated at $\mathbb P$ itself.
Since $\phi=\sum_{\mathbf a}c_{\mathbf a}H(\mathbf X^{\mathbf a})$ is linear in the entropies, $\delta^n\phi=\sum_{\mathbf a}c_{\mathbf a}\,\delta^nH(\mathbf X^{\mathbf a})$, and it suffices to compute the $n$-th functional derivative of a single entropy $H(\mathbf X^{\mathbf a})=-\sum_{\mathbf y\in\mathcal X^{\mathbf a}}\mathbb P(\mathbf y)\ln\mathbb P(\mathbf y)$, a function of the marginal distribution of the variables in $\mathbf a$.
 
The marginal $\mathbb P(\mathbf x^{\mathbf a})=\sum_{\mathbf z:\mathbf z^{\mathbf a}=\mathbf x^{\mathbf a}}\mathbb P(\mathbf z)$ is a sum of some of the joint probabilities $\mathbb P(\mathbf z)$, so its functional derivative with respect to any one of them is the indicator that $\mathbf z$ is among those being summed:
\begin{equation}
\frac{\delta\,\mathbb P(\mathbf x^{\mathbf a})}{\delta\mathbb P(\mathbf z)} = \mathbbm{1}[\mathbf z^{\mathbf a}=\mathbf x^{\mathbf a}] \: .
\label{eq:fiber}
\end{equation}
Using $\delta H(\mathbf{X}^{\mathbf a})=-\sum_{\mathbf y}\big[\delta\mathbb P(\mathbf y)\ln\mathbb P(\mathbf y)+\delta\mathbb P(\mathbf y)\big]$ and Eq.~\eqref{eq:fiber}, the first derivative is
\begin{equation}
\frac{\delta H(\mathbf X^{\mathbf a})}{\delta\mathbb P(\mathbf x_1)} = -\ln\mathbb P(\mathbf x_1^{\mathbf a}) - 1 \: .
\label{eq:d1H}
\end{equation}
Differentiating once more with respect to $\mathbb P(\mathbf x_2)$, only the first term depends on the distribution, again through Eq.~\eqref{eq:fiber}:
\begin{equation}
\frac{\delta^2 H(\mathbf X^{\mathbf a})}{\delta\mathbb P(\mathbf x_1)\delta\mathbb P(\mathbf x_2)} = -\frac{\mathbbm{1}[\mathbf x_2^{\mathbf a}=\mathbf x_1^{\mathbf a}]}{\mathbb P(\mathbf x_1^{\mathbf a})} \: .
\label{eq:d2H}
\end{equation}
We now claim that, for every $n\geq2$,
\begin{equation}
\boxed{\ \frac{\delta^n H(\mathbf X^{\mathbf a})}{\delta\mathbb P(\mathbf x_1)\cdots\delta\mathbb P(\mathbf x_n)} = (-1)^{n-1}(n-2)!\ \frac{\mathbbm{1}[\mathbf x_1^{\mathbf a}=\cdots=\mathbf x_n^{\mathbf a}]}{\mathbb P(\mathbf x_1^{\mathbf a})^{n-1}}\ .}
\label{eq:dnH}
\end{equation}
This holds for $n=2$ by Eq.~\eqref{eq:d2H} (with $(-1)^1\cdot0!=-1$). Assume it holds for some $n\geq2$. The indicator $\mathbbm{1}[\mathbf x_1^{\mathbf a}=\cdots=\mathbf x_n^{\mathbf a}]$ is fixed once the states are fixed and does not depend on $\mathbb P$, so differentiating once more with respect to $\mathbb P(\mathbf x_{n+1})$ acts only on the power of $\mathbb P(\mathbf x_1^{\mathbf a})$, again through Eq.~\eqref{eq:fiber}:
\begin{eqnarray*}
\frac{\delta^{n+1}H(\mathbf X^{\mathbf a})}{\delta\mathbb P(\mathbf x_1)\cdots\delta\mathbb P(\mathbf x_{n+1})}
&=& (-1)^{n-1}(n-2)!\ \mathbbm{1}[\mathbf x_1^{\mathbf a}=\cdots=\mathbf x_n^{\mathbf a}]\cdot\big[-(n-1)\big]\,\mathbb P(\mathbf x_1^{\mathbf a})^{-n}\cdot\mathbbm{1}[\mathbf x_{n+1}^{\mathbf a}=\mathbf x_1^{\mathbf a}] \\
&=& (-1)^n(n-1)!\ \frac{\mathbbm{1}[\mathbf x_1^{\mathbf a}=\cdots=\mathbf x_{n+1}^{\mathbf a}]}{\mathbb P(\mathbf x_1^{\mathbf a})^n} \: ,
\end{eqnarray*}
where the two indicators multiply to the indicator that all $n+1$ states agree. This is Eq.~\eqref{eq:dnH} with $n\to n+1$, completing the induction.
 
\subsection{The general $n$-th variation, at any distribution}\label{sec:var_general}
 
Substituting Eq.~\eqref{eq:dnH} into Eq.~\eqref{eq:taylor_n} for a single entropy,
\begin{equation*}
\delta^nH(\mathbf{X}^{\mathbf a}) = \frac{(-1)^{n-1}(n-2)!}{n!}\sum_{\mathbf x_1,\ldots,\mathbf x_n}\mathbbm{1}[\mathbf x_1^{\mathbf a}=\cdots=\mathbf x_n^{\mathbf a}]\,\frac{\delta\mathbb P(\mathbf x_1)\cdots\delta\mathbb P(\mathbf x_n)}{\mathbb P(\mathbf x_1^{\mathbf a})^{n-1}} \: .
\end{equation*}
Split the joint state space as $\mathcal X=\mathcal X^{\mathbf a}\times\mathcal X^{\mathbf a^c}$. For a fixed value $\mathbf y\in\mathcal X^{\mathbf a}$ on which all $n$ states must agree, the remaining coordinates of $\mathbf x_1,\ldots,\mathbf x_n$ are free and independent, so the $n$-fold sum factors:
\begin{equation*}
\sum_{\mathbf x_1,\ldots,\mathbf x_n:\ \mathbf x_i^{\mathbf a}=\mathbf y\ \forall i}\delta\mathbb P(\mathbf x_1)\cdots\delta\mathbb P(\mathbf x_n) = \Big[\delta\mathbb P^{(\mathbf a)}(\mathbf y)\Big]^n \: , \qquad \delta\mathbb P^{(\mathbf a)}(\mathbf y)\equiv\sum_{\mathbf z\in\mathcal X^{\mathbf a^c}}\delta\mathbb P(\mathbf y,\mathbf z) \: ,
\end{equation*}
the induced perturbation of the marginal distribution of $\mathbf a$. Using $(n-2)!/n!=1/[n(n-1)]$, and summing over $\mathbf a$ with coefficients $c_{\mathbf a}$, we obtain the general $n$-th variation of $\phi$, exact at any distribution $\mathbb P>0$ and for any alphabets:
\begin{equation}
\delta^n\phi = \frac{(-1)^{n-1}}{n(n-1)}\sum_{\mathbf a}c_{\mathbf a}\sum_{\mathbf y\in\mathcal X^{\mathbf a}}\frac{\big[\delta\mathbb P^{(\mathbf a)}(\mathbf y)\big]^n}{\mathbb P(\mathbf y)^{n-1}} \: , \qquad n\geq2 \: ,
\label{eq:dnphi_general}
\end{equation}
which is Eq.~\eqref{eq:nth-general} of the Methods. The $n$-th order response of $\phi$ is thus set by how the perturbation changes the marginal of each subset, raised to the $n$-th power and divided by the marginal probability to the power $n-1$, summed with the coefficients that define $\phi$.
 
\subsection{Reduction at the uniform distribution}\label{sec:var_uniform}
 
From now on the reference distribution is the uniform distribution, $\mathbb U(\mathbf x)=q^{-N}$, with $q$ states per variable. We describe the perturbed distribution $\mathbb U+\delta\mathbb P$ through its relative deviation from uniformity, $\rho=\delta\mathbb P/\mathbb U=q^N\delta\mathbb P$ (Eq.~\eqref{eq:rho} of the Methods), and the perturbation of each marginal through the relative deviation of that marginal,
\begin{equation*}
\rho_{\mathbf a}(\mathbf y)=\frac{\delta\mathbb P^{(\mathbf a)}(\mathbf y)}{\mathbb U(\mathbf y)}
=\frac{1}{q^{N-|\mathbf a|}}\sum_{\mathbf z\in\mathcal X^{\mathbf a^c}}\rho(\mathbf y,\mathbf z)\,,
\end{equation*}
the average of $\rho$ over the variables outside $\mathbf a$ (Eq.~\eqref{eq:rho-marginal} of the Methods). Every marginal of $\mathbb U$ is uniform, $\mathbb U(\mathbf y)=q^{-|\mathbf a|}$, and $\delta\mathbb P^{(\mathbf a)}(\mathbf y)=q^{-|\mathbf a|}\rho_{\mathbf a}(\mathbf y)$, so the inner sum of Eq.~\eqref{eq:dnphi_general} becomes
\begin{equation*}
\sum_{\mathbf y\in\mathcal X^{\mathbf a}}\frac{\big[q^{-|\mathbf a|}\rho_{\mathbf a}(\mathbf y)\big]^n}{q^{-(n-1)|\mathbf a|}}
=\frac{1}{q^{|\mathbf a|}}\sum_{\mathbf y\in\mathcal X^{\mathbf a}}\rho_{\mathbf a}(\mathbf y)^n
=\mathbb E_{\mathbb U}\big[\rho_{\mathbf a}^{\,n}\big]\,.
\end{equation*}
Every power of $q$ cancels, and
\begin{equation}
\delta^n\phi\big|_{\mathbb U}=\frac{(-1)^{n-1}}{n(n-1)}\sum_{\mathbf a\subseteq I_N}c_{\mathbf a}\,\mathbb E_{\mathbb U}\big[\rho_{\mathbf a}^{\,n}\big]\,,\qquad n\geq2\,,
\label{eq:si-nth-rho}
\end{equation}
which is Eq.~\eqref{eq:nth-rho} of the Methods. At any other reference distribution, the factor $\mathbb P(\mathbf y)^{1-n}$ in Eq.~\eqref{eq:dnphi_general} depends on $\mathbf y$, and the Fourier sums of Sec.~\ref{si:nth-uniform} do not close.
 
The term $n=1$, omitted so far, vanishes at $\mathbb U$. By Eq.~\eqref{eq:d1H}, $\delta\phi=\sum_{\mathbf a}c_{\mathbf a}\sum_{\mathbf x}\delta\mathbb P(\mathbf x)\big[-\ln\mathbb U(\mathbf x^{\mathbf a})-1\big]$, and at $\mathbb U$ the bracket is the constant $|\mathbf a|\ln q-1$, so $\delta\phi=\sum_{\mathbf a}c_{\mathbf a}(|\mathbf a|\ln q-1)\sum_{\mathbf x}\delta\mathbb P(\mathbf x)=0$ by normalization. At a generic reference distribution, $\delta\phi$ need not vanish.
 
\subsection{The discrete Fourier basis on \texorpdfstring{$\mathbb Z_q^N$}{Zq\^{}N}}\label{si:nth-fourier}
 
To evaluate the averages in Eq.~\eqref{eq:si-nth-rho}, we view the common alphabet $\{0,\ldots,q-1\}$ as the cyclic group $\mathbb Z_q$ under addition modulo $q$, which makes the joint state space the group $\mathbb Z_q^N$. For $\mathbf r\in\mathbb Z_q^N$, the characters of this group are
\begin{equation*}
\chi_{\mathbf r}(\mathbf x) = \omega^{\mathbf r\cdot\mathbf x} \: , \qquad \omega=e^{2\pi i/q} \: , \qquad \mathbf r\cdot\mathbf x=\sum_{i=1}^N r_ix_i\ (\mathrm{mod}\ q) \: .
\end{equation*}
They satisfy $\chi_{\mathbf r}\chi_{\mathbf s}=\chi_{\mathbf r+\mathbf s}$ and $\overline{\chi_{\mathbf s}}=\chi_{-\mathbf s}$. We use one elementary fact repeatedly, and for completeness we also prove it.
\begin{lemma}[character sum]\label{lem:character-sum}
For any subset $\mathbf b\subseteq I_N$ and any $\mathbf s\in\mathbb Z_q^N$,
\begin{equation}
\sum_{\mathbf z\in\mathcal X^{\mathbf b}}\chi_{\mathbf s}(\mathbf z) = \left\{\begin{array}{cl} q^{|\mathbf b|} & \text{if } s_i=0 \text{ for every } i\in\mathbf b \: , \\ 0 & \text{otherwise.}\end{array}\right.
\label{eq:lemma}
\end{equation}
\end{lemma}
\begin{proof}
Since $\chi_{\mathbf s}(\mathbf z)=\prod_{i\in\mathbf b}\omega^{s_iz_i}$ factors over coordinates, the sum over $\mathbf z\in\mathcal X^{\mathbf b}=\{0,\ldots,q-1\}^{|\mathbf b|}$ factors into a product of $|\mathbf b|$ single-coordinate sums, $\prod_{i\in\mathbf b}\big(\sum_{z_i=0}^{q-1}\omega^{s_iz_i}\big)$. If $s_i=0$, that factor is $\sum_{z_i}1=q$. If $s_i\neq0$, let $\alpha=\omega^{s_i}\neq1$ (since $\omega$ is a primitive $q$-th root of unity and $0<s_i<q$); the finite geometric series gives $\sum_{z_i=0}^{q-1}\alpha^{z_i}=(\alpha^q-1)/(\alpha-1)=0$, because $\alpha^q=(\omega^q)^{s_i}=1$. So the product is $q^{|\mathbf b|}$ if $s_i=0$ for every $i\in\mathbf b$, and $0$ as soon as one coordinate in $\mathbf b$ has $s_i\neq0$.
\end{proof}
 
Taking $\mathbf b=I_N$ gives the orthogonality of the characters, $\mathbb E_{\mathbb U}[\chi_{\mathbf r}\overline{\chi_{\mathbf s}}]=\delta_{\mathbf r,\mathbf s}$, so they form an orthonormal basis of the complex functions on $\mathbb Z_q^N$, and
\begin{equation}
\rho(\mathbf x)=\sum_{\mathbf r\neq\mathbf 0}\hat\rho(\mathbf r)\,\chi_{\mathbf r}(\mathbf x)\,,\qquad
\hat\rho(\mathbf r) = \mathbb E_{\mathbb U}\big[\rho\,\overline{\chi_{\mathbf r}}\big]=\mathbb E_{\mathbb P}\big[\overline{\chi_{\mathbf r}}\big] \: , \qquad \mathbf r\neq\mathbf 0 \: ,
\label{eq:si-rho}
\end{equation}
as in Eq.~\eqref{eq:rho} of the Methods. Normalization gives $\hat\rho(\mathbf 0)=0$, and since $\rho$ is real, $\hat\rho(-\mathbf r)=\overline{\hat\rho(\mathbf r)}$.
  
\subsection{The marginal identity}\label{sec:var_marginal}
 
For any subset $\mathbf a\subseteq I_N$, the relative deviation of the marginal keeps the components supported inside $\mathbf a$ and discards all others:
\begin{equation}
\rho_{\mathbf a}(\mathbf y) = \sum_{\mathbf r:\,a(\mathbf r)\subseteq\mathbf a}\hat\rho(\mathbf r)\,\chi_{\mathbf r}(\mathbf y) \: , \qquad \mathbf y\in\mathcal X^{\mathbf a} \: .
\label{eq:marg_fourier}
\end{equation}
Indeed, writing $\mathbf x=(\mathbf y,\mathbf z)$ with $\mathbf y\in\mathcal X^{\mathbf a}$ and $\mathbf z\in\mathcal X^{\mathbf a^c}$, and using $\chi_{\mathbf r}(\mathbf y,\mathbf z)=\chi_{\mathbf r}(\mathbf y,\mathbf 0)\,\chi_{\mathbf r}(\mathbf 0,\mathbf z)$, with $\chi_{\mathbf r}(\mathbf y)\equiv\chi_{\mathbf r}(\mathbf y,\mathbf 0)$,
\begin{equation*}
\rho_{\mathbf a}(\mathbf y)=\frac{1}{q^{N-|\mathbf a|}}\sum_{\mathbf z\in\mathcal X^{\mathbf a^c}}\sum_{\mathbf r}\hat\rho(\mathbf r)\,\chi_{\mathbf r}(\mathbf y,\mathbf z)
=\sum_{\mathbf r}\hat\rho(\mathbf r)\,\chi_{\mathbf r}(\mathbf y)\,\frac{1}{q^{N-|\mathbf a|}}\sum_{\mathbf z\in\mathcal X^{\mathbf a^c}}\chi_{\mathbf r}(\mathbf 0,\mathbf z) \: .
\end{equation*}
By Lemma~\ref{lem:character-sum}, with $\mathbf b=\mathbf a^c$, the last factor is one if $\mathbf r$ vanishes on every variable outside $\mathbf a$, that is, if $a(\mathbf r)\subseteq\mathbf a$, and zero otherwise. This is Eq.~\eqref{eq:marginal-fourier} of the Methods, written for the relative deviation.
 
\subsection{Closing the sum}\label{si:nth-uniform}
 
Raising Eq.~\eqref{eq:marg_fourier} to the $n$-th power and using $\chi_{\mathbf r_1}\cdots\chi_{\mathbf r_n}=\chi_{\mathbf r_1+\cdots+\mathbf r_n}$,
\begin{equation*}
\rho_{\mathbf a}^{\,n} = \sum_{\substack{\mathbf r_1,\ldots,\mathbf r_n\neq\mathbf 0\\ a(\mathbf r_i)\subseteq\mathbf a}}\hat\rho(\mathbf r_1)\cdots\hat\rho(\mathbf r_n)\,\chi_{\mathbf r_1+\cdots+\mathbf r_n} \: ,
\end{equation*}
a sum of products of $n$ coefficients, each multiplied by a character. The sum $\mathbf s=\mathbf r_1+\cdots+\mathbf r_n$ is supported in $\mathbf a$, so by Lemma~\ref{lem:character-sum} with $\mathbf b=\mathbf a$, $\mathbb E_{\mathbb U}[\chi_{\mathbf s}]=1$ if $\mathbf s=\mathbf 0$ and $0$ otherwise. Averaging therefore keeps only the closed tuples, those whose directions cancel,
\begin{equation*}
\mathbb E_{\mathbb U}\big[\rho_{\mathbf a}^{\,n}\big] = \sum_{\substack{\mathbf r_1,\ldots,\mathbf r_n\neq\mathbf 0,\ a(\mathbf r_i)\subseteq\mathbf a\\ \mathbf r_1+\cdots+\mathbf r_n=\mathbf 0\,(\mathrm{mod}\ q)}}\hat\rho(\mathbf r_1)\cdots\hat\rho(\mathbf r_n) \: .
\end{equation*}

We insert this into Eq.~\eqref{eq:si-nth-rho} and exchange the order of summation. For a fixed closed tuple, requiring all $n$ supports to lie in $\mathbf a$ is the same as requiring $\mathbf a\supseteq S$, where $S=a(\mathbf r_1)\cup\cdots\cup a(\mathbf r_n)$ is the joint support of the tuple. The tuple thus appears in the term of every subset $\mathbf a\supseteq S$. A set of size $m=|S|$ has $\binom{N-m}{k-m}$ supersets of size $k$, and by labeling symmetry each has coefficient $c_k$, so the tuple is weighted by
\begin{equation*}
\sum_{\mathbf a\supseteq S}c_{\mathbf a} = \sum_{k=m}^N c_k\binom{N-m}{k-m} = -\lambda_m \: ,
\end{equation*}
with $\lambda_m$ the order weights of Eq.~\eqref{eq:lam_general} of the main text. This gives the $n$-th variation of $\phi$ at the uniform distribution,
\begin{equation}
\boxed{\ \delta^n\phi\big|_{\mathbb U} = \frac{(-1)^{n}}{n(n-1)}\sum_{\substack{\mathbf r_1,\ldots,\mathbf r_n\neq\mathbf 0\\ \mathbf r_1+\cdots+\mathbf r_n=\mathbf 0\,(\mathrm{mod}\ q)}}\lambda_{|a(\mathbf r_1)\cup\cdots\cup a(\mathbf r_n)|}\ \hat\rho(\mathbf r_1)\cdots\hat\rho(\mathbf r_n)\ } \: , \qquad n\geq2 \: ,
\label{eq:dnphi_final}
\end{equation}
which is Eq.~\eqref{eq:nth-uniform} of the main text. The order weights govern every order: each closed tuple is weighted by the order weight of the number of variables it involves jointly, whatever the weights $\mathrm{wt}(\mathbf r_i)$ of the directions that form it. What changes with $n$ is only how many directions must close, the sign $(-1)^n$ and the prefactor $1/[n(n-1)]$. The order weights do not depend on $q$, which enters only through the number of directions on each subset.
 
\subsection{Local curvature: the Hessian ($n=2$)}\label{si:hessian}
 
For $n=2$, the constraint $\mathbf r_1+\mathbf r_2=\mathbf 0$ forces $\mathbf r_2=-\mathbf r_1$, and $a(-\mathbf r_1)=a(\mathbf r_1)$. Writing $\mathbf r\equiv\mathbf r_1$ and using $\hat\rho(-\mathbf r)=\overline{\hat\rho(\mathbf r)}$, Eq.~\eqref{eq:dnphi_final} gives
\begin{equation}
\delta^2\phi = \frac{1}2\sum_{\mathbf r\neq\mathbf 0}\lambda_{\mathrm{wt}(\mathbf r)}\,\big|\hat\rho(\mathbf r)\big|^2 \: ,
\label{eq:d2phi}
\end{equation}
which is Eq.~\eqref{eq:uni_var_Phi} of the main text. Two consequences follow. First, using $\binom{N-1}{k-1}=\frac kN\binom Nk$, the dependency property (ii), $c_N=-\sum_{k=1}^{N-1}\frac kN\binom Nkc_k$, makes $\lambda_1=0$: perturbing only the single-variable marginals (the directions with $\mathrm{wt}(\mathbf r)=1$) does not change $\phi$ at second order, as required of a measure of interdependence. Second, the order weights fix the curvature of $\phi$ at $\mathbb U$: positive along the directions of weight $m$ with $\lambda_m>0$, negative where $\lambda_m<0$, and flat where $\lambda_m=0$. Along flat directions, the nature of $\mathbb U$ is decided by the higher variations (Sec.~\ref{si:cubic}).
 
\subsection{Local curvature asymmetry: the cubic term ($n=3$)}\label{si:cubic}
 
For $n=3$, Eq.~\eqref{eq:dnphi_final} gives
\begin{equation}
\delta^3\phi = -\frac{1}6\sum_{\substack{\mathbf r,\mathbf r',\mathbf r''\neq\mathbf 0\\ \mathbf r+\mathbf r'+\mathbf r''=\mathbf 0}}\lambda_{|a(\mathbf r)\cup a(\mathbf r')\cup a(\mathbf r'')|}\,\hat\rho(\mathbf r)\,\hat\rho(\mathbf r')\,\hat\rho(\mathbf r'') \: ,
\label{eq:d3phi}
\end{equation}
which is Eq.~\eqref{eq:cubic} of the main text. Unlike the quadratic term, it is not diagonal: any three non-zero directions contribute as soon as they close, whatever their individual weights, with a weight fixed only by the number of variables their union involves. As a check, the joint entropy $\phi=H(\mathbf X)$ ($c_N=1$, $c_k=0$ otherwise) has $\lambda_m=-1$ for every $m$, so $\delta^3H(\mathbf X)=\frac{1}6\sum_{\mathbf r+\mathbf r'+\mathbf r''=\mathbf 0}\hat\rho(\mathbf r)\hat\rho(\mathbf r')\hat\rho(\mathbf r'')$, the cubic term of $H(\mathbb P)=N\ln q-D_{\mathrm{KL}}(\mathbb P\,\|\,\mathbb U)$ expanded directly to third order.
 
As a worked application, take the O-information ($c_1=1$,
$c_{N-1}=-1$, $c_N=N-2$) under a perturbation that biases every
pairwise Fourier direction equally, $\hat\rho(\mathbf r)=\alpha$
for every $\mathrm{wt}(\mathbf r)=2$, with $\alpha$ real, and
$\hat\rho(\mathbf r)=0$ otherwise. To evaluate Eq.~\eqref{eq:d3phi} we
need the ordered triples of directions of weight two that close,
$\mathbf r+\mathbf r'+\mathbf r''=\mathbf 0$, and the number of
variables each of them involves.
 
\emph{Which triples close.} Closure holds separately at each variable:
$r_i+r'_i+r''_i\equiv0\pmod q$ for every $i$. A variable that is
non-zero in only one of the three directions cannot satisfy this, so
every variable in the joint support must be non-zero in at least two of
them. Three directions of weight two have six non-zero entries in
total, so a joint support of $m$ variables requires $2m\leq6$. Only two
configurations are possible: the three directions lie on the same pair
of variables ($m=2$), or on the three pairs of a triangle ($m=3$). A
mixed configuration, such as two directions on $\{i,j\}$ and one on
$\{j,k\}$, leaves the variable $k$ in a single direction and does not
close.
 
\emph{Same pair, $m=2$.} If the three directions lie on $\{i,j\}$, each
of the two variables carries three non-zero entries that must sum to
zero. For $q=2$ the only non-zero entry is $1$, and $1+1+1\equiv1$, so
no such triple exists. For $q\geq3$ they do exist, for instance
$(1,1,0,\dots)+(1,1,0,\dots)+(1,1,0,\dots)\equiv\mathbf 0$ for $q=3$.
These triples are weighted by $\lambda_2$, which vanishes
for the O-information, so they do not contribute here. For a measure
with $\lambda_2\neq0$ they would: they are the cubic term of the mutual
information of the pair.
 
\emph{Triangle, $m=3$.} If the directions lie on $\{i,j\}$, $\{i,k\}$
and $\{j,k\}$, each variable is shared by exactly two of them, and
closure requires the two entries to sum to zero modulo $q$, that is,
the second is $-r\equiv q-r$ if the first is $r$:
\begin{equation*}
\begin{array}{l|ccc}
 & i & j & k\\ \hline
\mathbf r\ \text{on}\ \{i,j\} & r_i & r_j & 0\\
\mathbf r'\ \text{on}\ \{i,k\} & -r_i & 0 & r'_k\\
\mathbf r''\ \text{on}\ \{j,k\} & 0 & -r_j & -r'_k
\end{array}
\end{equation*}
The entries $r_i$, $r_j$ and $r'_k$ can be any non-zero residues, and
the remaining three are then fixed. Each triangle therefore carries
$(q-1)^3$ closed triples, for instance
$(1,2,0)+(2,0,1)+(0,1,2)\equiv\mathbf 0$ for $q=3$, and a single one
for $q=2$, $(1,1,0)+(1,0,1)+(0,1,1)$. Since the three directions have
different supports they are distinct, and each closed triple appears in
$3!=6$ orderings in the sum of Eq.~\eqref{eq:d3phi}.
 
\emph{Result.} There are $\binom N3$ triangles, each closed triple
contributes $\alpha^3$, and its weight is
\begin{equation*}
\lambda_3 = -\Big[c_{N-1}\binom{N-3}{N-4}+c_N\binom{N-3}{N-3}\Big] = -\big[-(N-3)+(N-2)\big] = -1 \: ,
\end{equation*}
independent of $N$. Eq.~\eqref{eq:d3phi} then gives
\begin{equation*}
\delta^3\Omega=-\frac16\cdot\binom N3\cdot6\,(q-1)^3\cdot\lambda_3\cdot\alpha^3
=(q-1)^3\binom N3\,\alpha^3\,,
\end{equation*}
which reduces to $\binom N3\alpha^3$ for Boolean variables. The
second variation vanishes along this perturbation
(Eq.~\eqref{eq:d2phi}, with $\lambda_2=0$), so the cubic term is the
leading one: the O-information increases for $\alpha>0$ and
decreases for $\alpha<0$, and the uniform distribution is a
saddle of $\Omega$ along the pairwise directions, not a local maximum.

\newpage

\section{Expansion around an arbitrary product distribution}
\label{si:efron-stein}
 
The local analysis of the main text takes the uniform distribution as
reference and the characters of $\mathbb Z_q^N$ as basis. Neither is
essential. This section shows that the same expansion, with the same
order weights, holds around any product distribution, for variables
with any marginals and with different numbers of states. The Fourier
basis is replaced by the Efron--Stein
decomposition~\cite{Hoeffding1948,Efron1981}, and the closure
rule for tuples of directions takes a more general form.
 
\subsection{The Efron--Stein decomposition}
 
Let $\mathbb Q=\prod_i\mathbb Q_i$ be a product distribution with full
support, where variable $i$ has $q_i$ states, and let
$\mathbb E_{\mathbb Q}$ denote the average over it. For a function $f$ of the state $\mathbf x$ of the $N$ variables and a
subset $\mathbf a\subseteq I_N$, we write
$\mathbb E_{\mathbb Q}[f\,|\,\mathbf x^{\mathbf a}]$ for the average of
$f$ over the variables outside $\mathbf a$, with those of $\mathbf a$
held fixed,
\begin{equation*}
  \mathbb E_{\mathbb Q}[f\,|\,\mathbf x^{\mathbf a}]
  =\sum_{\mathbf x^{\mathbf a^c}}f(\mathbf x^{\mathbf a},\mathbf x^{\mathbf a^c})
  \prod_{i\notin\mathbf a}\mathbb Q_i(x_i)\,.
\end{equation*}
 
A classical result, the Hoeffding decomposition~\cite{Hoeffding1948,Efron1981}, also known as the ANOVA
decomposition (see Sec.~8.3 of Ref.~\cite{ODonnell2014}), states that any real
function $f$ of $\mathbf x$ can be written in a unique way as
\begin{equation}
  f=\sum_{S\subseteq I_N}f_S\,,
  \label{eq:S-es}
\end{equation}
where each component $f_S$ (i) depends only on the variables of $S$, and
(ii) averages to zero over any single variable of $S$ when the others
are held fixed,
$\sum_{x_i}\mathbb Q_i(x_i)\,f_S(\mathbf x)=0$ for every $i\in S$.
The component $f_\emptyset$ is the average of $f$, $f_{\{i\}}$ is the
part of $f$ that depends on $x_i$ alone, $f_{\{i,j\}}$ the part that
depends jointly on $x_i$ and $x_j$ and is not the sum of two
single-variable parts, and so on. Explicitly,
$f_S=\sum_{\mathbf a\subseteq S}(-1)^{|S|-|\mathbf a|}\,\mathbb E_{\mathbb Q}[f\,|\,\mathbf x^{\mathbf a}]$.
The following properties, proved in the same reference, are the ones we
use:
\begin{itemize}
  \item they are orthogonal,
  $\mathbb E_{\mathbb Q}[f_S\,g_T]=0$ for $S\neq T$;
  \item averaging over the variables outside a subset $\mathbf a$ keeps
  the components supported inside it,
  $\mathbb E_{\mathbb Q}[f\,|\,\mathbf x^{\mathbf a}]=\sum_{S\subseteq\mathbf a}f_S$;
  \item the average of a product
  $\mathbb E_{\mathbb Q}[f_{S_1}g_{S_2}\cdots h_{S_n}]$ vanishes unless
  every variable of $S_1\cup\dots\cup S_n$ belongs to at least two of
  the sets, because averaging over a variable that appears in a single
  factor gives zero.
\end{itemize}
For $\mathbb Q=\mathbb U$, the component $f_S$ is the sum of the Fourier
terms whose support is exactly $S$,
$f_S=\sum_{a(\mathbf r)=S}\hat f(\mathbf r)\chi_{\mathbf r}$. The support
$a(\mathbf r)$ and the weight $\mathrm{wt}(\mathbf r)$ of the main text
become the set $S$ and its size.
 
\subsection{An exact identity}
 
For any distribution $\mathbb P$ and any subset $\mathbf a$, let
$\mathbb P^{(\mathbf a)}$ and
$\mathbb Q^{(\mathbf a)}=\prod_{i\in\mathbf a}\mathbb Q_i$ be the
marginals. Since the logarithm of $\mathbb Q^{(\mathbf a)}$ is a sum
over the variables of $\mathbf a$,
\begin{equation}
  H(\mathbf X^{\mathbf a})
  =-D_{\rm KL}\big(\mathbb P^{(\mathbf a)}\,\|\,\mathbb Q^{(\mathbf a)}\big)
  +\sum_{i\in\mathbf a}h_i\,,
  \qquad
  h_i=-\sum_{x_i}\mathbb P(x_i)\ln\mathbb Q_i(x_i)\,,
  \label{eq:S-es-entropy}
\end{equation}
where $h_i$ is the cross-entropy between the marginal of $X_i$ under
$\mathbb P$ and $\mathbb Q_i$. Inserting this in $\phi$, the last term
contributes
\begin{equation*}
  \sum_{\mathbf a}c_{|\mathbf a|}\sum_{i\in\mathbf a}h_i
  =\sum_{i}h_i\sum_{k=1}^{N}c_k\binom{N-1}{k-1}
  =-\lambda_1\sum_i h_i=0\,,
\end{equation*}
since each variable belongs to $\binom{N-1}{k-1}$ subsets of size $k$,
and $\lambda_1=0$ by condition~(ii) of the main text. Any term that is a
sum of single-variable quantities cancels in the same way, whatever
their values. Hence
\begin{equation}
  \phi(\mathbb P)=-\sum_{\mathbf a}c_{|\mathbf a|}\,
  D_{\rm KL}\big(\mathbb P^{(\mathbf a)}\,\|\,\mathbb Q^{(\mathbf a)}\big)
  \label{eq:S-es-kl}
\end{equation}
for every product distribution $\mathbb Q$ with full support. Each
divergence vanishes, together with its first variation, at
$\mathbb P=\mathbb Q$: every product distribution is a zero and a
stationary point of every measure of the class.
 
\subsection{The expansion}
 
Let $\rho=\mathbb P/\mathbb Q-1$ be the relative deviation, with
components $\rho_S$ (Eq.~\eqref{eq:S-es}). The relative deviation of
the marginal on $\mathbf a$ is
$\mathbb E_{\mathbb Q}[\rho\,|\,\mathbf x^{\mathbf a}]
=\sum_{S\subseteq\mathbf a}\rho_S$, the counterpart of
Eq.~\eqref{eq:marginal-fourier}: marginalization keeps the components
supported inside $\mathbf a$. Expanding
$(1+\rho)\ln(1+\rho)-\rho=\sum_{n\geq2}(-1)^n\rho^n/n(n-1)$ in each
divergence of Eq.~\eqref{eq:S-es-kl} and collecting the terms by the
union of their supports, as in Methods~\ref{sec:nth_var}, gives
\begin{equation}
  \kappa_S=\sum_{n\geq2}\frac{(-1)^n}{n(n-1)}
  \sum_{S_1\cup\dots\cup S_n=S}
  \mathbb E_{\mathbb Q}\big[\rho_{S_1}\cdots\rho_{S_n}\big]\,,
  \label{eq:S-es-kappa}
\end{equation}
and therefore
\begin{equation}
  \phi(\mathbb P)=\sum_{n\geq2}\frac{(-1)^n}{n(n-1)}
  \sum_{S_1,\dots,S_n}\lambda_{|S_1\cup\dots\cup S_n|}\;
  \mathbb E_{\mathbb Q}\big[\rho_{S_1}\cdots\rho_{S_n}\big]\,,
  \label{eq:S-es-phi}
\end{equation}
with the order weights $\lambda_m$ of Eq.~\eqref{eq:lam_general}. These
are Eqs.~\eqref{eq:kappa-series} and~\eqref{eq:nth-uniform} of the main
text with components in place of Fourier directions. The series
converges when $\|\rho\|_\infty\leq 1$, that is
$0<\mathbb P(\mathbf x)\leq 2\,\mathbb Q(\mathbf x)$, as in
Methods~\ref{sec:nth_var}.
 
\paragraph{Second order.} By orthogonality, the term $n=2$ is
\begin{equation}
  \phi(\mathbb P)\simeq\frac12\sum_{m=2}^{N}\lambda_m\,\chi^2_m\,,
  \qquad
  \chi^2_m=\sum_{|S|=m}\mathbb E_{\mathbb Q}\big[\rho_S^2\big]\,,
  \label{eq:S-es-second}
\end{equation}
which is Eq.~\eqref{eq:phi-chi2}. The order profile now splits the
$\chi^2$ divergence of $\mathbb P$ from $\mathbb Q$,
$\sum_m\chi^2_m=\mathbb E_{\mathbb Q}[\rho^2]$. The curvature of every
measure at every product distribution is thus given by the same order
weights: they do not depend on the marginals, nor on the numbers of
states. The component of order one does not contribute, since
$\lambda_1=0$, so $\mathbb Q$ need not have the marginals of
$\mathbb P$. Choosing $\mathbb Q=\prod_i\mathbb P(x_i)$ removes that
component altogether, and Eq.~\eqref{eq:S-es-kl} then expresses $\phi$
through the total correlations of the subsets.
 
\paragraph{Higher orders: the selection rule.}
A tuple $(S_1,\dots,S_n)$ contributes to Eq.~\eqref{eq:S-es-phi}
through the average
$\mathbb E_{\mathbb Q}[\rho_{S_1}\cdots\rho_{S_n}]$. Since $\mathbb Q$
is a product, this average can be taken one variable at a time. If a
variable $i$ belongs to only one of the sets, say $S_1$, the other
factors do not depend on $x_i$, and the average of $\rho_{S_1}$ over
$x_i$ vanishes by the defining property of the components. A tuple
therefore contributes only if every variable of
$S_1\cup\dots\cup S_n$ belongs to at least two of the sets. This is the
general form of the closure rule. For $n=3$, for instance, three
components on the pairs of a triangle, $\{i,j\}$, $\{i,k\}$ and
$\{j,k\}$, satisfy it, since each variable is shared by two of them,
whereas the components of an open chain, $\{i,j\}$ and $\{j,k\}$, need
$n=4$, each taken twice.
 
The condition is necessary but not sufficient: whether a tuple that
satisfies it actually contributes depends on the marginals. For
$\mathbb Q=\mathbb U$ the components are sums of characters, and the
average over $x_i$ of a product of characters is one if their entries
at $i$ sum to zero modulo $q$, and zero otherwise. Sharing a variable
is then not enough: the entries must cancel. This is the closure rule
of the main text. For Boolean variables it requires every variable to
appear an even number of times, so that three components on the same
pair give no contribution.
 
For non-uniform marginals this stronger condition is lost. Consider a
binary variable with $\mathbb Q_i(1)=p$. Every function of $x_i$ with
zero average is proportional to the standardized coordinate
$\psi_i=(x_i-p)/\sqrt{p(1-p)}$, which has
$\mathbb E_{\mathbb Q}[\psi_i]=0$, $\mathbb E_{\mathbb Q}[\psi_i^2]=1$
and
\begin{equation*}
  \mathbb E_{\mathbb Q}[\psi_i^3]=\frac{1-2p}{\sqrt{p(1-p)}}\,,
\end{equation*}
the skewness of the marginal. A variable shared by three factors thus
gives a non-zero average unless $p=\tfrac12$. For a pair of binary
variables with component $\rho_{ij}=a\,\psi_i\psi_j$, the tuple formed
by three copies of this component has
$\mathbb E_{\mathbb Q}[\rho_{ij}^3]=a^3\,\mathbb E_{\mathbb Q}[\psi_i^3]\,\mathbb E_{\mathbb Q}[\psi_j^3]$:
it vanishes for uniform marginals, in agreement with the rule of the
main text, and contributes a cubic term to the interdependence of the
pair as soon as both marginals are skewed. The triangle, by contrast,
involves each variable twice, and
$\mathbb E_{\mathbb Q}[\rho_{ij}\rho_{ik}\rho_{jk}]=a_{ij}a_{ik}a_{jk}$
for any marginals, as in Eq.~\eqref{eq:triangle} of the main text.
 
The structure of the expansion is therefore the same for every product
distribution: components supported on $S$ contribute to $\kappa_S$ at
second order, and components on smaller subsets contribute at higher
order when their supports cover $S$ with every variable shared. What
depends on the marginals is the value of each product average. Tuples
that vanish for uniform marginals can contribute, and the
coefficients of the higher-order terms, and possibly their signs,
change with the marginals.
\newpage
 
\section{Visualization of local geometry via the pairwise--triplet slice for three variables}
\label{si:slice}
 
\begin{figure}[h]
     \centering
     \includegraphics[width=0.7\linewidth]{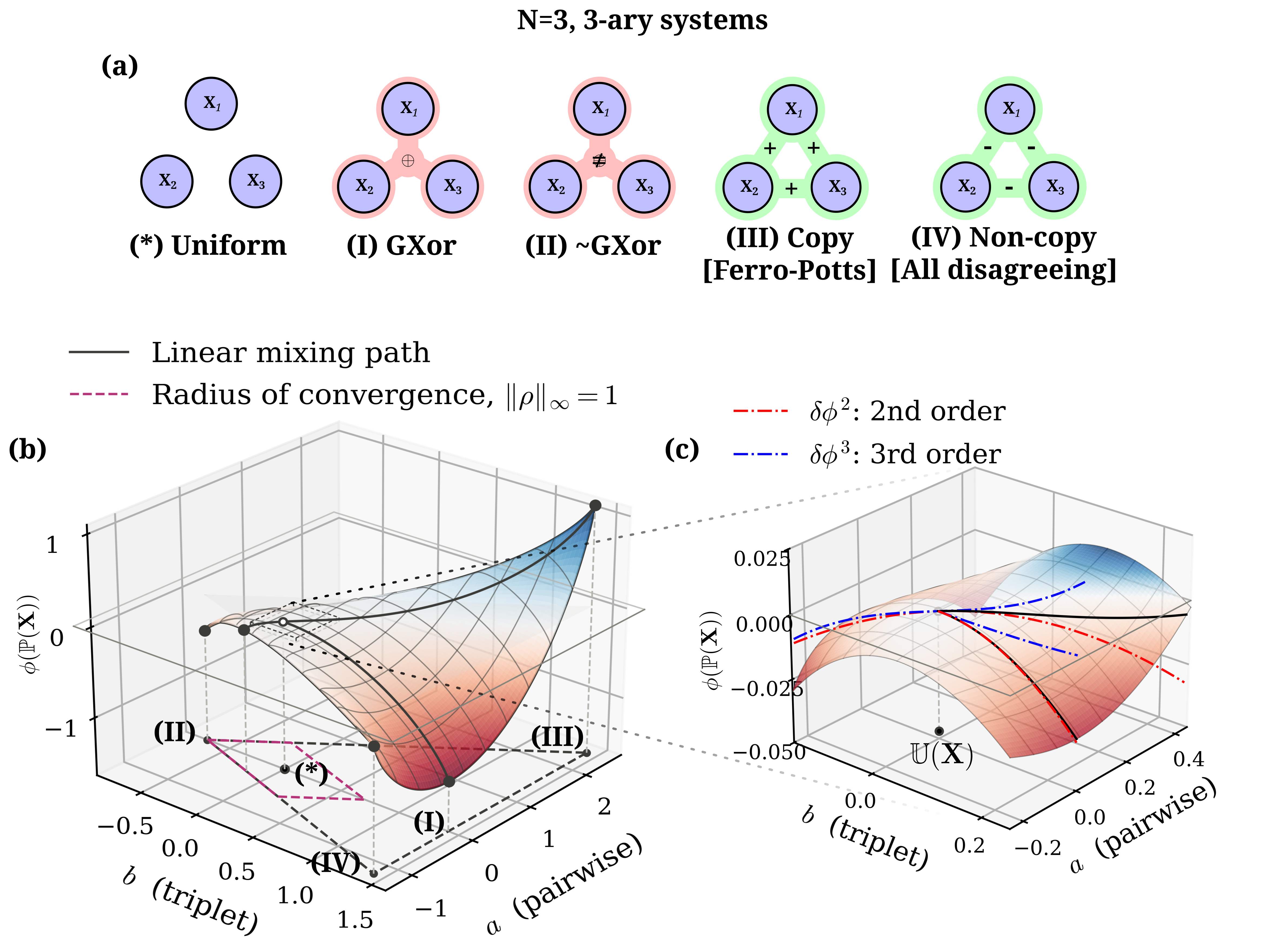}
\caption{\textbf{Geometry of $\phi$ on a two-dimensional slice of the
probability simplex for $N=3$ ternary variables ($q=3$).} Same
construction as Fig.~\ref{fig:slice} of the main text.
(a) The slice contains the distributions
$\mathbb P=\mathbb U\,(1+a\,\psi_2+b\,\psi_3)$, where $a$ and $b$ are
the signed amplitudes of the combinations of weight-2 and weight-3
Fourier directions of Eq.~\eqref{eq:psi23}. On this slice the simplex
is a triangle, with the uniform distribution $\mathbb U$ at the origin
and three corners: COPY (III, all variables agree), non-COPY (IV,
uniform over the six states in which the three variables take different
values), and $\sim$GXOR (II, uniform over the eighteen states with
$\sum_i x_i\not\equiv0 \pmod 3$). GXOR (I, uniform over the nine states
with $\sum_i x_i\equiv0 \pmod 3$) is not a corner: it lies on the edge
between COPY and non-COPY. Over the slice, $\phi$ is a scalar function
and forms a surface.
(b) The measure shown is the O-information $\Omega$: red, $\Omega<0$
(synergy-dominated); blue, $\Omega>0$ (redundancy-dominated). Solid
black lines: linear mixing paths from $\mathbb U$ towards COPY and
GXOR,
$\mathbb P_{\varepsilon}=(1-\varepsilon)\,\mathbb U+\varepsilon\,\mathbb P_{\rm target}$.
Magenta dashed line: radius of convergence of the expansion,
$\|\rho\|_\infty=1$, on the slice. The dashed box marks the region shown
in (c).
(c) Zoom around $\mathbb U$, with the second variation (red) and the
third variation (blue) along the line through $\mathbb U$ and COPY and along the mixing path towards GXOR.
Towards GXOR the leading term is quadratic, with negative curvature
($\lambda_3=-1$), and, unlike for $q=2$, the surface is not symmetric
under $b\mapsto-b$, because three triplet directions can close and add a
cubic term. The path towards COPY is not the pairwise axis: COPY has a
triplet component, so the second variation along it is negative and
$\Omega$ is slightly negative near $\mathbb U$ before the cubic term
turns it positive, as in Fig.~\ref{fig:mixing}b of the main text.}
\label{si:fig-slice-q3}
\end{figure}
 
To visualize the local geometry of $\phi$ for $N=3$ variables on
$\mathbb Z_q$ (Fig.~\ref{fig:slice} of the main text for $q=2$, and
Fig.~\ref{si:fig-slice-q3} for $q=3$), we restrict the simplex to a
two-dimensional plane through $\mathbb U$ spanned by two perturbations: $\psi_2$, a symmetric combination of
pairwise directions, and $\psi_3$, a combination of triplet directions. Define
\begin{equation}
  \psi_2(\mathbf x)=\frac{1}{\sqrt{3(q-1)}}
  \sum_{\substack{\mathrm{wt}(\mathbf r)=2\\ r_1+r_2+r_3\equiv0}}\chi_{\mathbf r}(\mathbf x)\,,
  \qquad
  \psi_3(\mathbf x)=\frac{1}{\sqrt{q-1}}
  \sum_{\substack{\mathrm{wt}(\mathbf r)=3\\ r_1=r_2=r_3}}\chi_{\mathbf r}(\mathbf x)\,.
  \label{eq:psi23}
\end{equation}
The first sum runs over the $3(q-1)$ directions of weight two whose two
non-zero entries are opposite modulo $q$, for instance
$\mathbf r=(1,q-1,0)$, and the second over the $q-1$ directions of
weight three with equal entries, $\mathbf r=(r,r,r)$ with $r\neq0$. Both
functions are real and normalized,
$\mathbb E_{\mathbb U}[\psi_2^2]=\mathbb E_{\mathbb U}[\psi_3^2]=1$.
Carrying out the sums,
\begin{equation*}
  \psi_2(\mathbf x)=\frac{1}{\sqrt{3(q-1)}}\sum_{i<j}\big[q\,\delta(x_i,x_j)-1\big]\,,
  \qquad
  \psi_3(\mathbf x)=\frac{1}{\sqrt{q-1}}\big[q\,\delta(x_1+x_2+x_3\equiv0)-1\big]\,,
\end{equation*}
so that $\psi_2$ raises the probability of the states in which pairs of
variables agree, and $\psi_3$ that of the states whose values sum to
zero modulo $q$. For $q=2$, $\psi_2=(s_1s_2+s_1s_3+s_2s_3)/\sqrt3$ and
$\psi_3=s_1s_2s_3$, with $s_i=(-1)^{x_i}$.
 
The slice is the family
\begin{equation}
  \mathbb P_{a,b}(\mathbf x)=\mathbb U(\mathbf x)\,\big[1+a\,\psi_2(\mathbf x)+b\,\psi_3(\mathbf x)\big],
  \label{eq:slice}
\end{equation}
restricted to $1+a\psi_2(\mathbf x)+b\psi_3(\mathbf x)\geq0$ for every
$\mathbf x$. Its points are exact distributions, and all surfaces in
Figs.~\ref{fig:slice} and~\ref{si:fig-slice-q3} are computed from their
entropies, without approximation. Since the slice contains no component of weight one,
every distribution in it has uniform single-variable marginals, and
since $\psi_2$ and $\psi_3$ treat the three variables alike, every
distribution is invariant under permutations of the variables.
 
For $q=2$ the slice contains all the distributions with these two
properties. Invariance under permutations requires the same coefficient
for all directions of the same weight, so that
$\rho=c_1(s_1+s_2+s_3)+c_2(s_1s_2+s_1s_3+s_2s_3)+c_3\,s_1s_2s_3$, with
one parameter per weight, and uniform marginals require $c_1=0$. The
two remaining parameters are $a$ and $b$. For $q\geq3$ this is no
longer the case: there are directions of the same weight on the same
variables that permutations do not exchange, such as $(r,-r,0)$ and
$(r,r,0)$, so the permutation-invariant distributions with uniform
marginals form a set of more than two dimensions, of which
Eq.~\eqref{eq:slice} is a two-dimensional section.
 
On the slice the order profile is $\chi^2_2=a^2$ and $\chi^2_3=b^2$.
The coordinates $a$ and $b$ are signed amplitudes, and their signs
carry information that the order profile discards. The sign of $a$
separates aligned pairs ($a>0$, towards COPY) from anti-aligned ones
($a<0$). No relabeling of states maps one onto the other, so the slice
and the surface are asymmetric in $a$. The sign of $b$ is different for
$q=2$. Flipping the three spins leaves $\psi_2$ unchanged and maps
$\psi_3\mapsto-\psi_3$. Since entropies are invariant under relabeling
of states, every measure of the class then satisfies
$\phi(a,b)=\phi(a,-b)$. For $q\geq3$ there is no such symmetry in $b$
(Fig.~\ref{si:fig-slice-q3}c).
 
For $q=2$ the positivity conditions give the kite
$|b|\leq\min(1+\sqrt3\,a,\ 1-a/\sqrt3)$, with vertices COPY
$(\sqrt3,0)$, XOR $(0,1)$, $\sim$XOR $(0,-1)$ (the odd-parity XOR, its
image under the global spin flip), and non-COPY $(-1/\sqrt3,0)$, the
uniform distribution over the six states that are not all equal. The
last is the configuration with the fewest agreeing pairs, which is
frustrated because three binary variables cannot all disagree pairwise.
For $q=3$ the $27$ states fall into three classes (all equal, two equal,
all different), and the slice is a triangle
(Fig.~\ref{si:fig-slice-q3}a) with vertices COPY $(\sqrt6,\sqrt2)$, the
uniform distribution over the six all-different states
$(-\sqrt{3/2},\sqrt2)$, and the uniform distribution over the eighteen
states with $\sum_ix_i\not\equiv0$ $(0,-1/\sqrt2)$. In general
GXOR sits at $(a,b)=(0,\sqrt{q-1})$ and COPY at
\begin{equation}
  (a,b)_{\mathrm{COPY}}=\Big(\sqrt{3(q-1)},\ \frac{\gcd(3,q)-1}{\sqrt{q-1}}\Big)\,.
\end{equation}
For $q=3$, COPY therefore carries the full triplet component of GXOR,
because every COPY state $(i,i,i)$ satisfies $3i\equiv0\pmod3$, and GXOR
lies on the edge between COPY and the all-different vertex
(Fig.~\ref{si:fig-slice-q3}a):
$\mathbb P_{\rm GXOR}=\tfrac13\mathbb P_{\rm COPY}+\tfrac23\mathbb P_{\rm all\text{-}diff}$.
This reflects the geometry of the slice, not a weaker dependence: every
pair of GXOR variables remains independent, and $\Omega(\mathbb P_{\rm GXOR})=-\ln q$.
The linear mixing paths
$\mathbb P_\varepsilon=(1-\varepsilon)\,\mathbb U+\varepsilon\,\mathbb P_{\rm target}$ towards COPY and
GXOR are straight rays from the origin, and the radius of convergence
$\|\rho\|_\infty=1$ is the polygon obtained by replacing $\geq0$ by
$\leq1$ in absolute value in the positivity conditions
(Fig.~\ref{si:fig-slice-q3}b): for $q=2$, the rhombus
$\sqrt3\,|a|+|b|=1$.

The slice is exact but not exhaustive: of the many directions of weight
two and three, it contains only the symmetric combinations $\psi_2$ and
$\psi_3$. Whether what it shows holds for other perturbations depends on
the term of the expansion considered. We examine in turn the curvature,
the curvature asymmetry, and the terms that depend on the alphabet.

\paragraph*{\textbf{Curvature: the same for every direction.}}\mbox{}\\
The Hessian eigenvalue of a direction depends only on its weight
$\mathrm{wt}(\mathbf r)$ (Sec.~\ref{si:hessian}), so the curvature
seen along $\psi_2$ and $\psi_3$, namely $\lambda_2$ and $\lambda_3$, is
the curvature along every direction of weight two and of weight three,
and along any combination of them. For $\Omega$, the flat pairwise axis ($\lambda_2=0$) and the
downward-curving triplet axis ($\lambda_3=-1$) are therefore not
artifacts of the choice of slice, and they are the same for $q=3$
(Fig.~\ref{si:fig-slice-q3}c).
 
\paragraph*{\textbf{Curvature asymmetry: general in mechanism, specific in magnitude.}}\mbox{}\\
The cubic term along $\psi_2$ comes from pairwise directions that close
into triangles (Eq.~\eqref{eq:cubic}). For Boolean variables and a
general pairwise perturbation
$\rho=\alpha\,(e_{12}s_1s_2+e_{13}s_1s_3+e_{23}s_2s_3)$ it is
\begin{equation}
  \delta^3\phi=-\lambda_3\,e_{12}\,e_{13}\,e_{23}\,\alpha^3\,,
  \label{eq:loop-cubic}
\end{equation}
proportional to the loop product of the three pair correlations. The
slice has equal pair correlations, $\alpha\,e_{ij}=a/\sqrt3$, which
maximizes the loop product for a given amount of pairwise dependence.
Along its pairwise axis, for any $q$,
\begin{equation*}
  \delta^3\phi=-\Big[\lambda_3+\frac{q-2}{2}\,\lambda_2\Big]
  \frac{a^3}{3\sqrt3\,\sqrt{q-1}}\,,
\end{equation*}
where the second term, absent for $q=2$ and for measures with
$\lambda_2=0$ such as $\Omega$, comes from triples of directions on the
same pair. Other combinations of pairwise directions have a smaller
triangle term, which vanishes when the pairwise dependence does not
close into a loop, for a single dependent pair or an open chain
$1$--$2$--$3$. The sign of the triangle term follows the loop product:
positive (redundancy for $\Omega$) when the three pairs are aligned,
negative (synergy) when an odd number of them are anti-aligned, as on
the $a<0$ side of the slice. The cubic tilt of the surface thus displays
the largest emergent triplet response that pairwise dependence can
produce, not a generic one.
 
\paragraph*{\textbf{Mixed and alphabet-dependent terms.}}\mbox{}\\
For $q=2$, two pairwise directions cannot close with a triplet
direction, and three triplet directions cannot close among themselves,
so the surface has no $a^2b$ or $b^3$ term; this is the symmetry
$\phi(a,b)=\phi(a,-b)$. For $q\geq3$ three non-zero residues can sum to
zero, and a $b^3$ term appears along the triplet axis. When $3$ divides
$q$, two pairwise directions can also combine into a triplet one, adding
an $a^2b$ term. The $q=3$ slice contains both, which is why the surface is not
symmetric about the pairwise axis and the profile towards GXOR differs
from that in the opposite direction (Fig.~\ref{si:fig-slice-q3}c).
 
\paragraph*{\textbf{What the slice does not show.}}\mbox{}\\
The slice omits single-variable directions, along which every measure
is flat ($\lambda_1=0$) and which contribute only to higher variations,
in combination with other directions, and pairwise perturbations with
unequal pair correlations, whose cubic terms are given by
Eq.~\eqref{eq:loop-cubic}. For $N>3$ it also omits directions of weight
four and above, and structures spanning more than three variables.

\newpage
 
\section{Linear-mixing and maximum-entropy paths}
\label{si:maxent}

In the main text we contrast two ways of moving away from the uniform distribution $\mathbb U$ towards a target distribution: the linear mixture, $\mathbb P_\varepsilon=(1-\varepsilon)\,\mathbb U+\varepsilon\,\mathbb P_{\rm target}$, and the maximum-entropy (MaxEnt) distribution with the same pairwise marginals.
Sections~\ref{si:maxent-potts}--\ref{si:maxent-exact} treat the $q$-ary COPY target. We show that, for any number of variables $N\geq3$ and any alphabet size $q\geq2$, the two paths leave $\mathbb U$ along directions of different Fourier weight.
Along the MaxEnt path, this fixes the sign near $\mathbb U$ of every measure with $\lambda_2=0$, which is the sign of $-\lambda_3$.
Along the linear mixture, the second variation collects the components of every weight, and for the O-information it is negative except for $q=2$, $N=3$.
Section~\ref{si:maxent-field} treats a target in which the variables are independent but biased by a common field, and the two independent copies are treated in Methods~\ref{sec:Combinations_of_chi}.

\subsection{The pairwise MaxEnt path is the ferromagnetic Potts model}
\label{si:maxent-potts}
 
The maximum-entropy distribution with prescribed pairwise marginals is
unique and has the form
$\mathbb P\propto\exp\sum_{i<j}\theta_{ij}(x_i,x_j)$~\cite{Jaynes1957,Schneidman2006}.
The pairwise marginals of the mixture,
$\mathbb P_\varepsilon(x_i,x_j)=(1-\varepsilon)/q^2+\varepsilon\,\delta(x_i,x_j)/q$,
are the same for every pair and depend on the two states only through
whether they are equal. The solution inherits both symmetries, so
$\theta_{ij}(x_i,x_j)=J\,\delta(x_i,x_j)$ up to a constant, and the MaxEnt distribution is the ferromagnetic Potts
model~\cite{Wu1982}
\begin{equation}
  \mathbb P_J(\mathbf x)=\frac{e^{J E(\mathbf x)}}{Z_J}\,,\qquad
  E(\mathbf x)=\sum_{i<j}\delta(x_i,x_j)\,,\qquad
  Z_J=\sum_{\mathbf x}e^{J E(\mathbf x)}\,,
  \label{eq:potts}
\end{equation}
where $E(\mathbf x)$ is the number of pairs of variables that agree in
the state $\mathbf x$.
 
In the language of statistical physics, $-E(\mathbf x)$ is the energy of
a Potts model with ferromagnetic interactions between all pairs, and
$J$ the coupling in units of the temperature. The coupling $J\geq0$ is fixed by requiring the same probability that
two variables agree,
$\mathbb P_J(x_1=x_2)=\mathbb P_\varepsilon(x_1=x_2)=1/q+\varepsilon\,(1-1/q)$.
This probability increases with $J$, from $1/q$ at $J=0$ (infinite-temperature limit) to one as
$J\to\infty$ (the zero-temperature limit), so each $\varepsilon\in[0,1)$ corresponds to one value of
$J$.
 
The MaxEnt path thus starts at $\mathbb U$ ($J=0$) and tends to
$\mathbb P_{\rm COPY}$ as $J\to\infty$. To compare it with the linear
mixture we label each of its points by the mixing strength
$\varepsilon$ of the mixture with the same pairwise marginals,
$J=J(\varepsilon)$, as in Fig.~\ref{fig:mixing} of the main text. At
every $\varepsilon$ the two distributions then agree on all pairwise
statistics, and differ only in their components of weight three and
above. Near $\mathbb U$, $J\simeq q\,\varepsilon$.

\subsection{Fourier coefficients and order profile of the two paths}
\label{si:maxent-fourier}
 
\paragraph{MaxEnt path.}
To apply the expansion of the main text to the Potts model we need the
Fourier coefficients of its relative deviation from uniformity,
$\rho_J=\mathbb P_J/\mathbb U-1$ (Methods~\ref{sec:Four_rep}), near
$\mathbb U$. We obtain them in three steps.
 
Since $\mathbb U(\mathbf x)=q^{-N}$, the
normalization of Eq.~\eqref{eq:potts} is
$Z_J=q^N\,\mathbb E_{\mathbb U}[e^{JE}]$, where
$\mathbb E_{\mathbb U}$ denotes the average under the uniform
distribution, and
\begin{equation}
  \rho_J(\mathbf x)=\frac{\mathbb P_J(\mathbf x)}{\mathbb U(\mathbf x)}-1
  =\frac{e^{J E(\mathbf x)}}{\mathbb E_{\mathbb U}[e^{JE}]}-1\,.
  \label{eq:rhoJ-exact}
\end{equation}
 
Writing the normalization in the exponent,
\begin{equation*}
  1+\rho_J=\exp\!\Big[J\,E-\ln\mathbb E_{\mathbb U}\big[e^{JE}\big]\Big]\,,
\end{equation*}
where $\ln\mathbb E_{\mathbb U}[e^{JE}]$ is the cumulant generating
function of $E$ under the uniform distribution,
\begin{equation*}
  \ln\mathbb E_{\mathbb U}\big[e^{JE}\big]
  =J\,\mathbb E_{\mathbb U}[E]+\frac{J^2}{2}\,\mathrm{Var}_{\mathbb U}(E)+O(J^3)\,.
\end{equation*}
The exponent is therefore
$J\,(E-\mathbb E_{\mathbb U}[E])-\tfrac{J^2}{2}\mathrm{Var}_{\mathbb U}(E)+O(J^3)$,
and expanding the exponential,
\begin{equation}
  \rho_J=J\,\big(E-\mathbb E_{\mathbb U}[E]\big)
  +\frac{J^2}{2}\Big[\big(E-\mathbb E_{\mathbb U}[E]\big)^2-\mathrm{Var}_{\mathbb U}(E)\Big]
  +O(J^3)\,.
  \label{eq:rhoJ}
\end{equation}
 
Two independent uniform variables agree with probability $1/q$, hence
$\mathbb E_{\mathbb U}[\delta(x_i,x_j)]=1/q$, and the term of first
order in $J$ is a sum over pairs of the agreement indicator of each
pair, measured from its average,
\begin{equation}
  E(\mathbf x)-\mathbb E_{\mathbb U}[E]
  =\sum_{i<j}\Big[\delta(x_i,x_j)-\frac1q\Big]\,.
  \label{eq:rhoJ-delta}
\end{equation}
 
The Fourier
coefficients of $\delta(x_i,x_j)$ are
$q^{-N}\sum_{\mathbf x}\delta(x_i,x_j)\,\overline{\chi_{\mathbf r}(\mathbf x)}$.
Since the function depends only on $x_i$ and $x_j$, they vanish for
every direction with a non-zero entry outside the pair. For a direction
supported on the pair, the sum over the other $N-2$ variables gives a
factor $q^{N-2}$, and the indicator sets $x_j=x_i$, which leaves
\begin{equation*}
  \frac{1}{q^{2}}\sum_{x_i=0}^{q-1}\omega^{-(r_i+r_j)\,x_i}
  =\begin{cases}
    1/q & \text{if } r_i+r_j\equiv0 \pmod q\,,\\
    0 & \text{otherwise,}
  \end{cases}
\end{equation*}
because the powers of a $q$-th root of unity other than one sum to
zero. The direction $\mathbf r=\mathbf 0$ gives the average $1/q$, and
therefore
\begin{equation}
  \delta(x_i,x_j)-\frac1q=\frac1q
  \sum_{\substack{a(\mathbf r)=\{i,j\}\\ r_i+r_j\equiv0}}\chi_{\mathbf r}(\mathbf x)\,,
  \label{eq:delta-fourier}
\end{equation}
a sum over the $q-1$ directions of weight two on the pair whose two
non-zero entries are opposite modulo $q$.
 
Inserting Eq.~\eqref{eq:delta-fourier} in Eqs.~\eqref{eq:rhoJ-delta}
and~\eqref{eq:rhoJ},
\begin{equation}
  \rho_J(\mathbf x)=\frac Jq
  \sum_{\substack{\mathrm{wt}(\mathbf r)=2\\ r_1+\dots+r_N\equiv0}}
  \chi_{\mathbf r}(\mathbf x)+O(J^2)\,,
  \label{eq:rhoJ-fourier}
\end{equation}
from which the coefficients can be read directly: to first order in
$J$, the Potts model contains only the directions of weight two with
opposite entries, all with the same coefficient
$\hat\rho_J(\mathbf r)=J/q$. The term of second order in $J$ in Eq.~\eqref{eq:rhoJ} contains the
square of this sum, that is, products of two of these characters. Since
$\chi_{\mathbf r}\chi_{\mathbf r'}=\chi_{\mathbf r+\mathbf r'}$, each
product is a character of weight at most four, so directions of weight
three and four have coefficients proportional to $J^2$, and directions
of higher weight appear only at higher powers of $J$.
 
There are $\binom N2(q-1)$ directions of weight
two with opposite entries, each contributing $(J/q)^2$, and the squared
coefficients of all other directions are of order $J^4$ or smaller.
Hence
\begin{equation}
  \chi^2_2(\rho_J)=\binom N2\frac{q-1}{q^2}\,J^2+O(J^3)\,,
  \qquad
  \chi^2_m(\rho_J)=O(J^4)\quad\text{for } m\geq3\,.
  \label{eq:chi2-potts}
\end{equation}
Near $\mathbb U$ the order profile of the Potts model is concentrated on
the directions of weight two.
 
For every measure with $\lambda_2=0$, such as the O-information, the
second variation along the MaxEnt path therefore has no term of order
$J^2$, and the leading term is the third variation
(Eq.~\eqref{eq:si-maxent-omega}). It is positive whenever
$\lambda_3<0$, as for every valid synergy--redundancy balance measure.
 
\paragraph{Linear mixture.}
We now obtain the same information for the linear mixture: the Fourier
coefficients of its relative deviation and, from them, its order
profile.
 
Dividing
$\mathbb P_\varepsilon=(1-\varepsilon)\,\mathbb U+\varepsilon\,\mathbb P_{\rm COPY}$
by $\mathbb U$ and subtracting one,
\begin{equation}
  \rho_\varepsilon=\varepsilon\,\Big(\frac{\mathbb P_{\rm COPY}}{\mathbb U}-1\Big)
  =\varepsilon\,\rho_{\rm COPY}\,,
  \label{eq:rho-eps}
\end{equation}
so the coefficients of the mixture are those of COPY multiplied by
$\varepsilon$, at every $\varepsilon$ and not only near $\mathbb U$.
 
For $\mathbf r\neq\mathbf 0$ the
coefficients are averages of the characters,
$\hat\rho_{\rm COPY}(\mathbf r)=\mathbb E_{\mathbb P_{\rm COPY}}[\overline{\chi_{\mathbf r}}]$
(Eq.~\eqref{eq:rho} of the Methods). COPY gives probability $1/q$ to
each of the $q$ states in which all variables take the same value $x$,
and on such a state
$\chi_{\mathbf r}(\mathbf x)=\omega^{\,x\,(r_1+\dots+r_N)}$. Hence
\begin{equation}
  \hat\rho_{\rm COPY}(\mathbf r)
  =\frac1q\sum_{x=0}^{q-1}\omega^{-x\,(r_1+\dots+r_N)}
  =\begin{cases}
    1 & \text{if } r_1+\dots+r_N\equiv0 \pmod q\,,\\
    0 & \text{otherwise,}
  \end{cases}
  \label{eq:rho-copy}
\end{equation}
because the powers of a $q$-th root of unity other than one sum to
zero. The mixture therefore contains every direction whose entries sum
to zero, whatever its weight, with the same coefficient,
$\hat\rho_\varepsilon(\mathbf r)=\varepsilon$, and no other direction.
Among the directions of weight two these are the ones with opposite
entries, the same that appear in the Potts model
(Eq.~\eqref{eq:rhoJ-fourier}), there with coefficient $J/q$; the two
paths have the same pairwise marginals when these coefficients
coincide, which near $\mathbb U$ gives $J\simeq q\,\varepsilon$.
 
How many directions of
weight $m$ have entries that sum to zero? The $m$ variables of the
support can be chosen in $\binom Nm$ ways. Let $A_m(q)$ be the number
of ways of assigning to them non-zero entries, each between $1$ and
$q-1$, whose sum is zero modulo $q$. For $q=3$ and $m=3$, for instance,
the only possibilities are $(1,1,1)$ and $(2,2,2)$, so $A_3(3)=2$. To
count them in general, assign the first $m-1$ entries freely, in
$(q-1)^{m-1}$ ways. The last entry is then fixed, since it must cancel
the sum of the others, and the assignment is valid only if this value
is non-zero. It is zero exactly when the first $m-1$ entries already
sum to zero, which happens in $A_{m-1}(q)$ ways. Hence
\begin{equation*}
  A_m(q)=(q-1)^{m-1}-A_{m-1}(q)\,,\qquad A_1(q)=0\,.
\end{equation*}
Unrolling the recursion gives the alternating sum
$A_m=(q-1)^{m-1}-(q-1)^{m-2}+\dots+(-1)^{m-2}(q-1)$, a finite geometric
series of ratio $-1/(q-1)$, whose sum is
\begin{equation}
  A_m(q)=\frac{(q-1)^m+(-1)^m(q-1)}{q}\,.
  \label{eq:Am}
\end{equation}
For instance $A_2(q)=q-1$, the directions with opposite entries on a
pair, and $A_3(q)=(q-1)(q-2)$, which vanishes for $q=2$ and is positive
for $q\geq3$. For $q=2$, $A_m=1$ for even $m$ and $0$ for odd $m$: a
Boolean direction has entries summing to zero when its weight is even.
 
Each of the $\binom Nm A_m(q)$ directions of
weight $m$ contributes $\varepsilon^2$ to the order profile
(Eq.~\eqref{eq:phi-chi2} of the main text), so that
\begin{equation}
  \chi^2_m(\rho_\varepsilon)=\varepsilon^2\binom Nm A_m(q)\,.
  \label{eq:chi2-mixture}
\end{equation}
 
Unlike the MaxEnt path, whose order profile near $\mathbb U$ is
concentrated on $m=2$ (Eq.~\eqref{eq:chi2-potts}), the linear mixture
has $\chi^2_m$ proportional to $\varepsilon^2$ for every weight allowed
by Eq.~\eqref{eq:rho-copy}. With $J\simeq q\,\varepsilon$ the two
profiles coincide at $m=2$,
$\chi^2_2=\binom N2(q-1)\,\varepsilon^2$, as they must since the two
paths share their pairwise marginals, and differ at every $m\geq3$:
of order $\varepsilon^2$ along the mixture and $\varepsilon^4$ along
the MaxEnt path.
 
For a general measure, Eq.~\eqref{eq:phi-chi2} of the main text then
gives
\begin{equation*}
  \delta^2\phi\big|_{\mathbb U}
  =\frac{\varepsilon^2}{2}\sum_{m=2}^{N}\lambda_m\binom Nm A_m(q)\,.
\end{equation*}
For $q\geq3$, $A_3(q)>0$, so this sum is negative for every measure
with $\lambda_2=0$, $\lambda_m\leq0$ for $m\geq3$ and $\lambda_3<0$,
which includes every valid synergy--redundancy balance measure (Sec.~\ref{sec:design} of the main
text). For $q=2$, only even weights contribute. 
For the O-information, $\lambda_m=2-m$, every term with $m\geq3$ is negative or zero, and the sum is strictly negative as soon as one weight $m\geq3$ has $A_m(q)>0$: for $N\geq3$ when $q\geq3$, and for $N\geq4$ when $q=2$, where $A_3=0$ and the first contribution comes from $m=4$. 
In these cases the mixture is synergistic near $\mathbb U$. For $q=2$ and $N=3$ the sum is empty, the second variation vanishes, and the mixture coincides with the MaxEnt path.

\subsection{Leading behavior near $\mathbb U$ along the MaxEnt path}
\label{si:maxent-leading}
 
The order profile of the mixture gives its second variation directly,
as shown above. For the MaxEnt path we need one more term. We consider
a measure with $\lambda_2=0$. Since $\rho_J=O(J)$, the $n$-th variation
is $O(J^n)$, and up to $J^3$ only the second and third contribute.
 
\emph{Second variation.} By Eq.~\eqref{eq:phi-chi2} of the main text,
$\delta^2\phi=\tfrac12\sum_m\lambda_m\chi^2_m$. The pairs do not
contribute, since $\lambda_2=0$, and the components of weight three and
above have $\chi^2_m(\rho_J)=O(J^4)$ (Eq.~\eqref{eq:chi2-potts}). The
second variation is therefore of order $J^4$.
 
\emph{Third variation.}
To order $J^3$ only the coefficients of first
order in $J$ enter, so the tuples in Eq.~\eqref{eq:cubic} of the main
text consist of three directions of weight two with opposite entries
that sum to zero. Closure holds separately at each variable, so every
variable of the joint support must appear in at least two of the three
directions, and the support has two or three variables. If it has two,
the three directions lie on the same pair and are weighted by
$\lambda_2=0$. If it has three, they lie on the three pairs of a
triangle $\{i,j,k\}$, each variable is shared by two of them, and
closure requires the two entries at each variable to be opposite:
\begin{equation*}
\begin{array}{l|ccc}
 & i & j & k\\ \hline
\text{on }\{i,j\} & r & -r & 0\\
\text{on }\{j,k\} & 0 & r & -r\\
\text{on }\{k,i\} & -r & 0 & r
\end{array}
\end{equation*}
A single non-zero value $r$ fixes all three directions, so each of the
$\binom N3$ triangles carries $q-1$ closed triples, in $3!$ orderings,
weighted by $\lambda_3=-1$. With coefficient $J/q$ for each direction
(Eq.~\eqref{eq:rhoJ-fourier}),
\begin{equation*}
  \delta^3\phi=-\frac16\,\lambda_3\binom N3\,3!\,(q-1)\Big(\frac Jq\Big)^3+O(J^4)\,.
\end{equation*}
 
Adding the two, for every $N\geq3$ and $q\geq2$,
\begin{equation}
  \phi(\mathbb P_J)=-\lambda_3\binom N3\frac{q-1}{q^3}\,J^3+O(J^4)\,,
  \label{eq:si-maxent-omega}
\end{equation}
which is Eq.~\eqref{eq:maxent-omega} of the main text. Every measure
with $\lambda_3<0$, including every valid synergy--redundancy balance measure, is therefore positive
for small $J>0$. Near $\mathbb U$ the pairwise directions close into
triangles, and directions of weight three and above contribute only at
order $J^4$. For the O-information, $\lambda_3=-1$, and with
$J\simeq q\,\varepsilon$,
$\Omega\simeq\binom N3(q-1)\,\varepsilon^3$, to be compared with the
negative term of order $\varepsilon^2$ of the mixture. For $q=2$ and
$N=3$ the two paths are the same family of distributions, and both
expressions give $\Omega=\varepsilon^3+O(\varepsilon^4)$. In all other
cases they separate already in the second variation, since the mixture
contains the components of weight three and above of COPY from the
start.

\subsection{Exact O-information along the mixture for binary variables}
\label{si:maxent-exact}

For $q=2$, the O-information along the mixture towards COPY has a closed form at every $\varepsilon$.
We write it as $\Omega=(2-N)\,\mathrm{TC}(\mathbf X)+\sum_{i=1}^{N}\mathrm{TC}(\mathbf X^{\setminus i})$~\cite{Rosas2019}.
Every marginal of $\mathbb U$ is uniform and every marginal of COPY is a COPY, so the marginal of $\mathbb P_\varepsilon$ on any $k$ variables is the same mixture for $k$ variables.
Its single-variable marginals are uniform, two of its $2^k$ states have probability $2^{-k}\big[1+(2^{k-1}-1)\varepsilon\big]$, and the others $2^{-k}(1-\varepsilon)$, so its total correlation is
\begin{equation}
  T_k(\varepsilon)=\big(1-2^{1-k}\big)(1-\varepsilon)\ln(1-\varepsilon)
  +\big[2^{1-k}(1-\varepsilon)+\varepsilon\big]\ln\big[1+(2^{k-1}-1)\,\varepsilon\big]\,,
  \label{eq:si-Tk}
\end{equation}
and, exactly for $0\leq\varepsilon\leq1$,
\begin{equation}
  \Omega(\mathbb P_\varepsilon)=(2-N)\,T_N(\varepsilon)+N\,T_{N-1}(\varepsilon)\,.
  \label{eq:si-omega-exact}
\end{equation}

Expanding the logarithms to second order, the linear terms cancel and $T_k(\varepsilon)=(2^{k-1}-1)\,\varepsilon^2/2+O(\varepsilon^3)$, so that
\begin{equation}
  \Omega(\mathbb P_\varepsilon)=\big[2^{N-3}(4-N)-1\big]\,\varepsilon^2+O(\varepsilon^3)\,,
  \label{eq:si-omega-eps2}
\end{equation}
which is the second variation of Sec.~\ref{si:maxent-fourier} for $q=2$.
For $N=3$ the coefficient vanishes, and the leading term is cubic (Fig.~\ref{fig:slice}c of the main text).
For $N\geq4$ it is negative, and its magnitude grows as $N2^{N-3}$.
The expansion, however, converges only for $\varepsilon\leq1/(2^{N-1}-1)$ (Methods~\ref{sec:nth_var}).
At fixed $\varepsilon$, Eq.~\eqref{eq:si-Tk} gives $T_k(\varepsilon)=(1-\varepsilon)\ln(1-\varepsilon)+\varepsilon\big[(k-1)\ln2+\ln\varepsilon\big]$ up to terms that vanish as $k\to\infty$, and Eq.~\eqref{eq:si-omega-exact} tends to
\begin{equation}
  \Omega(\mathbb P_\varepsilon)\to(N-2)\,\varepsilon\ln2-2h(\varepsilon)\,,\qquad
  h(\varepsilon)=-\varepsilon\ln\varepsilon-(1-\varepsilon)\ln(1-\varepsilon)\,,
\end{equation}
which is positive for large $N$.
As $N$ grows, the minimum of $\Omega$, computed numerically from Eq.~\eqref{eq:si-omega-exact}, moves towards $\mathbb U$ and becomes shallower, from $-0.074\ln2$ at $\varepsilon\simeq0.082$ for $N=8$ to $-0.051\ln2$ at $\varepsilon\simeq0.027$ for $N=12$ and $-0.005\ln2$ at $\varepsilon\simeq0.002$ for $N=20$. For $N\geq8$ it lies outside the radius of convergence, so Eq.~\eqref{eq:si-omega-eps2} gives the sign of $\Omega$ near $\mathbb U$ but not the depth of the minimum.

\subsection{Mixture of two independent regimes}
\label{si:maxent-field}
 
Here the variables are binary, $q=2$, and the target is a product distribution in which every variable has the same bias,
\begin{equation}
  \mathbb Q(\mathbf x)=\prod_{i=1}^{N}\mathbb Q_1(x_i)\,,\qquad \mathbb Q_1(1)=p\,,
  \label{eq:si-field-target}
\end{equation}
so that the data follow $\mathbb P_\varepsilon=(1-\varepsilon)\,\mathbb U+\varepsilon\,\mathbb Q$. In both regimes the variables are independent, and $\kappa_S=0$ for every subset with $|S|\geq2$, in $\mathbb U$ and in $\mathbb Q$. Fig.~\ref{fig:mixing}a,d of the main text uses $p=0.05$.
 
\paragraph{Fourier coefficients.}
For a single variable, the coefficient of its only non-zero direction is
\begin{equation*}
  \mu=\mathbb E_{\mathbb Q_1}\big[(-1)^{x_i}\big]=1-2p\,.
\end{equation*}
Since $\mathbb Q$ is a product and $\chi_{\mathbf r}(\mathbf x)=\prod_{i\in a(\mathbf r)}(-1)^{x_i}$ factorizes over the variables of the support, the expectation of a character factorizes too, and
\begin{equation}
  \hat\rho_{\mathbb Q}(\mathbf r)=\mathbb E_{\mathbb Q}\big[\chi_{\mathbf r}\big]=\mu^{\,\mathrm{wt}(\mathbf r)}
  \label{eq:si-field-rho}
\end{equation}
for every $\mathbf r\neq\mathbf 0$. The target thus has a component on every subset of variables, although none of them carries interdependence: as for two independent pairs (Methods~\ref{sec:Combinations_of_chi}), the components of a product distribution are products of those of its factors. Along the mixture, $\rho_\varepsilon=\varepsilon\rho_{\mathbb Q}$, so $\hat\rho_\varepsilon(\mathbf r)=\varepsilon\mu^{\,\mathrm{wt}(\mathbf r)}$. The components of weight two or more are then no longer the products of those of weight one, which would be $(\varepsilon\mu)^{\mathrm{wt}(\mathbf r)}$.
 
\paragraph{Near $\mathbb U$.}
There are $\binom Nm$ directions of weight $m$, so the order profile of the target is $\chi^2_m(\rho_{\mathbb Q})=\binom Nm\mu^{2m}$, and Proposition~\ref{prop:mixture} of the main text gives
\begin{equation}
  \phi(\mathbb P_\varepsilon)=\frac{\varepsilon^2}{2}\sum_{m=2}^{N}\lambda_m\binom Nm\mu^{2m}+O(\varepsilon^3)\,.
  \label{eq:si-field-U}
\end{equation}
For every valid measure, with $\lambda_2=0$, $\lambda_m\leq0$ and $\lambda_3<0$, this is negative whenever $p\neq\tfrac12$ and $N\geq3$. The mixture has interdependence at every order: by Eq.~\eqref{eq:kappa-series} of the Methods, $\kappa_S=\tfrac12\varepsilon^2\mu^{2|S|}+O(\varepsilon^3)$ for every $|S|\geq2$.
 
\paragraph{Near the biased regime.}
Close to $\varepsilon=1$ we expand around $\mathbb Q$ instead, with the Efron--Stein decomposition of Sec.~\ref{si:efron-stein}. Writing
\begin{equation*}
  \mathbb P_\varepsilon=\mathbb Q\,\big[1+(1-\varepsilon)\big(\mathbb U/\mathbb Q-1\big)\big]\,,\qquad
  \frac{\mathbb U}{\mathbb Q}=\prod_{i=1}^{N}\big[1+g(x_i)\big]\,,\qquad g(x_i)=\frac{1}{2\,\mathbb Q_1(x_i)}-1\,,
\end{equation*}
each factor $g(x_i)$ depends on $x_i$ alone and averages to zero under $\mathbb Q_1$. Expanding the product, the Efron--Stein component of $\rho=\mathbb P_\varepsilon/\mathbb Q-1$ on a subset $S$ is $(1-\varepsilon)\prod_{i\in S}g(x_i)$, with
\begin{equation*}
  \mathbb E_{\mathbb Q}\big[\rho_S^2\big]=(1-\varepsilon)^2\,\nu^{2|S|}\,,\qquad
  \nu^2=\mathbb E_{\mathbb Q_1}\big[g(x_i)^2\big]=\frac{1}{4p(1-p)}-1=\frac{\mu^2}{1-\mu^2}\,.
\end{equation*}
By Eq.~\eqref{eq:S-es-second},
\begin{equation}
  \phi(\mathbb P_\varepsilon)=\frac{(1-\varepsilon)^2}{2}\sum_{m=2}^{N}\lambda_m\binom Nm\nu^{2m}+O\big((1-\varepsilon)^3\big)\,,
  \label{eq:si-field-Q}
\end{equation}
which is again negative for every valid measure. The mixture is thus synergistic close to either regime. This expansion converges only for $1-\varepsilon\leq1/\max_{\mathbf x}|\mathbb U/\mathbb Q-1|=1/\big[(2\min(p,1-p))^{-N}-1\big]$, about $10^{-4}$ for $p=0.05$ and $N=4$, but the sign it predicts persists further. Along the whole path, the O-information changes sign twice, at $\varepsilon\simeq0.28$ and $0.98$ for $N=4$, $0.11$ and $0.994$ for $N=8$, and $0.048$ and $0.998$ for $N=12$. In between, it is positive, and the mixture is redundancy-dominated.
 
\paragraph{Maximum-entropy path.}
The pairwise marginal of two binary variables is fixed by the Fourier coefficients of its three non-zero directions, two of weight one and one of weight two. Along the mixture these are $\varepsilon\mu$, $\varepsilon\mu$ and $\varepsilon\mu^2$, for every pair. The maximum-entropy distribution with these marginals is unique and inherits their symmetry under permutations of the variables, so it has the form
\begin{equation}
  \mathbb P_{h,J}(\mathbf x)\propto\exp\Big[h\sum_{\mathrm{wt}(\mathbf r)=1}\chi_{\mathbf r}(\mathbf x)+J\sum_{\mathrm{wt}(\mathbf r)=2}\chi_{\mathbf r}(\mathbf x)\Big]\,,
  \label{eq:si-field-ising}
\end{equation}
an Ising model with a uniform field $h$ and a uniform coupling $J$, fixed by $\hat\rho(\mathbf r)=\varepsilon\mu$ for the directions of weight one and $\hat\rho(\mathbf r)=\varepsilon\mu^2$ for those of weight two. Its coefficients of weight one and two are therefore exactly those of the mixture, whereas those of weight three or more are of order $\varepsilon^2$, since they arise only from products of the characters in the exponent.
 
For a measure with $\lambda_2=0$, the second variation receives no contribution from the directions of weight one and two, since $\lambda_1=\lambda_2=0$, and the directions of weight three or more contribute only at order $\varepsilon^4$. At order $\varepsilon^3$, the third variation involves only the directions of weight one and two. Among these, the closed triples that contain a direction of weight one are formed by the two directions of weight one on a pair and the direction of weight two on the same pair, so their joint support has two variables and they are weighted by $\lambda_2=0$. The only remaining triples are the triangles of directions of weight two, as for COPY (Sec.~\ref{si:maxent-leading}), here one per triangle since $q=2$, and Eq.~\eqref{eq:triangle} of the main text gives
\begin{equation}
  \phi(\mathbb P_{h,J})=-\lambda_3\binom{N}{3}\mu^6\,\varepsilon^3+O(\varepsilon^4)\,,
  \label{eq:si-field-maxent}
\end{equation}
positive for every valid measure. Unlike for COPY, no conversion between the coupling and $\varepsilon$ is needed here, because the coefficients of weight two of the maximum-entropy path are matched to those of the mixture exactly. Numerically, the O-information remains non-negative along the whole maximum-entropy path for all the cases of Fig.~\ref{fig:mixing}a.

\newpage

\section{Sampling bias of plug-in estimates}
\label{si:bias}
 
This section gives the derivations behind Sec.~\ref{sec:bias} of the main text: the exact mean of the plug-in estimate on independent data, its expansion for large samples together with the fluctuations of the estimate, and the regime of small samples, down to fewer samples than states. It ends with two examples of how non-uniform marginals and temporal correlations change the bias.
 
\subsection{Exact mean}
\label{si:bias-exact}
 
Let $\mathbf x_1,\dots,\mathbf x_T$ be $T$ independent observations of
the $N$ variables drawn from $\mathbb P$; temporally correlated observations are discussed in Sec.~\ref{si:bias-beyond}. For a subset
$\mathbf a$, let $n(\mathbf x^{\mathbf a})$ be the number of
observations in which the variables of $\mathbf a$ are in state
$\mathbf x^{\mathbf a}$. The empirical distribution $\mathbb P_T$
assigns to each state its observed frequency,
$\mathbb P_T(\mathbf x^{\mathbf a})=n(\mathbf x^{\mathbf a})/T$, and
changes from one data set to another. The plug-in estimate of a measure
is its value on the empirical distribution,
\begin{equation}
  \hat\phi=\phi\big(\mathbb P_T\big)
  =\sum_{\mathbf a}c_{|\mathbf a|}\,\hat H(\mathbf X^{\mathbf a})\,,\qquad
  \hat H(\mathbf X^{\mathbf a})=-\sum_{\mathbf x^{\mathbf a}}
  \frac{n(\mathbf x^{\mathbf a})}{T}\ln\frac{n(\mathbf x^{\mathbf a})}{T}\,,
  \label{eq:S-plugin}
\end{equation}
with the convention $0\ln0=0$. Its bias is
$\mathbb E[\hat\phi]-\phi(\mathbb P)$, where $\mathbb E$ is the average
over data sets of $T$ observations.
 
Each count $n(\mathbf x^{\mathbf a})$ is the number of observations,
out of $T$, that fall in a state of probability
$\mathbb P(\mathbf x^{\mathbf a})$, so it follows a binomial distribution
with parameters $T$ and $\mathbb P(\mathbf x^{\mathbf a})$. The counts of different
states are not independent. Each term of Eq.~\eqref{eq:S-plugin},
however, involves a single count, so the mean of the estimate requires
only the distribution of each count separately. For a state of
probability $p$, let
\begin{equation}
  h_T(p)=\mathbb E\Big[\frac nT\ln\frac nT\Big]
  =\sum_{n=1}^{T}\binom Tn\,p^{n}(1-p)^{T-n}\,\frac nT\ln\frac nT\,,
  \qquad n\sim\mathrm{Bin}(T,p)\,,
  \label{eq:S-hT}
\end{equation}
as in Eq.~\eqref{eq:hT} of the Methods. Then
$\mathbb E[\hat H(\mathbf X^{\mathbf a})]
=-\sum_{\mathbf x^{\mathbf a}}h_T\big(\mathbb P(\mathbf x^{\mathbf a})\big)$,
and
\begin{equation}
  \mathbb E\big[\hat\phi\big]
  =-\sum_{\mathbf a}c_{|\mathbf a|}\sum_{\mathbf x^{\mathbf a}}
  h_T\big(\mathbb P(\mathbf x^{\mathbf a})\big)\,.
  \label{eq:S-mean-general}
\end{equation}
This expression is exact for every $T$ and every distribution. For
dependent variables it requires the marginals of all subsets, which
are what one is trying to estimate. For independent variables it
requires only the single-variable marginals, since
$\mathbb P(\mathbf x^{\mathbf a})=\prod_{i\in\mathbf a}\mathbb P(x_i)$,
and the true value is $\phi(\mathbb P)=0$, so
Eq.~\eqref{eq:S-mean-general} is the bias itself.
 
For independent uniform variables, every state of a subset of $k$
variables has probability $q^{-k}$. There are $q^k$ such states and
$\binom Nk$ such subsets, so
\begin{equation}
  \mathbb E\big[\hat\phi\big]
  =-\sum_{k=1}^{N}c_k\binom Nk\,q^{k}\,h_T\big(q^{-k}\big)\,.
  \label{eq:S-mean-uniform}
\end{equation}
Evaluating it requires $N$ sums of the form of Eq.~\eqref{eq:S-hT},
whatever the number of states.
 
To express this mean through the order weights, we insert
$c_k=-\sum_{m=k}^{N}(-1)^{m-k}\binom{N-k}{m-k}\lambda_m$
(Eq.~\eqref{eq:c-from-lambda}), exchange the sums and use
$\binom Nk\binom{N-k}{m-k}=\binom Nm\binom mk$:
\begin{equation}
  \mathbb E\big[\hat\phi\big]
  =\sum_{m=2}^{N}\lambda_m\binom Nm\,\beta_m(T)\,,
  \qquad
  \beta_m(T)=\sum_{k=0}^{m}(-1)^{m-k}\binom mk\,q^{k}\,h_T\big(q^{-k}\big)\,,
  \label{eq:S-mean-lambda}
\end{equation}
which is Eq.~\eqref{eq:bias-exact} of the main text. The term $k=0$
vanishes because $h_T(1)=0$, and the term $m=1$ because $\lambda_1=0$.
 
The coefficient $\beta_m(T)$ depends only on $m$, $q$ and $T$. It is
the mean plug-in estimate of the interdependence $\kappa_S$ of a subset
$S$ of $m$ independent uniform variables: for a system of $m$
variables, the measure whose only non-zero order weight is
$\lambda_m=1$ is $\kappa_{I_m}$ (Eq.~\eqref{eq:phi-kappa}), and
Eq.~\eqref{eq:S-mean-lambda} then reduces to $\beta_m$.
Equation~\eqref{eq:S-mean-lambda} is therefore
Eq.~\eqref{eq:phi-kappa} applied to the estimates: each of the
$\binom Nm$ subsets of $m$ variables contributes the same spurious
interdependence $\beta_m$, which the measure weights by $\lambda_m$.
 
\subsection{Expansion for large samples}
\label{si:bias-expansion}
 
\paragraph{One entropy.}
Write $n/T=p(1+\eta)$, where $\eta=(n-Tp)/Tp$ is the relative
fluctuation of the count, with $\mathbb E\,\eta=0$. Then
$\tfrac nT\ln\tfrac nT=p(1+\eta)\ln p+p(1+\eta)\ln(1+\eta)$. The first
term averages to $p\ln p$. Expanding
$(1+\eta)\ln(1+\eta)=\eta+\eta^2/2-\eta^3/6+\eta^4/12-\dots$ term by
term,
\begin{equation*}
  h_T(p)-p\ln p
  =p\,\mathbb E\Big[\frac{\eta^2}{2}-\frac{\eta^3}{6}
  +\frac{\eta^4}{12}-\dots\Big]\,.
\end{equation*}
The central moments of the binomial distribution give
$\mathbb E\,\eta^2=(1-p)/Tp$,
$\mathbb E\,\eta^3=(1-p)(1-2p)/T^2p^2$ and
$\mathbb E\,\eta^4=3(1-p)^2/T^2p^2+O(T^{-3})$, so that
\begin{equation}
  h_T(p)-p\ln p=\frac{1-p}{2T}+\frac{1-p^2}{12\,T^2\,p}
  +O(T^{-3})\,.
  \label{eq:S-hT-expansion}
\end{equation}
The expansion is asymptotic: each further term carries an additional
factor $1/Tp$, the inverse of the expected count of the state. Summing
over the $K$ states of a distribution with probabilities
$p_1,\dots,p_K>0$ gives the classical expansion of the plug-in
entropy~\cite{Miller1955},
\begin{equation}
  \mathbb E\big[\hat H\big]-H=-\frac{K-1}{2T}
  -\frac{1}{12T^2}\Big(\sum_{j=1}^{K}\frac1{p_j}-1\Big)
  +O(T^{-3})\,,
  \label{eq:S-MM}
\end{equation}
whose first term is the Miller--Madow correction. The first term
depends only on the number of states, and the second on the
distribution.
 
\paragraph{From entropies to order weights.}
For uniform variables, a subset of $k$ variables has $K=q^k$ states
and $\sum_j1/p_j=q^{2k}$, so that
\begin{equation}
  \mathbb E\big[\hat\phi\big]
  =-\frac1{2T}\sum_kc_k\binom Nk\big(q^k-1\big)
  -\frac1{12T^2}\sum_kc_k\binom Nk\big(q^{2k}-1\big)+O(T^{-3})\,.
  \label{eq:S-bias-ck}
\end{equation}
Both sums have the form $\sum_kc_k\binom Nk(x^k-1)$. Expanding
$x^k=\sum_m\binom km(x-1)^m$ and using
$\binom Nk\binom km=\binom Nm\binom{N-m}{k-m}$ together with the
definition of the order weights,
$\lambda_m=-\sum_kc_k\binom{N-m}{k-m}$
(Eq.~\eqref{eq:lam_general}),
\begin{equation}
  \sum_kc_k\binom Nk\big(x^k-1\big)
  =-\sum_{m=2}^{N}\lambda_m\binom Nm(x-1)^m\,.
  \label{eq:S-identity}
\end{equation}
The term $m=0$ cancels against the $-1$, and the term $m=1$ vanishes
because $\lambda_1=0$. With $x=q$ and $x=q^2$,
\begin{equation}
  \mathbb E\big[\hat\phi\big]
  =\frac{1}{2T}\sum_{m=2}^{N}\lambda_m\binom Nm(q-1)^m
  +\frac{1}{12T^2}\sum_{m=2}^{N}\lambda_m\binom Nm(q^2-1)^m
  +O(T^{-3})\,,
  \label{eq:S-bias-lambda}
\end{equation}
whose first term is Eq.~\eqref{eq:bias} of the main text. Comparing
with Eq.~\eqref{eq:S-mean-lambda} term by term in $\lambda_m$,
\begin{equation}
  \beta_m(T)=\frac{(q-1)^m}{2T}\Big[1+\frac{(q+1)^m}{6T}+O(T^{-2})\Big]\,.
  \label{eq:S-beta-expansion}
\end{equation}
The relative correction, $(q+1)^m/6T$, grows with the order and is
largest for $m=N$.
 
The same term follows from the local geometry of Sec.~\ref{sec:local}
of the main text. The Fourier coefficients of the relative deviation of
the empirical distribution, $\rho_T=\mathbb P_T/\mathbb U-1$, are
sample means of the characters,
$\hat\rho_T(\mathbf r)=\tfrac1T\sum_{t=1}^{T}\overline{\chi_{\mathbf r}(\mathbf x_t)}$
for $\mathbf r\neq\mathbf 0$. Under $\mathbb U$ the characters have
zero mean and unit modulus, and the observations are independent, so
$\mathbb E\,\hat\rho_T(\mathbf r)=0$ and
$\mathbb E|\hat\rho_T(\mathbf r)|^2=1/T$. There are
$\binom Nm(q-1)^m$ directions of weight $m$, so the expected order
profile of the empirical distribution is
$\mathbb E\,\chi^2_m(\mathbb P_T)=\binom Nm(q-1)^m/T$. Inserting it in
the second variation, $\phi\simeq\tfrac12\sum_m\lambda_m\chi^2_m$
(Eq.~\eqref{eq:phi-chi2}), gives the first term of
Eq.~\eqref{eq:S-bias-lambda}. Sampling noise populates every direction
with the same variance, and the measure converts the noise along the
directions of weight $m$ into bias with weight $\lambda_m$. Summed over
all weights, $\mathbb E\,\chi^2(\mathbb P_T\,\|\,\mathbb U)=(q^N-1)/T$:
the expected $\chi^2$ divergence of the empirical distribution from
uniformity is, up to one, the number of states per sample.
 
\paragraph{Fluctuations.}
For large samples the relative deviation of the empirical distribution
is small, $\hat\rho_T(\mathbf r)\sim T^{-1/2}$, and the estimate is
given, to leading order, by the second variation at $\mathbb U$
(Eq.~\eqref{eq:phi-chi2}) evaluated on the empirical distribution,
\begin{equation*}
\hat\phi\simeq\frac12\sum_{m=2}^{N}\lambda_m\,\chi^2_m(\mathbb P_T)\,.
\end{equation*}
Higher variations add corrections of order $T^{-3/2}$ to the
fluctuations and of order $1/T^2$ to the mean.
 
By the central limit theorem, the coefficients $\hat\rho_T(\mathbf r)$
are asymptotically Gaussian. Under $\mathbb U$, coefficients of
different directions are uncorrelated, except that
$\hat\rho_T(-\mathbf r)$ is the complex conjugate of
$\hat\rho_T(\mathbf r)$. Each pair of conjugate directions therefore
contributes two independent real Gaussian variables, its real and
imaginary parts, and each direction with $-\mathbf r=\mathbf r$ a
single real one. Hence $T\chi^2_m(\mathbb P_T)$ is asymptotically a
$\chi^2$ (chi-squared) variable $Y_m$ with $D_m=\binom Nm(q-1)^m$ degrees of freedom,
independent for different $m$, and
\begin{equation}
  \hat\phi\;\simeq\;\frac1{2T}\sum_{m=2}^{N}\lambda_m\,Y_m\,,
  \qquad
  \mathrm{Var}\big[\hat\phi\big]\simeq\frac1{2T^2}\sum_{m=2}^{N}\lambda_m^2D_m\,.
  \label{eq:S-var}
\end{equation}
Both the mean and the standard deviation decrease as $1/T$, so that
their ratio,
\begin{equation}
  \frac{\mathbb E[\hat\phi]}{\sqrt{\mathrm{Var}[\hat\phi]}}
  \simeq\frac{\sum_m\lambda_mD_m}{\sqrt{2\sum_m\lambda_m^2D_m}}\,,
  \label{eq:S-ratio}
\end{equation}
does not depend on the sample size. For $N=6$ it equals $-4.2$, $-16.7$
and $-41.8$ for the O-information with $q=2,3,4$, and $5.1$, $18.3$ and
$44.0$ for $\Sigma$. To this order, more data make the estimate on
independent variables smaller, but they do not bring it closer to zero
in units of its own fluctuations.
 
\subsection{Small samples}
\label{si:bias-numerics}
 
\paragraph{Where the expansion fails.}
By Eq.~\eqref{eq:S-beta-expansion}, the first term describes the
coefficient $\beta_m$ only when $T\gg(q+1)^m/6$. The highest order,
$m=N$, is the first to leave this regime. The first term of
Eq.~\eqref{eq:S-bias-lambda} therefore describes the bias of a measure
with $\lambda_N\neq0$ only when $T\gg(q+1)^N/6$. For $q=2$ and $N=6$,
this is about twice the number of states. For smaller samples, a finite
fraction of the states is never observed, and only the exact mean,
Eq.~\eqref{eq:S-mean-uniform}, is reliable.
 
\paragraph{The coefficients $\beta_m$.}
Table~\ref{tab:S-beta} gives the exact $\beta_m$ relative to its
leading value. For $T\geq2q^m$ the exact value exceeds the leading one,
as Eq.~\eqref{eq:S-beta-expansion} indicates. Below about $2q^m$,
$\beta_m$ decreases, and for the higher orders it changes sign.
 
The origin of these sign changes can be seen from the form of
$\beta_m$. In Eq.~\eqref{eq:S-mean-lambda}, $\beta_m$ is an alternating
sum over the number $k$ of variables, that is, an $m$-th finite
difference in $k$. Let $D(k)=k\ln q-\mathbb E[\hat H]$ be the downward
bias of the plug-in entropy of $k$ independent uniform variables. The
true entropy, $k\ln q$, is linear in $k$, and finite differences of
order $m\geq2$ vanish on linear functions, so $\beta_m$ is the $m$-th
finite difference of $D(k)$. For large samples,
$D(k)\simeq(q^k-1)/2T$ grows exponentially with $k$, and all its
finite differences are positive. When $q^k$ exceeds $T$, however, the
plug-in entropy cannot exceed $\ln T$, and $D(k)$ grows only linearly.
The finite differences of higher order then sample the bend between
the two regimes, and they take both signs. In Table~\ref{tab:S-beta},
the second differences stay positive, while those of higher order
change sign.
 
\begin{table}[h]
\centering
\caption{Exact coefficient $\beta_m(T)$ divided by its leading value
$(q-1)^m/2T$, for sample sizes relative to the number of states $q^m$
of the subset.}
\label{tab:S-beta}
\begin{tabular}{llcccc}
$q$ & $m$ & $T=q^m/2$ & $T=q^m$ & $T=2q^m$ & $T=5q^m$\\\hline
2 & 2 & $+0.69$ & $+1.32$ & $+1.37$ & $+1.11$\\
  & 3 & $-0.08$ & $+1.01$ & $+1.55$ & $+1.18$\\
  & 4 & $-0.99$ & $+0.30$ & $+1.76$ & $+1.31$\\
  & 5 & $-1.99$ & $-1.22$ & $+1.97$ & $+1.53$\\
  & 6 & $-2.46$ & $-4.37$ & $+2.06$ & $+1.91$\\[3pt]
3 & 2 & $+0.80$ & $+1.26$ & $+1.27$ & $+1.08$\\
  & 3 & $+0.61$ & $+1.24$ & $+1.37$ & $+1.12$\\
  & 4 & $+0.12$ & $+1.19$ & $+1.50$ & $+1.17$\\
  & 5 & $-0.52$ & $+1.09$ & $+1.68$ & $+1.23$\\
  & 6 & $-1.61$ & $+0.88$ & $+1.93$ & $+1.32$\\[3pt]
4 & 2 & $+0.95$ & $+1.23$ & $+1.23$ & $+1.07$\\
  & 3 & $+0.80$ & $+1.25$ & $+1.29$ & $+1.10$\\
  & 4 & $+0.61$ & $+1.28$ & $+1.37$ & $+1.12$\\
  & 5 & $+0.36$ & $+1.31$ & $+1.47$ & $+1.16$
\end{tabular}
\end{table}
 
\paragraph{The co-information.}
The only non-zero order weight of the co-information is
$\lambda_N$, so its bias is $\lambda_N\beta_N(T)$. This is the
coefficient that departs first from its leading value, and the first to
change sign as the sample shrinks. The bias of $\Omega$ and $\Sigma$,
in contrast, combines all the $\beta_m$ with weights of a single sign.
In all the cases we examined, the lower orders, whose $\beta_m$ are
still positive, outweigh the highest one.
 
\begin{figure}[h]
    \centering
    \includegraphics[width=\linewidth]{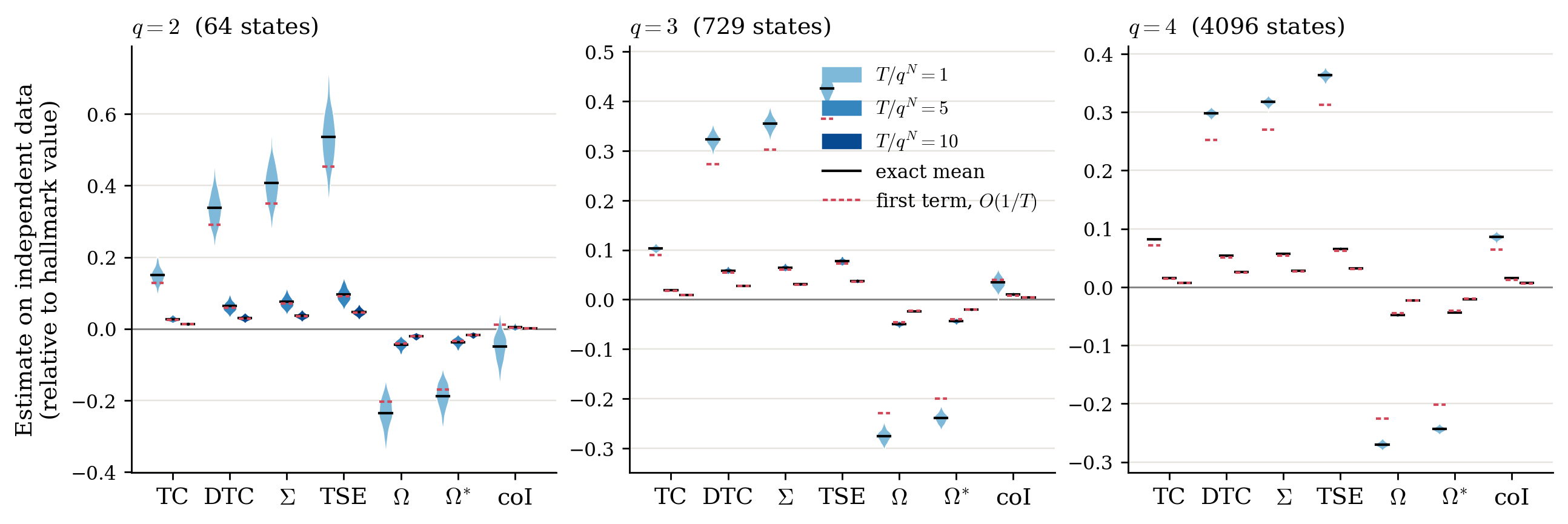}
    \caption{\textbf{Plug-in estimates on independent data, all
    measures.} Distribution of the estimates of the measures of
    Table~\ref{tab:measures} and of $\Omega^{*}$ (defined in
    Sec.~\ref{sec:design} of the main text) over $600$ data sets of
    $T=q^N$, $5q^N$ and $10q^N$ independent samples from the uniform
    distribution of $N=6$ variables with $q=2$, $3$ and $4$ states. The
    true value of every measure is zero. Estimates are divided by the
    largest absolute value of the measure at the hallmark distributions
    COPY and GXOR. Black lines mark the exact mean,
    Eq.~\eqref{eq:S-mean-uniform}, and red lines the first term
    of its expansion, Eq.~\eqref{eq:S-bias-lambda}.}
    \label{si:fig-bias}
\end{figure}

\paragraph{Simulations.}
Figure~\ref{si:fig-bias} shows the distribution of the estimates of
seven measures on independent uniform data, for $N=6$ and $q=2,3,4$,
with one, five and ten samples per state. Table~\ref{tab:S-bias}
compares, for $\Omega$, $\Sigma$ and the co-information, the
simulated mean with the exact mean and with the first term. The exact
mean agrees with the simulations in every case. The first term is about
$15\%$ too small for $\Omega$ and $\Sigma$ at one sample per state, and
$3$--$4\%$ too small at ten. For the co-information with $q=2$
and one sample per state, it has the wrong sign. The ratios of mean to
standard deviation at ten samples per state are close to
Eq.~\eqref{eq:S-ratio}.
 
\begin{table}[h]
\centering
\caption{Plug-in estimates on independent uniform data, $N=6$, in
nats: mean and standard deviation over simulated data sets ($1000$ for
$q=2,3$; $600$ for $q=4$), exact mean
(Eq.~\eqref{eq:S-mean-uniform}) and first term of
Eq.~\eqref{eq:S-bias-lambda}.}
\label{tab:S-bias}
\begin{tabular}{lllcccc}
$q$ & $T$ & measure & simulated mean & exact & first term & s.d.\\\hline
2 & $64$ ($=q^N$) & $\Omega$ & $-0.651$ & $-0.654$ & $-0.563$ & $0.108$\\
  &       & $\Sigma$ & $+1.691$ & $+1.694$ & $+1.453$ & $0.213$\\
  &       & coI       & $-0.035$ & $-0.034$ & $+0.008$ & $0.028$\\
  & $640$ ($=10q^N$) & $\Omega$ & $-0.0584$ & $-0.0587$ & $-0.0563$ & $0.0148$\\
  &       & $\Sigma$ & $+0.1491$ & $+0.1496$ & $+0.1453$ & $0.0305$\\
  &       & coI       & $+0.0010$ & $+0.0010$ & $+0.0008$ & $0.0014$\\[3pt]
3 & $729$ & $\Omega$ & $-1.208$ & $-1.209$ & $-1.010$ & $0.045$\\
  &       & $\Sigma$ & $+2.338$ & $+2.339$ & $+1.992$ & $0.081$\\
  &       & coI       & $+0.038$ & $+0.039$ & $+0.044$ & $0.013$\\
  & $7290$ & $\Omega$ & $-0.1040$ & $-0.1041$ & $-0.1010$ & $0.0064$\\
  &       & $\Sigma$ & $+0.2039$ & $+0.2042$ & $+0.1992$ & $0.0114$\\
  &       & coI       & $+0.0049$ & $+0.0049$ & $+0.0044$ & $0.0008$\\[3pt]
4 & $4096$ & $\Omega$ & $-1.497$ & $-1.498$ & $-1.252$ & $0.025$\\
  &       & $\Sigma$ & $+2.638$ & $+2.640$ & $+2.248$ & $0.042$\\
  &       & coI       & $+0.119$ & $+0.119$ & $+0.089$ & $0.006$\\
  & $40960$ & $\Omega$ & $-0.1288$ & $-0.1287$ & $-0.1252$ & $0.0030$\\
  &       & $\Sigma$ & $+0.2302$ & $+0.2301$ & $+0.2248$ & $0.0051$\\
  &       & coI       & $+0.0096$ & $+0.0096$ & $+0.0089$ & $0.0005$
\end{tabular}
\end{table}
 
\paragraph{Fewer samples than states.}
 
The simulations stop at one sample per state, but this is not where
data stop. The number of states grows as $q^N$: $N=20$ binary
variables have about $10^6$ states, and $N=40$ about $10^{12}$. For
systems of tens of variables, any realistic data set has far fewer
samples than states. The exact mean, Eq.~\eqref{eq:S-mean-uniform},
holds in this regime too. Since $\beta_m$ depends only on $q$, $m$ and
$T$, the regime is reached in the same way by reducing $T$ at fixed $N$
or by increasing $N$ at fixed $T$: a larger system adds orders with
fewer samples per state.
 
In this regime the estimates take a simple form. Consider a subset of
$k$ variables with many more states than observations, $q^k\gg T$.
Almost every observation then falls in a different state of the
subset, and the plug-in entropy of the subset is close to $\ln T$,
whatever its true value $k\ln q$. Repeated observations lower it
slightly: each of the $T(T-1)/2$ pairs of observations falls in the
same state with probability $q^{-k}$, and each such pair lowers the
entropy by about $(2/T)\ln2$.
 
\begin{figure}[h]
    \centering
    \includegraphics[width=\linewidth]{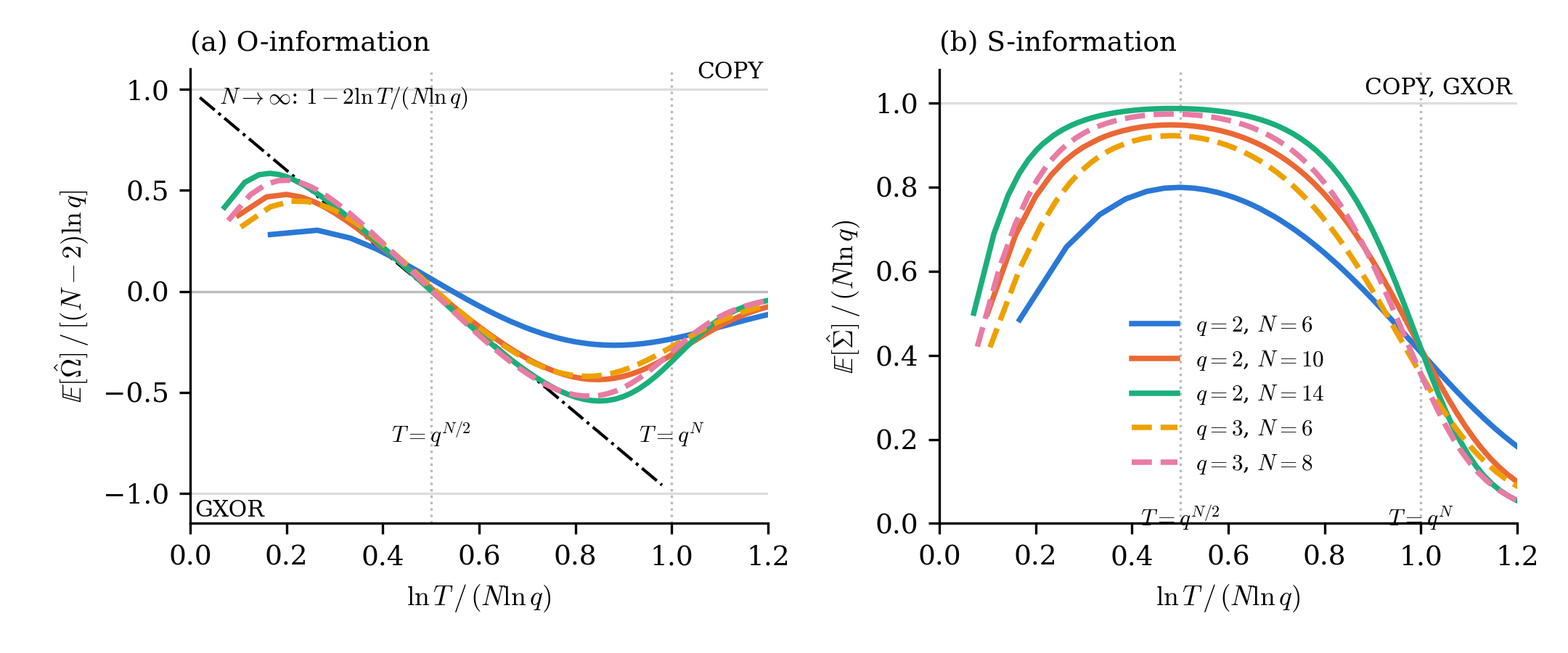}
    \caption{\textbf{Mean plug-in estimates on independent data, down to
    a few samples.} Exact mean, Eq.~\eqref{eq:S-mean-uniform}, of the
    estimates of (a) the O-information and (b) the S-information, for
    $N$ independent uniform variables with $q$ states, as a function of
    $\ln T/(N\ln q)$, which equals $1/2$ at $T=q^{N/2}$ and $1$ at one
    sample per state, $T=q^N$. Each estimate is divided by the largest
    absolute value of the measure at the hallmark distributions,
    $(N-2)\ln q$ for $\Omega$, reached at COPY ($+1$) and GXOR ($-1$),
    and $N\ln q$ for $\Sigma$, reached at both. Dash-dotted line in (a):
    limit of Eq.~\eqref{eq:S-omega-sat} for $N\to\infty$ at fixed
    $\ln T/(N\ln q)$.}
    \label{si:fig-saturation}
\end{figure}

For the O- and S-information, which involve only the entropies of
single variables, of $N-1$ variables and of the full set, this has a
direct consequence. When $q\ll T\ll q^{N-1}$, the single variables are
well sampled, but the subsets of $N-1$ and $N$ variables are saturated.
Almost every observation is then identified by the values of any $N-1$
variables. Within the sample, each variable is a function of the
others, as in COPY and in GXOR. The estimated conditional entropy of
each variable given the others vanishes, so that the estimated dual
total correlation equals the estimated joint entropy, $\ln T$. The
estimated total correlation is $\sum_i\hat H(X_i)-\ln T$. Since
$\Omega=\mathrm{TC}-\mathrm{DTC}$ and $\Sigma=\mathrm{TC}+\mathrm{DTC}$,
\begin{equation}
  \mathbb E\big[\hat\Omega\big]\simeq\sum_{i=1}^{N}\mathbb E\big[\hat H(X_i)\big]-2\ln T\,,
  \qquad
  \mathbb E\big[\hat\Sigma\big]\simeq\sum_{i=1}^{N}\mathbb E\big[\hat H(X_i)\big]\,,
  \qquad q\ll T\ll q^{N-1}\,.
  \label{eq:S-omega-sat}
\end{equation}
Repeated observations add corrections of order $N(q-1)T\ln2/q^N$.
Including them, these expressions agree with the exact mean to within
$0.025$ nats for $4\leq T\leq q^{N-1}/8$ in all the cases of
Fig.~\ref{si:fig-saturation}.
 
\paragraph{A sign reversal.}
Figure~\ref{si:fig-saturation} shows the exact mean from large samples
down to a few samples. The horizontal axis is $\ln T/(N\ln q)$, which
equals one at one sample per state and $1/2$ at $T=q^{N/2}$.
 
The bias of the O-information changes sign
(Fig.~\ref{si:fig-saturation}a). From large samples down to one sample
per state it is negative, as the order weights predict. It is most
negative near $T\simeq0.2$--$0.6\,q^N$, where it reaches $27$--$54\%$
of $|\Omega(\mathbb P_{\rm GXOR})|$ in the cases shown. For smaller
samples it increases. By Eq.~\eqref{eq:S-omega-sat}, it becomes
positive when $\sum_i\hat H(X_i)\simeq N\ln q$ exceeds $2\ln T$, that
is, below about $T\simeq q^{N/2}$. The exact crossings lie between
$q^{N/2}$ and $1.25\,q^{N/2}$. Below them, independent data appear
redundancy-dominated. For $N=20$ binary variables, this happens with
fewer than about a thousand samples.
 
The S-information, in contrast, stays positive at every sample size
(Fig.~\ref{si:fig-saturation}b). In the saturated regime it approaches
$N\ln q$, its value at COPY and at GXOR.
 
As $N$ grows, the curves approach a common shape. At fixed
$x=\ln T/(N\ln q)$, with $0<x<1$, Eq.~\eqref{eq:S-omega-sat} gives
$\mathbb E[\hat\Omega]/[(N-2)\ln q]\to1-2x$ and
$\mathbb E[\hat\Sigma]/(N\ln q)\to1$ (dash-dotted line in
Fig.~\ref{si:fig-saturation}a). None of these features appears in the
expansion for large samples, Eq.~\eqref{eq:S-bias-lambda}, which
predicts a bias that grows monotonically as $1/T$.
 
\subsection{Beyond independent uniform samples}
\label{si:bias-beyond}
 
The exact mean of Eq.~\eqref{eq:S-mean-uniform} assumes independent
samples of independent variables with uniform marginals. Real data
usually violate the last two assumptions. A full treatment of these
effects is beyond the scope of this work. Here we only illustrate,
with two examples, that both can change the bias considerably, and in
opposite directions.
 
\paragraph{Non-uniform marginals.}
Uniform marginals are the exception in data. Binarized neural activity,
for instance, is typically sparse: in short time bins, most variables
are inactive most of the time. For independent variables with
arbitrary marginals, the exact mean is still given by
Eq.~\eqref{eq:S-mean-general}, with
$\mathbb P(\mathbf x^{\mathbf a})=\prod_{i\in\mathbf a}\mathbb P(x_i)$,
and it requires only the single-variable marginals.
Table~\ref{tab:S-marginals} compares it with the uniform case for
$N=6$.
 
Skewed marginals make many joint states so rare that they are almost
never observed, and the system then behaves as if it had fewer states.
At realistic sample sizes the bias is therefore smaller than for
uniform marginals: by a factor of two to three at one sample per state
for mildly skewed marginals, and by two orders of magnitude for sparse
binary variables that are active $5\%$ of the time. Only when every
joint state is well sampled does the bias approach its value for
uniform marginals, to within a few percent. A correction computed for
uniform marginals is therefore too large. For the O-information, this
is conservative for claims of synergy, but it can make independent data
appear redundancy-dominated.

\begin{table}[h]
\centering
\caption{Exact mean of the plug-in estimates of $\Omega$ and $\Sigma$
on independent data, $N=6$ variables, in nats, for one, ten and one
hundred samples per state, $T/q^N$. Graded binary marginals:
$\mathbb P(x_i=1)=0.5,0.4,0.3,0.2,0.15,0.1$. Sparse binary marginals:
$\mathbb P(x_i=1)=0.05$ for every variable. Ternary marginals: the
probabilities of the three states, the same for every variable.}
\label{tab:S-marginals}
\begin{tabular}{llcccccc}
 & & \multicolumn{3}{c}{$\Omega$} & \multicolumn{3}{c}{$\Sigma$}\\
$q$ & marginals & $T=q^N$ & $10\,q^N$ & $100\,q^N$ & $T=q^N$ & $10\,q^N$ & $100\,q^N$\\\hline
2 & uniform          & $-0.654$ & $-0.0587$ & $-0.0056$ & $+1.694$ & $+0.1496$ & $+0.0146$\\
  & graded           & $-0.208$ & $-0.0545$ & $-0.0060$ & $+0.862$ & $+0.1459$ & $+0.0151$\\
  & sparse ($0.05$)  & $-0.003$ & $-0.0062$ & $-0.0022$ & $+0.159$ & $+0.0461$ & $+0.0086$\\[3pt]
3 & uniform          & $-1.209$ & $-0.1041$ & $-0.0101$ & $+2.339$ & $+0.2042$ & $+0.0200$\\
  & $(0.6,0.3,0.1)$  & $-0.501$ & $-0.0961$ & $-0.0105$ & $+1.194$ & $+0.1936$ & $+0.0205$\\
  & $(0.8,0.15,0.05)$& $-0.154$ & $-0.0467$ & $-0.0082$ & $+0.505$ & $+0.1117$ & $+0.0171$
\end{tabular}
\end{table}
 
\paragraph{Temporally correlated samples.}
The samples of a time series are rarely independent.
Table~\ref{tab:S-autocorr} shows simulations for $N=6$ independent
binary variables, each of which keeps its previous value with
probability $s$ and is otherwise drawn anew. Correlated samples carry
less information than independent ones, and the bias increases. For
$T=5000$, the bias of $\Omega$ is multiplied by $1.35$ for $s=0.6$ and
by $5$ for $s=0.9$, and that of $\Sigma$ by $1.5$ and $6$. When the
effective number of independent samples, roughly $T(1-s)/(1+s)$, falls
below the number of states, the estimates enter the small-sample
regime of Sec.~\ref{si:bias-numerics}. This is the case for $s=0.9$
and $T=500$, with about $26$ effective samples for $64$ states.
 
\begin{table}[h]
\centering
\caption{Plug-in estimates on temporally correlated data: $N=6$
independent binary variables, each keeping its previous value with
probability $s$. Simulated mean in nats ($2000$ data sets for $T=500$,
$600$ for $T=5000$; standard errors below $2\%$ of the mean), and its
ratio to the mean for independent samples ($s=0$).}
\label{tab:S-autocorr}
\begin{tabular}{rrcccc}
 & & \multicolumn{2}{c}{$\Omega$} & \multicolumn{2}{c}{$\Sigma$}\\
$T$ & $s$ & mean & ratio & mean & ratio\\\hline
$500$  & $0$   & $-0.0759$ & $1$    & $+0.1931$ & $1$\\
       & $0.3$ & $-0.0780$ & $1.03$ & $+0.2042$ & $1.06$\\
       & $0.6$ & $-0.1007$ & $1.33$ & $+0.2845$ & $1.47$\\
       & $0.9$ & $-0.3018$ & $3.98$ & $+1.0113$ & $5.24$\\[3pt]
$5000$ & $0$   & $-0.0071$ & $1$    & $+0.0184$ & $1$\\
       & $0.3$ & $-0.0075$ & $1.06$ & $+0.0200$ & $1.09$\\
       & $0.6$ & $-0.0096$ & $1.35$ & $+0.0276$ & $1.50$\\
       & $0.9$ & $-0.0356$ & $5.01$ & $+0.1110$ & $6.03$
\end{tabular}
\end{table}
 
\paragraph{Open questions.}
These examples show that the bias under uniformity, which we treat
exactly, is not the end of the story. The bias depends on the marginals
and on the temporal correlations, which must be estimated from the same
data, and a corrected estimate must still be compared with its spread.
An analytical null model that includes these effects, that is, the
distribution of $\hat\phi$ for independent variables with the marginals
and the temporal correlations of the data, is left for future work.
 
\newpage
 
\section{Sampling bias for Gaussian variables}
\label{si:gaussian-bias}
 
Section~\ref{sec:bias} of the main text gives the exact mean of the
plug-in estimate of any measure on independent discrete data. Here we
derive the corresponding result for Gaussian variables. The mean is
again exact and is governed by the order weights, but the orders enter
in a different way: interdependence of order $m$ contributes to the
bias only at order $T^{-(m-1)}$ in the sample size.
 
\subsection{Estimator}
 
Let $\mathbf x_1,\dots,\mathbf x_T$ be independent samples of an
$N$-variate Gaussian with covariance matrix $C$, and let
\begin{equation}
  S=\frac1n\sum_{t=1}^{T}(\mathbf x_t-\bar{\mathbf x})(\mathbf x_t-\bar{\mathbf x})^{\!\top},
  \qquad n=T-1\,,
\end{equation}
be the sample covariance ($n=T$ if the mean is known and not
estimated). The plug-in estimate replaces $C$ by $S$ in every entropy,
$\hat H(\mathbf X^{\mathbf a})=\tfrac12\ln\det(2\pi e\,S_{\mathbf a})$,
where $S_{\mathbf a}$ is the block of $S$ on the subset $\mathbf a$,
and
\begin{equation}
  \hat\phi=\sum_{k=1}^{N}c_k\sum_{|\mathbf a|=k}\hat H(\mathbf X^{\mathbf a})\,.
\end{equation}
It requires $T>N$, so that $S$ is non-singular.
 
\subsection{Exact mean}
 
For every subset $\mathbf a$ of $k$ variables, $n\,S_{\mathbf a}$
follows a Wishart distribution with $n$ degrees of freedom and scale
matrix $C_{\mathbf a}$. The determinant of a Wishart matrix is
distributed as $\det C_{\mathbf a}$ times a product of independent
$\chi^2$ variables with $n,n-1,\dots,n-k+1$ degrees of
freedom~\cite{Muirhead1982-ix}, so that
\begin{equation}
  \mathbb E\big[\ln\det S_{\mathbf a}\big]-\ln\det C_{\mathbf a}
  =\sum_{i=0}^{k-1}\psi\Big(\frac{n-i}2\Big)+k\ln\frac2n\,,
  \label{eq:S-wishart}
\end{equation}
with $\psi$ the digamma function. The right-hand side depends on the
subset only through its size, and not on $C$. Since
$\hat H(\mathbf X^{\mathbf a})-H(\mathbf X^{\mathbf a})
=\tfrac12\big[\ln\det S_{\mathbf a}-\ln\det C_{\mathbf a}\big]$,
every subset of $k$ variables has the same downward entropy bias,
\begin{equation}
  D(k)=H(\mathbf X^{\mathbf a})-\mathbb E\big[\hat H(\mathbf X^{\mathbf a})\big]
  =-\frac12\Big[\sum_{i=0}^{k-1}\psi\Big(\frac{n-i}2\Big)+k\ln\frac2n\Big]\,,
  \qquad |\mathbf a|=k\,,
  \label{eq:S-gauss-D}
\end{equation}
with $D(0)=0$. This is the Gaussian counterpart of the entropy deficit
$D(k)$ of Sec.~\ref{si:bias-numerics}. Summing over the $\binom Nk$
subsets of each size,
\begin{equation*}
  \mathbb E\big[\hat\phi\big]-\phi=-\sum_{k=1}^{N}c_k\binom Nk\,D(k)\,.
\end{equation*}
 
To express this bias through the order weights, we proceed as for
discrete variables (Eq.~\eqref{eq:S-mean-lambda}). We insert
$c_k=-\sum_{m=k}^{N}(-1)^{m-k}\binom{N-k}{m-k}\lambda_m$
(Eq.~\eqref{eq:c-from-lambda}), exchange the sums and use
$\binom Nk\binom{N-k}{m-k}=\binom Nm\binom mk$:
\begin{equation*}
  \mathbb E\big[\hat\phi\big]-\phi
  =\sum_{m=2}^{N}\lambda_m\binom Nm\,\beta^{\rm G}_m(n)\,,
  \qquad
  \beta^{\rm G}_m(n)=\sum_{k=0}^{m}(-1)^{m-k}\binom mk\,D(k)\,.
\end{equation*}
The term $m=1$ vanishes because $\lambda_1=0$. As in the discrete
case, $\beta^{\rm G}_m$ is the $m$-th finite difference of $D(k)$, and
it is the bias of the estimated interdependence $\kappa_S$ of a subset
$S$ of $m$ variables.
 
The finite difference can be carried out explicitly. One difference
turns the sum over $i$ in Eq.~\eqref{eq:S-gauss-D} into a single term,
\begin{equation*}
  D(k+1)-D(k)=-\frac12\Big[\psi\Big(\frac{n-k}2\Big)+\ln\frac2n\Big]\,.
\end{equation*}
The $m$-th difference of $D$ is therefore the $(m-1)$-th difference of
this term. The constant $\ln(2/n)$ drops out for $m\geq2$, since
finite differences remove constants. Hence
\begin{equation}
  \boxed{\;\mathbb E\big[\hat\phi\big]-\phi
  =\sum_{m=2}^{N}\lambda_m\binom Nm\,\beta^{\rm G}_m(n)\,,
  \qquad
  \beta^{\rm G}_m(n)=\frac12\sum_{j=0}^{m-1}(-1)^{m-j}\binom{m-1}{j}\,
  \psi\Big(\frac{n-j}2\Big)\;}
  \label{eq:S-gauss-exact}
\end{equation}
for every sample size $T>N$. For instance,
$\beta^{\rm G}_2=\tfrac12\big[\psi\big(\tfrac n2\big)-\psi\big(\tfrac{n-1}2\big)\big]$
and
$\beta^{\rm G}_3=\tfrac12\big[2\psi\big(\tfrac{n-1}2\big)-\psi\big(\tfrac n2\big)-\psi\big(\tfrac{n-2}2\big)\big]$.
Equation~\eqref{eq:S-gauss-exact} has the form of the discrete result,
Eq.~\eqref{eq:S-mean-lambda}, with $\beta_m(T)$ replaced by
$\beta^{\rm G}_m(n)$.
 
Two properties distinguish this result from the discrete one. First, it
holds for every Gaussian distribution, not only for independent
variables: the bias depends on $N$ and $T$ alone. Second, there is no
counterpart of the number of states. The correction of each Gaussian
entropy by Eq.~\eqref{eq:S-wishart} is standard~\cite{Ince2017};
Eq.~\eqref{eq:S-gauss-exact} is its combination over the entropies of
a measure.
 
\subsection{Expansion for large samples}
 
By Eq.~\eqref{eq:S-gauss-exact}, $\beta^{\rm G}_m$ is, up to the factor
$-1/2$, a finite difference of order $m-1$, in $j$, of the function
$\psi\big(\tfrac{n-j}2\big)$, evaluated at $j=0$. Finite differences of
order one or higher remove every term that does not depend on $j$. We
can therefore subtract $\psi(n/2)$ from each term of
Eq.~\eqref{eq:S-gauss-exact} without changing $\beta^{\rm G}_m$. For
large $n$, the digamma function has the expansion
$\psi(x)=\ln x-1/2x-1/12x^2+O(x^{-4})$, which gives
\begin{equation*}
  \psi\Big(\frac{n-j}2\Big)-\psi\Big(\frac n2\Big)
  =\ln\Big(1-\frac jn\Big)-\frac1{n-j}+\frac1n+O(n^{-3})
  =-\frac jn-\frac{j(j+2)}{2n^2}+O(n^{-3})\,.
\end{equation*}
 
The term of order $n^{-p}$ is a polynomial of degree $p$ in $j$. Its
highest power, $-j^p/(p\,n^p)$, comes from the logarithm. A finite
difference of order $m-1$ removes every polynomial of degree below
$m-1$, and turns $j^{m-1}$ into $(m-1)!$. The first term that survives
in $\beta^{\rm G}_m$ is therefore that of order $n^{-(m-1)}$, and
\begin{equation}
  \beta^{\rm G}_m(n)=\frac{(m-2)!}{2\,n^{m-1}}\Big[1+O\big(n^{-1}\big)\Big]\,,
  \qquad
  \mathbb E\big[\hat\phi\big]-\phi
  =\sum_{m=2}^{N}\lambda_m\binom Nm
  \Big[\frac{(m-2)!}{2\,n^{m-1}}+O\big(n^{-m}\big)\Big]\,.
  \label{eq:S-gauss-orders}
\end{equation}
The weight $\lambda_m$ thus first appears at order $n^{-(m-1)}$. The
two lowest coefficients, to second order, are
$\beta^{\rm G}_2=1/2n+3/4n^2$ and $\beta^{\rm G}_3=1/2n^2$, so that
\begin{equation}
  \mathbb E\big[\hat\phi\big]-\phi
  =\frac{\lambda_2}{2n}\binom N2
  +\frac{1}{4n^2}\Big[2\lambda_3\binom N3+3\lambda_2\binom N2\Big]
  +O(n^{-3})\,.
  \label{eq:S-gauss-expansion}
\end{equation}
In the discrete case, by contrast, every coefficient is of order $1/T$,
$\beta_m(T)\simeq(q-1)^m/2T$ (Eq.~\eqref{eq:S-beta-expansion}).
 
This hierarchy has a direct reading in the walk expansion of the
main text (Eq.~\eqref{eq:gauss-walks}). Rescaling a variable $X_i$ adds the
same term to the entropy of every subset that contains it. This is a
single-variable term, and it cancels in $\phi$ because $\lambda_1=0$.
The estimate $\hat\phi$ is therefore the value of $\phi$ for
standardized variables with correlation matrix $\mathbb I+r$, where
$r_{ij}$ is the sample (Pearson) correlation between $X_i$ and $X_j$.
Equation~\eqref{eq:gauss-walks} then applies to the estimate, with
$W_{ij}$ replaced by $r_{ij}$. On independent data the true
correlations vanish, and the sample correlations are the only source of
the estimate. Each of them has mean zero and variance
$\mathbb E\,r_{ij}^2=1/n$, so it is of order $n^{-1/2}$. Walks of length
two give $\tfrac12\lambda_2\sum_{i<j}r_{ij}^2$, whose mean,
$\lambda_2\binom N2/2n$, is the first term of
Eq.~\eqref{eq:S-gauss-expansion}. A closed walk that visits $m$
variables uses at least $m-1$ distinct pairs, and its mean is of order
$n^{-(m-1)}$ or smaller. Sampling noise of Gaussian variables is thus
pairwise, and it reaches the weight $\lambda_m$ only through
combinations of $m-1$ or more pair fluctuations. In the discrete case,
the empirical distribution has noise directions of every weight, all
of variance $1/T$, which is why every $\beta_m$ is of order $1/T$.
 
\subsection{Consequences for the measures}
 
\paragraph{Measures with $\lambda_2\neq0$.} The total correlation, the
dual total correlation, the S-information and the TSE complexity have
$\lambda_2>0$ and are biased upwards at order $1/T$, by
$\lambda_2\binom N2/2n$. Their fluctuations are also set by the walks of
length two. To leading order,
\begin{equation*}
  \hat\phi\simeq\frac12\lambda_2\sum_{i<j}r_{ij}^2\,,
\end{equation*}
and the walks of length three add corrections of order $n^{-3/2}$. On
independent data, $\sqrt n\,r_{ij}$ is asymptotically a standard
Gaussian variable. Two different pairs always have a variable that belongs to only one of
them. Changing the sign of that variable changes the sign of one sample
correlation and leaves the other unchanged, so the sample correlations
of different pairs are uncorrelated. Being asymptotically jointly
Gaussian, they are asymptotically independent. Each $n\,r_{ij}^2$ is
then a $\chi^2$ variable with one degree of freedom, with mean one and
variance two, and $n\hat\phi$ is $\tfrac12\lambda_2$ times a $\chi^2$
variable with $\binom N2$ degrees of freedom. Hence
\begin{equation}
  \mathrm{Var}\big[\hat\phi\big]\simeq\frac{\lambda_2^2}{2n^2}\binom N2\,,
  \qquad
  \frac{\mathbb E[\hat\phi]}{\sqrt{\mathrm{Var}[\hat\phi]}}
  \simeq\sqrt{\tfrac12\tbinom N2}\,.
  \label{eq:S-gauss-ratio2}
\end{equation}
As in the discrete case, the ratio of the mean to the standard
deviation does not decrease with the sample size; it equals $2.7$ for
$N=6$ and $4.7$ for $N=10$.

\paragraph{Measures with $\lambda_2=0$.} The O-information and
$\Omega^{*}$ have no bias at order $1/T$. Their leading bias is
$\lambda_3\binom N3/2n^2$, negative, towards synergy, as in the
discrete case, but smaller by a factor of order $N/n$ than the bias of
the measures above. Their fluctuations come from the walks of length
three, which go around the three pairs of a triangle of variables. To
leading order,
\begin{equation*}
  \hat\phi\simeq-\lambda_3\sum_{i<j<k}r_{ij}\,r_{ik}\,r_{jk}\,.
\end{equation*}
On independent data, each product has variance close to $1/n^3$. Two
different triangles always have a variable that belongs to only one of
them, and changing its sign changes the sign of only one of the two
products. The products of different triangles are therefore
uncorrelated to this order, and
\begin{equation}
  \mathrm{Var}\big[\hat\phi\big]\simeq\frac{\lambda_3^2}{n^3}\binom N3\,,
  \qquad
  \frac{\mathbb E[\hat\phi]}{\sqrt{\mathrm{Var}[\hat\phi]}}
  \simeq-\frac12\sqrt{\tbinom N3\Big/n}\,,
  \label{eq:S-gauss-ratio3}
\end{equation}
which does decrease with the sample size. It falls below one in
absolute value once $T$ exceeds about $\binom N3/4$, that is about $30$
samples for $N=10$ and $290$ for $N=20$. Beyond this sample size the
bias of the Gaussian estimate of the O-information is smaller than its
fluctuations. The discrete plug-in estimate does not have this property.
 
\paragraph{Co-information.} Its only weight is $\lambda_N$,
and by Eq.~\eqref{eq:S-gauss-orders} its bias is
$\lambda_N\,(N-2)!/2n^{N-1}$, negligible in practice for $N\geq4$.
\subsection{Numerical check}
 
\begin{figure}[h]
    \centering
    \includegraphics[width=\linewidth]{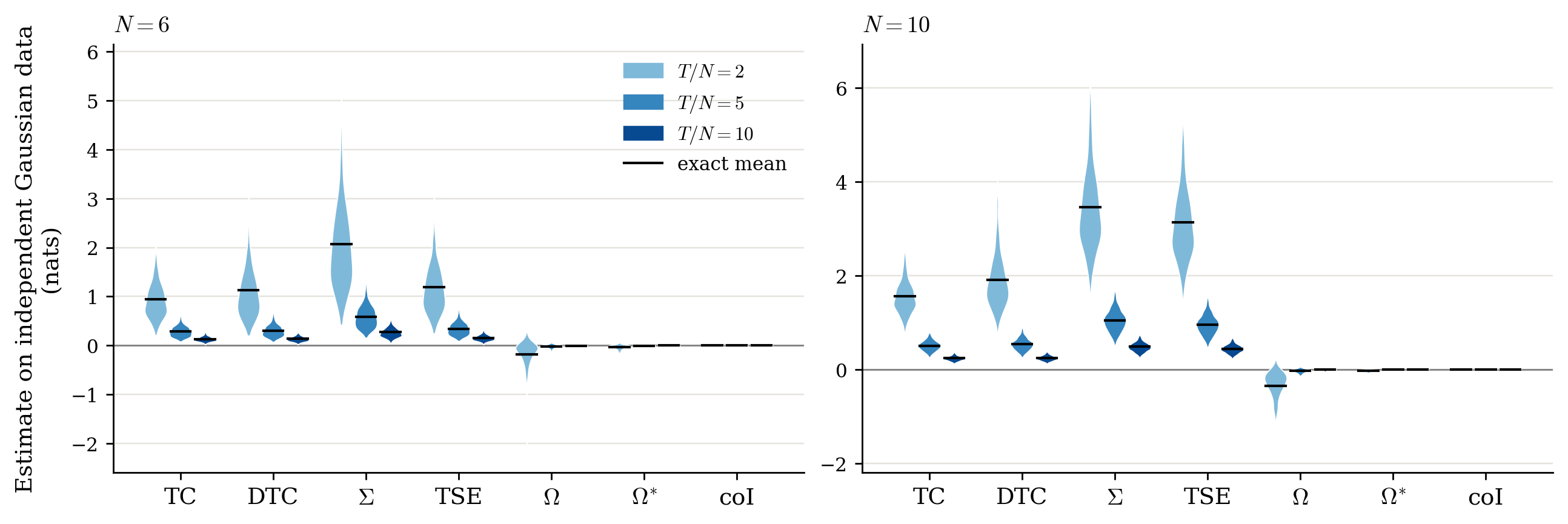}
    \caption{\textbf{Plug-in estimates on independent Gaussian data.}
    Distribution of the estimates of seven measures over $600$ data
    sets of $T=2N$, $5N$ and $10N$ independent samples of $N=6$ (left)
    and $N=10$ (right) independent Gaussian variables, in nats. The
    true value of every measure is zero. Black lines mark the exact
    mean, Eq.~\eqref{eq:S-gauss-exact}.}
    \label{si:fig-gaussian-bias}
\end{figure}

Figure~\ref{si:fig-gaussian-bias} shows the distribution of the
estimates on independent Gaussian data for $N=6$ and $N=10$ and sample
sizes of $2$, $5$ and $10$ samples per variable, together with
Eq.~\eqref{eq:S-gauss-exact}. Table~\ref{tab:S-gauss} lists the values
for $\Sigma$ and $\Omega$. The simulated means agree with the exact
ones within about two standard errors, and the ratios of
Eqs.~\eqref{eq:S-gauss-ratio2} and \eqref{eq:S-gauss-ratio3} are
approached as $T$ grows. We also checked that the bias does not depend on the distribution: for
three Gaussians with random, strongly correlated covariance matrices,
$C=AA^{\top}$ with $A$ a random Gaussian matrix ($N=6$, $T=30$,
$2\times10^4$ data sets each), the mean of $\hat\phi-\phi$ agrees with
Eq.~\eqref{eq:S-gauss-exact} within about two standard errors for TC,
DTC, $\Sigma$, $\Omega$ and the co-information.
 
\begin{table}[h]
\centering
\caption{Plug-in estimates on independent Gaussian data, in nats:
exact mean (Eq.~\eqref{eq:S-gauss-exact}), and mean and standard
deviation over $1000$ simulated data sets.}
\label{tab:S-gauss}
\begin{tabular}{llcccccc}
 & & \multicolumn{3}{c}{$\Sigma$} & \multicolumn{3}{c}{$\Omega$}\\
$N$ & $T$ & exact & mean & s.d. & exact & mean & s.d.\\\hline
6  & 12  & $2.065$ & $2.040$ & $0.864$ & $-0.1865$ & $-0.1812$ & $0.2761$\\
   & 30  & $0.590$ & $0.584$ & $0.224$ & $-0.0154$ & $-0.0137$ & $0.0364$\\
   & 60  & $0.270$ & $0.268$ & $0.097$ & $-0.0032$ & $-0.0032$ & $0.0112$\\
10 & 20  & $3.458$ & $3.519$ & $0.883$ & $-0.3506$ & $-0.3573$ & $0.3326$\\
   & 50  & $1.038$ & $1.039$ & $0.232$ & $-0.0319$ & $-0.0303$ & $0.0430$\\
   & 100 & $0.482$ & $0.484$ & $0.101$ & $-0.0069$ & $-0.0070$ & $0.0129$
\end{tabular}
\end{table}
 
\subsection{Scope}
 
Equation~\eqref{eq:S-gauss-exact} gives the mean of the estimate for
independent samples of a Gaussian distribution, and subtracting it
removes the bias for every such distribution. It does not give the
spread of the estimate, which does depend on the covariance matrix: in the correlated examples above the standard deviation of $\hat\Omega$
is $9$ to $14$ times larger than for independent variables at the same
$N$ and $T$. It also assumes independent samples; temporal correlations reduce
the effective number of samples and increase both the bias and the
spread. Finally, it concerns Gaussian data. When the Gaussian
estimator is applied to other data, for instance after a
rank-based transformation of each variable to a Gaussian
marginal~\cite{Ince2017}, the result holds only to the extent that the
joint distribution of the transformed variables is Gaussian.

\newpage

\section{A limitation of entropy-based measures: dyadic and triadic dependence}
\label{si:dyadic-triadic}
 
Every measure considered in the main text is a linear combination of
the entropies of subsets of variables. Two distributions with the same
subset entropies therefore receive the same value from all of them,
whatever the coefficients. This section illustrates the limitation
with the example of James and Crutchfield~\cite{James2017} and shows,
in the Fourier representation, what information the entropies discard.
 
\subsection{The two distributions}
 
Consider $N=3$ variables $X,Y,Z$ with $q=4$ states, and write each
state as two bits, $x=2x_0+x_1$. The dyadic and triadic distributions
of Ref.~\cite{James2017} are uniform over the eight joint states that
satisfy
\begin{align}
  \text{dyadic:}\quad & X_0=Y_1\,,\quad Y_0=Z_1\,,\quad Z_0=X_1\,;\\
  \text{triadic:}\quad & X_0+Y_0+Z_0=0 \pmod 2\,,\quad X_1=Y_1=Z_1\,.
\end{align}
In the first, each pair of variables shares one bit. In the second, the
three variables share one bit and their other bits obey a parity rule,
a dependence that involves the three variables jointly. In both
distributions every variable is uniform over its $4$ states, every pair
over $8$ of its $16$ states, and the triple over $8$ of its $64$
states. The entropies are $2$, $3$ and $3$ bits in both, so any
combination $\sum_{\mathbf a}c_{\mathbf a}H(\mathbf X^{\mathbf a})$
takes the same value on the two, whether or not it is
labeling-symmetric. In the decomposition of Eq.~\eqref{eq:phi-kappa},
both have $\kappa_S=\ln2$ for every pair and $\kappa_{XYZ}=0$, and
$\phi=3\lambda_2\ln2$ for every measure of the class: no choice of
order weights separates them.
 
\subsection{Different Fourier components, equal sums}
 
The two distributions differ already in their Fourier coefficients
$\hat\rho(\mathbf r)$, $\mathbf r\in\mathbb Z_4^3$, which occupy
different directions (Table~\ref{tab:S-dt}).
 
\begin{table}[h]
\centering
\caption{Non-zero Fourier coefficients of the dyadic and triadic
distributions, by weight.}
\label{tab:S-dt}
\begin{tabular}{lll}
 & weight 2 & weight 3\\\hline
dyadic & $6$ directions, $|\hat\rho|^2=\tfrac12$: & $20$ directions,\\
 & $(1,2,0),(3,2,0),(0,1,2),(0,3,2),(2,0,1),(2,0,3)$ & $\sum|\hat\rho|^2=4$\\[3pt]
triadic & $3$ directions, $|\hat\rho|^2=1$: & $8$ directions, $|\hat\rho|^2=\tfrac12$:\\
 & $(2,2,0),(0,2,2),(2,0,2)$ & all entries odd
\end{tabular}
\end{table}
 
The entropies retain only sums of these coefficients. A marginal that
is uniform on its support has entropy
$-\ln\sum_{\mathbf x}\mathbb P(\mathbf x)^2$, and by Parseval's
identity and Eq.~\eqref{eq:marginal-fourier} of the Methods,
\begin{equation}
  H(\mathbf X^{\mathbf a})=|\mathbf a|\ln q
  -\ln\Big[1+\sum_{\mathbf r\neq\mathbf 0:\,a(\mathbf r)\subseteq\mathbf a}
  |\hat\rho(\mathbf r)|^2\Big]\,.
  \label{eq:S-dt-entropy}
\end{equation}
For both distributions the sum is $1$ for each pair and $3+4=7$ for
the triple. Their order profiles coincide, $\chi^2_2=3$ and
$\chi^2_3=4$, although the directions that carry them do not. The
entropy of a subset records how much of the distribution lies in the
directions supported inside it, and not which directions these are nor
how they are related.
 
That relation is what distinguishes the two structures. In the dyadic
distribution the coefficients of weight three are fixed by those of
weight two: it is the distribution of maximum entropy given its
pairwise marginals. In the triadic distribution the pairwise marginals
leave the parity of $(X_0,Y_0,Z_0)$ undetermined, and the
maximum-entropy distribution with the same pairwise marginals has one
more bit of entropy. This is the hierarchical decomposition of
Refs.~\cite{Amari2001,Schneidman2003}, which Ref.~\cite{James2017}
shows to separate the two cases; for distributions of this type it can
be read from the components of each weight~\cite{Zhou2008}. In the
terms of the main text, the weight-three components of the dyadic
distribution are emergent, and the triadic distribution has a direct
one. The distinction is made on $\ln\mathbb P$ and is not contained in
the entropies.
 
\subsection{The limitation is not specific to deterministic rules}
 
The two distributions above have support on $8$ of $64$ states, which
might suggest that the coincidence is an artifact of deterministic
constraints. It is not.
 
First, mixing either distribution with the uniform one, a
regularization used in Ref.~\cite{Jansma2023}, preserves the
coincidence: the marginals of
$(1-\varepsilon)\,\mathbb U+\varepsilon\,\mathbb P$ take two values on
sets of the same sizes in the two cases, so all subset entropies agree
for every $\varepsilon\in[0,1]$.
 
Second, the same happens for maximum-entropy distributions with finite
couplings. With $s(x)=(-1)^x$, let
\begin{align}
  \mathbb P^{\rm dy}_{J}&\propto
  \exp\big\{J\,[s(X_0)s(Y_1)+s(Y_0)s(Z_1)+s(Z_0)s(X_1)]\big\}\,,\\
  \mathbb P^{\rm tri}_{J_3,J_2}&\propto
  \exp\big\{J_3\,s(X_0)s(Y_0)s(Z_0)
  +J_2\,[s(X_1)s(Y_1)+s(Y_1)s(Z_1)+s(X_1)s(Z_1)]\big\}\,,
\end{align}
which have full support and tend to the dyadic and triadic
distributions as the couplings grow. The first contains only pairwise
terms and has $\kappa_{XYZ}=0$ for every $J$. In the second, the
three-variable term contributes a positive $\kappa_{XYZ}$ and the
pairwise terms a negative one, and for every $J_3$ there is a value of
$J_2$ at which the two cancel. At that point all the subset entropies
of $\mathbb P^{\rm tri}$ equal those of $\mathbb P^{\rm dy}$ for a
suitable $J$ (Table~\ref{tab:S-dt-family}). The distributions of
Ref.~\cite{James2017} are thus the end of a one-parameter family of
pairs, one member with pairwise components only and the other with a
direct three-variable component, that no measure built from entropies
distinguishes.
 
\begin{table}[h]
\centering
\caption{Pairs of distributions with full support and identical subset
entropies. Single variables have $2$ bits in every case; the entropies
of the two members of each pair agree to six digits.}
\label{tab:S-dt-family}
\begin{tabular}{ccccc}
\multicolumn{2}{c}{$\mathbb P^{\rm tri}$} & $\mathbb P^{\rm dy}$ & \multicolumn{2}{c}{entropy (bits)}\\
$J_3$ & $J_2$ & $J$ & each pair & triple\\\hline
$0.3$ & $0.325$ & $0.424$ & $3.8813$ & $5.6440$\\
$1.0$ & $0.737$ & $1.152$ & $3.4389$ & $4.3167$\\
$2.0$ & $1.256$ & $2.169$ & $3.0995$ & $3.2985$\\
$\infty$ & $\infty$ & $\infty$ & $3$ & $3$
\end{tabular}
\end{table}
 
\bibliography{sn-bibliography}